\documentclass[11pt,a4paper]{article}
\usepackage{jheppub}
\usepackage[T1]{fontenc}
\usepackage{lmodern}
\usepackage{amsmath,amssymb,mathrsfs,booktabs,adjustbox,microtype,xcolor,graphicx,placeins}
\DeclareFontFamily{U}{rsfs}{\skewchar\font127 }
\DeclareFontShape{U}{rsfs}{m}{n}{<-6.5>rsfs5 <6.5-8>rsfs7 <8->rsfs10}{}
\newcommand{\cD}{\mathcal D}
\newcommand{\cL}{\mathcal L}
\numberwithin{equation}{section}
\definecolor{bmb}{HTML}{165C91}
\definecolor{bmg}{HTML}{12766E}

\title{Gravitons and membranes from protected inner products in BMN and ADHM theory}
\author{Ren-Jie Ying}
\affiliation{Peking University, Beijing 100871, China}
\emailAdd{2400018511@stu.pku.edu.cn}

\abstract{How do graviton interactions and the geometry sourced by many
	membranes emerge from the same microscopic degrees of freedom?
	We study protected inner products in the BMN matrix model and a
	large-charge sector of three-dimensional ADHM theory. At BMN
	ranks two and three, a quadratic observable selects a one-particle
	state among the degenerate vacua at any positive mass. As we
	remove the harmonic trap at fixed longitudinal momentum,
	interference among magnetic flux sectors in ADHM theory reproduces
	the tree-level supergravity three-point coefficient for every
	division of the momentum. These coefficients fix the leading
	extremal coupling of one ordinary trace to any fixed number of
	traces. At fixed mass and large BMN rank, we compute how the
	cost of splitting a single membrane in the lowest stack depends
	on the momentum fraction carried by either fragment. For regular
	Lin--Maldacena solutions with finitely many disks, this limiting
	curve determines the entire geometry in units set by the lowest
	stack.
	The same curve tells us how to tune an empty trap to reproduce
	the leading normalized overlaps of light particles in the geometry
	sourced by all the membranes.}

\hypersetup{pdfauthor={Ren-Jie Ying},pdftitle={Gravitons and membranes from protected inner products in BMN and ADHM theory},linkcolor=bmb,citecolor=bmg,urlcolor=bmb}
\makeatletter
\let\BMNtocsubsection\l@subsection
\renewcommand{\l@subsection}[2]{\vskip 3.5pt\BMNtocsubsection{#1}{#2}}
\makeatother
\renewcommand{\beforetochook}{%
	\pagestyle{myplain}\pagenumbering{roman}\begingroup
	\raggedbottom\linespread{1.14}\normalsize\setlength{\parskip}{0pt}%
	\setcounter{tocdepth}{2}}
\newcommand{\BMNtocbreak}{\par\bigskip\hrule\clearpage\hrule\section*{\contentsname}}
\renewcommand{\afterTocSpace}{\par\bigskip\endgroup}
\renewcommand{\afterTocRuleSpace}{\clearpage}
\begin{document}
	\maketitle
	\linespread{1.14}\selectfont
	\setlength{\parskip}{2pt plus 0.8pt minus 0.5pt}
	\setlength{\jot}{4pt}
	\setlength{\abovedisplayskip}{12pt plus 2pt minus 4pt}
	\setlength{\belowdisplayskip}{12pt plus 2pt minus 4pt}
	\raggedbottom
	
	\section{Introduction}\label{sec:introduction}
	
	Consider two units of momentum around a null circle. We can give
	both to a single graviton, or one to each of two gravitons. In
	matrix theory both systems are described by the same quantum
	mechanics of $2\times 2$ matrices. How do we prepare these two
	states, and what can their overlap tell us about the
	gravitational interaction?
	
	The question goes back to the interpretation of the continuous
	spectrum of the supersymmetric matrix Hamiltonian~\cite{n14}. In
	the proposal of Banks, Fischler, Shenker and Susskind
	(BFSS)~\cite{BFSS}, widely separated blocks of the matrices
	describe particles moving in eleven dimensions. In the discrete
	light-cone formulation~\cite{DLCQ,SenDLCQ,n02}, a system with momentum
	$P^+=m/R_-$ around a null circle of radius $R_-$ is described by
	matrices of rank $m$. Separating two blocks costs arbitrarily
	little energy. The mass deformation of the BFSS model introduced by
	Berenstein, Maldacena and Nastase (BMN)~\cite{BMN} puts the particles
	in a harmonic trap.
	The corresponding spacetime is the maximally supersymmetric plane
	wave of eleven-dimensional supergravity, obtained by taking a
	Penrose limit of either of its maximally supersymmetric
	$\mathrm{AdS}\times S$ solutions~\cite{n03,n04,BMN}.
	
	The trap makes the ground state of the relative motion
	normalizable even for two noninteracting particles~\cite{Finite}.
	There is now a different difficulty. The classical BMN vacua are
	labelled by partitions of $m$. A part of size $n$ stands for an
	$n$-dimensional irreducible representation of $SU(2)$ and, for
	$n>1$, describes a spherical membrane~\cite{n01,BMN,well}. At
	rank two the two wells correspond to $\mathbf 2$ and $\mathbf
	1\oplus\mathbf 1$. When the wells are far apart we can identify a
	ground state by the well in which it is localized. As we weaken
	the trap the ground states remain degenerate~\cite{short,Yee}. Energy alone gives
	us no prescription for following one of them.
	
	In the original proposal for AdS/CFT~\cite{Maldacena:1997re},
	Maldacena noted that matrix theory already gave a prescription
	for constructing asymptotic states and asked how to construct
	graviton states in the dual field theory.
	In the plane wave we can ask which operator in the parent
	conformal field theory prepares the BMN state that becomes
	a single graviton as we remove the trap.
	
	The magnetic fluxes of half-BPS monopole operators in ABJM
	theory~\cite{ABJM} were related to the partitions labelling
	the BMN vacua in~\cite{SJSimon}. At large angular momentum,
	the spectra of membrane excitations and their counterparts in
	ABJM theory were compared in~\cite{n08}. Komatsu, Lee
	and Patel (KLP)~\cite{KLPone,KLP} proposed a holographic
	description in which the angular momentum becomes large while the
	number of units of light-cone momentum stays finite. The
	supersymmetric indices of the BMN vacua~\cite{n05,n06} can be
	compared with those of the three-dimensional theories both at
	fixed total monopole charge~\cite{KLPone,KLP,Du} and in limits
	where the individual block sizes grow~\cite{CL,n07}. For our
	purposes the attraction of the three-dimensional $\mathcal N=4$
	ADHM theory~\cite{n19,n35} is that one can also compute matrix elements. There
	is a sector of operators on a great circle of $S^3$ for which
	supersymmetry makes correlators depend only on the ordering of
	the insertions~\cite{n21,n22}. Localization reduces their
	evaluation to a matrix integral~\cite{mirror,DFPY,GA,gas}. KLP related these correlators to
	observables in the matrix quantum mechanics~\cite{KLP}.
	
	Two questions raised in section~7 of~\cite{KLP} are closely
	related. A monopole insertion can contribute to several BMN
	vacua. Which state does it prepare, including the relative
	amplitudes in these vacua? And can a correlator of three
	monopoles of charges $p,q,-p-q$ measure the interaction of
	gravitons? The kinematics is extremal. The operator of charge
	$p+q$ has the same protected dimension and charges as the product
	of the operators of charges $p$ and $q$. Adding a multiple of one
	to the other changes the three-point coefficient at the order of
	interest. This familiar issue with extremal correlators in
	AdS/CFT~\cite{AF99,n37,n38,n39,BFZ} makes the choice of external
	states part of the interaction problem. For the states we construct
	below, the relative amplitudes in the different vacua cause the
	leading terms in the flux sum to cancel.
	The first surviving term in a weak trap gives the tree-level
	supergravity coefficient for every $p$ and $q$.
	
\begin{figure}[!htbp]
		\centering
		% Place BMN_Intro_Figure.pdf in figures/ or alongside main.tex.
		\IfFileExists{figures/BMN_Intro_Figure.pdf}
		{\includegraphics[width=\linewidth]{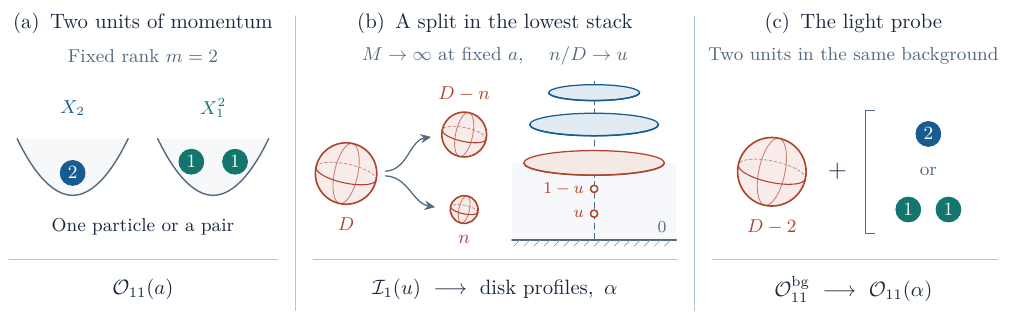}}
		{\includegraphics[width=\linewidth]{BMN_Intro_Figure.pdf}}
		\caption{(a) The normalized overlap of $X_2$ and $X_1^2$ in an
			empty trap of strength $a$ is $\mathcal O_{11}(a)$.
			(b) At large BMN rank $M$ and fixed $a$, the cost $\mathcal I_1(u)$
			of splitting one membrane, measured over all momentum fractions
			$u$, fixes the effective trap strength $\alpha$.
			(c) With two of the $M$ units of momentum as a probe, the same
			preparations have leading overlap $\mathcal O_{11}(\alpha)$.}
		\label{fig:introprobe}
	\end{figure}

	We can also resolve the contribution of each flux to the norm
	of a single state. Put many spherical membranes in the trap. At
	large BMN rank they can source a classical geometry~\cite{n48,LLM,LM}. Suppose that
	we can observe just one of the smallest membranes and measure the
	relative weights with which it divides its momentum between two
	fragments. How much can we learn about the other membranes? For a
	regular geometry with finitely many stacks we will see that these
	data determine the entire configuration. In particular, the
	splitting curve tells us how to adjust the empty trap so that
	the two-unit experiment reproduces the leading overlap in this
	background, as illustrated in figure~\ref{fig:introprobe}.
	
	To describe the measurement, put the $U(N)$ ADHM theory, with one
	adjoint and $N_f$ fundamental hypermultiplets, on a three-sphere.
	A monopole insertion on one hemisphere prescribes magnetic flux
	through a small sphere around the insertion~\cite{BKWDisorder,n20}. The path integral
	prepares a state on the equatorial two-sphere. Gluing on a second
	hemisphere with the conjugate insertion measures its squared
	norm~\cite{Gluing,DFPY,n24}. Placing the two positive charges on
	one side and the negative charge on the other turns the
	three-point function into an inner product. We take
	\[
	N,N_f\longrightarrow\infty,\qquad
	a=\frac{N_f^2}{8N}>0\quad\hbox{fixed},\qquad
	m\quad\hbox{fixed}.
	\]
	Here $m$ is the magnetic flux through the equator. In the
	proposed correspondence~\cite{KLP} it is the BMN rank, whereas
	$N$ is the rank of the three-dimensional gauge group. In the quantum
	mechanics we set $g_{\rm YM}^2=1$. The strength of the trap is
	then $a=(\mu/6)^3$, where $\mu$ is the BMN mass parameter. We
	take this ADHM limit for each finite $m$. In
	sections~\ref{sec:pairing} and \ref{sec:particles} we keep $m$
	fixed and vary the mass. In section~\ref{sec:geometry} we take the
	BMN rank large at fixed mass. For complete breakup into unit blocks
	we also consider a separate, iterated limit in
	section~\ref{sec:grate}.
	
	The total flux is conserved, but screening allows its
	distribution among colors to change between the insertion and the
	equator~\cite{DFPY,KLP}. Denote this distribution by a partition
	$\nu$ of $m$. For a specified $\nu$, KLP matched the measure and
	neutral insertions to the localization integral in the
	corresponding BMN vacuum~\cite{Asano,Mfive,KLP}. They also
	identified the classical instanton action in the relative weights
	of screened sectors~\cite{Yee,Lin,KLP}. With preparation $U$ on
	one hemisphere and the conjugate of $V$ on the other, we obtain,
	up to an overall normalization and after removing the free center
	of mass,
	\[
	(V,U)_a=\sum_{\nu\vdash m}\int d\mu_{\nu,a}\,
	\overline{Z_V^\nu}Z_U^\nu .
	\]
	The amplitudes $Z_U^\nu$ and $Z_V^\nu$ depend on scalar boundary
	values integrated with the common measure $d\mu_{\nu,a}$. A
	constant multiplying this measure cancels in a normalized
	expectation value within one vacuum. It survives in the sum. For
	different preparations the terms can have either sign. Their
	cancellation will fix the leading power of the mass in the
	graviton coupling. For $V=U$ each term is a nonnegative weight.
	Its dependence on the division of momentum will allow us to
	reconstruct the geometry.
	
	We choose the preparations using three-dimensional mirror
	symmetry~\cite{n18,mirror}. In the mirror gauge theory the gauge
	groups are arranged on a circle~\cite{n19}. Let $W$ be the product of fields
	around it once. We denote by $X_m$ the combination of monopoles
	assigned to the ordinary trace $\mathrm{Tr}\,W^m$ by the proposed
	map of~\cite{KLP}. The formula in \eqref{bm:newton} defines it
	directly in ADHM theory. In the two-unit example the choice is
	between a trace winding twice and two traces winding once each.
	As $a$ tends to zero the fraction of the squared norm carried by
	flux $(1,1)$ tends to $1/9$ for $X_2$ and to one for $X_1^2$. In
	the mixed inner product the contributions of $(2)$ and $(1,1)$
	have opposite signs and cancel in the limit. This cancellation
	takes place before we divide by the growing norm of the pair.
	
	How can we recognize $X_m$ in the matrix quantum mechanics? Act
	on a ground state with a protected quadratic trace. Two
	insertions at the same time measure the squared norm of the
	protected part of the resulting state. Separating the insertions
	by a long Euclidean time retains just its ground-state component.
	At ranks two and three there is a unique direction in the
	ground-state space for which these measurements agree at any
	given positive mass. It approaches the irreducible sphere at
	large mass. We integrate the two wave functions over their common
	boundary values on a time slice. The residues at which additional
	matrix modes become light fix the relative weights of the wells.
	At rank three this procedure also gives the inner products of all
	protected states of finite charge generated by quadratic and
	cubic traces. Comparing with the hemisphere calculation
	identifies this direction with $X_m$ and fixes the product states
	in the same basis. An independent calculation by Matos, Vilas
	Boas and Zhao~\cite{MVZ} gives the rank-two generating matrix in
	a basis defined by Euclidean evolution. We compare the two bases
	in the note added at the end of section~\ref{sec:discussion}. At
	higher ranks we compute the ADHM inner product and use the
	proposed correspondence~\cite{KLP} to make predictions for BMN
	theory.
	
	We now weaken the trap at fixed $m=p+q$. The two particles can
	move farther apart and the normalized wave function of their
	relative motion becomes small at any fixed separation. To isolate
	the interaction we first keep the mixed matrix element
	$(X_m,X_pX_q)_a$ unnormalized. The flux with all $m$ units on one
	color gives a finite positive contribution at zero mass. The sum
	of all the other fluxes cancels it exactly for every $p$ and $q$.
	We obtain this cancellation by combining the flux integrals into
	a single contour integral before removing the trap. At small
	positive mass the trap cuts off a negative tail at large
	separation, leaving a term of order $a^{1/2}$. When we normalize
	each of the three insertions separately, the center-of-mass
	integrals supply a further factor of $a^{1/4}$. The extremal
	three-point coefficient is
	\begin{equation}
		C_{p,q,m}(a)=\frac{2^{7/4}}{\pi^{1/4}}\,
		(pq)^{3/4}m^{1/4}a^{3/4}+o(a^{3/4}),
		\qquad p+q=m .
		\label{eq:introthree}
	\end{equation}
	If we normalize the product $X_p X_q$ as one state, the overlap
	of unit vectors is smaller by a factor of $\sqrt 2$ for $p=q$ at
	leading order.
	
	The coefficient in \eqref{eq:introthree} agrees, for every
	division of the momentum, with the large angular momentum limit
	of the tree-level supergravity three-point function on
	$\mathrm{AdS}_4\times S^7/\mathbb Z_{N_f}$~\cite{GomisOrbifold,n35,n36}
	in the ordinary trace basis~\cite{BZ,BFZ}. In flat space the three-graviton amplitude
	has been studied in BFSS theory by compactifying an additional
	direction~\cite{HM} and by localization with scattering boundary
	conditions~\cite{AIM}. In special kinematics an index also gives
	the single-minus graviton amplitudes at higher
	multiplicity~\cite{n44}. The three-graviton coupling can be read
	from the tail of the two-body bound state~\cite{MSY,BajajLin,SZ}. In the
	trap a local cubic vertex fixes how the mixing changes with the
	mass, assuming smooth matching at threshold. The cancellation in
	the flux sum fixes the integration constant.
	
	The same cancellation holds between $X_m$ and any product of two
	or more traces with total charge $m$. Differentiating the inner
	product with respect to $a$ inserts the same quadratic trace used
	to select the state. On each flux sector its action on $X_m$,
	after subtraction of a diagonal term, splits the trace in two. At
	large separation the remaining insertions divide between the two
	clusters. It follows that the binary coefficients in
	\eqref{eq:introthree} determine the leading extremal coefficient
	for any fixed number of traces. Each additional trace brings a
	factor $a^{3/4}$, with the full momentum dependence given in
	\eqref{eq:p3multi}.
	
	We now return to the membrane experiment. Here we keep the mass
	fixed and take a further large-rank limit of BMN. Choose a vacuum
	with $k_j$ membranes carrying $D_j$ units of momentum each,
	ordered by increasing $D_j$. Both the dimensions and the
	multiplicities of the blocks grow, with a finite number of
	distinct stacks. We denote the total BMN rank in this limit by
	$M=\sum_j k_jD_j$. At each $M$ we compare different divisions of
	the same total momentum. In \eqref{eq:gscale} the ratios
	$D_j/D_1$ and $k_j/k_1$ have finite positive limits, as does
	$k_1/(aD_1^4)$. We reserve $m$ in this experiment for the fixed
	charge of a light probe.
	
	In the Lin--Maldacena description~\cite{LLM,LM}, a system of
	conducting disks above a grounded plane determines the
	ten-dimensional geometry. The heights of the disks encode the
	momenta $D_j$ and their charges count the membranes $k_j$. The
	charge densities can be obtained from the eigenvalue densities of
	the localized matrix integral~\cite{AIOS,AIS}. Suppose instead
	that we are given only the relative weights for the splitting of
	one membrane in the lowest stack. What information about the
	other disks survives in these data?
	
	To make this precise, select a block of size $D=D_1$ and replace
	it by two blocks of sizes $n$ and $D-n$ on the equatorial sphere.
	All other blocks are left intact. Let $w(n)$ be the contribution
	of this flux to the squared norm of the preparation $U$ in
	\eqref{eq:gtwo}. We keep this preparation fixed for
	$2\leq n\leq D-2$.
	Neutral insertions on the two arcs of the circle separate the
	weights of the different fluxes by \eqref{eq:gtri}. For $n/D\to
	u$ and $n_0/D\to u_0$ in the open unit interval, the limiting
	cost $\mathcal I_1$ is measured by
	\[
	-\frac{D}{k_1}\log\frac{w(n)}{w(n_0)}
	\ \longrightarrow\ \mathcal I_1(u)-\mathcal I_1(u_0).
	\]
	Equal division is exponentially rarer than an asymmetric split.
	We construct a connected Euclidean D2 worldvolume carrying the
	two outgoing fluxes, building on earlier work on momentum
	transfer between membranes~\cite{PolchinskiPouliot}, D2
	instantons~\cite{Lin,vA,NSlimit} and membrane
	splitting~\cite{KSS}. The
	logarithm of the weight ratio is, to leading order, minus twice
	the difference of classical D2 actions. The factor of two is
	consistent with measuring a squared norm.
	
	The two fragments sample the potential at complementary heights
	$u$ and $1-u$ in units of the lowest disk height. The cost
	contains only the sum of the two potential values, up to a
	constant. The conductor boundary conditions turn this sum into
	the moments of a positive measure. These moments determine the
	potential throughout the gap. Upon analytic continuation the
	individual disks appear as cuts whose jumps give the projected
	charge densities. For a regular finite system of disks the exact
	continuous curve of limiting costs determines the radii, heights
	and charges of all the disks in units set by the lowest stack. In
	particular it determines the charge profiles on disks that took
	no part in the split.
	
	We can now compare panels~(a) and (c) of figure~\ref{fig:introprobe}.
	For every macroscopic two-body split, the two preparations in
	\eqref{eq:gtwo} have identical amplitudes even before integration,
	as shown in \eqref{eq:gequal}. Yet their common splitting curve
	predicts how they interfere when one fragment carries just two
	units of momentum.
	Leave $D-2$ units in the large fragment and prepare the other two
	with $X_2$ or $X_1^2$. Both flux distributions $(D-2,2)$ and
	$(D-2,1,1)$ now enter the inner product. To leading order the
	overlap is the one in the empty trap with $a$ replaced by an
	effective strength $\alpha$. The macroscopic splitting curve
	fixes $\alpha$ through the third derivative of the potential at
	the grounded plane. The replacement works for the full matrix of
	normalized inner products of these monopole preparations at any
	fixed light charge. Two backgrounds can agree on all these
	leading measurements. We exhibit a pair for which a charge-two
	probe distinguishes them at order $D^{-2}$ after the effective
	strength has been fitted.
	
	Section~\ref{sec:pairing} constructs the finite-mass states and
	matches their inner products at ranks two and three.
	Section~\ref{sec:particles} derives the weak-trap couplings and
	compares them with gravity. Section~\ref{sec:geometry} takes the
	large-rank limit, reconstructs the disks and computes the
	response of the light probes. In section~\ref{sec:discussion} we
	consider tests with higher-point functions and ask how the choice
	of probe and the boundary conditions affect the reconstruction.
	
	\FloatBarrier
	
	\section{Physical states and vacuum contributions in the BMN matrix model}\label{sec:pairing}
	
	Consider the protected circle of the three-dimensional ADHM theory on a sphere. In the proposal of Komatsu, Lee and Patel~\cite{KLP}, magnetic charge measures longitudinal momentum. There are two useful ways to prepare a state with two units of this momentum. We can insert a unit monopole twice on a hemisphere of the three-sphere, or we can take the linear combination corresponding to a single trace of degree two. To compare the preparations we put the conjugate of one of them on the other hemisphere~\cite{Gluing,DFPY}. The flux through the common two-sphere can be carried by one color or shared between two colors. In the matrix quantum mechanics these possibilities correspond to the $SU(2)$ representations $\mathbf 2$ and $\mathbf 1\oplus\mathbf 1$, respectively.
	
	\begin{figure}[tp]
		\centering
		\includegraphics[width=.90\linewidth]{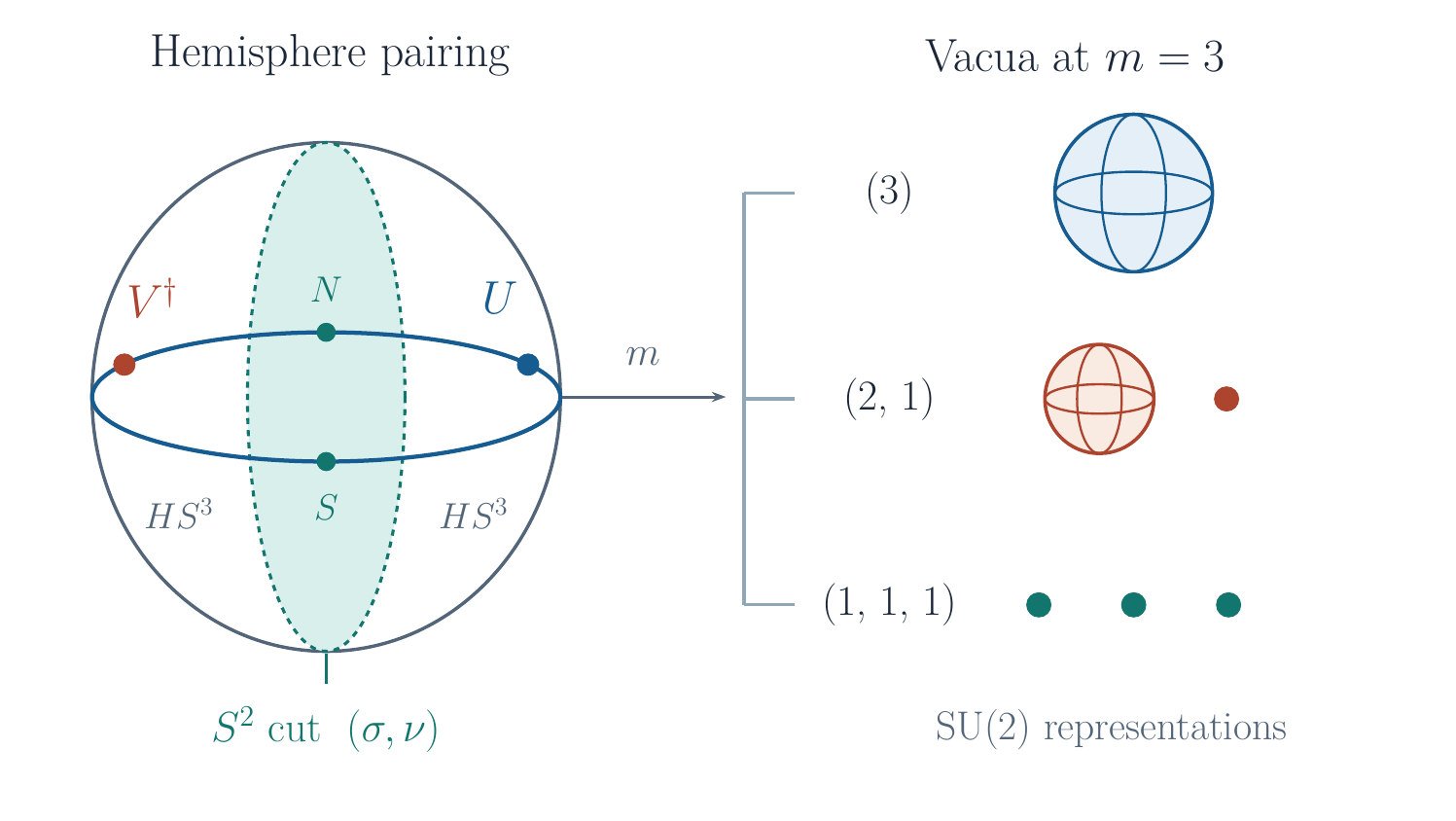}
		\caption{The circle carrying the insertions crosses the gluing sphere at $N$ and $S$. Both hemispheres share the scalar and flux data $(\sigma,\nu)$. At charge three the possible partitions give the representations on the right. A sphere denotes an irreducible block of dimension greater than one and a point a singlet. Their positions are schematic. The projection of the cut follows~\cite{DFPY}.}\label{fig:bm1}
	\end{figure}
	
	The distinction persists as the trap is removed. In the product state the fraction of the squared norm carried by two unit blocks tends to one. In the single-trace state it tends to $1/9$. At rank three the same fraction controls the contribution of two unit blocks within a pair far from a third particle. We will obtain the relative weights by evaluating a vacuum pairing at one time in the matrix model. The hemisphere construction then identifies the external states and gives a second calculation of the pairing.
	
	\subsection{Vacua and their protected matrix elements}
	
	In light-cone quantization on the maximally supersymmetric plane wave, fix $P^+=m/R_-$, where $R_-$ is the radius of the null circle. The BMN model has nine Hermitian matrices, a gauge field imposing the Gauss constraint and sixteen real adjoint fermions~\cite{BMN,Finite}. We separate the free trace multiplet. In units $g_{\rm YM}^2=1$ put
	\begin{equation}\label{bm:units}
		\adjustbox{max width=.92\linewidth}{$\displaystyle \gamma=\mu/6,\qquad a=\gamma^3,\qquad Y_I=X_I^{\rm phys}/\gamma,\qquad \tau=\gamma t.$}
	\end{equation}
	Here $\mu$ is the mass parameter in these units. The three matrices $Y_i$ have frequency two in $\tau$ and the six $Y_b$ have frequency one. We orient the three axes so that the bosonic Euclidean action is
	\begin{equation}\label{bm:action}
		\adjustbox{max width=.92\linewidth}{$\displaystyle S_B=a\int d\tau\,{\rm Tr}\left[\frac{1}{2}(D_\tau Y_I)^2+\frac{1}{2}\sum_i(2Y_i+\frac{i}{2}\epsilon_{ijk}[Y_j,Y_k])^2+V_6\right],$}
	\end{equation}
	\begin{equation}\label{bm:V6}
		\adjustbox{max width=.92\linewidth}{$\displaystyle V_6=\frac{1}{2}\sum_b Y_b^2-\frac{1}{2}\sum_{i,b}[Y_i,Y_b]^2-\frac{1}{4}\sum_{b,c}[Y_b,Y_c]^2.$}
	\end{equation}
	The first potential square fixes $Y_i=2L_i$ in a vacuum. The remaining terms set $Y_b=0$. Thus a partition $\nu=(n_1,\ldots,n_b)$ of $m$ specifies a vacuum by $L_i=\oplus_s L_i^{(n_s)}$~\cite{well}. In partition formulas $b$ denotes the number of blocks. The matrices of a block form a fuzzy sphere with $\sum_iY_i^2=(n_s^2-1){\mathbf{1}}$. The cubic term in the square describes the polarization of the pointlike constituents in the background flux~\cite{n09}. At large $a$ the wells separate. At finite $a$ we can prepare a superposition by projecting a boundary state onto the zero-energy space.
	
	Choose an axis $z$ in the triplet and an axis $w$ in the sextet. In the relative theory set
	\begin{equation}\label{bm:DJ}
		\adjustbox{max width=.92\linewidth}{$\displaystyle \phi=Y_z+iY_w,\qquad \cD=2\,{\rm Tr}\,\phi^2,\qquad j=i\,{\rm Tr}\,\phi^3.$}
	\end{equation}
	These traces generate the invariant polynomials of one traceless matrix at rank three. At rank two $j$ vanishes. A rotation by $\pi$ reversing $z$ and one other triplet axis sends $\phi$ to $-\phi^\dagger$. This accounts for the factor $i$ in $j$.
	
	For two vacuum preparations $v,w$ we measure $(v,w)_a[f]=\langle v|f(\cD,j)|w\rangle_a$. The polynomial is inserted on one time slice. A long Euclidean interval between factors projects the intermediate state onto the vacua. Comparing this measurement with the single-slice measurement isolates the component that selects the external state.
	
	\subsection{Selecting a state at positive mass}
	
	Let $\Pi$ be the vacuum projector and $P$ the projector onto the kernel of $\Delta=\{Q,Q^\dagger\}/2=H/\gamma-J$, with $J=-M_{vw}$ for a second sextet axis $v$. We choose the combination of plane-wave supercharges~\cite{n11} that commutes with $\phi$ and has this bound, as in appendix~\ref{sec:pairingappendix}. In a vacuum frame $|i\rangle$ write
	\begin{equation}\label{bm:G}
		\adjustbox{max width=.92\linewidth}{$\displaystyle (G_n)_{ij}=\langle i|\cD^n|j\rangle,\qquad A=G_0^{-1}G_1.$}
	\end{equation}
	A polynomial in $\phi$ takes a harmonic ket of fixed charge to a $Q$-closed ket. At each fixed polynomial degree, \eqref{bm:hod} makes the component orthogonal to $\ker\Delta$ exact. It drops out against a closed bra, so one can insert $P$ between factors on the same slice. Every triplet rotation of $Q$ has the same positive anticommutator with its adjoint and also annihilates every harmonic state. The mixed anticommutators generate the triplet rotations on this subspace, so the harmonic states are triplet singlets. The rotation below \eqref{bm:DJ} then gives $P\cD^\dagger P=P\cD P$ and $Pj^\dagger P=PjP$. In particular
	\begin{equation}\label{bm:hankel}
		(G_{r+s})_{ij}=\langle P\cD^r i|P\cD^s j\rangle .
	\end{equation}
	With only the vacuum projector between the two insertions we obtain $G_1G_0^{-1}G_1$. Subtracting this contribution from $G_2$ gives the positive operator
	\begin{equation}\label{bm:leak}
		\adjustbox{max width=.92\linewidth}{$\displaystyle \cL=a^2G_0^{-1}(G_2-G_1G_0^{-1}G_1),\qquad (v,\cL v)_a=a^2\Vert (P-\Pi)\cD v\Vert ^2$}
	\end{equation}
	for a vacuum $v$. We choose a null direction $S$ of $\cL$ and put $T=AS$. At ranks two and three this measurement at a single positive mass selects a unique ray.
	
	First consider the possible final states of the insertion. A state in $P$ with $J=0$ is a vacuum. The positive charges available to a quadratic polynomial are one and two. The charge-one harmonic weight is the highest-weight component of an $SO(6)$ sextet with zero triplet spin. This representation is absent from the symmetric bilinear in the coordinates. Thus $(P-\Pi)\cD$ on vacua takes values in the charge-two harmonic space. Its dimension follows from the half-BPS counting of Lin and Maldacena~\cite{LM} and the protected short multiplets~\cite{short}. With $N_n$ blocks of dimension $n$, the relative generating function is
	\begin{equation}\label{bm:count}
		\adjustbox{max width=.92\linewidth}{$\displaystyle (1-q)\prod_{n}\prod_{s=1}^{N_n}(1-q^s)^{-1}.$}
	\end{equation}
	The factor $1-q$ removes the total trace oscillator. For $(2),(1,1)$ the coefficients of $q^2$ are $0,1$. For $(3),(2,1),(1,1,1)$ they are $0,1,1$. Summing the constant terms gives two and three vacua, respectively. At each of these two ranks the target of $(P-\Pi)\cD$ has dimension one less than its domain. There is at least one null direction for every $a>0$.
	
	To compare preparations at different masses, keep $Y$ fixed. We choose the frame by the first equation below. The second is the corresponding Ward identity.
	\begin{equation}\label{bm:flow}
		\adjustbox{max width=.92\linewidth}{$\displaystyle \Pi\partial_a|i\rangle=\frac{1}{2}\Pi\cD|i\rangle,\qquad \partial_a G_n=G_{n+1}.$}
	\end{equation}
	Operationally one applies $1+\delta a\,\cD/2$ and projects with $\Pi(a+\delta a)$ by long Euclidean evolution. At fixed rank and positive mass the spectrum is discrete~\cite{n12}. Iteration transports the ray on any compact interval of positive masses. For the moment identity we retain the normalization in \eqref{bm:flow}. The chosen supercharge obeys $\partial_a Q=[L,Q]$, with $L$ given in \eqref{bm:diff}. Hence $(\partial_a-L)|i\rangle$ is closed. The vacuum matrix elements of $L$ vanish by rotation symmetry, and the charge-two part obeys $L_{+2}=-\cD_{+2}/2$. The $(\mathbf1,\mathbf6)$ required at charge one is absent from the rotation content of $L$ as well. The closed vector $(\partial_a-L-\cD/2)|i\rangle$ therefore has zero harmonic projection. Modulo exact states the two variations give
	\[
	\partial_a (G_n)_{ij}=
	\langle i|(-L+\cD/2)\cD^n+\cD^n(L+\cD/2)|j\rangle
	=(G_{n+1})_{ij},
	\]
	since $[L,\cD]=0$. Appendix~\ref{app:mixed} gives the derivation, including the charge-one sector at rank three.
	
	The Hankel positivity in \eqref{bm:hankel} and the transport law \eqref{bm:flow} give a common positive matrix measure $M$ on the real line,
	\begin{equation}\label{bm:moment}
		\adjustbox{max width=.92\linewidth}{$\displaystyle G_n(a)=\int_{\mathbb R}\vartheta^n e^{a\vartheta}M(d\vartheta).$}
	\end{equation}
	Here $\vartheta$ is the value of the quadratic insertion in the protected pairing. To see what this implies for the choice of external state, take a null vector $S$ at one mass $a_*$ and set $T=A(a_*)S$. Equation~\eqref{bm:leak} gives
	\begin{equation}\label{bm:transportnull}
		\int e^{a_*\vartheta}(\vartheta S-T)^\dagger M(d\vartheta)(\vartheta S-T)=0
		\quad\Longrightarrow\quad M(d\vartheta)(\vartheta S-T)=0 .
	\end{equation}
	Positivity gives the implication separately on every measurable set. Multiplying the last relation by $e^{a\vartheta}$ and integrating gives $G_1(a)S=G_0(a)T$. The norm in \eqref{bm:transportnull} also vanishes with $a_*$ replaced by $a$. Both $S$ and $T$ have constant coordinates in the transported frame. Since we can start at either end of any positive mass interval, the dimension of the kernel is constant.
	
	To find this dimension and identify the well, consider the large-$a$ oscillator limit~\cite{well,n10}. There is one vacuum per partition. A sextet mode of spin $\ell$ under the background generators has frequency $\sqrt{1+4\ell(\ell+1)}=2\ell+1$. Only the commuting colors, with $\ell=0$, can carry one unit of charge at unit energy. On the well ground state the charge-two part of $a\cD$ reduces after projection, up to an overall phase, to
	\begin{equation}\label{bm:double}
		\frac12\sum_{\alpha=1}^{\sum_n N_n^2-1}(b^\dagger_\alpha)^2|0\rangle_\nu .
	\end{equation}
	Here $b^\dagger_\alpha$ creates a unit-charge oscillator in an orthonormal basis of the relative commutant. The sum is gauge invariant. Each orthogonal double excitation contributes $2!/4=1/2$ to the limiting squared norm. In decreasing order of the classical value of $\cD$ we find
	\begin{equation}\label{bm:wells}
		\adjustbox{max width=.92\linewidth}{$\displaystyle m=2:\quad A\to{\rm diag}(4,0),\qquad \cL\to{\rm diag}(0,3/2),$}
	\end{equation}
	\begin{equation}\label{bm:wells3}
		\adjustbox{max width=.92\linewidth}{$\displaystyle m=3:\quad A\to{\rm diag}(16,4,0),\qquad \cL\to{\rm diag}(0,1/2,4).$}
	\end{equation}
	The limits are in orthonormal well bases. The second eigenvalue of $\cL$ tends to $3/2$ or $1/2$, respectively. This bounds the dimension of the kernel by one at sufficiently large finite $a$. Transport and the charge count now give exactly one line throughout. Its vector approaches the irreducible sphere.
	
	Write $S_m$ for the selected state at each rank. The support of the measure distinguishes the remaining wells. Let $V_c$ denote the subspace of constant vectors whose measures are supported in $\vartheta\leq c$. For each fixed vector $v$ the Rayleigh quotient of $A$ is the mean of $\vartheta$ in the tilted measure $e^{a\vartheta}v^\dagger M(d\vartheta)v$. Its derivative is the variance. The quotient tends monotonically to the upper end of the support. Applying the min-max principle to the large-mass limits in \eqref{bm:wells} and \eqref{bm:wells3} gives $\dim V_0=1$ at both ranks and $\dim V_4=2$ at rank three. Appendix~\ref{sec:pairingappendix} gives the limiting-subspace argument.
	
	At rank two put $E_2=(A-4)S_2$ and $Y_2=AS_2$. The combination $E_2$ removes the isolated contribution at $\vartheta=4$. At rank three put $T_3=AS_3$ and choose $W$ along $V_0$. Equivalently, transport the lowest eigenline of $A$ from a large reference mass to the working mass and take the reference mass to infinity.
	
	The directions of $S_3$ and $W$ have now been specified without invoking a monopole operator. What remains is to compute their wave functions on a time slice. For instance, multiplying $M$ by a bounded, strictly positive function of $\vartheta$ preserves the transport law and the relation between $S$ and $T$. The relative normalizations of different parts of the measure must therefore come from the vacuum integral itself.
	
	\subsection{The vacuum integral on a time slice}
	
	Prepare the ket by evolution from negative Euclidean time and the bra from positive time. The vacuum wave functions are integrated over the same matrices at $\tau=0$~\cite{n27}. At generic eigenvalues the modes joining two colors have a nonzero rotation frequency under the square of the supercharge. When this frequency vanishes, the radial coordinate of the mode can acquire a nonzero value. Keeping this possibility will fix the normalization of a bound block relative to its constituents.
	
	Represent the fermions as differential forms~\cite{n13}. The right wave function $\psi_+$ and the exterior dual $\psi_-$ of the bra obey
	\begin{equation}\label{bm:closed}
		\adjustbox{max width=.92\linewidth}{$\displaystyle (d+a\iota_V-\eta a\,d{\mathcal{U}}\wedge)\psi_\eta=0,\qquad \eta=\pm1.$}
	\end{equation}
	The differential contains the antiholomorphic derivative in $\phi$ and the ordinary derivatives in the seven remaining matrices. Write $A_\eta=e^{-\eta a\mathcal U}\psi_\eta$ for the two closed forms. The ket carries $e^{-a\mathcal U}$ and the exterior dual of the bra carries $e^{+a\mathcal U}$. The opposite twists cancel in the product. The paired form with an insertion $f(\cD,j)$ is closed under $d+a\iota_V$. We first localize the commutator $[\phi,\phi^\dagger]$ to zero. Write $z_i=x_i+it_i$ for the eigenvalues, with $\sum_i z_i=0$. The holomorphic Vandermonde from this step cancels the inverse root factors of the off-diagonal entries of $Y_v$.
	
	The diagonal part $s$ of $Y_v$ is noncompact. Combine the six remaining matrices into three complex matrices. A component $U_e$ of root $\alpha_e$ has squared modulus $\rho_e=|U_e|^2$ and frequency
	\begin{equation}\label{bm:freq}
		\adjustbox{max width=.92\linewidth}{$\displaystyle g_e=\alpha_e\cdot z-c_e,\qquad c_e=2,-1,-1$}
	\end{equation}
	in the three planes, respectively. The part of the twist linear in $s$ is $(\mathbf m+it)\cdot s$, with $\mathbf m=2x-\sum_e\alpha_e\rho_e/2$. For each component $s_i$ take a primitive of the twisted ket from the end at which its exponential decays, from $+\infty$ if $\mathbf m_i>0$ and from $-\infty$ if $\mathbf m_i<0$. In the paired integral, with $s_i'$ the variable in the primitive, the real exponential left by the two twists obeys
	\begin{equation}\label{bm:boundtwist}
		\exp\!\left[a\mathbf m_i(s_i-s_i')\right]\leq1 .
	\end{equation}
	The Gaussian decay of the original wave functions therefore controls the boundary term at infinity. As $\mathbf m_i$ increases through zero the primitive jumps by minus the integral of the ket form along the whole line. The resulting boundary term at $\mathbf m_i=0$ pairs this integral with the corresponding line integral of the bra. All previously integrated components have $\mathbf m_j=0$, so the estimate applies in turn to every remaining component. This imposes
	\begin{equation}\label{bm:mslice}
		\adjustbox{max width=.92\linewidth}{$\displaystyle 4x=\sum_e\alpha_e\rho_e.$}
	\end{equation}
	This ties the real parts of the eigenvalues to the modes joining them. The orientations and the boundary terms are worked out in appendix~\ref{sec:pairingappendix}.
	
	On \eqref{bm:mslice} the remaining deformation has damping factor $\exp(-a\tau_{\rm loc}\sum_e |g_e|^2\rho_e)$. As $\tau_{\rm loc}$ tends to infinity, each nonzero component must have $g_e=0$. Draw an arrow $i\to j$ for an active component of root $e_i-e_j$. Along an arrow $t_i=t_j$ and $x_i-x_j=c_e$. Equation \eqref{bm:mslice} equates $4x_i$ to the outgoing flow minus the incoming flow at the vertex.
	
	\begin{figure}[tp]
		\centering
		\includegraphics[width=.90\linewidth]{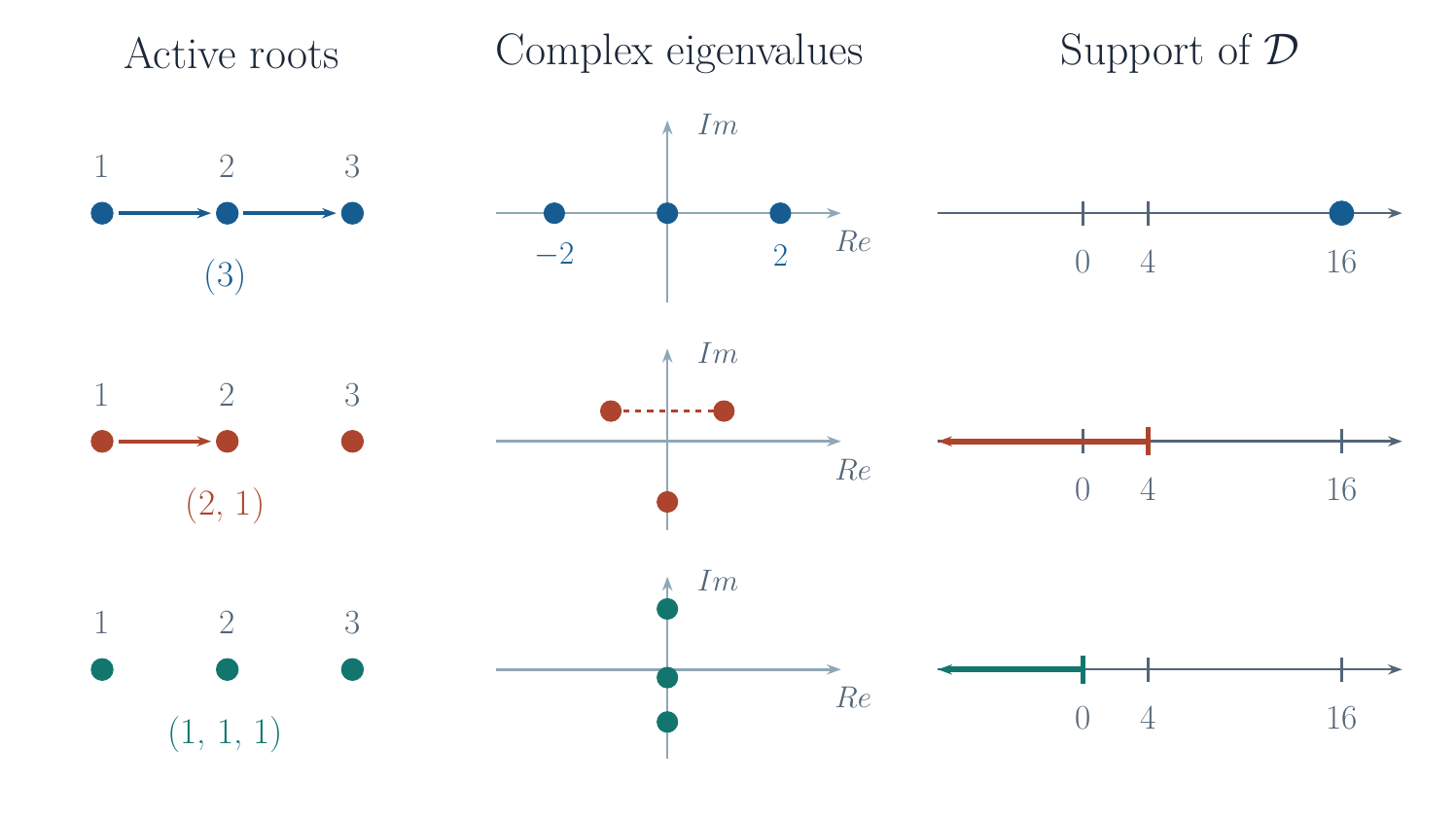}
		\caption{Regular contributions to the rank-three pairing. Each arrow fixes a difference to two. In the middle panel each connected string can move along the imaginary axis, subject to zero total trace. The right panel shows the resulting supports of the quadratic insertion. The continuous supports end at the bars at $4$ and $0$. The isolated point is at $16$.}\label{fig:bm2}
	\end{figure}
	
	A single arrow has $\rho=4$ and fixes the two real parts to $1,-1$. Two consecutive arrows at rank three have $\rho=8$ each and fix the real parts to $2,0,-2$. A connected chain has lost all its internal relative translations. Its center still translates together with the other centers subject to the trace constraint. At rank three the remaining, degenerate configurations lie at $\vartheta=4$ and $16/3$. We first insert a sufficiently high even power of $(\cD-4)(\cD-16/3)$, so that the normal integrals determine the measure away from both values. To remove this factor we have to decide whether a point mass is present at either value.
	
	Above $4$ the measure acts on the one-dimensional quotient by $V_4$. The image of $S_3$ spans this quotient, since its Rayleigh quotient tends to $16$. In the quotient $T_3$ is a scalar multiple of $S_3$, and \eqref{bm:transportnull} forces the support to consist of that single scalar. It is therefore $16$. This excludes a mass at $16/3$ and gives $T_3-16S_3\in V_4$.
	
	A mass at $4$ would have a different effect. If a vector $v\in V_4$ had nonzero weight there, its normalized tilted measure would satisfy
	\begin{equation}\label{bm:atom}
		\adjustbox{max width=.92\linewidth}{$\displaystyle a^2\langle(\vartheta-4)^2\rangle_{v,a}\to0$}
	\end{equation}
	as $a\to\infty$. Indeed after extracting $e^{4a}$ the denominator tends to the weight of the atom and the numerator tends to zero by dominated convergence. The left side bounds the Rayleigh quotient of $\cL$ from above since
	\[
	\|(P-\Pi)\cD v\|^2\leq\|P\cD v-4v\|^2 .
	\]
	The separation of upper endpoints makes the normalized $v$ asymptotically orthogonal to $S_3$. Its Rayleigh quotient thus has lower limit at least $1/2$ by \eqref{bm:wells3}, contradicting \eqref{bm:atom}. Hence $M(\{4\})$ annihilates $V_4$. It annihilates $T_3-16S_3$ in particular, and by \eqref{bm:transportnull} it also annihilates $T_3-4S_3$. This excludes the atom on the whole space and leaves the endpoint of the middle continuum intact.
	
	The relative normalization follows from a local integral. Away from a zero of $g$, radial localization gives
	\[
	\tau_{\rm loc}\bar g\int_0^\infty
	e^{-a\tau_{\rm loc}|g|^2\rho}\,d\rho=\frac{1}{ag}.
	\]
	Near a nonzero solution $\rho_*$ the two normal coordinates are the real and imaginary parts of $g$. With $b=\partial_\rho{\rm Re}\,g>0$ and $y={\rm Im}\,g$, their integral is
	\begin{equation}\label{bm:active}
		\adjustbox{max width=.92\linewidth}{$\displaystyle 2\tau_{\rm loc}\rho_* b\int_{\mathbb R^2}e^{-a\tau_{\rm loc}\rho_*(b^2\delta\rho^2+y^2)}d(\delta\rho)\,dy=2\pi/a.$}
	\end{equation}
	Thus an independent active edge replaces a simple pole by $2\pi$ times its residue. For two edges the corresponding Jacobian is the Gram determinant of the roots up to a constant, which cancels against the numerator of the normal form. The sign in \eqref{bm:active} is fixed by the orientation of the original pairing.
	
	The integrals of the twisted states along $s$ will be called their periods. Only their scalar components enter the normal integral. At fixed $z$ the field $V$ vanishes along the contraction of an active coordinate to zero, so closure makes the scalar period constant along that path. At zero transverse coordinates it is holomorphic in the $z_i$. The orientation of the $s$ integral changes by the Weyl sign of the permutation. Dividing by the Vandermonde therefore leaves a symmetric entire function. In the transported frame the remaining mass dependence is $e^{a\cD/2}$ times a common power of $a$ which cancels against the normal integrals, as in \eqref{bm:per}. We denote the resulting functions by $P_{\eta,v}$, keeping track of the two ends until their relative normalization is fixed. Denote $r_{ij}=z_i-z_j$ and set
	\begin{equation}\label{bm:Z}
		\adjustbox{max width=.92\linewidth}{$\displaystyle {\mathcal{Z}}(r)=\frac{-r^2}{(4-r^2)(1-r^2)^2},\qquad k(x)={\mathcal{Z}}(ix)=\frac{x^2}{(4+x^2)(1+x^2)^2}.$}
	\end{equation}
	The numerator comes from the two Vandermondes. The three frequencies in \eqref{bm:freq} give the denominator. The measure on the imaginary Cartan is a product of $k$'s. A block of length two uses $\mathrm{Res}_{r=2}{\mathcal{Z}}=1/9$, and the nonadjacent colors of a length-three block give $\mathcal Z(4)=4/675$.
	
	To bound the growth of the periods we remove the trap. We use the oscillator-scale limit of normalized vacuum sequences in the 24 September 2026 version of~\cite{Threshold}. In the coordinates $X'=\sqrt a\,Y$ the limiting norm is exhausted, along subsequences, by collapsed clusters and the ground states of their relative centers. The annular bound gives uniform integrability of the second moments, as detailed in appendix~\ref{sec:pairingappendix}. A collapsed cluster has zero internal size in these coordinates. Each orthonormal relative center has variances $1/4,1/2$ along $z,w$ respectively, and vanishing mixed moment. It contributes $2(1/4-1/2)=-1/2$ to the expectation of $a\cD$. At ranks two and three there are at most two relative centers. Applying the bound to a sequence of minimizing unit vectors gives
	\begin{equation}\label{bm:weak}
		\liminf_{a\downarrow0}\lambda_{\min}(aA)\geq-1,
		\qquad \Vert v(a)\Vert^2\leq C_v a^{-5/4}.
	\end{equation}
	For a transported $v$ the first bound and \eqref{bm:flow} give, at sufficiently small $a$,
	\[
	\partial_a\log\|v(a)\|^2=\frac{(v,Av)_a}{\|v(a)\|^2}\geq-\frac{5}{4a}.
	\]
	Integration toward smaller $a$ gives the second bound in \eqref{bm:weak}. The slack of $1/4$ separates the powers below.
	
	On $|z|\leq a^{-1/2}$ the Gaussian estimate in oscillator coordinates and local regularity bound the periods, after removal of their known mass dependence, by a fixed power of $a^{-1}$. Sending $a$ to zero in the Cauchy estimates makes $P_{\eta,v}$ polynomials. The null relation implies $P_{\eta,T}=\cD P_{\eta,S}$ on the imaginary Cartan and hence identically. At rank two the density $k(d)$ falls as $d^{-4}$. If either polynomial for $S_2$ were nonconstant, the factor $\cD^2=d^4$ in the norm of $T_2$ would leave at least two powers of $d$ in the integrand. The region $|d|\sim a^{-1/2}$ would give at least $a^{-3/2}$, in conflict with \eqref{bm:weak}. We choose $P_{S_2}=-1$, so $P_{E_2}=4-\cD$.
	
	At rank three the open interval $0<\vartheta<4$ is covered only by the two-block locus. The state $W$ has no weight there. Its two mixed pairings with $S_3$ force both periods of $W$ to vanish on the line $r_{12}=2$, since the periods of $S_3$ are nonzero at the irreducible point on that line. Permuting colors shows that both are divisible by $Q_3=\prod_{i<j}(4-r_{ij}^2)$. Separate one color by a distance $l$ along the imaginary Cartan while keeping the other pair at fixed separation. The product of the three $k$'s decays as $l^{-8}$ and $Q_3$ grows as $l^4$. A nonconstant symmetric quotient adds at least two powers on an open set of near separations, giving squared norm at least of order $a^{-3/2}$. We can therefore normalize both periods of $W$ to $Q_3$. Hermiticity of the pairing with $W$ then identifies the left and right periods as conjugates on the imaginary Cartan. The polynomial identity extends to the other loci as explained in appendix~\ref{app:periods}.
	
	In the same region a period for $S_3$ growing as $l^q$ gives one for $T_3$ growing as $l^{q+2}$. Its norm squared from $l$ of order $a^{-1/2}$ is bounded below by a constant times $a^{3/2-q}$. Thus $q\leq2$. Symmetry and tracelessness leave a constant and $\cD$. Finally the two-block density \eqref{bm:prod} has a fourth-order singularity in the relative coordinate $u$ at zero, where $\cD=4-4u^2/3$. Integrability fixes the zero of $P_{S_3}$ at $\cD=4$. Choosing the remaining scale of the vector, we obtain
	\begin{equation}\label{bm:poly}
		\adjustbox{max width=.92\linewidth}{$\displaystyle Q_3=\prod_{i<j}(4-r_{ij}^2),\qquad P_W=Q_3,\qquad P_{S_3}=\frac{9}{2}(4-\cD),\qquad P_{T_3}=\cD P_{S_3}.$}
	\end{equation}
	
	We can now state the full rank-three answer. Define $\mathcal F=\overline{P_v}P_w f(\cD,j)e^{a\cD}$, with conjugation taken on the indicated real integration locus. The three representative spectra are
	\begin{equation}\label{bm:loci}
		\adjustbox{max width=.92\linewidth}{$\displaystyle (3):\quad z=(2,0,-2),\qquad (2,1):\quad z=(1+iu/3,-1+iu/3,-2iu/3),$}
	\end{equation}
	\begin{equation}\label{bm:locus}
		\adjustbox{max width=.92\linewidth}{$\displaystyle (1,1,1):\quad z_i=it_i,\qquad x=t_1-t_2,\quad y=t_1-t_3,\quad \sum_i t_i=0.$}
	\end{equation}
	Choose the common scale of the pairing to agree with the elementary monopole convention below. Writing $k_3=k(x)k(y)k(x-y)$, the result is
	\begin{equation}
		\begin{aligned}
			(v,w)_a[f]&=\frac{4}{81\pi}\frac{4}{675}\mathcal F_{3}+\frac{2}{9\pi^2}\int_{\mathbb R}\frac{(1+u^2)\mathcal F_{21}}{u^4(9+u^2)(4+u^2)^2}\,du\\
			&\quad+\frac{1}{6\pi^3}\int_{\mathbb R^2} k_3\,\mathcal F_{111}\,dx\,dy.
		\end{aligned}
		\label{bm:pair}
	\end{equation}
	Each active configuration has six ordered realizations. Relative to $1/(6\pi^3)$, their coefficients are $6(2\pi/9)$ and $6(2\pi/9)^2$. Since $S_3,T_3,W$ span the vacuum space, \eqref{bm:pair} gives all matrix elements of every invariant polynomial in $\phi$ up to the common normalization. Varying one preparation measures the relative phase on a given cut. A common phase on that cut cancels.
	
	At rank three, which excited states can we prepare from the vacua?
	At fixed $a>0$ let $\mathcal H_J$ be the charge-$J$ part of
	$\ker\Delta$ with the center of mass removed, and put
	$\mathcal H_{\leq d}=\bigoplus_{J=0}^d\mathcal H_J$.
	Write $[f]v=P f(\cD,j)v$. For any nonnegative integer $d$ a basis
	of $\mathcal H_{\leq d}$ is
	\begin{equation}
		\begin{array}{ll}
			{}[\cD^i j^k]W,   & 2i+3k\leq d,\\
			{}[\cD^i]S_3,     & 0\leq i\leq 1+\lfloor d/2\rfloor,\\
			{}[j\cD^i]S_3,    & 0\leq i\leq \lfloor(d-1)/2\rfloor .
		\end{array}
		\label{bm:finitebasis}
	\end{equation}
	Here $i,k$ are nonnegative integers. The upper bounds on the last
	two rows reflect the choice of the particle state. The first
	quadratic insertion gives $[\cD]S_3=T_3$, still a vacuum. The
	cubic insertion on the same state gives the unique charge-one
	line, $\mathcal H_1=\operatorname{span}\{PjS_3\}$. We prove these statements
	using the count \eqref{bm:count} in appendix~\ref{app:periods}.
	
	To prepare a state of definite charge $d>0$, subtract from each new
	vector in \eqref{bm:finitebasis} its orthogonal projection onto
	$\mathcal H_{\leq d-1}$. Both this subtraction and a measurement
	between the resulting states use only vacuum moments. In fact,
	for vacuum vectors $v,w$ and polynomials $f,g,h$,
	\begin{equation}
		([f]v,[g]w)_a[h]=(v,w)_a[\overline f\,h\,g] .
		\label{bm:finitepair}
	\end{equation}
	The bar conjugates the coefficients. The insertions $\cD,j$ are
	real on all three loci of \eqref{bm:pair}. Thus the relative
	weights determined from the vacua also fix the normalization of
	every charged excitation in this sector.
	
	\subsection{Identifying the monopole states}
	
	We next prepare the states on a unit three-sphere in the three-dimensional $\mathcal N=4$ ADHM theory with gauge group $U(N)$, one adjoint hypermultiplet and $N_f$ fundamental hypermultiplets. We use the protected circle and the scaling limit of Komatsu, Lee and Patel~\cite{KLP},
	\begin{equation}\label{bm:scale}
		\adjustbox{max width=.92\linewidth}{$\displaystyle N,N_f\to\infty,\qquad a=\frac{N_f^2}{8N}=g_{\rm loc}^{-2}>0,\qquad m=Q_T\quad\mathrm{fixed}.$}
	\end{equation}
	The magnetic flux prescribed on a small sphere around an insertion defines the monopole~\cite{n20}. Its total charge $Q_T$ becomes the number of units of longitudinal momentum. On the protected circle the positions can be varied while keeping the cyclic order of insertions~\cite{n21,n22}. The BMN calculation above holds at fixed $m=2,3$. The hemisphere measure below has a definition for every fixed positive $m$.
	
	Let $E_r$ raise $r$ distinct colors by one unit, summed over their Weyl orbit. Use the ordered product on the circle, with a positive highest-charge coefficient. In the commuting positive subalgebra define
	\begin{equation}\label{bm:newton}
		\adjustbox{max width=.92\linewidth}{$\displaystyle X_m=(-1)^{m-1}m[t^m]\log\left(1+\sum_{r\geq1}t^r E_r\right).$}
	\end{equation}
	In particular $X_1=E_1$, $X_2=E_1^2-2E_2$ and $X_3=E_1^3-3E_1E_2+3E_3$. We keep these preparations fixed as we vary $a$. In the mirror quiver~\cite{n19,GA} the proposed identification of elementary monopoles with antisymmetric characters~\cite{KLP} makes \eqref{bm:newton} the Newton formula for the power sum $\mathrm{Tr}\,W^m$, where $W$ is the loop around the necklace. The column prescription of~\cite{KLP} for $(m)$ gives $(\mathrm{Tr}\,W)^m$. On the hemisphere, \eqref{bm:newton} defines $X_m$ independently of the mirror description. Products such as $X_1X_2$ specify several incident particles. Screening of the individual color fluxes allows the partition $\nu$ at the cut to differ from the incident partition~\cite{DFPY}.
	
	Let $x_s=2\sigma_s$ for the charged colors and $Q_{\rm cm}=\sum_s n_s x_s/m$. The neutral insertions of~\cite{KLP} read the power sums of the strings
	\begin{equation}\label{bm:strings}
		\adjustbox{max width=.92\linewidth}{$\displaystyle z_{sh}=ix_s+1-n_s+2h,\qquad 0\leq h<n_s.$}
	\end{equation}
	Indeed the difference of the Bernoulli polynomials on the two arcs telescopes to the sum over $h$. We subtract the mean eigenvalue before forming the traces. Equivalently we put $Q_{\rm cm}=0$. Then
	\begin{equation}\label{bm:cutD}
		\adjustbox{max width=.92\linewidth}{$\displaystyle \cD=C_\nu-2\sum_s n_s x_s^2,\qquad C_\nu=\frac{2}{3}\sum_s n_s(n_s^2-1).$}
	\end{equation}
	The strings in \eqref{bm:strings} are exactly the spectra of $2L_z$ shifted by the commuting scalar in fixed-vacuum localization~\cite{Asano,Mfive,KLP}.
	
	Write $Z_U^\nu$ for the amplitude of the preparation $U$ after removing the common bare factor on that sector. Orient the cut as in figure~\ref{fig:bm1}, with $U$ on the ket. The polarization at the gluing sphere fixes which data are shared by the two wave functions~\cite{n27}. Both hemispheres are evaluated at the same $(\sigma,\nu)$~\cite{DFPY,KLP}. Gluing the conjugate preparation gives the positive pairing of sphere quantization~\cite{n24}. Removing the center integral $\sqrt{\pi/(2ma)}$ and a common factor exponential in $m$ gives
	\begin{equation}\label{bm:glue}
		\adjustbox{max width=.92\linewidth}{$\displaystyle (V,U)_a[f]=\sum_{\nu\vdash m}\int d\mu_{\nu,a}\,\overline{Z_V^\nu}Z_U^\nu f(\cD,j),$}
	\end{equation}
	\begin{equation}\label{bm:measure}
		\adjustbox{max width=.92\linewidth}{$\displaystyle d\mu_{\nu,a}=\frac{\delta(Q_{\rm cm})e^{a\cD}}{\prod_n N_n!}\prod_s(c_{n_s}dx_s)\prod_{s<t}K_{n_s n_t}(x_s-x_t),$}
	\end{equation}
	\begin{equation}\label{bm:kernel}
		\adjustbox{max width=.92\linewidth}{$\displaystyle c_n=\frac{\Gamma(n+1)^2}{4n\Gamma(n+1/2)^2},\qquad K_{rs}(d)=\prod_{h=|r-s|,\,{\mathrm{step}}\,2}^{r+s-2}\frac{(d^2+h^2)[d^2+(h+2)^2]}{[d^2+(h+1)^2]^2}.$}
	\end{equation}
	For fixed $\nu$ the scalar potential and pair factor occur in the normalized matrix integral of~\cite{Asano,KLP}. In comparing different $\nu$ we need the constant per block as well. The distinction arises because the same total charge can displace different numbers of neutral eigenvalues. We describe the reduction keeping this dependence explicit.
	
	Put $\ell=N_f$, $\lambda_\ell=N/\ell^2\to\lambda=1/(8a)$. The fundamental weight and the off-diagonal factor in the localized integral are respectively
	\begin{equation}\label{bm:hn}
		\mathsf h_n(z)=\frac{|\Gamma((n+1)/2+iz)|^2}{2\pi},
		\qquad F_n(z)=(z^2+n^2/4)
		\left|\frac{\Gamma((n+1)/2+iz)}{\Gamma(1+n/2+iz)}\right|^4 .
	\end{equation}
	Write $U_n=-\log\mathsf h_n$, $L_n=\log F_n$. In the neutral eigenvalue gas a charged color of flux $n_s$ at $\sigma_s$ acts as a source $L_{n_s}(y-\sigma_s)$ for each neutral eigenvalue $y$~\cite{KLP}. Denote the sum of the sources by $\mathsf W$. If $Z_M[\mathsf W]$ is the partition function of $M$ neutral colors in this source, the factor from the neutral integral relative to the empty insertion is $Z_{N-b}[\mathsf W]/Z_N[0]$. The remaining charged factors before the amplitudes are given explicitly in \eqref{bm:finite}.
	
	To compare the two ranks, form $\Xi_{\mathsf W}=\sum_M e^{uM}Z_M[\mathsf W]$~\cite{gas} and choose $u$ so that the mean number in the unperturbed gas is $N$. The probabilities of $N-b$ with source and $N$ without have ratio tending to one for fixed $b$. Indeed the number variance diverges, while the displacement of the mean is small compared with its standard deviation. The estimates in appendix~\ref{sec:pairingappendix} give
	\begin{equation}\label{bm:canonical}
		\begin{aligned}
			\log\frac{Z_{N-b}[\mathsf W]}{Z_N[0]}
			&=bu+\log\frac{\Xi_{\mathsf W}}{\Xi_0}+o(1)\\
			&=bu+\mathrm{Tr}(\mathsf W K_0)+\frac12\langle\mathsf W,\mathsf T\mathsf W\rangle+o(1).
		\end{aligned}
	\end{equation}
	Here $K_0$ is the unperturbed occupation kernel and $\mathsf T$ the density response in the bulk. In fact the derivative of $\log\Xi_{t\mathsf W}$ is the integral of $\mathsf W$ against the density at source $t\mathsf W$. The change of that density in the bulk is $t\mathsf T\mathsf W$ to the required order. Integrating from $t=0$ to $1$ gives the factor $1/2$. The change at the edges contributes $o(1)$ to this quadratic term.
	
	At zero displacement the relative classical exponent is given in
	\cite{KLP}. Its displacement dependence
	follows by integrating the exterior tail in \eqref{bm:out}. Combining the linear response
	with the charged one-body potential in \eqref{bm:one} gives
	\begin{equation}\label{bm:blockcancel}
		\begin{aligned}
			\mathcal I_\nu
			&\equiv\mathrm{Tr}(\mathsf W K_0)-\ell\sum_s U_{n_s}(\sigma_s)\\
			&=-bu+m\beta+\sum_s\left[\frac{n_s(n_s^2-1)}{12\lambda_\ell}
			-\frac{n_s\sigma_s^2}{\lambda_\ell}\right]+o(1),\\
			bu+\mathcal I_\nu
			&=m\beta+a\cD-2maQ_{\rm cm}^2+o(1).
		\end{aligned}
	\end{equation}
	The common $\beta$ includes the edge correction per unit of charge. In the last line we take $\lambda_\ell\to\lambda$ at fixed $\sigma_s$ and form $\cD$ with $x_s-Q_{\rm cm}$. Appendix~\ref{sec:pairingappendix} controls the tails of the displacement integral. The chemical potential from returning to fixed total rank cancels the term proportional to the number of blocks. The center integral and the common exponential can now be removed independently of $\nu$.
	
	The quadratic response in \eqref{bm:canonical} fixes the finite factor for each block. For the normalized Poisson kernel $P_c(y)=c/[\pi(y^2+c^2)]$ the Fourier transform in \eqref{bm:bulk} gives $\mathsf T L_n=-P_{n/2}$ and $L_n=P_{n/2}*L_0$. Since the widths add under convolution,
	\begin{equation}\label{bm:sourcepair}
		\frac12\langle\mathsf W,\mathsf T\mathsf W\rangle
		=-\frac12\sum_{s,t}\log F_{n_s+n_t}(\sigma_s-\sigma_t).
	\end{equation}
	For $s\ne t$ the response combines with the direct pair factor to give $F_{|n_s-n_t|}/F_{n_s+n_t}$ at $\sigma_s-\sigma_t$, precisely $K_{n_s n_t}(x_s-x_t)$. The diagonal terms, set aside at fixed flux in~\cite{KLP}, are independent of the eigenvalues but depend on the block lengths. Including the adjoint zero weight and $d\sigma=dx/2$ gives
	\begin{equation}\label{bm:const}
		c_n\,dx=\frac{d\sigma}{2\sqrt{F_{2n}(0)}}
		=\frac{dx}{4\sqrt{F_{2n}(0)}}=
		\frac{\Gamma(n+1)^2}{4n\Gamma(n+1/2)^2}\,dx .
	\end{equation}
	This is the relative normalization in \eqref{bm:measure}.
	
	It is useful to compare the weights in the perturbative partition
	function of~\cite{Asano}. Identify their real
	eigenvalues with $x_s$, set $2j_s+1=n_s$ for each block and match
	the Gaussian by $g_{\rm PW}^{-2}=a$. The off-diagonal factors give
	$K_{rs}$, while omitting the diagonal zero mode gives
	\[
	2\prod_{J=1}^{n-1}\frac{4J(J+1)}{(2J+1)^2}=2\pi c_n .
	\]
	Let $d\lambda_\nu^{\rm pert}$ include their coefficient
	$C_{\mathcal R_\nu}$ for the representation specified by $\nu$,
	with the same center removed. Up to one factor common at fixed $m$,
	\[
	d\mu_{\nu,a}
	=\frac{e^{aC_\nu}}{C_{\mathcal R_\nu}(2\pi)^b\prod_n N_n!}\,
	d\lambda_\nu^{\rm pert}.
	\]
	In the perturbative sum each background carries its determinant
	constant, the multiplicity of the background eigenvalues and the
	volume factors from diagonalizing the unbroken groups. Here the
	two wave functions share a single gauge quotient on the cut.
	There are $N!/[(N-b)!\prod_n N_n!]$ assignments of the $b$
	charged colors. Multiplying by the sphere Weyl factor $1/N!$
	leaves $1/(N-b)!$ for the neutral gas and $1/\prod_n N_n!$
	for the cut. The factor
	$e^{aC_\nu}$ comes from \eqref{bm:blockcancel}.
	
	For example, $C_{\mathcal R_{(2)}}=\pi$ and
	$C_{\mathcal R_{(1,1)}}=\pi^3/4$. Stripping off the classical
	exponent and the pair kernel, the ratio of the split to the
	one-block coefficient is $9\pi^2/16$ in the perturbative sum and
	$c_1^2/(2c_2)=9/(16\pi)$ in the cut measure. The latter equals
	$1/(4\rho)$ in the time-slice calculation below, where the factor
	of four accounts for the one-block amplitude of $X_2/2$.
	
	In particular $c_1=1/\pi$, $c_2=8/(9\pi)$ and $c_3=64/(75\pi)$. For $f=1$ the fraction $p_\nu(U)$ is the contribution of $\nu$ to \eqref{bm:glue} with $V=U$, divided by the full squared norm. In a mixed inner product the terms retain their signs. We now compare both measurements with the vacuum integral.
	
	\subsection{Two units of momentum}
	
	At rank two let $d=x_1-x_2$ in the split sector. The relative quadratic insertion takes the value $4$ on $(2)$ and $-d^2$ on $(1,1)$. In the matrix integral the two orientations of the active root give a combined weight $\rho=4\pi/9$. The continuum has density $k(d)$. With the periods $4-\cD,-1$ for $(E_2,S_2)$, put
	\begin{equation}\label{bm:twoK}
		\adjustbox{max width=.92\linewidth}{$\displaystyle K(d)=\frac{d^2(d^2+4)}{(1+d^2)^2},\qquad v(d)=(1,-1/(4+d^2))^{\rm t},\qquad e=(0,1)^{\rm t}.$}
	\end{equation}
	Then the matrix of pairings in this basis is
	\begin{equation}\label{bm:twoG}
		\adjustbox{max width=.92\linewidth}{$\displaystyle G[f]=\frac{1}{2\pi^2}\left[\rho e^{4a}f(4)ee^{\rm t}+\int_{\mathbb R} e^{-ad^2}K(d) f(-d^2)v(d)v(d)^{\rm t}\,dd\right].$}
	\end{equation}
	On the sphere $E_2$ produces only $(1,1)$, with amplitude one.
	The two orders in $E_1^2$ give the amplitudes in the first column
	below~\cite{KLP}. Taking the Newton combination gives the second,
	\[
	\begin{array}{c|cc}
		\nu & Z_{E_1^2}^\nu & Z_{X_2/2}^\nu\\ \hline
		(2) & 1 & 1/2\\
		(1,1) & 2-2/(4+d^2) & -1/(4+d^2)
	\end{array}
	\qquad
	\frac{c_2/4}{c_1^2/2}=\frac{4\pi}{9}=\rho .
	\]
	The isolated weight relative to the split measure thus agrees
	with the two oriented residues. The hemisphere pairing reproduces
	\eqref{bm:twoG} for every $f$, including the mixed element, with
	\begin{equation}\label{bm:twoid}
		\adjustbox{max width=.92\linewidth}{$\displaystyle S_2=X_2/2,\qquad X_1^2=2(E_2+S_2),\qquad Y_2=E_2+4S_2=AS_2.$}
	\end{equation}
	Here and below an equality between preparations identifies their protected matrix elements. The state $Y_2$ will be useful as a second probe of a heavy background.
	
	We can select the product ray directly in the matrix model. Transport the lower eigenline of $a_0 A(a_0)$ to $a$ and then take $a_0\downarrow0$. The relative oscillator makes the lower eigenvalue tend to $-1/2$, while the other tends to zero. For the limiting eigenvector $E_2+\alpha S_2$ the second row of the generalized eigenvalue equation gives
	\[
	\alpha=\frac{I_1(0)}{\rho+I_2(0)}=1,\qquad
	I_j(a)=\int_{\mathbb R}e^{-ad^2}K(d)(4+d^2)^{-j}\,dd .
	\]
	This is the ray of two unit insertions.
	
	The relative volume makes the distinction between the two preparations particularly sharp at small mass. Write $H=\rho e^{4a}$ and $B=I_0-2I_1+I_2$. From \eqref{bm:twoG} we obtain
	\begin{equation}\label{bm:frac}
		\adjustbox{max width=.92\linewidth}{$\displaystyle p_{11}(X_1^2)=\frac{B}{H+B},\qquad p_{11}(X_2)=\frac{I_2}{H+I_2},$}
	\end{equation}
	\begin{equation}\label{bm:ovtwo}
		\adjustbox{max width=.92\linewidth}{$\displaystyle {\mathcal{O}}_{11}=\frac{(X_2,X_1^2)_a}{\Vert X_2\Vert \Vert X_1^2\Vert }=\frac{H+I_2-I_1}{\sqrt{(H+I_2)(H+B)}} .$}
	\end{equation}
	\begin{figure}[tp]
		\centering
		\includegraphics[width=.90\linewidth]{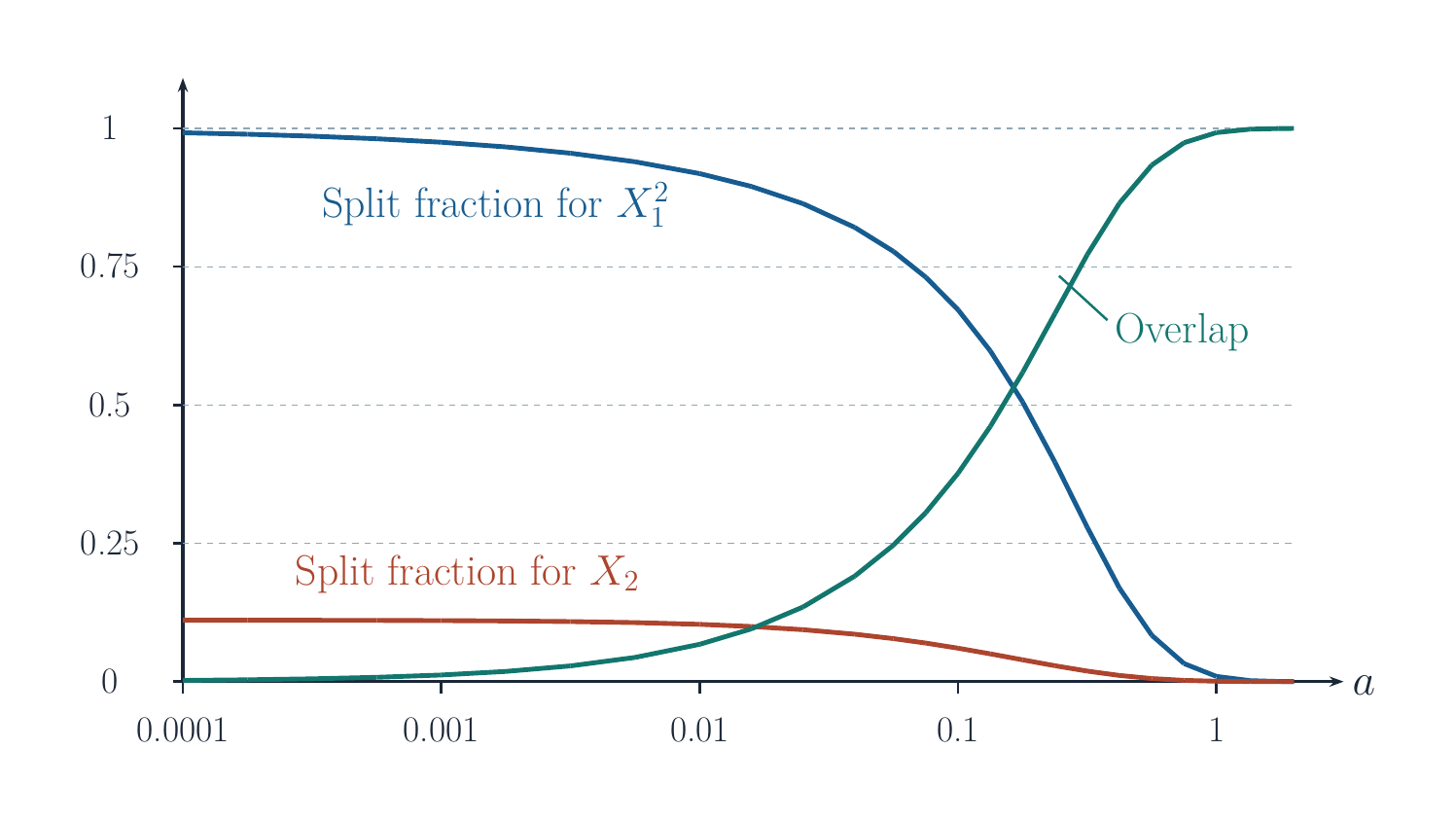}
		\caption{The fraction of the norm at flux $(1,1)$ for two unit insertions (blue) and for $X_2$ (red), and their normalized overlap (green). The horizontal scale is logarithmic. The curves use the error functions of appendix~\ref{sec:pairingappendix}.}\label{fig:bm3}
	\end{figure}
	
	For two unit insertions the relative coordinate ranges over a volume of order $a^{-1/2}$. In $X_2$ the constant at large separation cancels. Its split contribution stays finite, with $I_2(0)=\pi/18$. Thus $p_{11}(X_1^2)\to1$ and $p_{11}(X_2)\to1/9$. In the mixed numerator the constant terms cancel, leaving a
	contribution from distances of order $a^{-1/2}$,
	\[
	\rho+I_2(0)=I_1(0),\qquad
	\mathcal O_{11}\sim 2\sqrt{2}\,\pi^{-1/4}a^{3/4}.
	\]
	At large mass the irreducible block dominates both norms and the overlap approaches one.
	
	Two further measurements separate the choice of state from the choice of weights. First, replacing the product ray by $p=E_2+\alpha S_2$ gives
	\begin{equation}\label{bm:mixed}
		\adjustbox{max width=.92\linewidth}{$\displaystyle \frac{(E_2,p)_a[4-\cD]}{(E_2,p)_a}=\frac{4I_0-I_0'-\alpha I_0}{I_0-\alpha I_1}.$}
	\end{equation}
	The isolated point drops out. Since $(4I_0-I_0')I_1>I_0^2$ by strict Cauchy-Schwarz, the ratio determines the ray whenever the denominator is nonzero. One diagonal measurement then determines the relative weight of the isolated point.
	
	Second, the first two compressed moments select different bases of vacua. This can be detected independently of the choice of basis. In $(S_2,Y_2)$ set $m_j=\partial_a^j(S_2,S_2)_a$ and $\Delta_n=\det[m_{i+j}]_{0\leq i,j<n}$. For $A_r=a^r G_0^{-1}G_r$ we find
	\begin{equation}\label{bm:comm}
		\adjustbox{max width=.92\linewidth}{$\displaystyle 2\sqrt{-{\rm Tr}([A_1,A_2]^2)/2}=2a^3\frac{\Delta_3}{\Delta_2^{3/2}}>0.$}
	\end{equation}
	Indeed, in the first two orthonormal polynomials of the $S_2$ measure, multiplication by $\vartheta$ has off-diagonal element $\sqrt{\Delta_2}/\Delta_1$. Multiplication twice passes through the next polynomial with squared matrix element $\Delta_3\Delta_1/\Delta_2^2$~\cite{SimonMoments}. This path supplies the extra term in the compressed second moment. Both determinants are positive because the measure has continuous support. Thus changing a neutral insertion changes which superpositions of vacua are resolved. Any isometry preserving $G_0,G_1,G_2$ must preserve the null line of $\cL$ and intertwine $A$. At rank two this fixes $S_2$ and $AS_2$ up to a common phase. The same determinants will control how accurately two light states distinguish heavy backgrounds.
	
	\subsection{Three units of momentum}
	
	At rank three there are now two continuous components, with overlapping ranges of $\cD$. The cubic insertion separates them. On the trace-free Cartan the discriminant is
	\begin{equation}\label{bm:disc}
		\adjustbox{max width=.92\linewidth}{$\displaystyle \prod_{i<j}r_{ij}^2=\cD^3/16+3j^2.$}
	\end{equation}
	It is nonpositive on the imaginary Cartan and equals $4(1+u^2)^2$ on the $(2,1)$ component. Consequently one can test the relative normalization of the two continua using neutral insertions even where $\cD$ alone is degenerate.
	
	In the hemisphere construction the amplitudes of $X_3$ are
	\begin{equation}\label{bm:amps}
		\adjustbox{max width=.92\linewidth}{$\displaystyle Z_{X_3}^{3}=1,\qquad Z_{X_3}^{21}=-\frac{3}{9+u^2},\qquad Z_{X_3}^{111}=\frac{9(4-\cD)}{2Q_3}.$}
	\end{equation}
	The orders in the product of monopoles are summed before taking its norm~\cite{DFPY,KLP}. For example, writing $R(r)=(r-1)^2/[r(r-2)]$ and $v=iu$, the second entry is
	\begin{equation}\label{bm:shift}
		\adjustbox{max width=.92\linewidth}{$\displaystyle R(v-1)+R(v+1)+R(-v-1)-3=\frac{3}{v^2-9}.$}
	\end{equation}
	The three terms come from inserting the short color before, between or after the two shifts of the long color. The subtraction is fixed by the Newton combination~\cite{Macdonald}. The fully split amplitude follows by summing six orders as in appendix~\ref{sec:pairingappendix}.
	
	On the imaginary Cartan the common factor $Q_3$ converts the period to the cut amplitude. On the other components one must first take the active residues in \eqref{bm:pair}. For example, $P_{S_3}=6u^2$ on $(2,1)$. It cancels the apparent pole in the norm. In the cut measure the same density is $c_2c_1 K_{21}(u)|Z_{X_3}^{21}|^2$. Both calculations give the following three terms in $h_3=(S_3,S_3)_a$,
	\begin{equation}\label{bm:h3}
		\adjustbox{max width=.92\linewidth}{$\displaystyle h_{3;(3)}=\frac{64}{75\pi}e^{16a},$}
	\end{equation}
	\begin{equation}\label{bm:h21}
		\adjustbox{max width=.92\linewidth}{$\displaystyle h_{3;(21)}=\frac{8}{\pi^2}\int_{\mathbb R}\frac{(1+u^2)e^{a(4-4u^2/3)}}{(9+u^2)(4+u^2)^2}\,du,$}
	\end{equation}
	\begin{equation}\label{bm:h111}
		\adjustbox{max width=.92\linewidth}{$\displaystyle h_{3;(111)}=\frac{27}{8\pi^3}\int_{\mathbb R^2}(4-\cD)^2e^{a\cD} k_3\,dx\,dy,$}
	\end{equation}
	where $\cD=-2[x^2+y^2+(x-y)^2]/3$ in the last line. The product $X_1X_2$ has amplitude one on $(3)$ and $1-3/(9+u^2)$ on $(2,1)$. On all three sectors its amplitude is $(\cD-12)Z_{X_3}/4$. Finally $E_3$ has unit amplitude on $(1,1,1)$ alone. It follows that
	\begin{equation}\label{bm:threeid}
		\adjustbox{max width=.92\linewidth}{$\displaystyle S_3=X_3,\qquad W=E_3,\qquad Y_{12}\equiv X_1X_2=(T_3-12S_3)/4.$}
	\end{equation}
	The number $12$ in this identification has come from the ordered monopole product. It can be compared with a moment of the BMN state selected at finite mass.
	
	Set $h_m=(X_m,X_m)_a$ and $d_m=\partial_a\log h_m$ in the relative normalization of \eqref{bm:measure}. In particular $h_2=4(S_2,S_2)_a$. The first moment is finite as the trap is removed. Table~\ref{tab:lowrank} gives the result of the residue integrals. We list the signed contribution to the mixed matrix element separately from the positive fraction of the norm.
	
	\begin{table}[tp]
		\centering\renewcommand{\arraystretch}{1.23}
		\begin{tabular}{cccccc}
			\toprule
			$m$ & $\nu$ & support of $\vartheta$ & norm & first moment & mixed \\
			\midrule
			$1$ & $(1)$ & $0$ & $1$ & $0$ & --- \\
			\midrule
			$2$ & $(2)$ & $4$ & $8/9$ & $32/9$ & $8/9$ \\
			& $(1,1)$ & $(-\infty, 0]$ & $1/9$ & $-5/9$ & $-8/9$ \\
			& sum &  & $1$ & $3$ & $0$ \\
			\midrule
			$3$ & $(3)$ & $16$ & $64/75$ & $1024/75$ & $64/75$ \\
			& $(2,1)$ & $(-\infty, 4]$ & $19/150$ & $-98/75$ & $-53/75$ \\
			& $(1,1,1)$ & $(-\infty, 0]$ & $1/50$ & $-26/75$ & $-11/75$ \\
			& sum &  & $1$ & $12$ & $0$ \\
			\bottomrule
		\end{tabular}
		\caption{Contributions at $a=0^+$ in the relative theory. The last three columns give $\pi h_{m;\nu}$, $\pi h'_{m;\nu}$ and $\pi(X_m,X_1X_{m-1})_\nu$, respectively. A single number in the support column denotes a point mass. Each row refers to one term of a common inner product.}\label{tab:lowrank}
	\end{table}
	
	The volume of relative motion selects the plane in which to
	look for the two-particle state. Write a transported vector as
	$U=\alpha S_3+\beta T_3+\delta W$ with constant coefficients.
	With both relative coordinates of order $a^{-1/2}$, the three
	unit blocks in \eqref{bm:pair} give $\|W\|^2\sim{\rm const.}/a$.
	Indeed $P_W=Q_3$ converts each factor $k(x)$ in the measure
	to $x^2(4+x^2)/(1+x^2)^2$, bounded and tending to one at
	large separation. The other two states have $\|S_3\|^2=O(1)$ and
	$\|T_3\|^2=O(a^{-1/2})$, as evaluated below. Requiring
	the volume of a single relative center, $\|U\|^2=O(a^{-1/2})$,
	forces $\delta=0$ by the triangle inequality.
	
	The first moment of the state $S_3$ is $d_3(0^+)=12$. Thus the vector $(T_3-cS_3)/(16-c)$ which has the same amplitude as $S_3$ on the isolated block has vanishing unnormalized overlap with $S_3$ at zero trap precisely for $c=12$. This agrees with the independent product calculation in \eqref{bm:threeid}. At finite mass the entire comparison in this plane can be written in terms of a single function,
	\begin{equation}\label{bm:read}
		\adjustbox{max width=.92\linewidth}{$\displaystyle \frac{(S_3,Y_{12})_a}{h_3}=\frac{d_3-12}{4},\qquad \frac{\Vert Y_{12}\Vert ^2}{h_3}=\frac{d_3'+(d_3-12)^2}{16}.$}
	\end{equation}
	
	All three rays can be selected by measuring $G_0,G_1$ at a small
	positive reference mass $a_0$. Order the eigenlines of
	$a_0 A(a_0)$ by decreasing eigenvalue and transport them to the
	working mass by \eqref{bm:flow}. To identify their limits use the
	fixed transported basis
	\[
	(S_3,Y_{12},6W+3Y_{12}-2S_3)=(X_3,X_1X_2,X_1^3),
	\]
	where the third entry follows from \eqref{bm:newton} and
	\eqref{bm:threeid}. The $i$th norm squared is of order
	$a_0^{-(i-1)/2}$ and each free relative center contributes
	$-1/2$ to the limiting mean of $a_0\cD$. For $l>i$,
	\eqref{eq:p3forest} gives
	$(a_0^sG_s)_{il}=O(a_0^{-(i-1)/2+(l-i)/2})$ for $s=0,1$,
	since the Gaussian absorbs the insertion $a_0\cD$.
	By Hermiticity the entries below the diagonal have the same bounds
	as their transposes. Dividing each row by its own squared norm,
	with $D_G=\mathrm{diag}((G_0)_{ii})$, gives
	\[
	D_G^{-1}G_0\longrightarrow\mathbf 1,\qquad
	D_G^{-1}a_0G_1\longrightarrow\mathrm{diag}(0,-1/2,-1).
	\]
	Thus $a_0 A(a_0)$ has three distinct limiting eigenvalues
	in these fixed coordinates.
	As $a_0\downarrow0$ the transported lines select the one-, two-
	and three-particle preparations in that order.
	
	The sensitivity to relative weights is particularly transparent at rank three. Multiply the three measures, in the order of the table, by
	\begin{equation}\label{bm:reweight}
		\adjustbox{max width=.92\linewidth}{$\displaystyle 1+5\epsilon/128,\qquad 1+\epsilon,\qquad 1-8\epsilon,\qquad |\epsilon|<1/8 .$}
	\end{equation}
	Every normalized correlator restricted to a single vacuum is unchanged. So are $\pi h_3(0^+)$ and the leading long-distance coefficient computed below. Yet the table gives $d_3(0^+)=12+2\epsilon$. A measurement of the first moment therefore probes data at finite separation in addition to the normalization of the asymptotic wave function.
	
	\subsection{The internal state of a distant pair}\label{sec:internalpair}
	
	For two D0-branes in flat space the threshold state and the large-distance behavior of its wave function have been studied through the index and the zero-energy equations~\cite{n15,n16}. Here we can ask how the two flux partitions of a pair enter a protected measurement when a third unit of momentum is far away. The second derivative of the norm samples precisely this region. In \eqref{bm:h21} two derivatives cancel the falloff of the rational kernel at large $|u|$. Setting $u=v/\sqrt{a}$ gives
	\begin{equation}\label{bm:tail21}
		\adjustbox{max width=.92\linewidth}{$\displaystyle \lim_{a\downarrow0}\sqrt{a}\,h_{3;(21)}''(a)=\frac{128}{9\pi^2}\int_{\mathbb R}e^{-4v^2/3}dv.$}
	\end{equation}
	The fully split continuum contributes at the same order. In one of its three equivalent regions $x$ is the shortest separation. Keep $x$ fixed and put $y=v/\sqrt{a}$. The other two separations are large and $\cD^2(4-\cD)^2 k(y)k(x-y)$ tends to $256/81$. The remaining integral is $\int k(x)dx=\pi/18$, precisely the split part of the rank-two pairing. Adding the three choices gives
	\begin{equation}\label{bm:tail111}
		\adjustbox{max width=.92\linewidth}{$\displaystyle \lim_{a\downarrow0}\sqrt{a}\,h_{3;(111)}''(a)=\frac{16}{9\pi^2}\int_{\mathbb R}e^{-4v^2/3}dv.$}
	\end{equation}
	\begin{figure}[tp]
		\centering
		\includegraphics[width=.90\linewidth]{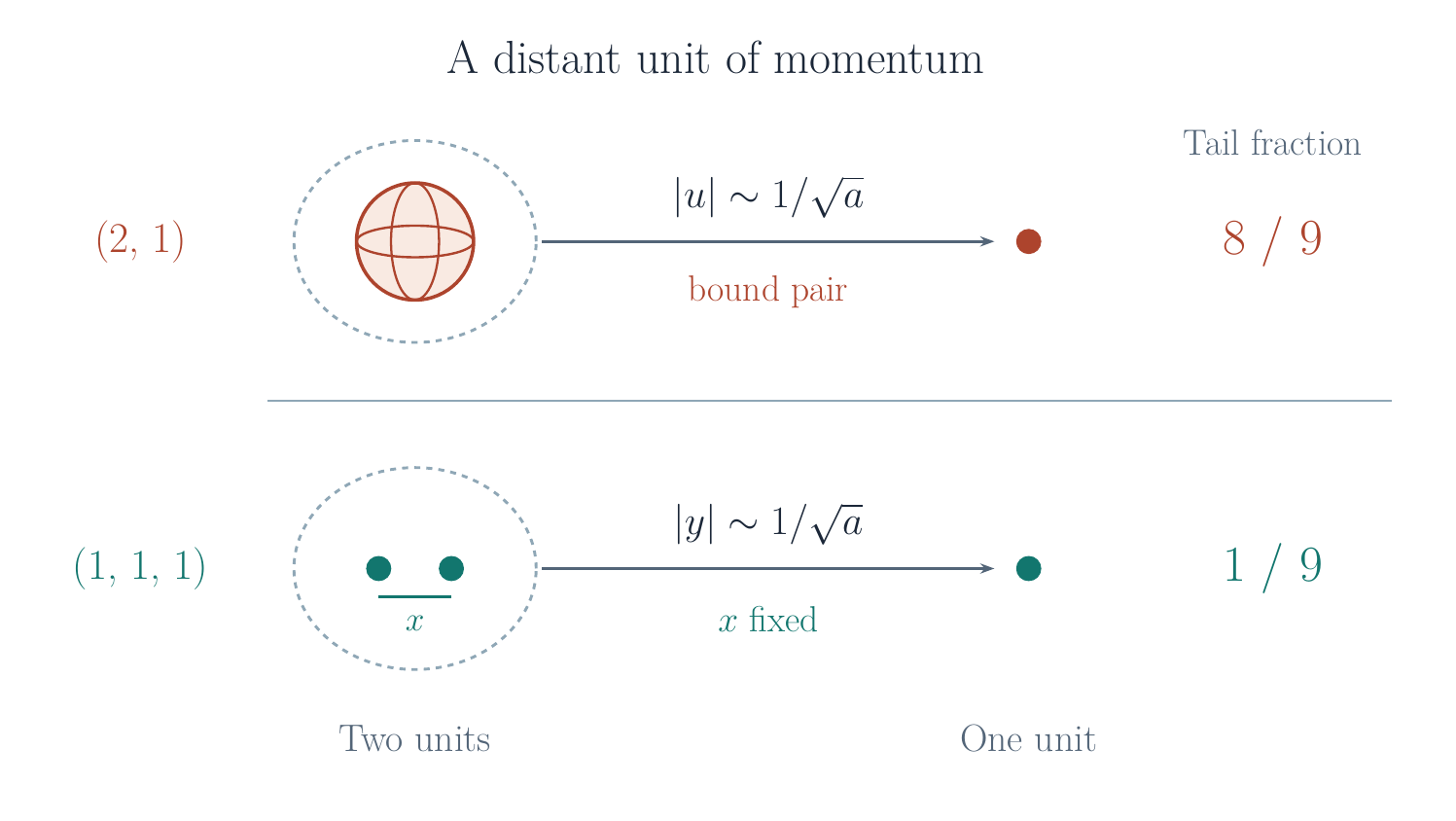}
		\caption{Two contributions to the tail of $h_3''$. In the upper configuration the pair is a dimension-two block. In the lower one its two unit blocks have a finite relative separation. The tail fractions include all three choices of the near pair. Positions refer to the relative integration coordinates.}\label{fig:bm4}
	\end{figure}
	
	The isolated block has finite second derivative. Since $h_3(0^+)=1/\pi$ and $h_3'(0^+)$ is finite, the two continua give
	\begin{equation}\label{bm:tailres}
		\adjustbox{max width=.92\linewidth}{$\displaystyle \lim_{a\downarrow0}\sqrt{a}\,d_3'(a)=8\sqrt{3/\pi},\qquad \log[\pi h_3(a)]=12a+\frac{32}{3}\sqrt{3/\pi}\,a^{3/2}+o(a^{3/2}).$}
	\end{equation}
	The two contributions in figure~\ref{fig:bm4} are in the ratio eight to one. The same ratio followed at rank two from a residue and a real integral. A particle far from a pair measures the sum of both contributions to the wave function of the pair. This explains why the partition with three individual colors contributes to a two-cluster process.
	
	The distinction between norm and interference also gives a simple description of the dependence on the trap. For $m=2,3$ define $c=3,12$ respectively and set $s=\vartheta-c$. In the probability measure of $X_m$, the normalized overlap with $X_1X_{m-1}$ is
	\begin{equation}\label{bm:overlap}
		\adjustbox{max width=.92\linewidth}{$\displaystyle {\mathcal{O}}_{1,m-1}=\frac{\langle s\rangle}{\sqrt{\langle s^2\rangle}}=\frac{d_m-c}{\sqrt{d_m'+(d_m-c)^2}} .$}
	\end{equation}
	The support of $s$ is $\{1\}\cup(-\infty,-3]$ at rank two and $\{4\}\cup(-\infty,-8]$ at rank three. On either support $s^2$ decreases strictly with $s$, so
	\[
	\partial_a\langle s\rangle={\rm Var}(s)>0,\qquad
	\partial_a\langle s^2\rangle={\rm Cov}(s^2,s)<0 .
	\]
	The overlap increases strictly from zero to one. Near the weak-trap end \eqref{bm:tailres} gives
	\begin{equation}\label{bm:ov3}
		\adjustbox{max width=.92\linewidth}{$\displaystyle {\mathcal{O}}_{12}=4\sqrt{2}\,(3/\pi)^{1/4}a^{3/4}+o(a^{3/4}).$}
	\end{equation}
	The extra relative coordinate gives a factor $a^{1/4}$ in the normalized overlap. Cancellation of the constant mixed moment in table~\ref{tab:lowrank} supplies the other $a^{1/2}$. At rank three all three partitions enter this cancellation. We next sum over fluxes at arbitrary fixed charge and normalize each external particle separately. The two-cluster tail will determine the leading three-point coupling.
	
	\FloatBarrier
	
	\section{Asymptotic particles and gravitational couplings}\label{sec:particles}
	
	Consider a state carrying $m$ units of longitudinal momentum. We can
	prepare it by a single insertion $X_m$, or we can send in two particles
	carrying $p$ and $q$ units, with $p+q=m$. In the second experiment the
	relative position of the particles spreads out as we turn off the trap.
	The normalized relative wave function at fixed separation then tends
	to zero. To separate this volume dependence from the mixing, we first
	measure the unnormalized overlap with the common center removed.
	
	For the ordinary traces of section~\ref{sec:pairing} the constant term
	in this overlap cancels in the sum over fluxes on the gluing sphere.
	The leading signal comes from separations of order $a^{-1/2}$ in
	the scalar coordinate of the hemisphere integral. We find that the
	extremal three-point coefficient, with each external particle normalized
	to one, is
	\begin{equation}
		C_{p,q,m}(a)=
		\frac{2^{7/4}}{\pi^{1/4}}\,(pq)^{3/4}m^{1/4}a^{3/4}
		+o(a^{3/4}) .
		\label{eq:p3answer}
	\end{equation}
	The coefficient agrees with the tree-level coupling of the corresponding
	charged spherical harmonics in the ordinary trace basis. We will see
	how two-body splittings determine the leading extremal coefficients
	for any fixed number of traces and how neutral insertions on a
	single particle resolve the individual two-body couplings at fixed $m$.
	
	We take $N,N_f\to\infty$ at fixed $a=N_f^2/(8N)>0$ and fixed positive
	integer charges, followed by $a\downarrow0$. At general $m$ our starting
	point is the protected hemisphere pairing \eqref{bm:glue}--\eqref{bm:kernel}. With the
	state identification of section~\ref{sec:pairing} and the proposal
	of~\cite{KLP}, this gives predictions for the BMN model at
	$P^+=m/R_-$ and $a=(\mu/6)^3$. At $m=2,3$ the time-slice calculation
	in section~\ref{sec:pairing} supplies an independent identification of the preparations.
	
	\subsection{The sum over fluxes}\label{sec:p3sum}
	
	Place $X_p X_q$ on the ket hemisphere and $X_m^\dagger$ on the bra
	hemisphere~\cite{Gluing,DFPY}. It is useful to keep the center of mass out of both
	integrals until we normalize the external states. Write
	\begin{equation}
		\begin{gathered}
			h_m(a)=(X_m,X_m)_a,\\
			T_{pq}(a)=(X_m,X_p X_q)_a,\qquad
			\mathcal O_{pq}(a)=
			\frac{T_{pq}(a)}{\sqrt{h_m(a)}\,\|X_p X_q\|_a}.
		\end{gathered}
		\label{eq:p3pair}
	\end{equation}
	The last quantity compares two unit vectors in the same Hilbert space.
	For the three-point coefficient we divide by the norm of each insertion
	separately. A two-point function of charge $n$ contains the factor
	$e^{n\beta}Z_n^{\rm cm}$, where $Z_n^{\rm cm}=\sqrt{\pi/(2na)}$ is the integral over the
	common center and $\beta$ is independent of $n$ at fixed $a$.
	The full squared norm is $e^{n\beta} Z_n^{\rm cm} h_n$. In the mixed matrix
	element there is a single common center, giving $e^{m\beta} Z_m^{\rm cm} T_{pq}$.
	The exponential cancels by charge conservation. Consequently
	\begin{equation}
		C_{p,q,m}=
		\sqrt{\frac{Z_m^{\rm cm}}{Z_p^{\rm cm} Z_q^{\rm cm}}}\,
		\frac{T_{pq}}{\sqrt{h_p h_q h_m}}
		=\left(\frac{2apq}{\pi m}\right)^{1/4}
		\frac{T_{pq}}{\sqrt{h_p h_q h_m}} .
		\label{eq:p3legs}
	\end{equation}
	Thus a finite $T_{pq}(0)$ would contribute already at order $a^{1/4}$.
	
	The difficulty with taking the limit on the gluing sphere is that the
	states on its two sides can assign different meanings to the same
	flux. On a single block of size $m$, both amplitudes are one. This
	block alone contributes $c_m$ to $T_{pq}(0)$ for every way of splitting
	$m$. The other blocks have to cancel precisely this number. For example,
	at $m=4$ the same contribution $1024/(1225\pi)$ occurs for both $1+3$
	and $2+2$, although the two products have different amplitudes on the
	other cuts.
	
\begin{figure}[tbp]
		\centering
		\adjustbox{max width=.97\linewidth}{\includegraphics{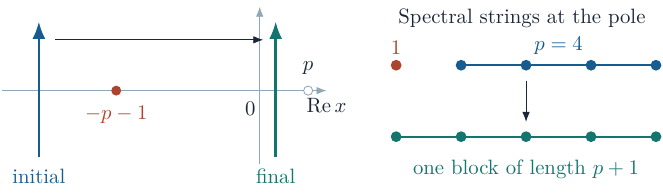}}
		\caption{A unit of flux joins a block of length $p$.
			On the left $x=v_{\rm new}-v_{\rm old}$, with the old center held fixed.
			The lines run upwards. The deformation crosses the pole at $-p-1$.
			The pole at $p$ of the ordered pair factor stays to the right.
			On the right the dots are the eigenvalues on the cut. The extra
			eigenvalue is two units below the first one in the old string.
			The new center is $v_{\rm old}-1$.}
		\label{fig:p3fusion}
	\end{figure}

	To do the sum we use the elementary insertions $E_k$ of \eqref{bm:newton}.
	A product $E_{k_1}\cdots E_{k_h}$ specifies $h$ groups of unit fluxes,
	each group moving together~\cite{KLP}. Give the groups distinct integration lines
	in the complexified scalar plane. When we bring these lines together,
	a unit flux can be absorbed by a preexisting block. The pole which
	allows this to happen makes the two strings of eigenvalues in \eqref{bm:strings}
	join end to end. Its residue supplies the measure for the longer
	string, including its normalization relative to the shorter ones.
	Figure~\ref{fig:p3fusion} shows one such step.
	
	Here is the integral before moving the lines. Divide $m$ labels into
	ordered sets $G_\alpha$ of sizes $k_\alpha$ and integrate
	$v_i$ upwards on $\mathrm{Re}\,v_i=\eta_\alpha$ for $i\in G_\alpha$,
	with $\eta_{\alpha+1}-\eta_\alpha>4m$. Put
	\begin{equation}
		z(x)=\frac{(x+1)^2}{x(x+2)},\qquad
		\kappa(x)=K_{11}(-ix)=\frac{x^2(x^2-4)}{(x^2-1)^2}.
		\label{eq:p3z}
	\end{equation}
	Denote the analytic continuation of the unit-flux bra amplitude by
	$Z_V^{(1^m)}(v)$, conjugating the coefficients of $V$.
	For real combinations of the $E_k$ the bra and ket functions coincide
	by path reversal. The formula is
	\begin{align}
		&Z_m^{\rm cm}\,(V,E_{k_1}\cdots E_{k_h})_a \notag\\
		&\quad =
		\frac{1}{\prod_\alpha k_\alpha!}
		\int_{\{\eta\}} \prod_{i=1}^m\frac{dv_i}{i\pi}\,
		e^{2a\sum_i v_i^2} Z_V^{(1^m)}(v)\notag\\
		&\qquad\times \prod_{i<j}\kappa(v_i-v_j)
		\prod_{\alpha<\beta}\ \prod_{\substack{i\in G_\alpha\\j\in G_\beta}}
		z(v_i-v_j).
		\label{eq:p3contour}
	\end{align}
	The factors $z$ record which insertion moved first. In particular
	$\kappa(x)z(x)=1-1/(x-1)^2$. When a new group enters from the left,
	the pole on the left comes from the bra. With the measure $dv/i$ the
	residue of the labelled density is $-1/(2\pi)$ times the fused density.
	An upward line on the left equals the line on the right minus $2\pi$
	times the residue. Thus every fusion enters with a plus sign.
	Appendix~\ref{app:p3contour} derives this statement with the other
	colors present and accounts for identical blocks.
	
	For $V=X_m$ the logarithm in \eqref{bm:newton} has a particularly simple effect.
	Allow $L$ successive layers of elementary insertions, including empty
	layers, and set $E(t)=\sum_{k\geq0}E_k t^k$, with $E_0=1$. Then
	\begin{equation}
		X_m=(-1)^{m-1}m[t^m]\left.\partial_L E(t)^L\right|_{L=0}.
		\label{eq:p3layers}
	\end{equation}
	At fixed charge the coefficient is a polynomial in $L$, since a history
	with $b$ occupied layers has $\binom Lb$ placements. Expand
	$z(x)=1+1/[x(x+2)]$ in the bra. The second term draws an edge between
	two labels and orders their layers. If the graph has two disconnected
	parts, their layer sums are independent. Each part uses at least one
	layer and its polynomial vanishes at $L=0$. The derivative in
	\eqref{eq:p3layers} therefore keeps just the connected graphs.
	
	First integrate the mean imaginary coordinate, which gives $Z_m^{\rm cm}$.
	At fixed offsets we can now let $a$ go to zero. A spanning tree
	provides an integrable bound in the $m-1$ relative coordinates.
	For $h>1$ we can then separate the lines arbitrarily far. Every
	connected graph has an edge between two lines and its contribution
	vanishes. The order of these operations matters because a Gaussian on a
	vertical line grows with the real part of its center.
	
	For $h=1$ the same expansion, now including $\kappa$, leaves just a
	connected integral of the pair function $\kappa-1$. Indeed the first
	occupied layer of a graph with several layers couples to the others
	only by factors $-1/(x-1)^2$. Its common contour can be closed to the
	left. Denote the connected integral by $B_m$, with one coordinate
	fixed, the factor $1/m!$ for the labels and a factor $1/\pi$ for
	each of the $m$ fluxes. The one occupied layer in the bra contributes
	$(-1)^{m-1}m$, so that $(X_m,E_m)_0=(-1)^{m-1}m B_m$.
	
	To fix the absolute normalization, put the relative coordinates on a
	circle of circumference $2\pi/\epsilon$ and use normalized angular
	measure. Let $\Xi(v)$ sum the circle integrals with weight $v^n/n!$
	and the periodic pair factor of \eqref{eq:p3circle}, which tends to
	$\kappa(iy)$ at fixed separation $y$. Taking the logarithm retains
	the connected graphs~\cite{UeltschiCluster}. One angle integrates to one, leaving $m-1$
	relative angles to convert to lengths. The Hall--Littlewood
	evaluation~\cite{HNO,Macdonald} in appendix~\ref{app:p3norm} gives
	\begin{equation}
		[v^m]\log\Xi(v)\sim\frac{1}{m^2}
		\left(\frac{\epsilon}{2}\right)^{m-1},\qquad
		B_m=\frac{1}{\pi^m}\lim_{\epsilon\downarrow0}
		\left(\frac{2\pi}{\epsilon}\right)^{m-1}[v^m]\log\Xi(v)
		=\frac{1}{\pi m^2}.
		\label{eq:p3absolute}
	\end{equation}
	Combining the two cases gives
	\begin{equation}
		\lim_{a\downarrow0}(X_m,E_{k_1}\cdots E_{k_h})_a=
		\begin{cases}
			(-1)^{m-1}/(\pi m),& h=1,\\
			0,&h>1 .
		\end{cases}
		\label{eq:p3vanish}
	\end{equation}
	Only the linear term $(-1)^{m-1}m E_m$ of the second $X_m$ survives
	in its norm. Every product of two or more positive-charge traces
	contains at least two elementary factors. We conclude that
	\begin{equation}
		h_m(0)=m^2B_m=\frac1\pi,\qquad
		(X_m,X_{\lambda_1}\cdots X_{\lambda_l})_0=0
		\quad(l\geq2,\ \textstyle\sum_i\lambda_i=m).
		\label{eq:p3orth}
	\end{equation}
	Here the subscript zero denotes the limit of the centered matrix
	element. The norm of the product itself diverges. The vanishing in
	\eqref{eq:p3orth} concerns the matrix element before dividing by this
	large norm.
	
	\subsection{Fixing the relative weights with spectator particles}
	\label{sec:p3weights}
	
	Suppose we knew the matrix integral within each vacuum~\cite{Asano,KLP}, including the
	amplitudes of the states, and wanted to determine how the different
	vacua enter the same measurement. Multiply each measure in \eqref{bm:measure} by
	an unknown number $w_\nu>0$, independent of $a$ and of the scalar
	coordinates. We work at fixed $m$ and allow a separate number for every
	partition $\nu$. One overall factor drops out of all the following
	experiments.
	
	Let $\lambda$ specify the incoming particles, $X_\lambda=\prod_i
	X_{\lambda_i}$, and obtain $\mu$ by splitting one of them into two.
	The other particles are prepared in the same way on the two sides.
	Form the normalized overlap
	\begin{equation}
		R^w_{\lambda\mu}(a)=
		\frac{(X_\lambda,X_\mu)^w_a}
		{\|X_\lambda\|^w_a\,\|X_\mu\|^w_a}.
		\label{eq:p3R}
	\end{equation}
	A state of $l$ particles has $l-1$ free relative centers. Its squared
	norm is of order $a^{-(l-1)/2}$. The extra center on the split side
	accounts for a factor $a^{1/4}$ in $R^w$. For example, increasing
	$w_{(m)}$ by $\epsilon$ adds just $\epsilon c_m e^{a C_{(m)}}$ to
	each unnormalized matrix element of trace products. Starting from the
	weights in \eqref{bm:measure}, this change preserves the limit $R^w\to0$.
	To test the cancellation we must resolve the coefficient of $a^{1/4}$.
	
	Choose \emph{one} splitting for each $\lambda\ne(1^m)$. We may always
	take $r\to(r-1)+1$ for any one part $r>1$. Then
	\begin{equation}
		R^w_{\lambda\mu}(a)=o(a^{1/4})\ \text{for all chosen pairs}
		\quad\Longleftrightarrow\quad w_\nu=w_{(1^m)}\quad(\nu\vdash m).
		\label{eq:p3unique}
	\end{equation}
	In particular the test recovers the relative constants of \eqref{bm:measure}
	without a factorization hypothesis on the $w_\nu$.
	
	Two properties of the large relative volume give the result. First,
	for the original measure a product of $l$ traces in the bra gives $l$
	connected components on the unit-flux lines. A ket with $l+1$
	traces requires at least $l+1$ lines. Thus at least one of the
	components has to connect distinct lines. Separating them by
	distances of order $a^{-1/2}$ bounds the extra edge by $O(a)$, while
	the extra center gives $O(a^{-1/2})$. More precisely,
	\begin{equation}
		(X_\lambda,X_\mu)_a=O\big(a^{-(l-1)/2+1/2}\big),\qquad
		\|X_\lambda\|_a^2\asymp a^{-(l-1)/2}.
		\label{eq:p3volume}
	\end{equation}
	The estimates are proved in appendix~\ref{app:p3volume}.
	They give $R_{\lambda\mu}=O(a^{3/4})$. Positivity bounds each
	reweighted norm squared between the smallest and largest $w_\nu$
	times the original norm squared. Hence the left side of
	\eqref{eq:p3unique} is equivalent to the vanishing of
	$a^{(l-1)/2}(X_\lambda,X_\mu)^w_a$ in the limit.
	
	Second, consider a cut with exactly $l$ blocks and set $x_i=y_i/\sqrt a$.
	For distinct $y_i$ every pair factor tends to one. The elementary
	insertions become elementary symmetric polynomials in variables $u_i$
	which count how much flux enters each block. Equation \eqref{bm:newton} becomes
	the ordinary power sum~\cite{Macdonald}. In particular,
	\begin{equation}
		Z_{X_\lambda}^{\nu}\ \longrightarrow\,
		[u^\nu]\prod_{\alpha=1}^l\left(\sum_{i=1}^l u_i^{\lambda_\alpha}\right)
		=g_\lambda\delta_{\nu\lambda},\qquad
		g_\lambda=\prod_n N_n(\lambda)! .
		\label{eq:p3far}
	\end{equation}
	Every block must be occupied, so each trace has exactly one destination.
	On this cut the split product tends to the number $N_{\lambda\mu}$
	of assignments of its labelled traces to the $l$ blocks with the
	prescribed sums. Recombining the split pair gives at least one
	assignment. The centered Gaussian volume is
	\begin{equation}
		V_\lambda=\int\prod_i dy_i\,\delta\left(\frac{\sum_i\lambda_i y_i}{m}\right)
		e^{-2\sum_i\lambda_i y_i^2}
		=\left(\frac{\pi}{2}\right)^{(l-1)/2}
		\sqrt{\frac{m}{\prod_i\lambda_i}} .
		\label{eq:p3V}
	\end{equation}
	
	Set $w_*=w_{(1^m)}$ and proceed in decreasing order of the number of
	blocks. Suppose that all weights with more than $l$ blocks equal
	$w_*$. These sectors drop out of the difference
	\[
	\Delta_{\lambda\mu}=(X_\lambda,X_\mu)^w_a-w_*(X_\lambda,X_\mu)_a .
	\]
	Those with fewer than $l$ blocks have too little volume to contribute
	in the following limit. On the remaining cuts \eqref{eq:p3far}
	cancels the stabilizer in the measure, giving
	\begin{equation}
		\lim_{a\downarrow0}a^{(l-1)/2}\Delta_{\lambda\mu}
		=(w_\lambda-w_*)\,V_\lambda N_{\lambda\mu}\prod_i c_{\lambda_i}.
		\label{eq:p3step}
	\end{equation}
	All factors multiplying the difference of weights are positive. This
	fixes $w_\lambda$ and completes the induction. In fact the same
	measurement gives the size and sign of a relative normalization
	error once the finer partitions have been fixed.
	
	With $X_m$ alone in the bra, reconstruction requires the signed
	integrals in \eqref{eq:p3diag} to be nonzero. Spectators replace
	them by the positive volumes in \eqref{eq:p3step}. We now use the
	resulting measure to calculate the first term that survives the
	cancellation.
	
	\subsection{Two distant clusters}\label{sec:p3tail}
	
	The quantity to calculate is now $T_{pq}(a)-T_{pq}(0)$. In flat
	matrix theory a separation into clusters organizes the asymptotic
	ground-state wave function~\cite{n17}. Here we will need the tail
	of a trace amplitude in the scalar integral on the gluing sphere.
	At fixed
	scalar coordinates the change in the integrand is of order $a$.
	The expansion ceases to be uniform when some of the coordinates become
	large. To see which configurations matter, divide the blocks on a cut
	into two sets $A,B$ of charges $r,s$. Keep the coordinates within each
	set fixed and separate the charge-weighted centers by $d=Q_A-Q_B$.
	Writing $S=\sum_i n_i(x_i-Q_{\rm cm})^2$ we have
	\begin{equation}
		S=S_A+S_B+\frac{rs}{m}d^2,\qquad
		\cD=\cD_A+\cD_B-b_{rs}d^2,\qquad b_{rs}=\frac{2rs}{m}.
		\label{eq:p3kin}
	\end{equation}
	The subscripts on the right indicate that each cluster has its own
	center removed. Both can have any internal flux partition.
	
	The leading tail of a single trace follows from the same layer
	expansion that gave \eqref{eq:p3orth}. In the shift representation
	of~\cite{DFPY,KN,OY,KLP} a color $i$ starts at $ix_i-n_i$ and advances
	by two each time it is chosen. A layer selecting $i$ and leaving $j$
	fixed contributes $F(y)=(y+1)/y$ for their instantaneous difference
	$y$. A step followed by the reverse step contributes
	$F(y)F(-y-2)=z(y)$. Removing the common net displacement leaves
	$\min(n_i,n_j)-c_{ij}$ such factors, where $c_{ij}$ counts layers in
	which the two colors moved together.
	
	Let $a_h,b_h$ count the colors selected in $A,B$ in layer $h$. The
	cross factors on a history are therefore
	\begin{equation}
		1+\frac{1}{(id)^2}
		\left(\sum_{i\in A,\,j\in B}\min(n_i,n_j)-\sum_h a_h b_h\right)
		+O(|d|^{-3}).
		\label{eq:p3sync}
	\end{equation}
	The constant and the first sum factor into independent histories
	on $A$ and $B$. Each cluster has positive charge, so these terms
	start at $L^2$. The remaining term ties the two clusters to a common
	layer. To count the choices on this layer, replace $E$ by
	$D_t E$ with $D_t=t\partial_t$ on both sides. Since positive
	insertions commute~\cite{KN,Macdonald}, summing over the position of the layer gives
	\begin{equation}
		L\big(E_A^{L-1}D_t E_A\big)
		\big(E_B^{L-1}D_t E_B\big).
		\label{eq:p3mark}
	\end{equation}
	The coefficient of $L$ involves $D_t\log E$ in each bracket.
	It produces an ordinary single trace in each cluster. Including the
	sign in \eqref{eq:p3layers} and the factor $i^2$ in
	\eqref{eq:p3sync} gives
	\begin{align}
		Z_{X_m}^{\nu}
		&=-\frac{m}{d^2}\,Z_{X_r}^{A}Z_{X_s}^{B}+O(|d|^{-3}),\notag\\
		Z_{X_pX_q}^{\nu}
		&=(\delta_{rp}\delta_{sq}+\delta_{rq}\delta_{sp})
		Z_{X_r}^{A}Z_{X_s}^{B}+O(|d|^{-2}).
		\label{eq:p3tails}
	\end{align}
	The second line follows by assigning each complete trace to one
	cluster at zeroth order. Thus the product selects the longitudinal
	momenta, while the single trace supplies a tail whose coefficient
	depends only on the total momentum.
	
	To use this result throughout the integral, order the real coordinates
	and cut at their largest gap. With $g_i$ the successive gaps, the
	connected expansion gives a uniform bound
	\begin{equation}
		|Z_{X_m}^\nu|\ \leq\ {\rm const.}_m\,\prod_i(1+g_i^2)^{-1}.
		\label{eq:p3bound}
	\end{equation}
	After we rescale $d=y/\sqrt a$, all the remaining gaps have an
	integrable bound independent of $a$. This is what permits us to
	keep the internal separations finite in \eqref{eq:p3tails}.
	Appendix~\ref{app:p3gaps} supplies the estimate also when several
	gaps are comparable. Configurations with three widely separated
	clusters give a subleading contribution.
	
	The two internal integrals now give $h_p(0)$ and $h_q(0)$, including
	the sum over all cuts of each particle. The change from $(Q_A,Q_B)$
	to $(Q_{\rm cm},d)$ has unit absolute Jacobian. Using the full line
	for $d$, the two assignments at $p=q$ cancel the exchange factor
	$1/2!$. We obtain
	\begin{align}
		T_{pq}(a)-T_{pq}(0)
		&=m h_p(0)h_q(0)\int_{\mathbb R}
		\frac{1-e^{-a b_{pq}d^2}}{d^2}\,dd+o(\sqrt a)\notag\\
		&=2m h_p(0)h_q(0)\sqrt{\pi a b_{pq}}+o(\sqrt a).
		\label{eq:p3T}
	\end{align}
	The sign has a simple origin. The trap suppresses the negative part of
	the mixed matrix element at large separation. The surviving positive
	term is determined by the amount removed. Differentiating the integral
	with respect to $a b_{pq}$ gives a Gaussian, fixing its coefficient.
	Together with \eqref{eq:p3orth} and \eqref{eq:p3legs} this proves
	\eqref{eq:p3answer}.
	
	For the norm of the pair the two assignments in \eqref{eq:p3tails}
	are squared before dividing by the exchange factor. This leaves
	\begin{equation}
		\|X_pX_q\|_a^2\sim(1+\delta_{pq})\,h_p(0)h_q(0)
		\sqrt{\frac{\pi}{a b_{pq}}},\qquad
		\mathcal O_{pq}\sim\frac{C_{p,q,m}}{\sqrt{1+\delta_{pq}}}.
		\label{eq:p3fock}
	\end{equation}
	For two identical particles the exchange factor therefore enters
	the overlap of unit states. It will enter again when we compare
	to canonically normalized two-body wave functions.
	
	\subsection{The gravitational coupling}\label{sec:p3gravity}
	
	We can identify the coupling in \eqref{eq:p3answer} by following the
	momentum of each particle back to angular momentum on the parent
	sphere. There is also a local description of the same momentum
	dependence in the weak trap. The latter makes it possible to separate
	the effect of the cubic vertex from the choice of the external states.
	
\begin{figure}[tbp]
		\centering
		\adjustbox{max width=.97\linewidth}{\includegraphics{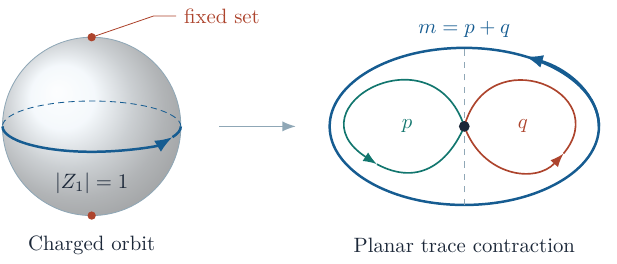}}
		\caption{The extremal polarizations and the choice of trace.
			Left, a two-sphere section with one complex $Z_1$ and one real
			$Y_1$. It meets the fixed locus at the poles. The highest-weight
			waves are concentrated on the equator. Right, the two winding traces
			are paired to the two arcs of the conjugate trace. The dot denotes
			their common color sum. The cyclic order fixes the combinatorial factor for the extremal
			three-point function.}
		\label{fig:p3orb}
	\end{figure}

	For this comparison take $\ell=N_f\geq2$, so both incoming
	degrees are at least two. In the D2--D6 construction the number of fundamental
	hypermultiplets fixes the order of the orbifold~\cite{n35,n36}.
	On the covering space of
	$\mathrm{AdS}_4\times S^7/\mathbb Z_\ell$ the flux is $N\ell$ and
	$R_{S^7}^6=32\pi^2 N\ell\,l_{\rm P}^6$. In complex coordinates the
	quotient acts by
	\begin{equation}
		(Z_1,Z_2,Y_1,Y_2)\ \longmapsto\,
		(\omega Z_1,\omega^{-1}Z_2,Y_1,Y_2),\qquad \omega=e^{2\pi i/\ell}.
		\label{eq:p3orb}
	\end{equation}
	The modes carrying $p$ and $q$ units of momentum along the orbit
	in figure~\ref{fig:p3orb} are represented by $Z_1^k$ and $Z_1^l$ with $k=p\ell$, $l=q\ell$.
	The outgoing wave is $\bar Z_1^{\,h}$ with $h=k+l=m\ell$.
	These modes concentrate near the circle $|Z_1|=1$ at large degree.
	All three are bulk modes. They vanish on the fixed $S^3$ at
	$Z_1=Z_2=0$ supporting the localized gauge fields~\cite{n36,n41}.
	The polarizations of the two incident particles are parallel, and
	their contraction with the conjugate outgoing tensor is one. On the
	quotient each unit harmonic acquires a factor $\sqrt{\ell}$ and
	the volume integral a factor $1/\ell$.
	
	The extremal prescription matters here. The dimensions on the cover
	are $k/2,l/2,h/2$. Continuing the three-point integral in the
	dimensions gives a factor $\Gamma((k+l-h)/4)$ from the region near
	the outgoing boundary point. Its pole cancels a zero of the cubic
	coupling. The finite product fixes the extremal answer in a specified
	operator basis~\cite{n37,n38}. Using the extremal continuation
	of the tree-level three-point
	function in \cite{BZ}, with this factor $\sqrt{\ell}$,
	gives
	\begin{equation}
		\begin{gathered}
			C^{\rm tree}_{p,q,m}
			=\frac{1}{N^{3/4}\ell^{1/4}(2\pi^2)^{1/4}}
			\left[(k+1)(l+1)(h+1)\frac{D_h}{D_kD_l}\right]^{1/2},
			\\
			D_n=\frac{\Gamma(n+1)}{\Gamma(1+n/2)^2}.
		\end{gathered}
		\label{eq:p3BZ}
	\end{equation}
	At extremality a change of basis mixing the single trace with products
	changes the answer at the order of interest~\cite{BFZ,n39}. This is
	why we specified the preparations before taking the limit. For the loop $W$ winding once around the necklace,
	the proposed mirror map~\cite{KLP} identifies the generating
	function of elementary steps up to rescaling of $t$,
	\[
	1+\sum_{r\geq1}t^r E_r=\det(1+tW),\qquad X_m=\mathrm{Tr}\,W^m .
	\]
	At fixed
	$\ell$, planar contractions in the one-dimensional Higgs branch
	theory~\cite{n23,MPW} make the two short traces occupy consecutive arcs of the
	long one, with a single shared color at the joining point. Their
	normalized coefficient is precisely \eqref{eq:p3BZ}, as shown in
	appendix~\ref{app:p3mirror}. Subtracting the projection of
	$X_m$ on the product would set the corresponding overlap to zero.
	For the construction of single-particle operators orthogonal to all
	products in four dimensions see~\cite{n40}.
	
	Since $D_n\sim 2^n\sqrt{2/(\pi n)}$, the powers of two cancel between
	the harmonics. At large $\ell$ the remaining expression is
	\begin{equation}
		C^{\rm tree}_{p,q,m}\sim
		\frac{(pq)^{3/4}m^{1/4}}{\sqrt{2}\,\pi^{1/4}}\,
		\frac{\ell^{3/2}}{N^{3/4}}
		=\frac{2^{7/4}}{\pi^{1/4}}(pq)^{3/4}m^{1/4}a^{3/4}.
		\label{eq:p3tree}
	\end{equation}
	Here we first retained the tree coefficient at fixed $\ell$ and then
	took $\ell$ large. In \eqref{eq:p3T} we summed the fluxes in the
	fixed-$a$ limit before making the trap weak. The two expansions agree
	in the first surviving term, including its normalization for each
	partition of the incident momentum into two parts. These are
	successive limits of the leading coefficients. For a simultaneous
	flat-space limit, the residual shift in $x^+$ also has to vanish,
	requiring $\ell^2\ll N\ll\ell^5$ in the conventions of
	\cite{KLP}. In our order of limits
	$N/\ell^5\to0$ at each fixed $a>0$.
	
	We next look at the same process in the plane wave
	of~\cite{BMN,Finite}. The weak trap provides a normalized wave packet
	for the relative motion. The two-graviton potential in this background
	probes the elastic channel~\cite{n45}. Here the interaction joins
	the two gravitons into one. We use a threshold state for each
	longitudinal momentum and the relative polarizations of the asymptotic
	two-body states~\cite{n42}. We match the leading local cubic
	interaction~\cite{n43} to the flat-space three-graviton amplitude
	in the normalization of~\cite{HM}. At rank two, BFSS localization with
	scattering boundary conditions reproduces the momentum dependence
	of the amplitude~\cite{AIM}. We assume smooth short-distance
	matching as the frequencies go to zero. At the order of interest we take
	the source to act on the free relative coordinate and a single
	cubic insertion to supply the mixing of the one- and two-particle
	channels. We keep the center of mass in its ground state.
	This prescription separates a possible local correction to the
	source from a contact term in the vertex. For example, a source
	confined to a fixed physical distance with a bounded coefficient
	multiplying $\gamma(\Delta X)^2$ contributes
	$O(\gamma L_{\rm osc}^{-9/2})$ against a normalized relative packet
	of size $L_{\rm osc}=\gamma^{-1/2}$. The term we compute has an
	intermediate oscillator propagator and contributes already at
	order $L_{\rm osc}^{-9/2}$.
	
	In the notation of \eqref{bm:G}--\eqref{bm:flow}, set $t=a\cD$ and write
	\begin{equation}
		\mathcal A=a A=\Pi t\Pi,\qquad
		\cL=\Pi t^2\Pi-\mathcal A^2,\qquad
		\ell_{pq}=\langle 0|\cL|pq\rangle .
		\label{eq:p3ell}
	\end{equation}
	Here $|0\rangle$ denotes the one-particle eigenline of $\mathcal A$
	at momentum $m$, and $|pq\rangle$ tends to the relative oscillator
	ground state for the indicated pair. We label the two-particle spectral subspace by its asymptotic
	blocks and parallel transport the subspace as a whole. The limiting eigenvalues are $0$ and $-1/2$, respectively.
	The latter is the expectation of the relative quadratic insertion
	in the oscillator ground state. The off-diagonal element in
	\eqref{eq:p3ell} can be measured with $t^2$ since $\mathcal A^2$
	preserves the one-particle line and its orthogonal complement.
	
	Let $\nu_{\rm red}=pq/m$. We use the conventions of
	appendix~C of~\cite{MSY}, with $R_-=1$ and $M_{11}=(2\pi)^{1/3}$.
	In the transverse center-of-mass frame the particle momenta are
	$\mathbf u,-\mathbf u$. The quadratic dependence of the cubic vertex
	in \cite{HM} is proportional to
	\begin{equation}
		\frac{m^2(m u_i)(m u_j)}{(pq)^2\sqrt{pqm}}
		=m\nu_{\rm red}^{-5/2}u_i u_j .
		\label{eq:p3mass}
	\end{equation}
	To fix the coefficient, first undo the compactification of $x^9$
	used in~\cite{HM}. With circle radius $R_9$ and integer momenta
	$n_1,n_2$, the numerator contains
	$(n_1q-n_2p)^2=R_9^2(m u_9)^2$. Converting the three states to
	continuum normalization and removing the momentum delta function
	gives $\sqrt{2\pi R_9}$. On the complex null branch
	$\mathbf u=u_9(e_9+i e_8)$, the unit helicity tensor built from
	$\varepsilon=(e_9+i e_8)/\sqrt{2}$ gives
	$(\mathbf u\cdot\varepsilon^*)^2=2u_9^2$. The coefficient of the
	traceless tensor in \eqref{eq:p3mass} is therefore
	\begin{equation}
		(2\pi)^3 M_{11}^{-9/2} R_- R_9^{-5/2}
		\,R_9^2\sqrt{2\pi R_9}\,\frac12=\frac{(2\pi)^2}{2}.
		\label{eq:p3compact}
	\end{equation}
	In terms of the physical positions $\mathbf X_1,\mathbf X_2$ of
	the two centers, the canonical variables and the
	delta-function normalization in nine dimensions are
	\[
	\mathbf r=\sqrt{\nu_{\rm red}}(\mathbf X_1-\mathbf X_2),\qquad
	\mathbf k=\frac{\mathbf u}{\sqrt{\nu_{\rm red}}},\qquad
	|\mathbf k\rangle=\nu_{\rm red}^{9/4}|\mathbf u\rangle .
	\]
	The two powers of momentum give a further $\nu_{\rm red}$. At equal
	longitudinal momenta the amplitude for an exchange-symmetric state on a half-space
	is $\sqrt{2}$ times the matrix element on the full relative
	space~\cite{MSY,SZ}. Thus the coupling to a unit wave function on
	the full space is
	\begin{equation}
		|g_{pq}|=\frac{(2\pi)^2}{2}\,
		\frac{m\nu_{\rm red}^{-5/2}\nu_{\rm red}^{9/4}\nu_{\rm red}}
		{\sqrt{1+\delta_{pq}}}
		=\frac{2\pi^2m\nu_{\rm red}^{3/4}}{\sqrt{1+\delta_{pq}}}.
		\label{eq:p3g}
	\end{equation}
	Upon squaring, the factor $m^2\nu_{\rm red}^{3/2}/(1+\delta_{pq})$
	also occurs in the flat-space radial probability in the canonical
	coordinate $|\mathbf r|$~\cite{SZ}.
	
	For all $p,q$ the remaining calculation is a single oscillator matrix
	element. The oscillator length in physical coordinates is
	$L_{\rm osc}=a^{-1/6}$. Put
	$\mathbf s=\mathbf r/L_{\rm osc}$, with $\gamma=\mu/6$.
	In \eqref{eq:p3T} the variable $d$ is a localized scalar in the
	units of $Y$ in \eqref{bm:units}, with width $a^{-1/2}$.
	Indeed $\gamma a^{-1/2}=L_{\rm osc}$ at fixed charges. Removing
	the common center from $a\cD$ gives
	$2\gamma\nu_{\rm red}(\Delta X_z+i\Delta X_w)^2
	=t_s=2(s_z+i s_w)^2$, where $\Delta\mathbf X=\mathbf X_1-\mathbf X_2$.
	The ground-state variances along $z,w$ are $1/4,1/2$, giving
	$\langle t_s\rangle=-1/2$ and $\langle t_s^2\rangle=3/4$.
	We can therefore subtract the ground-state component of $t_s^2$
	by using $O=\mathrm{Re}(t_s^2+3t_s/2)$. The term linear in $t_s$ is
	diagonal in the chosen basis and the rotation of \eqref{bm:DJ}
	allows us to take the real polarization. The one-particle channel
	has no relative coordinate. The source first
	excites the relative oscillator, which propagates to the cubic
	vertex. With $H_{\rm rel}^{+}$ the inverse on excited states and $V$
	the interaction, this gives
	\begin{equation}
		\ell_{pq}^{(1)}
		=-\langle 0|V H_{\rm rel}^{+}\,
		\mathrm{Re}(t_s^2+3t_s/2)|pq\rangle .
		\label{eq:p3resolvent}
	\end{equation}
	Only the quadratic term of the propagated wave function at the
	origin will be needed. Write it as $L_{\rm osc}^{2-9/2}F_0\psi$,
	where $\psi$ is the unit oscillator ground state in $\mathbf s$.
	The complete first-order interaction has zero matrix elements
	between the unperturbed vacua since their energies stay zero.
	We can thus add a ground state to the solution and set $F_0(0)=0$.
	Solving the oscillator equation in appendix~\ref{app:p3osc} gives
	\begin{equation}
		F_0(\mathbf s)=\tfrac12(s_z^2-s_w^2)+O(|\mathbf s|^4),
		\qquad \psi(0)=2^{3/4}\pi^{-9/4}.
	\end{equation}
	The value, gradient and Laplacian of $F_0\psi$ vanish at the
	origin. This removes scalar contact terms and the off-shell trace
	of the two-derivative vertex. The surviving traceless part is fixed
	by \eqref{eq:p3g} under the matching assumption above. The graviton
	component of the relative fermion vacuum~\cite{KY} has polarization
	$T_f=\mathrm{diag}(\mathbf{1}_3/3,-\mathbf{1}_6/6)$, of norm squared
	$1/2$. Its contraction with $\partial_i\partial_j F_0(0)$ is
	$1/3+1/6=1/2$. The inverse Hamiltonian contributes $L_{\rm osc}^2$,
	which cancels the two physical derivatives of the vertex. The
	surviving factor is the relative wave function at the origin,
	proportional to $L_{\rm osc}^{-9/2}=a^{3/4}$. This yields
	\begin{equation}
		|\ell_{pq}^{(1)}|=\tfrac12|g_{pq}|\psi(0)L_{\rm osc}^{-9/2}=
		\frac{2^{3/4}}{\pi^{1/4}}\,
		\frac{m\nu_{\rm red}^{3/4}}{\sqrt{1+\delta_{pq}}}\,a^{3/4}.
		\label{eq:p3vertex}
	\end{equation}
	For $p=q=1$ we can also compute this element directly from the
	rank-two BMN pairing \eqref{bm:twoG}. In the eigenbasis of
	$\mathcal A$ the result is $|\ell_{11}|=\sqrt2\,\pi^{-1/4}a^{3/4}
	+O(a^{5/4})$ (appendix~\ref{app:p3osc}).
	
	There is one more step in comparing this transition to a preparation
	on a hemisphere. As we change the mass, the vacuum eigenlines rotate.
	In a parallel orthonormal frame, with a dot denoting
	$\partial_{\log a}$, \eqref{bm:flow} gives
	\begin{equation}
		\dot{\mathcal A}=\mathcal A+\cL,\qquad
		\dot{\widehat v}=\tfrac12(\mathcal A-
		\langle\mathcal A\rangle_{\widehat v})\widehat v .
		\label{eq:p3transport}
	\end{equation}
	The second equation applies to a normalized transported preparation.
	The eigenvalue difference gives
	$\langle pq|\dot 0\rangle=2\ell_{pq}^*$ at first order.
	Take $s=\langle pq|\widehat X_m\rangle$ and
	$y=\langle 0|\widehat{X_pX_q}\rangle$. Keeping one mixing insertion,
	\begin{equation}
		\dot s+\tfrac14s=-2\ell_{pq}^*,\qquad
		\dot y-\tfrac14y=2\ell_{pq}.
		\label{eq:p3rotate}
	\end{equation}
	Since the forcing varies as $a^{3/4}$, boundedness fixes
	$s=-2\ell_{pq}^*$. The other equation admits
	$y=c_{pq}^{\rm hom}a^{1/4}+4\ell_{pq}$. Hence, to this order,
	\begin{equation}
		\mathcal O_{pq}=s^*+y=c_{pq}^{\rm hom}a^{1/4}+2\ell_{pq}.
		\label{eq:p3hom}
	\end{equation}
	To first order in the mixing, adding a constant multiple of
	$X_m$ to the product changes precisely the homogeneous term.
	For a finite admixture the normalization of the new product
	also contributes at order $a^{3/4}$, since the square of the
	relative amplitude is of order $a^{1/2}$. For the trace preparations, \eqref{eq:p3orth} gives
	$c_{pq}^{\rm hom}=0$. Choosing the phases of the external
	states as in \eqref{bm:newton}, the forced term, multiplied by
	$\sqrt{1+\delta_{pq}}$, gives \eqref{eq:p3answer}. In this description
	the long-distance interaction fixes the response to changing the
	trap, while the interference between cuts supplies its boundary
	condition.
	
	\subsection{Multi-trace couplings and splitting channels at fixed rank}
	\label{sec:p3readout}
	
	In \eqref{eq:p3legs} each external charge sets the matrix rank of
	a separate quantum mechanics~\cite{DLCQ,BMN}. At fixed total rank
	a neutral insertion can change the number of traces. First we use
	this operation to compute the coupling of $X_m$ to a product of
	traces in the hemisphere pairing. We then prepare $X_m$ on both
	sides and resolve the two-particle channels by single-slice moments
	and by projections onto intermediate states.
	
	The quadratic insertion already cuts one trace into two. With the
	center removed, the identity on every flux sector is
	\begin{equation}
		\left(\cD-\frac{m(m^2-1)}{2}\right)Z_{X_m}^{\nu}
		=\sum_{r=1}^{m-1}r(m-r)\,Z_{X_rX_{m-r}}^{\nu}.
		\label{eq:p3cut}
	\end{equation}
	One way to see the coefficient is to separate two clusters of
	charges $r$ and $s=m-r$. The term $-b_{rs}d^2$ in \eqref{eq:p3kin}
	cancels the inverse square in \eqref{eq:p3tails} and leaves $2rs$.
	For $r\ne s$ both orders contribute. At $r=s$ the two assignments
	in \eqref{eq:p3tails} give the same factor of two. On one block all
	trace amplitudes equal one, so the constant
	to subtract is $C_{(m)}-\sum_r r(m-r)=m(m^2-1)/2$.
	Regularity of the shift coefficients extends the identity to finite
	separation, as shown in appendix~\ref{app:p3cut}. Pairing with $X_m$
	and using \eqref{eq:p3orth} fixes the initial slope,
	\begin{equation}
		\begin{gathered}
			h'_m-\tfrac12 m(m^2-1)h_m
			=\sum_{r=1}^{m-1}r(m-r)T_{r,m-r},\\
			d_m(0)=\left.\partial_a\log h_m\right|_{0^+}=\tfrac12m(m^2-1).
		\end{gathered}
		\label{eq:p3slope}
	\end{equation}
	
	The same insertion determines the first nonzero overlap with any
	fixed number of particles. Keep $X_m$ on the bra and prepare
	$k$ labelled traces on the ket, with positive charges $r_i$ indexed
	by $I$ and total charge $m$. For each nonempty subset define
	\[
	R_A=\sum_{i\in A}r_i,\qquad X_A=\prod_{i\in A}X_{r_i},\qquad
	T_A=(X_{R_A},X_A)_a,\qquad \varnothing\ne A\subseteq I .
	\]
	At positive $a$ the Gaussian in
	\eqref{bm:measure} permits differentiation under the integral.
	The trace preparations are fixed, so the derivative inserts $\cD$.
	By \eqref{eq:p3cut},
	\begin{equation}
		T_I'-\tfrac12 m(m^2-1)T_I
		=\sum_{p=1}^{m-1}p(m-p)(X_pX_{m-p},X_I)_a .
		\label{eq:p3multiode}
	\end{equation}
	
	For $k\geq2$, the two bra traces divide the ket labels between them.
	Indeed each bra trace supplies a connected graph in the ordered
	contour integral. A ket line shared between the graphs
	costs an extra factor $a^{1/2}$ in \eqref{eq:p3forest}. At leading order the
	two groups therefore have independent internal integrals. Their
	relative center supplies the volume in \eqref{eq:p3V}. For $p+q=m$,
	\eqref{eq:p3forestfactor} gives
	\begin{equation}
		(X_pX_q,X_I)_a
		=a^{-1/2}V_{(p,q)}
		\sum_{\substack{A\sqcup B=I\\ R_A=p,\ R_B=q}} T_A T_B
		+O(a^{(k-2)/2}) .
	\end{equation}
	Each unordered division $\{A,B\}$ occurs twice in
	\eqref{eq:p3multiode}. At $p=q$ the two assignments occur within
	the same summand.
	
	The center volumes multiply according to
	\[
	V_A=\left(\frac{\pi}{2}\right)^{(|A|-1)/2}
	\sqrt{\frac{R_A}{\prod_{i\in A}r_i}},\qquad
	V_{(p,q)}V_AV_B=V_I .
	\]
	For a single label the initial value is $h_{r_i}(0)=1/\pi$.
	For $k\geq2$, \eqref{eq:p3orth} gives $T_I(0)=0$. By induction the
	source in \eqref{eq:p3multiode} is of order $a^{(k-3)/2}$, integrable
	even for $k=2$. Integrating from zero with the factor
	$e^{-am(m^2-1)/2}$ gives
	\begin{equation}
		\begin{gathered}
			T_I\sim a^{(k-1)/2}V_I D_I,\qquad D_{\{i\}}=1/\pi ,\\
			(k-1)D_I=4\sum_{\{A,B\}} R_A R_B D_A D_B .
		\end{gathered}
		\label{eq:p3rec}
	\end{equation}
	
	To count these divisions, give a tree on $I$ weight
	$\prod_i r_i^{\deg(i)-1}$. Its Pr\"ufer sequence contains each label
	$i$ exactly $\deg(i)-1$ times, so the total weight is
	$m^{k-2}$~\cite{DKM}. Mark one edge and cut it. Summing the endpoint
	weights on the two subtrees gives $R_A$ and $R_B$, with a singleton
	contributing one after its endpoint is included. Thus
	\[
	\sum_{\{A,B\}} R_A^{|A|-1}R_B^{|B|-1}=(k-1)m^{k-2},
	\qquad D_I=\frac{4^{k-1}}{\pi^k}m^{k-2}\prod_{i\in I}r_i ,
	\]
	where the second equality follows by substitution in \eqref{eq:p3rec}.
	Restoring the centers and normalizing each external trace separately
	as in \eqref{eq:p3legs}, we obtain
	\begin{align}
		C_{I;m}(a)
		&=\left(\frac{Z_m^{\rm cm}}{\prod_i Z_{r_i}^{\rm cm}}\right)^{1/2}
		\frac{T_I}{\sqrt{h_m\prod_i h_{r_i}}}\notag\\
		&=\big(2^{7/4}\pi^{-1/4}a^{3/4}\big)^{k-1}
		m^{k-7/4}\prod_i r_i^{3/4}+o(a^{3(k-1)/4}).
		\label{eq:p3multi}
	\end{align}
	Each extra particle contributes $a^{1/2}$ from the centered overlap
	and $a^{1/4}$ from the external legs. To make contact with the
	three-point measurement, strip off these powers of $a$,
	\[
	\gamma_I=\lim_{a\downarrow0}a^{-3(k-1)/4}C_{I;m},\qquad
	\gamma_{p,q}=\lim_{a\downarrow0}a^{-3/4}C_{p,q,p+q}.
	\]
	With $\gamma_{\{i\}}=1$ the recursion takes the form
	\[
	(k-1)\gamma_I=\sum_{\{A,B\}}\gamma_{R_A,R_B}\,\gamma_A\gamma_B .
	\]
	Thus the three-point coefficients determine the leading protected
	extremal couplings in this trace basis.
	
	We now return to $X_m$ at positive mass. The same cutting identity
	selects it within the space of ordinary traces. In the hemisphere
	pairing let
	$\mathcal V_m$ be the span of the trace product amplitudes and
	$P_m$ the orthogonal projection onto this space. For any of the
	strictly positive sector weights of section~\ref{sec:p3weights},
	\begin{equation}
		\ker\!\left(\left.P_m\cD(1-P_m)\cD P_m\right|_{\mathcal V_m}\right)
		=\mathbb C X_m .
		\label{eq:p3kernel}
	\end{equation}
	Indeed $\cD$ acts by real multiplication, so a vector $U$ lies in
	the kernel precisely when $\cD U$ is another trace combination.
	Equation~\eqref{eq:p3cut} gives this property for $X_m$. Suppose
	$X_\lambda$ occurs in $U$ with a nonzero coefficient and the
	largest number of traces, say $l\geq2$. On $\nu=\lambda$ take
	$x_i=R y_i$ with distinct fixed $y_i$ and $\sum_i\lambda_i y_i=0$.
	Positivity on this cut and regularity at separated real coordinates
	allow us to evaluate the equality along the ray. By \eqref{eq:p3far}
	the limit of $U$ is $g_\lambda$ times the chosen coefficient.
	Products with fewer traces vanish in this limit. Multiplication by
	$\cD$ gives growth as $-2R^2\sum_i\lambda_i y_i^2$ times the nonzero
	limit, incompatible with bounded trace amplitudes. Thus in the
	hemisphere space the positive-mass test of \eqref{bm:leak} selects
	the preparation, and the weak-trap test with spectators fixes the
	relative weights.
	
	We can now check the normalization of \eqref{eq:p3vertex} in
	the hemisphere space for every fixed $m$. Use $P_m$ in place of
	$\Pi$ in \eqref{eq:p3ell}. As the trap is removed, normalized trace
	products become orthogonal. In the subspace with $l$ traces,
	$\mathcal A$ and $\cL$ tend to $-(l-1)/2$ and $(l-1)/2$ times
	the identity, respectively. These are the mean and variance of
	the negative quadratic form of the $l-1$ relative Gaussian centers
	(appendix~\ref{app:p3volume}). Write $|\widehat X\rangle$ for the
	normalized $X_m$ and $|\widehat P_{pq}\rangle$ for the normalized
	$X_p X_q$. The exact identity \eqref{eq:p3cut} reads
	\begin{align}
		\mathcal A|\widehat X\rangle
		&=\tfrac{a}{2}m(m^2-1)|\widehat X\rangle
		+\sum_{\substack{p\leq q\\p+q=m}}d_{pq}|\widehat P_{pq}\rangle,
		\notag\\
		d_{pq}&=\frac{2apq}{1+\delta_{pq}}\,
		\frac{\|X_p X_q\|_a}{\sqrt{h_m}}=O(a^{3/4}).
		\label{eq:p3residual}
	\end{align}
	The gap from the one-particle line to the two-particle space
	tends to $1/2$. Inverting $\mathcal A$ on the complement of that
	line thus gives
	$|0\rangle=|\widehat X\rangle+
	2\sum_{p\leq q}d_{pq}|\widehat P_{pq}\rangle+o(a^{3/4})$,
	where $p+q=m$ and the phase is chosen by positive overlap.
	Since $\cL|\widehat X\rangle=0$ and the two-particle eigenvalue
	of $\cL$ tends to $1/2$, we obtain, in the asymptotic channel basis,
	\begin{equation}
		\ell_{pq}=d_{pq}+o(a^{3/4})
		=\frac{C_{p,q,m}}{2\sqrt{1+\delta_{pq}}}+o(a^{3/4}).
		\label{eq:p3hemicheck}
	\end{equation}
	The last equality uses \eqref{eq:p3orth} and \eqref{eq:p3fock}
	with \eqref{eq:p3answer}. This gives the same coefficient as the
	local vertex without resolving the small splitting within the
	two-particle subspace.
	
	At $m=4$, the right hand side of the state identity contains
	$6X_1X_3+4X_2^2$. Varying the strength of the quadratic source first
	measures a sum over the two channels.
	
	To distinguish them consider the cubic insertion $j=i\,\mathrm{Tr}\,
	\phi^3$ of \eqref{bm:DJ}. On the strings \eqref{bm:strings} it gives
	\begin{equation}
		j=\sum_i n_i\left[(x_i-Q_{\rm cm})^3-
		(n_i^2-1)(x_i-Q_{\rm cm})\right].
		\label{eq:p3j}
	\end{equation}
	For two distant groups the leading quadratic moment measures their
	separation, while the cubic moment changes sign on interchanging
	their momenta at fixed oriented separation.
	In fact $Q_A-Q_{\rm cm}=sd/m$ and $Q_B-Q_{\rm cm}=-rd/m$, so
	\begin{equation}
		j=\frac{rs(s-r)}{m^2}d^3+O(d),\qquad
		\frac{j^2}{(-\cD)^3}\ \longrightarrow\,
		\lambda_r=\frac{(m-2r)^2}{8mr(m-r)}.
		\label{eq:p3node}
	\end{equation}
	The limit is independent of the separation and of both internal
	states. We use this ratio to identify which powers of $j$ distinguish
	the channels. The single-slice insertions are all polynomials.
	
	\begin{figure}[tbp]
		\centering
		\adjustbox{max width=.97\linewidth}{\includegraphics{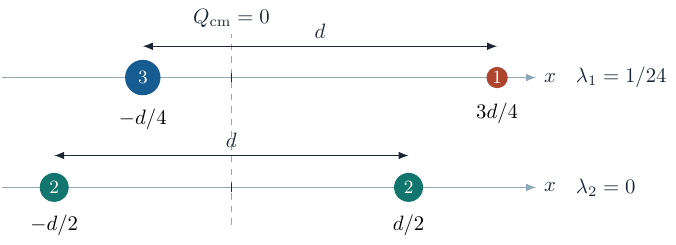}}
		\caption{The two momentum divisions at $m=4$, drawn at the same
			separation. The labels are the charges of the clusters. In the upper
			configuration $j=3d^3/8+O(d)$. In the lower one the cubic terms
			cancel at order $d^3$. Reversing the orientation changes the
			sign of the cubic term. Its square retains the distinction.}
		\label{fig:p3four}
	\end{figure}
	
	Write $\langle f\rangle_{m,a}=(X_m,X_m)_a[f]/h_m$ and
	$L_m=\lfloor m/2\rfloor$. Measure the following $L_m$ moments,
	\begin{equation}
		\mathcal M_k(a)=\frac{8\sqrt\pi\,a^{2+3k}}{\Gamma(3k+1/2)}
		\langle\cD^2 j^{2k}\rangle_{m,a},\qquad 0\leq k<L_m .
		\label{eq:p3mom}
	\end{equation}
	The factor $\cD^2$ removes the fourth power of the separation in the
	denominator of $|Z_{X_m}|^2$. The remaining integral samples the
	relative Gaussian. For the orientation in which charge $r$ lies on
	the right, put $d=y/\sqrt a>0$. The leading term is
	\begin{align}
		&\lim_{a\downarrow0}a^{1/2+3k}\langle\cD^2 j^{2k}\rangle_{m,a}
		\notag\\
		&\quad =
		\frac{m^2}{h_m(0)}\sum_{r=1}^{m-1}
		h_r(0)h_s(0)\,b_{rs}^{\,2}\lambda_r^k
		\int_0^\infty e^{-b_{rs}y^2}(b_{rs}y^2)^{3k}\,dy ,
		\qquad s=m-r .
		\label{eq:p3momentcalc}
	\end{align}
	The integral equals $\Gamma(3k+1/2)/(2\sqrt{b_{rs}})$.
	Comparing with the square of \eqref{eq:p3T} after the normalization
	in \eqref{eq:p3legs}, we find
	\begin{equation}
		\mathcal M_k(a)=
		\sum_{r=1}^{L_m}(2-\delta_{2r,m})\,\lambda_r^k
		|C_{r,m-r,m}(a)|^2+o(a^{3/2}).
		\label{eq:p3sumrule}
	\end{equation}
	Here $\lambda_r^0=1$, including for equal charges. For $k=0$ we
	can replace the second moment by the variance to this accuracy,
	because \eqref{eq:p3slope} is finite. Thus
	\begin{align}
		8a^2\partial_a^2\log h_m
		&=\sum_{r=1}^{m-1}|C_{r,m-r,m}|^2+o(a^{3/2}),\notag\\
		\log[\pi h_m(a)]
		&=\tfrac12 m(m^2-1)a
		+\tfrac16\sum_{r=1}^{m-1}|C_{r,m-r,m}(a)|^2+o(a^{3/2}) .
		\label{eq:p3log}
	\end{align}
	The second line follows by integrating the first twice. At $m=3$
	it gives $12a+(32/3)\sqrt{3/\pi}\,a^{3/2}$ through this order,
	as in \eqref{bm:tailres}. The initial slope involves all separations. The
	first nonanalytic term is fixed entirely by the distant pair.
	
	The numbers $\lambda_r=m/[8r(m-r)]-1/(2m)$ decrease strictly up to
	$L_m$. Write $P_r(t)=\prod_{u\ne r}(t-\lambda_u)/
	(\lambda_r-\lambda_u)=\sum_k P_{rk}t^k$, with the product over
	$1\leq u\leq L_m$. Then
	\begin{equation}
		|C_{r,m-r,m}(a)|^2=
		\frac{\sum_{k=0}^{L_m-1}P_{rk}\mathcal M_k(a)}
		{2-\delta_{2r,m}}+o(a^{3/2}).
		\label{eq:p3project}
	\end{equation}
	For the two configurations in figure~\ref{fig:p3four} this gives
	\begin{equation}
		|C_{1,3,4}|^2=12\mathcal M_1+o(a^{3/2}),\qquad
		|C_{2,2,4}|^2=\mathcal M_0-24\mathcal M_1+o(a^{3/2}).
		\label{eq:p3four}
	\end{equation}
	In particular the asymmetric channel can be measured by a single
	mixed moment. The predicted ratio of the two squared couplings tends
	to $(3/4)^{3/2}$. The sign convention in \eqref{eq:p3answer} came from
	the choice of charged operators. These single-slice moments
	determine the leading magnitudes.
	
	To compare two paths from the same initial state to the same
	final state we need to select a particular intermediate pair.
	Work in $\mathcal V_m$ with the measure
	\eqref{bm:measure} at fixed $m\geq2$. For sufficiently small $a>0$
	let $\mathsf R_l$ project onto the eigenvalues of $\mathcal A$
	within $1/4$ of $-(l-1)/2$. Thus $\mathsf R_1=|0\rangle\langle0|$.
	To resolve the two-particle subspace, diagonalize
	\begin{equation}
		\mathcal B_m=\left.\frac8{15}\,\mathsf R_2 P_m(a^3j^2)P_m\mathsf R_2
		\right|_{\mathrm{ran}\,\mathsf R_2}.
		\label{eq:p3filter}
	\end{equation}
	We square $j$ on the cut before projecting. For a pair with
	momenta $p\leq q$, $p+q=m$, the relative coordinate
	$y=\sqrt{a b_{pq}}\,d$ has limiting density
	$e^{-y^2}/\sqrt\pi$. By \eqref{eq:p3node}, $a^3j^2$ tends to
	$\lambda_p y^6$, whose mean is $15\lambda_p/8$. Matrix elements
	between different divisions tend to zero
	(appendix~\ref{app:p3gaps}). The distinct limits $\lambda_p$
	therefore select one-dimensional spectral projections
	$\mathsf P_{p,q}$ of $\mathcal B_m$. We extend them by zero to
	the rest of $\mathcal V_m$. Restricting to the two-particle
	space first keeps the equal split, whose eigenvalue tends to
	zero, distinct from the other particle numbers.
	
	Put $v_m=\mathsf R_2\cL|0\rangle$. Here the small rotation from
	$|\widehat X\rangle$ to $|0\rangle$ in \eqref{eq:p3residual}
	supplies the entire leading signal, since $\cL|\widehat X\rangle=0$.
	As $\|v_m\|=O(a^{3/4})$, an $o(1)$ error in a channel projector
	costs only $o(a^{3/2})$ in its squared projection. Hence
	\eqref{eq:p3hemicheck} and \eqref{eq:p3sumrule} give
	\begin{align}
		\|\mathsf P_{p,q}v_m\|^2
		&=\frac{|C_{p,q,m}|^2}{4(1+\delta_{pq})}+o(a^{3/2}),\notag\\
		\mathcal M_k(a)&=8\langle v_m|\mathcal B_m^k|v_m\rangle
		+o(a^{3/2}),\qquad 0\leq k<L_m .
		\label{eq:p3spectral}
	\end{align}
	The single-slice measurement in \eqref{eq:p3mom} takes the full
	Gaussian moment of degree $6k$. The spectral measurement projects
	after each pair of insertions. Their leading weights agree since
	$8/[4(1+\delta_{pq})]=2-\delta_{pq}$.
	
	We can follow the next splitting with any fixed set of spectators.
	Let $\lambda$ have $l$ parts, with $n_j$ particles of charge $j$.
	Project each normalized trace product with $\mathsf R_l$ and
	orthonormalize symmetrically within this subspace, retaining the
	trace phases. Denote the resulting channels by $e_\lambda$.
	When a particle of charge $r$ splits into $p\leq q$ with $p+q=r$,
	the final partition
	$\mu$ has $l+1$ parts. In \eqref{eq:p3forestfactor} one incoming
	trace receives two labels and each spectator receives one of equal
	charge. Their multiplicities give the Bose factors. For these projected
	channels the leading matrix element of $\cL$ is half the overlap
	$R_{\lambda\mu}$ of the original unit trace products
	(appendix~\ref{app:p3volume}),
	\begin{equation}
		(e_\mu,\cL e_\lambda)_a
		=\frac{\sqrt{n_r(n_p+1)(n_q+1+\delta_{pq})}}{2(1+\delta_{pq})}\,
		C_{p,q,r}+o(a^{3/4}) .
		\label{eq:p3splitmatrix}
	\end{equation}
	All other transitions from $l$ to $l+1$ particles are $o(a^{3/4})$.
	
	At $m=4$ the two divisions in figure~\ref{fig:p3four} have
	$\lambda_1=1/24$ and $\lambda_2=0$. Either can reach $(1,1,2)$
	by one further splitting. The three-particle space $\mathrm{ran}\,
	\mathsf R_3$ is now a single line. For $\rho=(1,3),(2,2)$ define
	\begin{equation}
		B_\rho=\mathsf R_3\cL\mathsf P_\rho\cL\mathsf R_1,\qquad
		\mathcal W_4=\mathrm{Tr}_{\mathcal V_4}
		\bigl(B_{1,3}^{\dagger}B_{2,2}\bigr).
		\label{eq:p3paths}
	\end{equation}
	These are products of matrix elements in the same protected
	pairing. Rephasing any of the four lines leaves $\mathcal W_4$
	invariant. For example, the difference of the squared norms of
	$(B_{1,3}+B_{2,2})|0\rangle$ and $(B_{1,3}-B_{2,2})|0\rangle$
	is $4\,\mathrm{Re}\,\mathcal W_4$.
	
	Choose unit vectors on these lines by positive overlap with the
	corresponding trace products. The two-particle projectors select
	the same limiting channels as in \eqref{eq:p3splitmatrix}. The
	$o(1)$ rotation within that subspace multiplies an $O(a^{3/4})$
	block. For the two possible choices of spectator we obtain
	\begin{equation}
		\begin{aligned}
			\langle 1,1,2|\cL|1,3\rangle
			&=C_{1,2,3}/\sqrt2+o(a^{3/4}),\\
			\langle 1,1,2|\cL|2,2\rangle
			&=C_{1,1,2}/2+o(a^{3/4}).
		\end{aligned}
		\label{eq:p3spectatorlegs}
	\end{equation}
	In the first path either unit in the final state can be the
	spectator. In the second, either particle of charge two can split.
	Including the initial matrix elements \eqref{eq:p3hemicheck} gives
	\begin{equation}
		\mathcal W_4=\frac{C_{1,3,4}C_{2,2,4}C_{1,2,3}C_{1,1,2}}{16}
		+o(a^3),\qquad
		\lim_{a\downarrow0}a^{-3}\mathcal W_4=\frac{192\sqrt2}{\pi}.
		\label{eq:p3interference}
	\end{equation}
	Thus the two paths interfere constructively at leading order.
	Reversing the sign of one path would reverse the interference
	term while leaving both measurements in \eqref{eq:p3four} unchanged.
	
	So far we have used the cut in two ways. Summing its fluxes with their
	relative weights produced a particle state, and measuring its scalar
	moments resolved the divisions of its momentum. Inserting the
	channel projectors let us compare two paths between the same states.
	We next keep
	track of a specified flux distribution when many blocks are occupied.
	The cost of changing that distribution by splitting a large block
	will give a geometric description of the same measure. It will then
	be possible to ask how this background changes the inner product of
	two light preparations.
	
	\FloatBarrier
	
	\section{Membrane splitting and light probes of bubbling geometries}
	\label{sec:geometry}
	
	Section~\ref{sec:particles} related the overlap of one particle
	and a pair to their longitudinal momenta. We now embed these
	preparations in a background of many spherical membranes.
	At fixed total momentum we resolve how one membrane splits.
	Two macroscopic fragments measure a potential difference in the
	Lin--Maldacena geometry~\cite{LM}. When one fragment carries only
	a few units of momentum, its internal state can be probed by
	interference as in section~\ref{sec:pairing}.
	
	Varying the macroscopic momentum fraction fixes a harmonic function
	below the lowest conducting disk. Its third derivative determines
	the leading inner product at fixed light charge up to a common
	normalization. We will construct two backgrounds with the same
	leading answer and show how the light probe measures the difference
	of their fifth derivatives.
	Both observables are defined in the limiting ADHM pairing.
	Their spacetime interpretation uses the fixed-vacuum electrostatic
	dictionary. The comparison with a wrapped D2 brane will be at the
	level of the classical bosonic action.
	
	\subsection{Two measurements on the same state}\label{sec:gprep}
	
	Consider a vacuum with $k_j$ blocks of dimension $D_j$,
	$j=1,\ldots,J$, ordered by increasing dimension. In the matrix model
	these blocks specify representations of $SU(2)$, and in the membrane
	description a block carries $D_j$ units of longitudinal momentum
	\cite{BMN,well,LM}. Write
	\begin{equation}
		D=D_1,\quad k=k_1,\quad K=\sum_j k_j,\quad
		M=\sum_j k_jD_j,\qquad P^+=M/R_- .
		\label{eq:gblocks}
	\end{equation}
	For each finite diagram we first take the ADHM limit of section~\ref{sec:pairing}.
	For our main large-rank limit we hold $a=N_f^2/(8N)>0$ fixed and take
	\begin{equation}
		D\longrightarrow\infty,\qquad
		\frac{k}{aD^4}\longrightarrow\xi>0,\qquad
		\frac{D_j}{D}\longrightarrow h_j,\qquad
		\frac{k_j}{k}\longrightarrow\lambda_j .
		\label{eq:gscale}
	\end{equation}
	Here $1=h_1<\cdots<h_J$, $\lambda_1=1$ and $\lambda_j>0$.
	The number of disks is finite. A light charge $m$ stays fixed in this
	limit. Each comparison will be between states of the same total charge
	$M$, including the part of the original block that remains after we
	extract $m$ units.
	
	The columns of the diagram have lengths $c(t)=\sum_{D_j\geq t}k_j$.
	The same vacuum admits a transverse fivebrane description
	\cite{n49,n48}. In the disk geometry the jumps $k_j$ of $c(t)$ count
	the D2 flux units on the disks and the widths $D_j-D_{j-1}$ of its
	plateaux count the NS5 flux units in the gaps, with $D_0=0$~\cite{LM}.
	Denote the product of elementary monopoles for the columns above
	the first $D$ layers by
	$\mathscr R=\prod_{t>D} E_{c(t)}$. The ordinary column preparation is
	$\mathscr R E_K^D$~\cite{KLP}. To insert a light preparation $P$ of
	charge $m$, expand it in products of $E_i$ and pad each monomial to
	$D-m$ factors with $E_0=1$. For $D>2m$ define the linear operation
	\begin{equation}
		\mathscr L_m\left(\prod_{t=1}^{D-m} E_{r_t}\right)=
		\mathscr R E_{K-1}^{\,m}\prod_{t=1}^{D-m}E_{K+r_t},
		\qquad \sum_t r_t=m .
		\label{eq:glift}
	\end{equation}
	The charge on the right is $M$. We use $U=\mathscr L_m X_m$ and
	$V=\mathscr L_m(X_p X_q)$, $p+q=m$, on the ket hemisphere, with
	their conjugates on the bra. For example,
	\begin{align}
		U&=\mathscr R E_{K-1}^2 E_K^{D-4}
		(E_{K+1}^2-2 E_K E_{K+2}),\notag\\
		V&=\mathscr R E_{K-1}^2 E_K^{D-4}E_{K+1}^2
		\qquad (m=2).
		\label{eq:gtwo}
	\end{align}
	The relative coefficient in the first line is the one that prepares
	$X_2$ in the vacuum.
	
	\begin{figure}[tbp]
		\centering
		\adjustbox{max width=.97\linewidth}{\includegraphics{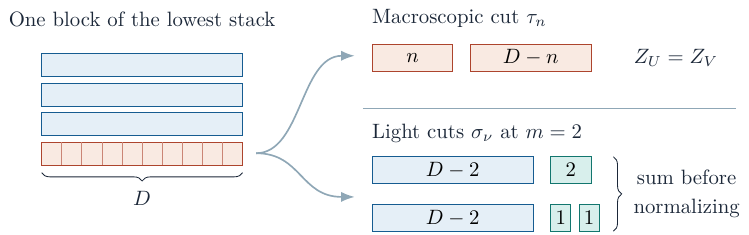}}
		\caption{Two resolutions of a fixed total charge. The upper stacks and
			the other $k-1$ rows are common to all cuts. The top right shows an
			interior split. Below, the complement has fixed length $D-2$ and the
			two units left over can occupy one or two colors. Both alternatives
			enter the same matrix element.}
		\label{fig:gchoices}
	\end{figure}
	
	Let $\mathcal B_-$ denote the original partition with one $D$ removed.
	The two types of cuts in figure~\ref{fig:gchoices} are
	\begin{equation}
		\tau_n=(\mathcal B_-,n,D-n),\qquad
		\sigma_\nu=(\mathcal B_-,D-m,\nu),\qquad \nu\vdash m .
		\label{eq:gcuts}
	\end{equation}
	In each case the longest rows must move on every available layer.
	Removing them fixes the next longest rows in turn. These spectator
	colors undergo only a net displacement relative to the remaining
	ones, so their shift factors cancel against the bare factors of
	appendix~\ref{app:p3}. On $\sigma_\nu$ the $K-1$ full spectators exhaust the
	first $m$ layers in \eqref{eq:glift}. The complement must move on
	all the remaining $D-m$ layers. This leaves exactly the shifts of
	$P$ on $\nu$. Thus
	\begin{equation}
		Z_{\mathscr L_m P}^{\sigma_\nu}=Z_P^\nu .
		\label{eq:gstrip}
	\end{equation}
	The heavy colors still enter the measure.
	
	On $\tau_n$ there are only $K+1$ colors. Every term containing
	$E_{K+2}$ or a larger step vanishes. The coefficient of $E_1^m$ in
	both $X_m$ and $X_pX_q$ is one. It follows pointwise that
	\begin{equation}
		Z_U^{\tau_n}=Z_V^{\tau_n}=
		Z_{\mathscr R E_{K-1}^m E_K^{D-2m}E_{K+1}^m}^{\tau_n},
		\qquad m\leq n\leq D-m .
		\label{eq:gequal}
	\end{equation}
	The difference of the two preparations has zero weight on all these
	cuts. The endpoint $\tau_m=\sigma_{(m)}$ belongs to both families.
	On the remaining light cuts the terms which distinguish the two
	preparations survive.
	We can therefore change the measurement while keeping the external
	operators fixed.
	
	For a cut $\lambda$ let
	$W_\lambda(P,Q)=\int d\mu_{\lambda,a}\,
	\overline{Z_P^\lambda}Z_Q^\lambda$ in the convention of \eqref{bm:measure}.
	The two observables we need are
	\begin{equation}
		w(n)=W_{\tau_n}(U,U),\qquad
		G^{\rm bg}_m(P,Q)=
		\sum_{\nu\vdash m}W_{\sigma_\nu}(\mathscr L_m P,\mathscr L_m Q).
		\label{eq:gobs}
	\end{equation}
	For ratios of the binary weights we take $m\leq n,n_0\leq D-m$.
	The probability of measuring flux $\lambda$ on the gluing sphere is
	$p_\lambda=W_\lambda(P,P)/(P,P)_a$ for any nonzero preparation $P$.
	On a subspace with Gram matrix $G$ the operators $G^{-1}W_\lambda$
	are positive in the $G$ inner product and sum to the identity.
	The compressed operators need not be projectors. For example,
	in \eqref{bm:twoG} the only nonzero eigenvalue for flux $(2)$ is
	$H/(H+I_2-I_1^2/I_0)<1$ by strict Cauchy--Schwarz, with
	$H=\rho e^{4a}$.
	
	How closely can we prepare a single block by varying the incident
	state? Consider the empty trap after taking the ADHM limit.
	At fixed $m\geq2$ we may vary the coefficients of the ordinary trace
	products in $\mathcal V_m$ with $a$. Normalize the amplitude on
	$(m)$ to one and measure the odds of finding any other cut,
	\begin{equation}
		\epsilon_m^{\mathrm{opt}}(a)
		=\min_{\substack{P\in\mathcal V_m\\ Z_P^{(m)}=1}}
		\frac{1-p_{(m)}(P)}{p_{(m)}(P)}
		=\frac{1}{\lambda_{\max}(G^{-1}W_{(m)})}-1 .
		\label{eq:gpurity}
	\end{equation}
	At large $a$ the nearest competing cut is $w=(m-1,1)$.
	Its amplitude for $X_m$ depends on the center separation $d$.
	The other preparations at fixed top amplitude can only add a
	constant on this cut. Subtracting the weighted mean leaves the
	variance of the amplitude. For fixed $m\geq3$ this gives
	\begin{equation}
		\begin{aligned}
			\epsilon_m^{\mathrm{opt}}(a)
			&=\frac{c_{m-1}c_1}{c_m}
			\frac{K_{m-1,1}(0)}{2b^2m^6}\sqrt{\frac{\pi}{b}}\,
			a^{-5/2}e^{-a\Delta}\big[1+O_m(a^{-1})\big],\\
			b&=\frac{2(m-1)}m,\qquad \Delta=C_{(m)}-C_w=2m(m-1).
		\end{aligned}
		\label{eq:gopt}
	\end{equation}
	For $m\geq3$ the ratio of the optimal odds to those of the
	particle state $X_m$ in \eqref{eq:p3kernel} is asymptotic to
	$1/[2(a\Delta)^2]$. This residual weight depends
	on which operators are available for the preparation
	(appendix~\ref{app:opt}).
	
	We now return to the two measurements at fixed $a$. The light pairing
	$G^{\rm bg}_m$ is normalized only after summing the cuts.
	Polarization of the norm recovers the interference terms.
	To resolve the flux using protected insertions, measure the power
	sums of the $M$ centered string entries $z_i$ by neutral differences
	on the two arcs of the circle~\cite{KLP}. Adjacent entries of a
	string differ by two. This gives a test for whole strings.
	Let $\Pi_\mu$ consist of the set partitions of the $M$ labels with
	group sizes $\mu$. Define
	\begin{equation}
		Q_\mu(z)=\sum_{\pi\in\Pi_\mu}
		\prod_{\substack{i<j\\i\not\sim_\pi j}}
		[4-(z_i-z_j)^2],\qquad
		d_\mu=\tfrac12\left(M^2-\sum_i\mu_i^2\right).
		\label{eq:gQ}
	\end{equation}
	Splitting a string between groups kills the corresponding summand.
	Grouping whole strings gives a positive product almost everywhere.
	Thus $Q_\mu$ detects exactly the cuts $\lambda$ refining $\mu$,
	written $\lambda\preceq\mu$. To give each such cut unit weight
	independently of the scalar coordinates, put
	\begin{equation}
		Y=\frac{M^3-M}{3}-\frac{\cD}{2},\qquad
		U_\mu=\frac{Q_\mu}{|\Pi_\mu|[4(M^2+Y)]^{d_\mu}} .
		\label{eq:gtest}
	\end{equation}
	In the normalized expectation in $P$, the bound $0\leq U_\mu\leq1$
	of appendix~\ref{app:gweights} gives
	\begin{equation}
		\lim_{n\to\infty}\langle1-(1-U_\mu)^n\rangle_P
		=\sum_{\lambda\preceq\mu}p_\lambda .
		\label{eq:gtri}
	\end{equation}
	Subtracting proper refinements recursively recovers $p_\lambda$.
	At fixed $n$ the integrand is accessible as a limit of polynomial
	insertions (appendix~\ref{app:gweights}). We take that limit first,
	then $n\to\infty$, and complete the inversion at finite charge
	before taking the logarithm of a small weight.
	
	\subsection{The cost of splitting a membrane}\label{sec:grate}
	
	In the first experiment, $n/D\to u$ with $0<u<1$.
	The identical amplitudes in \eqref{eq:gequal} allow us to use either
	incident state. To isolate the cost of varying the split, define
	\begin{equation}
		{\cal I}_1(u)=-\lim_{u_0\downarrow0}
		\lim_{\substack{D,k\to\infty\\ n/D\to u,\ n_0/D\to u_0}}
		\frac{D}{k}\log\frac{w(n)}{w(n_0)} .
		\label{eq:gdefinition}
	\end{equation}
	The reference is an interior split throughout the large-charge
	limit. This is important since the unbroken diagram has zero
	amplitude in \eqref{eq:gtwo}. An equivalent experiment uses the
	ordinary column preparation, for which the unbroken diagram has
	unit stripped amplitude.
	
	To hold all the other centers fixed while inserting a new row we
	first integrate over the common translation removed in
	\eqref{bm:measure}. On a cut of lengths $n_b$ put
	$\bar x=Q_{\rm cm}=\sum_b n_b x_b/M$. The stripped amplitudes and
	the centered insertions are invariant under a common translation.
	Since the kernels depend only on differences, restoring the full
	Gaussian gives
	\begin{equation}
		\sum_b n_b x_b^2=\sum_b n_b(x_b-\bar x)^2+M\bar x^2,\qquad
		\widetilde W_\lambda(P,Q)=\sqrt{\frac{\pi}{2aM}}\,W_\lambda(P,Q).
		\label{eq:gcenterfull}
	\end{equation}
	In the variables $s=x/D$ the integral over $\bar s$ relative to
	$\delta(\bar s)$ gives $\sqrt{\pi/(2aM)}/D$. This factor cancels
	in every ratio at fixed total charge. We use the full integral when
	conditioning on the spectator centers below.
	
	At fixed flux the planar integral and the identification with
	conducting disks are known~\cite{Asano,AIOS,AIS,NSexist}.
	We retain the constants that change when a row of the diagram is
	replaced. Put $s=x/D$, use $r_j$ for the density of centers of
	length $D_j$ divided by $k$, and define
	\begin{equation}
		P_z(s)=\frac{z}{\pi(s^2+z^2)},\qquad P_0=\delta_0,\qquad
		W_{uh}=\pi(P_{|u-h|}-P_{u+h}).
		\label{eq:gP}
	\end{equation}
	The second term is the image in the grounded plane. For a single
	disk $W_{11}=\pi(\delta_0-P_2)$ gives the kernel of Love's equation
	for two coaxial disks at opposite potentials~\cite{n51}. Here the
	external field supplies a quadratic source and regularity at the rim
	fixes the disk radius~\cite{LM,n50}. With
	$V_{nM'}(x)=-\log K_{nM'}(x)$ and Fourier convention
	$\widehat f(p)=\int e^{-ips}f(s)\,ds$, \eqref{bm:kernel} gives, for
	$u=n/D$, $h=M'/D$,
	\begin{align}
		\widehat{D V_{nM'}(D\,\cdot\,)}(p)
		&=\eta_D(p)\widehat W_{uh}(p),\qquad
		\eta_D(p)=\frac{\tanh(|p|/2D)}{|p|/2D},\notag\\
		\widehat W_{uh}(p)&=\pi(e^{-|u-h||p|}-e^{-(u+h)|p|}).
		\label{eq:gFourier}
	\end{align}
	In units $k^2/D$ the density-dependent part of the action becomes
	\begin{equation}
		{\cal E}[r]=
		\sum_j\frac{2h_j}{\xi}\int s^2 r_j(s)\,ds+
		\frac12\sum_{i,j}\int r_i(s)(W_{h_i h_j}*r_j)(s)\,ds,
		\qquad \int r_j=\lambda_j .
		\label{eq:gfunctional}
	\end{equation}
	The half-line Dirichlet Green function in \eqref{eq:gFourier}
	makes the interaction strictly positive on nonzero density
	variations. Confinement then gives a unique even minimum. We consider
	regular disks, with $r_j>0$ on $(-b_j,b_j)$ and zero outside the
	closed interval. The density vanishes continuously at the edges.
	
	Replacing one row probes the first variation in units $k/D$.
	A fragment of length $uD$ and position $Ds$ contributes
	\begin{equation}
		{\cal U}(s,u)=\frac{2us^2-2u^3/3}{\xi}
		+\sum_j(W_{u h_j}*r_j)(s).
		\label{eq:gU}
	\end{equation}
	In particular the constant $-2u^3/(3\xi)$ comes from $e^{a C_\nu}$
	in \eqref{bm:measure}. The term linear in the length cancels by momentum
	conservation. Dropping the cubic term would preserve the density
	on every fixed disk while changing the relative weight of different
	splittings. With it the potential is harmonic in $(s,u)$ between
	successive heights. Write
	\begin{equation}
		{\cal U}(s,0)=0,\qquad
		{\cal E}_j(s)={\cal U}(s,h_j)-\nu_j\geq0,\qquad
		r_j(s){\cal E}_j(s)=0 ,
		\label{eq:geuler}
	\end{equation}
	where $\nu_j$ is the value on disk $j$. We set $h_0=\nu_0=0$ and
	$\mathcal E_0=0$.
	
	In the lowest strip subtract the linear interpolation of the
	conducting potentials,
	\begin{equation}
		G(s,u)={\cal U}(s,u)-u\nu_1,\qquad g(u)=G(0,u),\qquad
		H_u(s)=\frac{\sin(\pi u)}{2[\cosh(\pi s)+\cos(\pi u)]}.
		\label{eq:gH}
	\end{equation}
	Here $\int H_u=u$. Solving the Dirichlet problem gives
	\begin{equation}
		G(s,u)=(H_u*{\cal E}_1)(s),\qquad g(0)=g(1)=0 .
		\label{eq:gstripgreen}
	\end{equation}
	Only the excess potential beyond the rim contributes. At $D=2$,
	Ref.~\cite{KLP} found a near cancellation of the elementary splitting
	cost. Here $D$ grows. As the disk widens, the support of the excess
	moves away from the axis and the decay of $H_u$ suppresses the cost.
	
	For each interior height the least expensive position is $s=0$.
	To see this for several disks, consider $\partial_s{\cal U}$ in the
	positive quadrant with the conducting intervals removed. It vanishes
	on the axes and the interiors of the conductors. The jump of its
	normal derivative on the continuation of a disk beyond its rim is
	negative. Thus it is superharmonic, with nonnegative limiting
	boundary values. The minimum principle and the boundary point lemma~\cite{GT}
	give $\partial_s{\cal U}>0$ for $s>0$ between disks and
	$\mathcal U_{ss}(0,u)>0$ there. Details of the edge argument are in
	appendix~\ref{app:gaxis}. Harmonicity implies $g''(u)<0$.
	
	There are $\binom{D-2m}{n-m}$ admissible histories in
	\eqref{eq:gequal}. Their logarithmic contribution is of order at
	most $D$, whereas the cost of moving one block is of order
	$k/D\sim a\xi D^3$. To obtain a lower bound one can keep the two
	centers in disjoint small intervals near zero. On these intervals
	the stripped paths add with a common leading sign. This also treats
	equal fragments, for which the pair measure vanishes at coincidence.
	The estimates in appendix~\ref{app:grate} give
	\begin{equation}
		\displaystyle {\cal I}_1(u)=g(u)+g(1-u)
		={\cal U}(0,u)+{\cal U}(0,1-u)-\nu_1 .
		\label{eq:gbinary}
	\end{equation}
	The rate is positive, with its maximum at equal division. At fixed
	total charge an equal division is exponentially rarer than an
	asymmetric split. This is a statement about the distribution of
	flux on the gluing sphere.
	
	For the ordinary column state we can also measure the cost relative
	to the unbroken row. This requires an insertion at the height of a
	populated disk, where interactions with rows of the same length are
	singular at coincidence. The leading free energy has scale $k^2/D$,
	whereas a single insertion changes it by order $k/D$. To isolate
	this change, let $Z_+$ and $Z_-$ be the full labelled integrals with
	and without one row of type $j$, in the same $s$ coordinates and at
	the same values of the couplings. For now omit the Casimir and the
	constant factors. Call the increment of the action $\Delta H$ and
	the last marginal of the larger ensemble $q_+$. Inserting the row
	with a smooth trial density $q$ inside the disk gives a lower bound
	by Jensen's inequality. For the upper bound we keep the two
	marginals of the larger ensemble and use subadditivity of entropy~\cite{CoverThomas}.
	With $S(q)=-\int q\log q\,ds$ this gives
	\begin{equation}
		S(q)-\langle\Delta H\rangle_{-\otimes q}
		\ \leq\ \log\frac{Z_+}{Z_-}
		\ \leq\ S(q_+)-\langle\Delta H\rangle_+ .
		\label{eq:ginsert}
	\end{equation}
	The trial density smooths the singularity on the left. On the right,
	exchangeability assigns the last row its share of the one-body and
	cross energies and twice its share of the pair energy within its
	own species. In units $k/D$ both expectations thus give the value
	of the first variation on the support, $\nu_j+2h_j^3/(3\xi)$,
	by \eqref{eq:geuler}. The entropies contribute at lower order
	(appendix~\ref{app:grate}). Restoring the Casimir leaves the cost
	$\nu_j$. It follows that a fixed number of fragments of fractions
	$u_i>0$, $\sum_i u_i=1$, costs $\sum_i g(u_i)$ relative to the
	unbroken row.
	
	Complete breakup into $D$ unit fragments requires a separate
	limit. For a single stack first take $k\to\infty$ at fixed $D$
	and $\xi$, so $a=k/(\xi D^4)$. If $A_D(s)$ is the potential of
	an intact row with its constant omitted, the partition costs
	\begin{equation}
		\sum_i g_D(n_i/D),\qquad
		g_D(u)=\min_s[H_u*(A_D-\min A_D)](s).
		\label{eq:gfinite}
	\end{equation}
	The variance $(1-u^2)/3$ of $H_u/u$ supplies the Casimir difference
	through convolution with the quadratic potential. The minimum
	principle gives strict concavity of $g_D$ (appendix~\ref{app:grate}).
	Among nontrivial partitions $(D-1,1)$ costs least and $(1^D)$ most.
	Sending $D$ to infinity in the latter cost gives $g'(0^+)$
	by \eqref{eq:gunitrate}. We now convert to spacetime units to compare
	with the transfer of momentum to unit blocks~\cite{Lin,vA}.
	
	\begin{figure}[tbp]
		\centering
		\adjustbox{max width=.97\linewidth}{\includegraphics{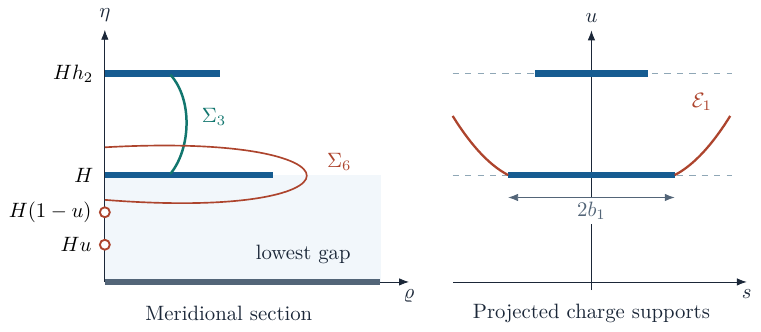}}
		\caption{Two descriptions of a two-disk background. On the left
			the $S^2$ shrinks on the conductors and the $S^5$ on the open axis.
			Fibering them over the green path and the red arc, respectively,
			gives the cycles carrying the fivebrane and membrane fluxes
			\cite{LM}. The circles on the axis mark the two fragment heights.
			On the right the horizontal intervals support the projected densities.
			The red curve, drawn relative to the lower conductor, indicates the
			excess potential outside its support.}
		\label{fig:gLM}
	\end{figure}
	
	For the gravitational interpretation let $H=\pi D/2$. The conducting
	disks have heights $Hh_j$, radii $Hb_j$ and charges
	$Q_j=\pi^2 k_j/8$ at leading order. The fluxes through the cycles
	in figure~\ref{fig:gLM} count $D_j-D_{j-1}$ and $k_j$, respectively,
	with $D_0=0$. In these units the background potential is
	$(2a/\pi^2)(\varrho^2\eta-2\eta^3/3)$. The charge projected on a
	diameter in the interval $ds$ is $(\pi^2 k/8)r_j(s)\,ds$.
	The electrostatic dictionary of~\cite{AIOS,AIS,NSexist} therefore gives
	\begin{equation}
		\frac{4D}{\pi k}V_{\rm LM}(Hy,Hu)
		=\frac1\pi\int_0^\pi {\cal U}(y\cos\theta,u)\,d\theta .
		\label{eq:gLM}
	\end{equation}
	We use equality here for the limiting shape.
	Write $V(\eta)=V_{\rm LM}(0,\eta)$. The binary rate in
	\eqref{eq:gbinary} measures the combination
	$V(Hu)+V(H(1-u))-V(H)-V(0)$ in units of $\pi k/(4D)$.
	In section~\ref{sec:ginverse} we recover the axis potential in the
	gap up to an affine function. The angular average in \eqref{eq:gLM}
	converts the two-dimensional harmonic extension into the
	axisymmetric potential away from the axis. This distinction will
	also fix the normalization of the light probe.
	
	For example, $g'(0^+)$ is $4D/(\pi k)$ times
	$HV'(0)-V(H)+V(0)$.
	Here the derivative of the potential at the plane measures the
	cost per unit of flux delivered there.
	
	\subsection{A membrane with two outgoing spheres}\label{sec:gbrane}
	
	A point on the open axis of figure~\ref{fig:gLM} supports a
	two-sphere of finite size. A D2 wrapping this sphere can carry
	longitudinal momentum as magnetic flux. At the two ends of the gap
	the sphere collapses. This gives a spacetime description of the
	four potentials entering the binary split. Keep the equilibrium disks fixed
	at leading order in $1/k$. We will obtain the Euclidean action
	\begin{equation}
		S_{\rm D2}(u)=\frac{2}{\pi}
		\big[V(Hu)+V(H(1-u))-V(H)-V(0)\big].
		\label{eq:gaction}
	\end{equation}
	The affine ambiguity in $V$ cancels. According to
	\eqref{eq:gLM} and \eqref{eq:gbinary},
	\begin{equation}
		\lim_{D,k\to\infty}\frac{2D}{k} S_{\rm D2}(u)={\cal I}_1(u).
		\label{eq:gmatch}
	\end{equation}
	More directly, at fixed interior fractions $u,u_0$, the
	comparison of the two leading exponents reads
	\begin{equation}
		\log\frac{w(n)}{w(n_0)}
		=-2\big[S_{\rm D2}(u)-S_{\rm D2}(u_0)\big]+o(k/D).
		\label{eq:gactionratio}
	\end{equation}
	The common flux measure supplies the term of order $k/D$.
	The logarithms of the stripped amplitudes are subleading.
	The factor of two compares a single Euclidean trajectory with a
	norm containing a preparation and its conjugate. Sending $u_0$
	to zero after the large-charge limit gives \eqref{eq:gmatch}.
	
	Lin related the instanton action to an electrostatic superpotential
	and constructed the spherically symmetric wrapped brane~\cite{Lin}.
	The process in which one row is converted to unit blocks was studied
	in the full disk potential in~\cite{vA}. In the NS5 limit Asano,
	Ishiki and Shimasaki considered small probe blocks whose total D0
	charge equals the number of units of NS three-form flux. When each
	block carries a small fraction of this charge, the weak-coupling
	exponent of their fixed-vacuum integral approaches twice the
	instanton action~\cite{NSlimit}. For two fragments of fixed
	positive fractions the exponent of the squared norm in
	\eqref{eq:gmatch} is twice the action of the trajectory below.
	The first variation of the electrostatic energy suggests
	\eqref{eq:gaction} for two macroscopic fragments.
	To realize it on a connected worldvolume, magnetic flux must be free
	to move in the angular directions. We use the classical abelian D2
	action and allow this angular dependence.
	
	Use $\alpha'=1$, $T_2=1/(4\pi^2)$ and a regular interval of the
	axis with $\mathcal K=-V''>0$ and $\mathcal K''<0$. Primes denote
	derivatives with respect to $\eta$. To express the axis fields in
	terms of the potential, define, with positive square roots,
	\begin{equation}
		A=\sqrt{-8\mathcal K/\mathcal K''},\qquad
		B=\mathcal K'/\mathcal K,\qquad L^2=B^2+4/A^2,\qquad
		c=B/L^2,\qquad \lambda=AL^2/2 .
		\label{eq:gaxiscoeffs}
	\end{equation}
	Let $\omega$ denote the area form on the unit two-sphere,
	$\int_{S^2}\omega=4\pi$. Let $\tau_E$ be Euclidean target time in
	the Lin--Maldacena coordinates. On each local sheet choose
	\begin{equation}
		\sigma=-2\tau_E-\log{\cal K}(\eta),\qquad
		R=e^\sigma,\qquad g_0=d\sigma^2+d\Omega_2^2,\qquad
		2\pi F=2(\eta\omega+*_0 w).
		\label{eq:gworld}
	\end{equation}
	A constant in the logarithm shifts the origin of time. The one-form
	$w$ parametrizes the full worldvolume field strength. This choice
	of $\sigma$ puts the gradients of the embedding and the flux on
	the same footing. Orient the brane by $d\mu_0=d\sigma\wedge\omega$,
	write $g$ for the induced string-frame metric and take
	$\mathcal F=2\pi F-B_2$. With $C_1,C_3$ the real coefficients
	after continuing the Ramond--Ramond coupling, the Euclidean action
	in this orientation is~\cite{n56,LM,Lin}
	\begin{equation}
		S=T_2\int e^{-\phi}\sqrt{\frac{\det(g+\mathcal F)}{\det g_0}}\,d\mu_0
		+T_2\int(C_3+C_1\wedge\mathcal F).
		\label{eq:gbraneaction}
	\end{equation}
	Set $P=\lambda(d\eta+c\,d\sigma)$ and $Q=\lambda(w+c\,d\sigma)$,
	with contractions in $g_0$. The axis fields of appendix~\ref{app:gDBI}
	give $g=(2/\lambda)(g_0+P\otimes P)$ and
	$\mathcal F=(2/\lambda)*_0Q$. In units of $T_2\,d\mu_0$ the
	Born--Infeld density obeys
	\begin{align}
		\mathcal L_{\rm BI}
		&=\frac{2\mathcal K}{L^2}\sqrt{(1+P\cdot Q)^2+|P-Q|^2}\notag\\
		&\geq\frac{2\mathcal K}{L^2}(1+P\cdot Q)\notag\\
		&=\frac{A^2\mathcal K}{2}
		[1+B(\eta_\sigma+w_\sigma)+L^2d\eta\cdot w] .
		\label{eq:gDBIbound}
	\end{align}
	The Wess--Zumino density is the negative of the last expression
	with $L^2$ replaced by $B^2$ in the last term. The constant and
	both terms linear in the gradients cancel. Using
	$A^2(L^2-B^2)=4$ and the Bianchi identity
	$d*_0 w=-d\eta\wedge\omega$ gives
	\begin{equation}
		S\geq 2T_2\int{\cal K}\,d\eta\wedge *_0 w
		=-2T_2\int d\big[V' *_0 w+V\omega\big].
		\label{eq:gbound}
	\end{equation}
	Equality holds for $w=d\eta$. The Bianchi identity now fixes the
	shape of the membrane,
	\begin{equation}
		\eta_{\sigma\sigma}+\eta_\sigma+\Delta_{S^2}\eta
		=R^2\nabla_{\mathbf X}^2\eta=0,\qquad
		\mathbf X=R\,\widehat{\mathbf n}(\Omega).
		\label{eq:gharmonic}
	\end{equation}
	Here $\mathbf X$ parametrizes the worldvolume. The height in the
	electrostatic problem is a scalar field on this auxiliary space.
	The backreacted geometry enters the conversion from $R$ to physical
	time and the boundary term in \eqref{eq:gbound}.
	
\begin{figure}[tbp]
		\centering
		\adjustbox{max width=.97\linewidth}{\includegraphics{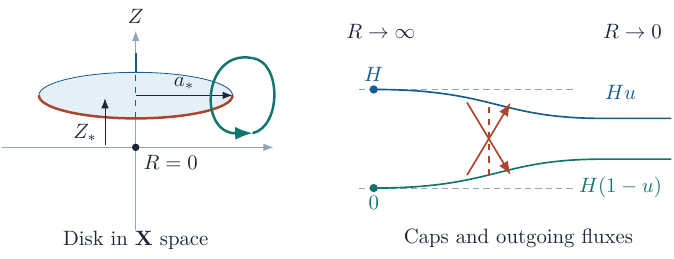}}
		\caption{The auxiliary branch disk and the two ends of the membrane.
			The green circuit links the rim once in the base. Its lift ends
			on the other sheet. The diagram on the right
			records the boundary data for $u>1/2$. The arrows denote the
			exchange across the cut. Each of the two preimages of the origin
			supports a sphere at late Euclidean time. The branch disk on the
			left is in the coordinates of \eqref{eq:gharmonic}, distinct from
			the conductors in figure~\ref{fig:gLM}.}
		\label{fig:gbranch}
	\end{figure}

	In the matrix description the partitions at the two ends prescribe
	$SU(2)$ boundary data for Nahm's equations~\cite{n52,Yee}. The
	continuum equations admit a harmonic description~\cite{n53,KSS}.
	To obtain two outgoing spheres we use the method of branched
	potentials introduced by Sommerfeld~\cite{n54}, with the circular
	cut studied by Hobson~\cite{n55}. As in figure~\ref{fig:gbranch}, take two copies of $\mathbb R^3$
	and exchange the sheets across a disk of radius $a_*$ at $Z=Z_*$.
	This construction is related by inversion to the branched harmonic
	functions used for continuum membrane splitting in~\cite{KSS}. In cylindrical coordinates on
	the two copies write
	\begin{equation}
		\rho_X=a_*\sqrt{(1+x^2)(1-v^2)},\qquad
		Z=Z_*+a_*xv,\qquad x\in\mathbb R,\quad -1\leq v\leq1 .
		\label{eq:goblate}
	\end{equation}
	At the two infinities prescribe the heights $H$ and $0$. Equation
	\eqref{eq:gharmonic} reduces to $\partial_x[(1+x^2)\eta_x]=0$
	for a solution independent of $v$. It gives
	\begin{equation}
		\eta=H\left(\frac12+\frac{\arctan x}{\pi}\right),\qquad
		\frac{Z_*}{a_*}=\tan\!\left[\pi\left(u-\frac12\right)\right].
		\label{eq:gtwoleaf}
	\end{equation}
	The preimages of $\mathbf X=0$ have $v=\pm1$ and
	$x=\mp Z_*/a_*$. They are at heights $Hu$ and $H(1-u)$.
	Changing $a_*$ at fixed ratio translates the process in time.
	
	Near an origin $\eta=\eta_i+O(R)$ and $\tau_E\to+\infty$.
	In the gauge regular at the lower conductor the D0 Page charge
	counts the flux of $F$ on the outgoing sphere~\cite{n57,n58},
	\begin{equation}
		n_i=\frac1{2\pi}\int_{S^2}F=\frac{2\eta_i}{\pi}.
		\label{eq:gcharge}
	\end{equation}
	Thus $u=n/D$ implements the two quantized outgoing momenta. At the
	two infinities the heights approach $H$ and $0$ with a $1/R$ tail.
	At a regular cap $\mathcal K$ vanishes linearly, so $R\mathcal K$
	has a finite nonzero limit and the sphere closes at finite time.
	On the upper cap we subtract $2H\omega$ from $B_2$ and $2\pi F$
	together. The gauge transition carries $2H/\pi=D$ units, accounting
	for the entire incident block.
	
	The projection to $\mathbf X$ branches along the circle $x=v=0$.
	The image of the brane in spacetime also has a self-intersection.
	At $x=0$ the points $v$ and $-v$ at the same azimuth have the
	same $\mathbf X$ by \eqref{eq:goblate}. Throughout the interior
	of the disk, away from an asymptotic end, the two preimages are
	distinct and \eqref{eq:gtwoleaf} gives on both
	\begin{equation}
		\eta=H/2,\qquad \tau_E=-\tfrac12\log[R\mathcal K(H/2)] .
	\end{equation}
	Thus the two sheets coincide there in target space. We evaluate the
	classical abelian action on the parametrized worldvolume, counting
	each preimage. The disk interior is internal to this worldvolume.
	At the branch circle the induced metric loses one direction. Here
	$d\mathbf X$ vanishes on both $\partial_x$ and $\partial_v$,
	whereas $\partial_x\eta=H/\pi$. The flux keeps the Born--Infeld
	determinant nonzero there. Indeed, in coordinates $(x,\varphi,v)$,
	\begin{equation}
		\left.\det(g+\mathcal F)\right|_{x=v=0}
		=g_{xx}\mathcal F_{\varphi v}^{\,2}>0,\qquad
		\left.\mathcal F_{\varphi v}\right|_{x=v=0}=\frac{2Ha_*}{\pi R}.
		\label{eq:gringdet}
	\end{equation}
	The abelian equations therefore extend by continuity in these
	coordinates. The shrinking tube about the ring carries no extra
	flux or boundary term, as verified in appendix~\ref{app:gDBI}.
	
	At each end $\partial_\sigma\eta$ tends to zero. Only $V\omega$
	in \eqref{eq:gbound} contributes, with opposite orientations at the
	origins and infinities. Since $8\pi T_2=2/\pi$, the four ends give
	\eqref{eq:gaction}. In particular the background term
	$V_{\rm bare}(\eta)=-4a\eta^3/(3\pi^2)$ gives $aDn(D-n)$
	for one trajectory~\cite{Yee,Lin}. Twice this value is precisely
	$a[C_{(D)}-C_{(n,D-n)}]$ in the cut measure
	\eqref{bm:cutD}~\cite{KLP}. The disk contribution changes the cost by
	exactly the amount measured in the protected rate. Inverting the
	auxiliary radius by $\mathbf Y=\mathbf X/R^2$ gives a harmonic
	function $\eta(\mathbf Y/|\mathbf Y|^2)/(2\pi^2|\mathbf Y|)$
	with a point source $D/(4\pi|\mathbf Y|)$ on one sheet and the
	specified outgoing fluxes. This is the harmonic problem of the
	continuum Nahm construction~\cite{KSS}.
	
	Take a fixed number $r$ of positive fractions $u_i$ summing to one.
	At finite $D$ the Page charges $D u_i$ are integers. Arbitrary
	limiting fractions can be approached by integer partitions.
	Exchange neighboring sheets across $r-1$ caps at successively
	smaller radii.
	With one infinity at $H$ and the others at zero,
	appendix~\ref{app:gmulti} constructs a connected solution with the
	prescribed outgoing charges. Its classical action is
	\begin{equation}
		S_r=\frac{2}{\pi}\left[\sum_i V(Hu_i)-V(H)-(r-1)V(0)\right].
		\label{eq:gmultiact}
	\end{equation}
	The intermediate endpoints cancel in a sequence of binary splits,
	giving the same bosonic action. For the inverse problem we use
	the hemisphere rate \eqref{eq:gdefinition} and the conductor
	boundary conditions.
	
	\subsection{Recovering the disks from a single gap}\label{sec:ginverse}
	
	So far the disk densities have served as input. We now use the
	splitting weights as data. There is an apparent loss of information
	in \eqref{eq:gbinary}. Every measurement at height $u$ includes
	a second contribution at $1-u$. Harmonicity and the support of the
	conductors allow us to undo this sum.
	
	Put $\mathcal I_*=\mathcal I_1(1/2)$, $z=\cos^2(\pi u)$ and
	$x(s)=\mathrm{sech}^2(\pi s)$. Adding the two Poisson kernels in
	\eqref{eq:gstripgreen} gives
	\begin{align}
		B(z)&=\frac{{\cal I}_1(u)}{{\cal I}_*\sin(\pi u)}
		=\int_0^1\frac{d\omega(x)}{1-zx},\notag\\
		\int F(x)\,d\omega(x)
		&=\frac{1}{{\cal I}_*}\int_{\mathbb R}
		F(x(s))\,{\cal E}_1(s)\,\mathrm{sech}(\pi s)\,ds .
		\label{eq:gomega}
	\end{align}
	The measure $d\omega$ has unit mass. The Taylor coefficients
	$M_j=[z^j]B(z)$ give all its moments, which determine it uniquely
	on the compact interval~\cite{SchmudgenMoments}. The two preimages
	$\pm s$ of $x$ have the same excess potential. Changing variables
	back thus gives, for $s>0$,
	\[
	\frac{\mathcal E_1(s)}{\mathcal I_*}
	=\pi\sqrt{x(1-x)}\,\frac{d\omega}{dx}(x),\qquad
	x=\mathrm{sech}^2(\pi s).
	\]
	Equation~\eqref{eq:gstripgreen} now recovers $g/\mathcal I_*$,
	including its odd derivatives, from the symmetric binary rate.
	
	The first geometric quantity follows without solving an integral
	equation. The support ends at $X=\mathrm{sech}^2(\pi b_1)$.
	The ratios $M_{j+1}/M_j$ increase to $X$ by positivity and the existence of
	mass in every left neighborhood of $X$. Hence
	\begin{equation}
		b_1=\lim_{j\to\infty}\frac1\pi
		\mathrm{arcosh}\sqrt{\frac{M_j}{M_{j+1}}}.
		\label{eq:gradius}
	\end{equation}
	Each finite ratio gives an upper bound on the radius in units of
	the disk height. A simple edge gives a leading excess
	$1/[\pi j\tanh(\pi b_1)]$ in this estimate. This procedure uses the
	continuous curve obtained after taking \eqref{eq:gscale}.
	
\begin{figure}[tbp]
		\centering
		\adjustbox{max width=.97\linewidth}{\includegraphics{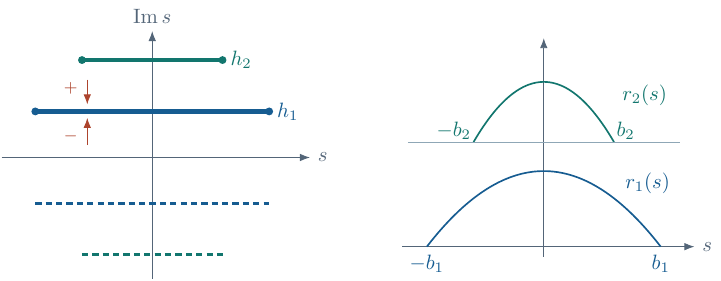}}
		\caption{Reading the projected disk charges from the discontinuities
			of $\mathcal B$. The signs mark the two sides $\mathrm{Im}\,s=h_1\pm\epsilon$.
			The jump is the lower value minus the upper one.
			The dashed cuts are its reflected partners. The two profiles on the
			right are schematic and are drawn on separate baselines. Their
			supports fix the disk radii and their integrals fix the charges.}
		\label{fig:gjumps}
	\end{figure}

	To see the other disks, use the behavior far outside the lowest one,
	\begin{equation}
		{\cal E}_1(s)=\frac{2s^2}{\xi}+C_0-
		\frac{2}{s^2}\sum_j\lambda_j+O(s^{-4}).
		\label{eq:gfar}
	\end{equation}
	The coefficient $-2$ is common to all the disks because every source
	has its reflected image. Subtract the quadratic and constant terms
	and call the integrable remainder $R_1$. For $p>0$ define
	\begin{equation}
		L(p)=\frac{\widehat R_1(p)}{2\pi\sinh p}
		=\sum_j e^{-h_jp}\widehat r_j(p),\qquad
		\mathcal B(s)=\int_{\mathbb R}\frac{dp}{2\pi}\,e^{ips}L(|p|).
		\label{eq:gL}
	\end{equation}
	The equality follows from \eqref{eq:gFourier} at $u=1$.
	The division removes the common image factor and leaves
	$\mathcal B=\sum_j P_{h_j}*r_j$. Its continuation in the complex
	$s$ plane has finite horizontal cuts. In fact
	\begin{equation}
		P_h(z)=\frac1{2\pi i}\left(\frac1{z-ih}-\frac1{z+ih}\right)
	\end{equation}
	implies the discontinuity formula~\cite{CCSPlemelj}
	\begin{equation}
		\lim_{\epsilon\downarrow0}
		\left[\mathcal B(s+i(y-\epsilon))-\mathcal B(s+i(y+\epsilon))\right]
		=\sum_{h_j=y} r_j(s),\qquad y>0 .
		\label{eq:gjump}
	\end{equation}
	The arrows in figure~\ref{fig:gjumps} specify the two limits
	in \eqref{eq:gjump}. The complement of a finite collection of
	such segments is connected.
	Two disk configurations with the same real-axis function therefore
	have the same continuation on the common complement and the same
	jumps. Their heights, half-lengths and jump integrals give precisely
	$h_j,b_j,\lambda_j$. If we used only the normalized curve in
	\eqref{eq:gomega}, the jumps initially give $r_j/{\cal I}_*$.
	The lowest one has known mass $\int r_1=1$, which fixes the missing
	scale. The quadratic term in \eqref{eq:gfar} then determines $\xi$.
	This reconstruction uses the exact continuous curve in the regular
	finite-disk family. High disks enter $L(p)$ with the small factor
	$e^{-h_jp}$ at fixed $p>0$. Appendix~\ref{app:inversebounds}
	quantifies the resulting sensitivity to noise~\cite{Trefethen}
	and the ambiguity of a finite set of measurements.
	
	Evenness and compact support give $L(0^+)=\sum_j\lambda_j$ and
	$-L'(0^+)=\sum_j h_j\lambda_j$. These are the total block count
	and longitudinal momentum number in units of $k$ and $kD$,
	respectively.
	
	The incident Young diagram already specifies the heights and total
	charges~\cite{LM,AIS}. A further test of the reconstructed densities is to change
	the fluxes on two higher disks. Let $l=h_{j-1}$,
	$\Delta=h_j-l$ with $j\geq2$. For the ordinary column state,
	remove one block at each height and replace them by blocks of
	heights $l+v\Delta$ and $l+(1-v)\Delta$. Their sum is unchanged.
	After the common taller rows are removed, the two active rows
	saturate the capacity of the first two rows in every column.
	They both move below $l$ and exactly one moves in the gap.
	Consequently the same argument as for \eqref{eq:gbinary} gives the
	rate relative to the original cut,
	\begin{align}
		{\cal I}_j(v)&={\cal U}(0,l+v\Delta)+{\cal U}(0,l+(1-v)\Delta)
		-\nu_{j-1}-\nu_j\notag\\
		&=\int_{\mathbb R}\frac{ds}{\Delta}\,
		\frac{[{\cal E}_{j-1}(s)+{\cal E}_j(s)]\sin(\pi v)
			\,\mathrm{sech}(\pi s/\Delta)}
		{1-\cos^2(\pi v)\,\mathrm{sech}^2(\pi s/\Delta)} .
		\label{eq:gupper}
	\end{align}
	The second line solves the Dirichlet problem in this gap after
	subtracting the linear interpolation of the conductor potentials.
	It predicts the new rate from the measurements below the first disk.
	
	The jump reconstruction uses the full continuous curve. Two local
	measurements at equal division, its height and curvature, already
	bound the interaction of a light particle with the disks. We first
	describe how the curvature appears in a second matrix element.
	
	For this comparison take one disk and even $D=2r$.
	For a word of total charge $D$ pad it to $D$ steps and shift each
	$E_i$ to $E_{k-1+i}$. Denote this operation by $\mathscr P_k$.
	Use the two preparations
	\begin{equation}
		A=\mathscr P_k X_D,\qquad
		B_{\rm cut}=\mathscr P_k\left(\sum_{p=1}^{D-1}p(D-p)X_p X_{D-p}\right).
	\end{equation}
	On $(D^{k-1},r,r)$ the $k-1$ spectators cancel from the amplitudes.
	Writing $d=x_1-x_2$ for the separation of the two equal blocks, the
	quadratic identity of section~\ref{sec:particles} then gives
	\begin{equation}
		\frac{\mathrm{Re}\,W_{\tau_r}(A,B_{\rm cut})}{W_{\tau_r}(A,A)}
		=\frac{D(D^2-1)}6-\frac{D^3}{2}
		-\frac D2\langle d^2\rangle_{A,\tau_r}.
		\label{eq:gwidthread}
	\end{equation}
	Here the brackets denote a conditional average on this cut. Thus
	interference measures the width of the relative scalar coordinate.
	
	Keep $a>0$ fixed and take $D=2r$ and $k$ large together as in
	\eqref{eq:gscale}. The relative displacement $d$ is insensitive to
	the common shift of the minimum. Its restoring force is set by
	$\kappa={\cal U}_{ss}(0,1/2)>0$. The stripped amplitude $Z_D(d)$ of
	$X_D$ on $(r,r)$ tends to zero at coincidence as $D$ grows. To
	determine the width we need its variation on the scale of the
	fluctuations. Equation~\eqref{eq:gwidthuniform} in
	appendix~\ref{app:gwidth} shows that after factoring out
	$|Z_D(0)|^2$ the product of the pair kernel and the squared
	amplitude is $d^2[\pi^2/4+o(1)]$, uniformly on compact real intervals.
	The double zero of the pair measure therefore survives on the scale
	$d=O(D^{-1/2})$. Expanding the potential of the two centers about
	their common minimum gives the limiting density
	$w^2\exp(-\kappa w^2/4)$ up to normalization for
	$w=\sqrt{k/D^3}\,d$. The tail bound in appendix~\ref{app:gwidth}
	also controls the second moment. Since $-{\cal I}_1''(1/2)=2\kappa$,
	\begin{equation}
		\mathcal W=\lim_{\substack{D,k\to\infty\\ k/(aD^4)\to\xi}}
		\frac{k}{D^3}\langle d^2\rangle_{A,\tau_r}=\frac6\kappa,
		\qquad [-{\cal I}_1''(1/2)]\,\mathcal W=12 .
		\label{eq:g12}
	\end{equation}
	The quadratic zero for identical fragments triples the Gaussian
	second moment. The width probes the middle of the gap. A fragment
	of fixed charge probes the neighborhood of the grounded plane.
	
	\subsection{The inner product of light particles}\label{sec:gprobe}
	
	In the same scaling \eqref{eq:gscale} we can use any fixed number
	of disks. For the second experiment in figure~\ref{fig:gchoices}
	we keep the complement $D-m$ and sum over the light cuts $\sigma_\nu$.
	For any two light preparations of fixed total charge
	$m$ in the positive algebra we find
	\begin{align}
		G_m^{\rm bg}(P,Q)&=A_{D,k,m}
		\left[\sqrt{\frac{\pi}{2m\alpha}}\,(P,Q)_\alpha+o(1)\right],
		\notag\\
		\alpha&=-\frac{a\xi}{4}\,g'''(0^+)>0 .
		\label{eq:gGram}
	\end{align}
	Here $(P,Q)_\alpha$ is exactly the centered vacuum pairing \eqref{bm:glue}
	at parameter $\alpha$. The common positive factor $A_{D,k,m}$ is
	independent of both preparations. In particular the relative
	constants of the different light cuts are predicted along with the
	shape of each integral. This matters for the interference that
	removed the order $a^{1/4}$ contribution in section~\ref{sec:particles}.
	
	Take $P=X_m$ and $Q=X_pX_q$, with $m=p+q$.
	By \eqref{eq:gstrip} their amplitudes on the light cuts are the
	ones used in \eqref{eq:p3pair}. Both the heavy factor and the
	light center integral cancel in the normalized overlap,
	\[
	\lim_{D,k\to\infty}
	\frac{G_m^{\rm bg}(P,Q)}
	{\sqrt{G_m^{\rm bg}(P,P)G_m^{\rm bg}(Q,Q)}}
	=\mathcal O_{pq}(\alpha).
	\]
	The limit is taken at fixed geometry as in \eqref{eq:gscale}.
	If we subsequently let $\alpha$ decrease to zero, \eqref{eq:p3fock}
	gives the leading overlap $C_{p,q,m}(\alpha)/\sqrt{1+\delta_{pq}}$
	for the chosen division of the light momentum.
	
	To derive \eqref{eq:gGram} use the full integral in
	\eqref{eq:gcenterfull}. The center removed in \eqref{bm:measure}
	belongs to all $M$ units of charge. The center of the $m$ light
	units can move relative to the heavy blocks and must be integrated
	over. For fixed heavy data $Y=\{(M_b,y_b)\}$, including the complement, define
	the potential of one unit of light flux by
	\begin{equation}
		f_Y(x)=2ax^2+\sum_b V_{1M_b}(x-y_b),\qquad
		V_{1M}(x)=-\sum_{\pm}\log[1-(M\pm ix)^{-2}].
		\label{eq:gunit}
	\end{equation}
	The potential for a block of length $n$ follows by evaluating this
	same function along the string. With $t_l=1-n+2l$,
	\begin{equation}
		F_{n,Y}(x)=\sum_{l=0}^{n-1} f_Y(x+i t_l)
		=2anx^2-\frac{2a}{3}n(n^2-1)+\sum_b V_{nM_b}(x-y_b).
		\label{eq:gstring}
	\end{equation}
	The finite products telescope in \eqref{bm:kernel}, and
	$\sum_l t_l^2=n(n^2-1)/3$. We use the logarithm continued from
	the real axis in a strip free of heavy poles. The imaginary
	displacements give the constant in \eqref{eq:gstring}. A calculation
	of the force on a pointlike probe alone would lose this constant.
	
	In terms of the scaled coordinate the potential converges to
	\begin{equation}
		\begin{gathered}
			\Phi(s)=\lim\frac{f_Y(Ds)}{D^2}
			=a\xi\,\partial_u{\cal U}(s,0)
			=2as^2+a\xi\sum_j(v_{h_j}*r_j)(s),
			\\
			v_h(s)=2\,\mathrm{Re}\,(h+is)^{-2}.
		\end{gathered}
		\label{eq:gPhi}
	\end{equation}
	This is the normal derivative of the same potential that measured
	the macroscopic rate. In \eqref{eq:gstripgreen} its kernel is
	\[
	J(s)=\left.\partial_uH_u(s)\right|_{u=0}
	=\frac{\pi}{2(\cosh\pi s+1)}
	=\frac{\pi}{4}\,\mathrm{sech}^2(\pi s/2).
	\]
	The kernel is even and decreasing for positive $s$, while
	$\mathcal E_1$ increases outside the disk. Their convolution has a
	unique minimum at zero with strictly positive curvature. By
	harmonicity,
	\begin{equation}
		\Phi''(0)=-a\xi\,g'''(0^+)=4\alpha,\qquad
		\alpha=-\frac{\pi^2}{8}\,\partial_\eta^3 V_{\rm LM}(0,0)
		\label{eq:gAlpha}
	\end{equation}
	in the normalization of \eqref{eq:gLM}~\cite{AIS,NSexist}.
	
	At finite size expand about the minimum $x_*$ of each individual
	$f_Y$, and put $f_*=f_Y(x_*)$. For fixed $z$ and $n\leq m$,
	\begin{equation}
		F_{n,Y}(x_*+z)=nf_*+2\alpha n z^2
		-\frac{2\alpha}{3}n(n^2-1)+o(1).
		\label{eq:glocal}
	\end{equation}
	The factor $e^{-mf_*}$ is common to the partitions. The surviving
	pair kernels, stabilizers and $c_n$ are unchanged. Equation
	\eqref{eq:gstrip} restores the vacuum amplitudes. The remaining
	center of the light particles moves relative to the heavy
	background, so integrating it contributes the square root in
	\eqref{eq:gGram}. For the leading limit, weak concentration from
	appendix~\ref{app:grate} suffices. Indeed the heavy kernels and
	their derivatives at the light end are bounded and smooth for
	$h_j\geq1$. They converge uniformly on compact sets, while the
	quadratic trap controls the tails. The exceptional probability
	decays exponentially on the scale $k^2/D$, which absorbs the
	$e^{O_m(D^2)}$ change of weight of a fixed light charge.
	Appendix~\ref{app:gfluct} controls the fluctuations needed at the
	next order.
	
	There is a direct formula for $\alpha$ which uses only the measured
	curve. Differentiating the kernel in \eqref{eq:gstripgreen} three
	times gives
	\begin{equation}
		\frac{8\alpha}{\pi^3a\xi{\cal I}_*}
		=\int\varphi(x)\,d\omega(x),\qquad
		\varphi(x)=\frac{1-2\sqrt{x}}{(1+\sqrt{x})^2}.
		\label{eq:gphi}
	\end{equation}
	Even the height and curvature of the peak constrain the answer.
	Expanding \eqref{eq:gomega} about $u=1/2$ gives
	$M_1=1/2+{\cal I}_1''(1/2)/(2\pi^2{\cal I}_*)$.
	The function $\varphi$ is convex, so its tangent and the chord on
	$[0,X]$ give
	\begin{equation}
		\max\{0,\varphi(M_1)\}\ \leq\
		\frac{8\alpha}{\pi^3 a\xi{\cal I}_*}\ \leq\
		1-\frac{1-\varphi(X)}{X}M_1 .
		\label{eq:gbounds}
	\end{equation}
	Here $X=\mathrm{sech}^2(\pi b_1)$ if the lowest radius is known,
	and one may use $X=1$ otherwise. This prediction requires no
	analytic continuation.
	
	A particularly simple comparison uses two macroscopic cuts of the
	very same state $U$. Along $6\mid D$ put
	\begin{equation}
		\Lambda=\lim_{D,k}\frac1{D^3}\log\frac{w(D/6)}{w(D/2)}
		=a\xi\big[{\cal I}_1(1/2)-{\cal I}_1(1/6)\big]>0.
		\label{eq:gLambda}
	\end{equation}
	Now widen the bottom disk after taking \eqref{eq:gscale}. In the
	interior of a wide disk the first sine mode of the electrostatic
	potential is the mode of the fivebrane throat
	\cite{LM,n50,AIOS,NSexist}. In the NS5 double scaling limit at
	fixed fivebrane charge the probe eigenvalue integral of
	\cite{NSlimit} contains
	$\sin(\pi n_s/n_1)\cosh(\pi q/n_1)$ for a block of length $n_s$
	and eigenvalue $q$ in their conventions. Here the disk height in matrix units has already
	gone to infinity at fixed $a$. On the protected side
	$0\leq x\leq\mathrm{sech}^2(\pi b_1)$ gives
	\begin{equation}
		\frac{{\cal I}_1(u)}{{\cal I}_*}=
		\sin(\pi u)[1+O(e^{-2\pi b_1})],\qquad
		\frac{\alpha}{\Lambda}=\frac{\pi^3}{4}[1+O(e^{-\pi b_1})].
		\label{eq:gwide}
	\end{equation}
	The complementary heights cancel the even modes in the binary
	rate. The derivative at the ground plane also samples those modes,
	which accounts for the different errors.
	
	Let $\mathcal O^{\rm bg}_{pq}$ denote the normalized overlap of
	$X_m$ and $X_pX_q$ in $G_m^{\rm bg}$. For a single disk at fixed
	$a$, the wide-disk limit has $\alpha\to0$. More generally take a
	family with $b_1\to\infty$ and $\alpha\to0$. Substitution of the
	weak-trap result of section~\ref{sec:particles} in \eqref{eq:gGram} gives
	\begin{equation}
		\lim\frac{\sqrt{1+\delta_{pq}}\ \mathcal O^{\rm bg}_{pq}}
		{\Lambda^{3/4}}
		=2^{1/4}\pi^2(pq)^{3/4}m^{1/4},\qquad
		\displaystyle \lim\frac{\mathcal O^{\rm bg}_{11}}
		{\Lambda^{3/4}}=\pi^2 .
		\label{eq:gpi}
	\end{equation}
	The last relation compares the weight ratio in \eqref{eq:gLambda}
	with the angle between the two preparations \eqref{eq:gtwo} on
	the light cuts. The heavy-state normalization and the bare coupling
	have both canceled.
	
	\subsection{Distinguishing geometries with the same effective coupling}
	\label{sec:gshape}
	
	For a single disk, one overlap at known $a$ already fixes the radius.
	Indeed $\zeta(b)=\alpha/a$ decreases strictly from one to zero as
	the radius $b$ increases from zero to infinity
	(appendix~\ref{app:gsingle}). The vacuum overlap
	$\mathcal O_{11}(\alpha)$ increases strictly with $\alpha$ by
	section~\ref{sec:internalpair}. Their composition is therefore one-to-one. Several
	disks allow the charges to be redistributed while preserving
	$\alpha$. In this case \eqref{eq:gGram} assigns the same limiting
	normalized inner products to every fixed light charge.
	
	To identify the first further measurement, expand the axis potential
	about the ground plane. Define the even moments
	\begin{equation}
		M_l^{\rm g}=\sum_j\int r_j(s)\,
		\mathrm{Re}\,(h_j+is)^{-l}\,ds .
		\label{eq:ggeom}
	\end{equation}
	Expanding the
	two image terms in \eqref{eq:gU} gives
	\begin{equation}
		g(u)=(2M_2^{\rm g}-\nu_1)u+
		\left(2M_4^{\rm g}-\frac{2}{3\xi}\right)u^3
		+2M_6^{\rm g}u^5+O(u^7).
		\label{eq:gaxisseries}
	\end{equation}
	The first term contributes a common factor to a fixed-charge
	pairing. The next two terms have different effects on the relative
	motion. By harmonicity the Taylor expansion of
	$\Phi(s)-\Phi(0)$ starts with $2\alpha s^2+\beta_4 s^4$, where
	\begin{equation}
		\alpha=a(1-3\xi M_4^{\rm g}),\qquad
		\beta_4=\frac{a\xi}{24}\,g^{(5)}(0^+)=10a\xi M_6^{\rm g}.
		\label{eq:gquartic}
	\end{equation}
	Returning to $x=Ds$ in \eqref{eq:gPhi}, the quartic potential is
	$\beta_4 x^4/D^2$. The fifth derivative is taken on $g$ recovered
	by \eqref{eq:gomega} and \eqref{eq:gstripgreen}. Differentiating
	the symmetric binary rate directly would also sample the upper
	endpoint.
	
	At this order the size of background fluctuations matters. Take
	$D_j=h_jD$, $k=a\xi D^4+O(1)$ and $k_j=\lambda_j k+O(1)$ on an
	integer sequence, with fixed separated heights. We use regular
	profiles with piecewise smooth derivatives of bounded variation.
	On translating each background to its own minimum set
	$\alpha_Y=f_Y''(x_*)/4$. Include the common factor $e^{-mf_*}$ in
	the probability law of the heavy variables. The estimates of
	appendix~\ref{app:gfluct} give
	\begin{align}
		\mathbb E|\alpha_Y-\alpha|^2&=O(D^{-3}\log D),\qquad
		D f_Y'''(x_*)=O_{L^2}(D^{-3/2}\sqrt{\log D}),\notag\\
		D^2f_Y^{(4)}(x_*)&\longrightarrow 24\beta_4 .
		\label{eq:gdrift}
	\end{align}
	The random displacement drops out of the relative amplitudes.
	The bound allows a mean curvature shift of order
	$D^{-3/2}\sqrt{\log D}$, larger than the quartic signal. Both its
	square and the variance are $o(D^{-2})$. Thus through this order the
	change in the quadratic term is a shift of one common parameter.
	
	To see what survives its calibration, write $z_b=x_b-x_*$ for the
	displacement of the center of light block $b$ and
	$t_{bl}=1-n_b+2l$ for its string offsets. Expanding \eqref{eq:gstring}
	about $x_*$ and extracting $e^{-mf_*}$ and the quadratic weight at
	$\alpha_Y$ leaves the factor
	\begin{equation}
		1-\frac{\beta_4}{D^2}\sum_b\sum_{l=0}^{n_b-1}
		(z_b+i t_{bl})^4+o(D^{-2})
		\label{eq:gshapeinsert}
	\end{equation}
	under the averaged integral. The cubic term is $O(D^{-5/2}\sqrt{\log D})$ after
	averaging in absolute value by \eqref{eq:gdrift}. The same bounds
	and the Gaussian tails justify expanding under the integral
	(appendix~\ref{app:gfluct}). The remaining quartic insertion is
	the first independent change of shape.
	
	There is a measurement at $m=2$ that separates the two effects.
	Use $S_2=X_2/2$ and $Y_2=E_2+4S_2$ as in \eqref{bm:twoid}. Their lifts are
	linear combinations of the very same $U,V$ of \eqref{eq:gtwo},
	namely $U/2$ and $(3U+V)/2$. Here $\cD$ is evaluated on the
	light blocks after subtracting their common center. It equals $4$
	on $(2)$ and $-d^2$ on $(1,1)$. Since $Z_{Y_2}=\cD Z_{S_2}$ on
	both cuts, the three real vacuum inner products are the
	entries of $\mathbf m=(m_0,m_1,m_2)^{\rm t}$ with
	\begin{align}
		m_0(\alpha)&=\frac{c_2}{4}e^{4\alpha}
		+\frac{c_1^2}{2}\int_{\mathbb R}
		\frac{K_{11}(d)e^{-\alpha d^2}}{(d^2+4)^2}\,dd,\notag\\
		m_j&=\partial_\alpha^j m_0,\qquad
		\Delta_n=\det[m_{i+j}]_{0\leq i,j<n}.
		\label{eq:gmom}
	\end{align}
	The three background measurements, denoted by $\mathbf m_{\rm bg}$,
	are $G_2^{\rm bg}(S_2,S_2)$, $\mathrm{Re}\,G_2^{\rm bg}(S_2,Y_2)$
	and $G_2^{\rm bg}(Y_2,Y_2)$. We use their two ratios to the first
	entry, $U_{\rm bg}$ and $V_{\rm bg}$.
	
	The quartic insertion \eqref{eq:gshapeinsert} must be integrated
	over the light center as well. Denote its displacement from $x_*$
	by $X$. The two arguments in the sum are $X\pm i$ on $(2)$ and
	$X\pm d/2$ on $(1,1)$, with $d=x_1-x_2$. On both cuts the sum of their
	fourth powers is
	\begin{equation}
		2X^4-3X^2\cD+\frac{\cD^2}{8},\qquad
		\langle X^2\rangle_{\rm cm}=\frac{1}{8\alpha}.
		\label{eq:gfourth}
	\end{equation}
	The first term changes only the scale, the second shifts the fitted
	curvature and the last is independent of both. Expanding the
	Boltzmann weight and absorbing common factors in $A_D^{\rm light}>0$
	gives
	\begin{equation}
		\frac{\mathbf m_{\rm bg}}{A_D^{\rm light}}=
		\mathbf m+\left(\delta\alpha_D+\frac{3\beta_4}{8\alpha D^2}\right)
		\mathbf m'
		-\frac{\beta_4}{8D^2}\mathbf m''+o(D^{-2}),
		\label{eq:gmvec}
	\end{equation}
	where $\delta\alpha_D$ is the mean curvature shift and
	$(\delta\alpha_D)^2=o(D^{-2})$. The continuous part of the measure
	in \eqref{eq:gmom} gives a strictly positive norm to every nonzero
	polynomial, hence $\Delta_2,\Delta_3>0$.
	
	Define $U_0=m_1/m_0$, $V_0=m_2/m_0$ and determine
	$\alpha_{\rm fit}$ from $U_0(\alpha_{\rm fit})=U_{\rm bg}$.
	This is locally unique since $U_0'=\Delta_2/m_0^2>0$.
	The second ratio then gives
	\begin{equation}
		\displaystyle
		\lim_{D\to\infty}D^2\big[V_{\rm bg}-V_0(\alpha_{\rm fit})\big]
		=-\frac{\beta_4}{8}\frac{\Delta_3}{m_0\Delta_2}.
		\label{eq:gdistinguish}
	\end{equation}
	Indeed the determinant of $(\mathbf m,\mathbf m',\mathbf m'')$
	is $m_0^3(U_0'V_0''-V_0'U_0'')=\Delta_3$. Fitting the first
	ratio projects away the tangent to the vacuum curve. The
	determinant measures the part of the second derivative that
	survives this projection. The coefficient of $\beta_4$ has a
	definite sign. Charge two is the lowest charge with two independent
	ratios after removal of the center.
	
	Equation~\eqref{eq:gdistinguish} also holds for integer diagrams
	whose height ratios approach incommensurate limits. Under the uniform
	profile bounds in appendix~\ref{app:moving}, we expand about the
	continuous equilibrium at the actual ratios of each diagram.
	Fitting the curvature absorbs the drift of this reference point
	before we take the limit.
	
	\begin{figure}[tbp]
		\centering
		\adjustbox{max width=.97\linewidth}{\includegraphics{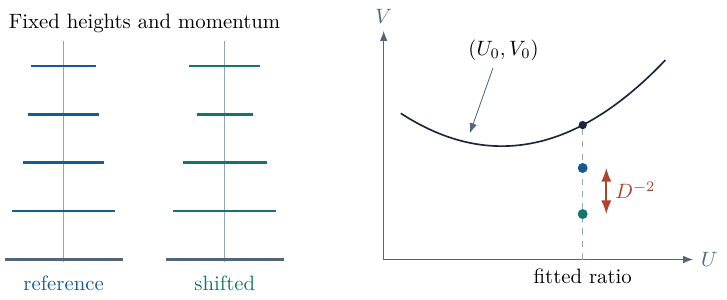}}
		\caption{Changing the upper disk charges while keeping the leading
			light coupling fixed. The left drawing uses the small-$\xi$ radii
			proportional to $(\lambda_j/h_j)^{1/3}$. On the right each
			measurement is compared to the vacuum curve at its own measured
			first ratio. The vertical offsets are shown schematically at a
			common abscissa after this calibration. Their difference has the
			sign and scaling in \eqref{eq:gdifference}. At fixed leading
			coupling the lower point (green) has the smaller limiting value
			of $A_0/H$, where $4A_0$ is the Euclidean time component of the
			string-frame metric at the origin.}
		\label{fig:gequalalpha}
	\end{figure}
	
	Figure~\ref{fig:gequalalpha} shows a family in which the two
	responses are independent.
	Take heights $(1,2,3,4)$ and keep the bottom charge fixed. At small
	fixed $\xi$ the disks are narrow, and
	\begin{equation}
		\lambda_j=\frac{8h_j b_j^3}{3\pi\xi}[1+O(\xi)],\qquad
		M_l^{\rm g}=\sum_j\lambda_j h_j^{-l}+O(\xi^{2/3}).
		\label{eq:gnarrow}
	\end{equation}
	For the three upper charges start at $(1,1,1)$ and add
	$t\mathbf v+s\mathbf w$, with
	\begin{equation}
		\mathbf v=(781,-5022,3376),\qquad \mathbf w=(2,0,-1),
		\qquad t=10^{-4}.
		\label{eq:gchoice}
	\end{equation}
	Both directions preserve the total momentum. At leading order
	$\mathbf v$ holds $M_4^{\rm g}$ fixed and increases $M_6^{\rm g}$,
	whereas $\mathbf w$ changes $M_4^{\rm g}$ with slope $31/256$.
	For sufficiently small $\xi$, continuity allows an adjustment
	$s=O(\xi^{2/3})$ that matches $M_4^{\rm g}$ exactly while keeping
	$\delta M_6^{\rm g}>0$. Appendix~\ref{app:gsingle} gives the bounds
	and the integer realization.
	
	Write $\mathcal R_D=V_{\rm bg}-V_0(\alpha_{\rm fit})$.
	The difference of the two calibrated measurements is therefore
	\begin{equation}
		\lim_{D\to\infty}D^2
		(\mathcal R_D^{\rm shifted}-\mathcal R_D^{\rm reference})
		=-\frac{5a\xi}{4}\,\delta M_6^{\rm g}
		\frac{\Delta_3}{m_0\Delta_2}<0 .
		\label{eq:gdifference}
	\end{equation}
	At fixed bare coupling, disk heights and total longitudinal momentum,
	the calibrated measurement resolves the fifth derivative of the
	potential. To read this derivative from the shape of the macroscopic
	curve, combine \eqref{eq:gstripgreen} with \eqref{eq:gomega} to obtain
	\begin{equation}
		\frac{g(u)}{\mathcal I_*}=
		\frac{\sin(\pi u)}2\int_0^1
		\frac{d\omega(x)}{1+\sqrt{x}\cos(\pi u)} .
		\label{eq:discshape}
	\end{equation}
	The same measure that resolves the symmetric binary split therefore
	determines the response near just one end of the gap. This form
	also gives a comparison in which the overall height of the
	splitting curve cancels.
	
	We can test this prediction with the same three charge-two
	matrix elements.
	Fit $\alpha_{\rm fit}$ to their first ratio and subtract the
	predicted second ratio, as in \eqref{eq:gdistinguish}. Evaluating
	the vacuum moments and determinants at the fitted coupling, we get
	\begin{equation}
		\lim_{D\to\infty}
		\frac{m_0\Delta_2}{\alpha_{\rm fit}\Delta_3}\,
		D^2\big[V_{\rm bg}-V_0(\alpha_{\rm fit})\big]
		=\frac{g^{(5)}(0^+)}{48\,g'''(0^+)} .
		\label{eq:disccomparison}
	\end{equation}
	Indeed, the left hand side tends to $-\beta_4/(8\alpha)$.
	The bare coupling and the density scale drop out on using
	\eqref{eq:gAlpha} and \eqref{eq:gquartic}. The two sides can
	be obtained from disjoint sets of cuts of the same preparations.
	The left hand side keeps the probe charge equal to two as $D$
	increases. On the right we hold the splitting fraction in the
	open interval $(0,1)$ in taking the limit and then reconstruct
	the potential at the end of the gap.
	
	The two ratios have a local interpretation at the point where
	the axis meets the grounded plane. Denote the limit in
	\eqref{eq:disccomparison} by $\mathcal R$ and put
	$A_0=A(0^+)$ in \eqref{eq:gaxiscoeffs}. For the axis potential
	$V(\eta)=V_{\rm LM}(0,\eta)$, odd reflection gives
	$\mathcal K=-V'''(0)\eta+O(\eta^3)$ and
	$\mathcal K''=-V^{(5)}(0)\eta+O(\eta^3)$.
	
	To fix the sign at the plane, consider
	$F=(\varrho^{-1}\partial_\varrho)^2V_{\rm LM}$.
	The metric condition $\ddot V_{\rm LM}-2\dot V_{\rm LM}\geq0$
	of~\cite{LM} gives $F\geq0$.
	The axisymmetric Laplace equation gives
	$(\partial_\varrho^2+5\varrho^{-1}\partial_\varrho+\partial_\eta^2)F=0$
	and $F(0,\eta)=V^{(4)}(\eta)/8$. Thus $F$ extends smoothly through
	the axis as a harmonic function of six transverse coordinates and
	$\eta$. It vanishes on the plane. If $F$ vanished throughout the
	gap, $V_{\rm LM}$ would be quadratic in $\varrho$ with an affine
	coefficient of $\varrho^2$. This coefficient vanishes on both
	conductors, forcing $V'''(0)=0$ in conflict with \eqref{eq:gAlpha}.
	The boundary point lemma~\cite{GT} now gives $V^{(5)}(0)=8\partial_\eta F(0,0)>0$.
	
	It follows that $A_0^2=-8V'''(0)/V^{(5)}(0)$. In units of the first
	disk height $H=\pi D/2$ write $\widehat A_0=\lim_{D\to\infty}A_0/H$.
	Each $u$ derivative in \eqref{eq:gLM} brings down a factor of $H$.
	Using \eqref{eq:gAlpha} and $\mathcal K L\to -V'''(0)$ in the
	axis fields of appendix~\ref{app:gDBI}, we find
	\[
	\mathcal R=-\frac{1}{6\widehat A_0^2},\qquad
	\lim_{D\to\infty}\frac{g^{\rm str}_{\tau_E\tau_E}(0)}{H}
	=4\widehat A_0,\qquad
	\lim_{D\to\infty}\frac{e^{-\phi(0)}}{H^{3/2}}
	=\frac{2\alpha}{\pi^2}\widehat A_0^{3/2}.
	\]
	Time here has the Lin--Maldacena normalization. The measured ratio $U_{\rm bg}$
	fixes $\alpha$ in the limit. The calibrated residual in $V_{\rm bg}$ fixes $\widehat A_0$, so at the
	common $\alpha$ of figure~\ref{fig:gequalalpha} the two backgrounds
	differ in both local fields.
	
	The lowest disk also bounds the magnitude of the response.
	Using the kernel $J$ of the normal derivative, normalize $\mathcal E'_1(s)[-J'(s)]\,ds$ on $s>b_1$ to a
	probability measure $d\mu(s)$. Taking two more derivatives of
	the convolution for $\Phi''$ in appendix~\ref{app:gaxis} and
	using the explicit form of $J$ gives
	\[
	\mathcal R=-\frac{\Phi^{(4)}(0)}{48\Phi''(0)}
	=-\frac{\pi^2}{48}
	+\frac{\pi^2}{16}\int_{b_1}^\infty
	\mathrm{sech}^2(\pi s/2)\,d\mu(s).
	\]
	Thus every regular finite system of disks obeys
	\[
	-\frac{\pi^2}{48}<\mathcal R<0,\qquad
	0<\mathcal R+\frac{\pi^2}{48}
	<\frac{\pi^2}{16}\,\mathrm{sech}^2(\pi b_1/2).
	\]
	The lower endpoint also follows from the first throat mode~\cite{n50}.
	The coefficients of $s^4$ and $s^2$ in $\cosh(\pi s)$ have ratio
	$\pi^2/12$, which gives $-\pi^2/48$ in the calibrated observable.
	The finite-disk bound fixes the side of approach and gives an
	error $O(e^{-\pi b_1})$.
	
	Taking the large-background limit at fixed geometry and then
	widening the disk, we find
	\begin{equation}
		\displaystyle
		\lim_{b_1\to\infty}\lim_{D\to\infty}
		\frac{m_0\Delta_2}{\alpha_{\rm fit}\Delta_3}\,
		D^2\big[V_{\rm bg}-V_0(\alpha_{\rm fit})\big]
		=-\frac{\pi^2}{48}.
		\label{eq:widecomparison}
	\end{equation}
	The shape of the macroscopic splitting curve fixes the first
	departure of the light inner products from the vacuum curve,
	in addition to the leading overlap in \eqref{eq:gpi}.
	Thus the same
	protected pairing that distinguishes a single particle from a
	pair in the empty trap also resolves a change in the distribution
	of membrane charge far above the probe.
	
	\FloatBarrier
	
	\section{Discussion}\label{sec:discussion}
	
	What makes a good probe of a spacetime? A membrane in the lowest
	stack carries a vanishing fraction $D/M$ of the total momentum,
	yet the distribution of momentum between its fragments determines
	the charge profile of every stack. A pair of particles carrying
	two units of momentum is also a small probe of this background.
	At leading order it measures just one number, the effective trap
	strength $\alpha$. This difference in resolving power has a
	simple origin. Varying the momentum fraction lets the two
	macroscopic fragments sample the whole gap between the plane and
	the first disk. A fragment of fixed charge stays near one end. In
	both cases it matters which states we prepare and what we choose
	to resolve in their inner product.
	
	\subsection{Particle states and gravitational interactions}\label{sec:discstates}
	
	Given a cubic vertex in the bulk, we can compute a matrix
	element between specified particle states. Starting from the
	microscopic theory, how do we identify the states that enter
	this matrix element? For example, one could subtract from $X_pX_q$ its
	projection on $X_{p+q}$. The two preparations would then be
	orthogonal for all masses. In holographic conformal field
	theories orthogonalization against products is a useful way of
	defining single-particle operators~\cite{n39,ADHP,n40}. Here we keep
	the sources fixed as we change the trap. The distinction is
	measurable. To first order in the mixing, adding a constant
	multiple of $X_{p+q}$ to $X_pX_q$ changes the coefficient of the
	homogeneous solution in \eqref{eq:p3hom}. The cubic interaction
	fixes the inhomogeneous term. The trace prescription sets the
	homogeneous term to zero through a cancellation among flux
	sectors.
	
	How much of this choice can we recover from the long-distance
	wave function~\cite{n16,n17,MSY,BajajLin,SZ}? At rank three one can vary the
	weights of the three sectors as in \eqref{bm:reweight} while
	preserving the limiting squared norm and the leading tail
	coefficient. The logarithmic derivative of the squared norm with
	respect to $a$ at $0^+$ changes from $12$ to $12+2\epsilon$.
	Conversely, if the only unknowns are constant multipliers of the
	sector measures, the absence of the homogeneous term in
	splittings with spectators fixes all their ratios
	(section~\ref{sec:p3weights}). Thus the dependence on the trap
	can test the relative normalization of wave functions at finite
	separation.
	
	A direct test in the matrix quantum mechanics is possible at rank
	four. The invariance of the supercharge cohomology under a change
	of positive mass~\cite{CDDLT,CEP} leaves the inner product of
	harmonic representatives to be determined. At this rank there are
	five vacua and five relative protected states of charge two.
	Counting alone leaves open whether the map from the former to the
	latter in \eqref{bm:leak} has a kernel. The oscillator
	calculation and transport bound its dimension by one. The ADHM
	calculation predicts one null direction and a further,
	phase-sensitive test. The paths from $(4)$ to $(1,1,2)$ through
	$(1,3)$ and $(2,2)$ interfere constructively, with the
	coefficient in \eqref{eq:p3interference}. This sign is invariant
	under rephasing any of the intermediate states. Computing the
	corresponding projected matrix elements by boundary
	localization~\cite{MVZ} would test the identification of the
	external states beyond the two ranks treated here.
	
	A different test of the prescription is available in the parent
	conformal field theory. Consider three outgoing particles. Write
	$\gamma_{p,q}$ for the coefficient of $a^{3/4}$ in
	\eqref{eq:introthree} and $\gamma_{p,q,r}^{(3)}$ for the
	coefficient of $a^{3/2}$ with three labelled outgoing traces. The
	prediction of \eqref{eq:p3multi} is
	\[
	2\gamma_{p,q,r}^{(3)}=
	\gamma_{p,q}\gamma_{p+q,r}+
	\gamma_{q,r}\gamma_{q+r,p}+
	\gamma_{r,p}\gamma_{r+p,q}.
	\]
	In the matrix integral the factor of two comes from integrating
	the response to the trap. How does this factor arise in a bulk
	calculation? Extremal correlators are sensitive to boundary terms
	and to mixing with products of operators~\cite{n37,n38,BFZ}. A
	useful comparison would be the extremal four-point function on
	the parent orbifold, with the three short operators at distinct
	points. One could first extract the leading large-$N$ coefficient
	at fixed $N_f$, then send $N_f$ to infinity with $p,q,r$ fixed.
	The angular momenta are $N_f$ times the respective charges. On
	the field theory side the ordered contractions of the mirror
	theory~\cite{n23,MPW,KLP} specify the trace basis. On the gravity
	side the sum over the three pairings gives a precise target for
	the combined exchange and contact contributions. The comparison
	would determine whether the recursion survives this change in the
	order of limits.
	
	\subsection{Local measurements of the geometry}\label{sec:discprobe}
	
	At fixed $a$ and $\xi$, the third derivative of the axis potential
	fixes the leading normalized inner products of the light particles.
	The fifth derivative first appears
	after a change of the quadratic potential has been fitted away.
	At charge two, three real matrix elements suffice to make this
	separation. In the Lin--Maldacena coordinates~\cite{LM} they
	determine the time component of the string-frame metric and the
	dilaton at the origin, in the scaling units of
	section~\ref{sec:gshape}. The two backgrounds in
	figure~\ref{fig:gequalalpha} have the same leading normalized
	inner products of light particles but differ in both local fields.
	
	There is a direct way to isolate these derivatives with large
	fragments. Use the ordinary column preparation of
	section~\ref{sec:gprep}. Compare the partition of one row into
	fractions $(x,x,1-2x)$ with the partition $(2x,1-2x)$, leaving
	all other rows intact. Write $w_3$ and $w_2$ for their
	contributions to the squared norm. The common fragment drops out
	of the difference of costs. Let $g$ be the axis potential with
	the linear interpolation between the conductors subtracted, as in
	\eqref{eq:gH}. By section~\ref{sec:grate} and
	appendix~\ref{app:grate}, for $0<x<1/2$,
	\begin{align}
		F(x)&=-\lim_{D,k\to\infty}\frac{D}{k}
		\log\frac{w_3(x,x,1-2x)}{w_2(2x,1-2x)}
		=2g(x)-g(2x) \notag\\
		&=-g'''(0^+)\,x^3-\tfrac14 g^{(5)}(0^+)\,x^5+O(x^7).
		\label{eq:discfragment}
	\end{align}
	Here $k=k_1$ and $\xi=\lim k/(aD^4)$ in \eqref{eq:gscale}. We
	first take this limit along integer partitions with the stated
	fractions, then take $x$ small. Thus the two smaller fragments
	still carry macroscopic momentum. The linear term cancels by
	momentum conservation and the even derivatives vanish by
	reflection at the grounded plane, as in \eqref{eq:gaxisseries}.
	Writing $F(x)=f_3x^3+f_5x^5+\cdots$, we find
	\[
	f_3=\frac{4\alpha}{a\xi},\qquad
	\frac{f_5}{f_3}=12\mathcal R=-\frac{2}{\widehat A_0^2}.
	\]
	Here $\mathcal R$ is the response of the charge-two probe in
	\eqref{eq:disccomparison} and $\widehat A_0$ sets the local
	metric in units of the first disk height. Allowing one extra
	fragment thus gives an independent way to measure both local
	fields. Only the behavior of the cost near one endpoint is
	needed.
	
	How accurately can one infer a local field from a limited set of
	measurements? In the continuum limit, with no bound on the number
	of disks, a finite list of continuous observables leaves distinct
	backgrounds with the same total momentum and block count
	(appendix~\ref{app:inversebounds}). Even with four disks, a fixed
	redistribution of charge at heights of order $L$ can change the
	normalized splitting curve by only $O(L^{-4})$. For a local
	measurement there is an alternative to resolving these distant
	charges. Each binary rate, normalized by the cost at equal
	division, gives a linear constraint on the positive measure in
	\eqref{eq:gomega}. The upper and lower bounds in
	\eqref{eq:gbounds} illustrate this for $\alpha$. To bound the
	ratio of derivatives in \eqref{eq:disccomparison}, one could test
	a proposed bound by multiplying through by $g'''(0^+)<0$. The
	resulting inequality is linear in the
	measure~\cite{BertsimasPopescu,Lasserre}. It would be interesting
	to determine how sharply a few such measurements constrain the
	local metric when the disk radii are poorly resolved.
	
	How much momentum must a probe carry to distinguish the two
	geometries in figure~\ref{fig:gequalalpha} at leading order?
	Consider the normalized overlap of $X_m$ and $X_pX_{m-p}$ at
	fixed $p/m$. As $D$ increases, how fast can $m$ grow in the
	regime $1\ll m\ll D$ while a single effective trap strength
	still describes both backgrounds?
	
	\subsection{Membrane splitting and charge transfer}\label{sec:discmembrane}
	
	The connected D2 configuration with three outgoing spheres and
	two successive binary splittings have the same classical action
	by \eqref{eq:gmultiact}. The potentials at the intermediate ends
	cancel. Thus an agreement of exponents leaves a physical question
	about which histories contribute to the protected matrix element.
	To answer it one needs the fermion zero modes and the boundary
	states that absorb them~\cite{Yee,Lin}. In the D2 construction of
	section~\ref{sec:gbrane}, adapted from the branched harmonic
	solutions of~\cite{KSS}, the branch circle deserves particular
	attention. There the magnetic flux keeps the Born--Infeld
	determinant nonzero while the projection onto the auxiliary space
	degenerates. One could impose the D2 $\kappa$-symmetry condition
	across the two gauge patches using the fermion action
	of~\cite{n59}, and determine which fluctuations extend across the
	circle. Where the two sheets meet in target space, strings
	stretched between them may also become light~\cite{WittenBranes}.
	
	There is already a test of the fluctuation measure for two equal
	fragments in a one-disk background. The curvature of the cost
	fixes a Gaussian width. The matrix integral weights the Gaussian
	by the square of the relative separation, tripling its second
	moment. A brane calculation that accounts for this zero should
	give the product $[-{\cal I}_1''(1/2)]\,\mathcal W=12$ in
	\eqref{eq:g12}. This comparison is sensitive to the treatment of
	identical fragments even when the two classical actions agree.
	
	The role of the grounded plane suggests a related experiment in
	maximally supersymmetric Yang--Mills theory on $\mathbb R\times
	S^2$. Its dual has conducting disks in a quadratic external
	potential, with no grounded plane~\cite{LM,AIS}. Consider a gap
	between disks at heights $l$ and $h$. In the plane wave model the
	redistribution in \eqref{eq:gupper} replaces a pair of blocks at
	these heights by two blocks in the gap with the same sum of
	heights. Its cost samples the part of the axis potential even
	about the midpoint $c=(l+h)/2$, after subtraction of the line
	joining the endpoint values.
	
	In the Yang--Mills geometry, reflecting the array of disks about
	$c$ changes the external potential only by an affine function of
	height, which cancels from this cost. Hence the proposed
	symmetric measurement in one gap would give identical data for an
	array and its reflection. To compare backgrounds of equal total
	magnetic charge one can choose $c$ to be the charge-weighted mean
	height of the disks. The grounded plane in the BMN problem fixes
	an orientation through the image charges. A way to recover
	orientation in its absence would be to make measurements about
	two different known midpoints in a common flux convention. The
	first task is to identify a protected pair of monopole
	preparations that redistributes flux at fixed total charge and to
	fix their relative normalization across vacua. With those
	preparations in hand, one could ask whether measurements in two
	gaps predict the cost of redistributing flux in a third.
	
	\par\penalty-300
	\begin{samepage}
		\paragraph{Note added.}
		Matos, Vilas Boas and Zhao~\cite{MVZ} compute the rank-two
		BMN generating matrix in the ground-state basis obtained by
		Euclidean evolution of their boundary states. Their section~S10
		compares a basis-independent ratio with ADHM theory. In our
		conventions their eqs.~(S140)--(S146) and \eqref{eq:gpurity} give
		\[
		R_{\rm BMN}(\widetilde a)=R_{\rm ADHM}(\widetilde a)
		=\frac{1}{\epsilon_2^{\rm opt}(a)},\qquad \widetilde a=2a .
		\]
		We can also compare the full matrix at each positive mass.
		Using the $(E_2,S_2)$ pairing in \eqref{bm:twoG}, we recover their eq.~(6),
		\[
		\begin{gathered}
			\frac{W_t^{\rm MVZ}}{2}
			=\frac{\pi^2\widetilde a^{3/2}}{2\sqrt{2\pi}}\,
			L_{\widetilde a}^{\rm t}G[f_t]L_{\widetilde a},\\
			L_{\widetilde a}=
			\begin{pmatrix}1&-e^{-\widetilde a}\\0&-4e^{-\widetilde a}\end{pmatrix},
			\qquad f_t(\vartheta)=\cosh\!\left(\frac{t}{2}
			\sqrt{3\widetilde a\vartheta}\right).
		\end{gathered}
		\]
		This follows by setting $v=d^2/2$ on the continuous branch and
		evaluating the isolated term at $\vartheta=4$. The change of
		basis depends on the mass. Their Outlook announces instanton
		corrections at general finite rank. Our construction selects
		the external states in matrix quantum mechanics at ranks two
		and three. We use the large-charge ADHM pairing to determine
		how ordinary traces couple in the weak trap and how membrane
		splitting weights encode the geometry seen by light probes.
		
	\end{samepage}
	
	\acknowledgments
	I became aware of the independent work of Matos, Vilas Boas
	and Zhao~\cite{MVZ} only after completing the first draft of
	this manuscript.
	
	I used OpenAI's ChatGPT Astra 6.3 extensively in developing and
	checking analytical derivations, searching the literature,
	performing symbolic and numerical calculations, and drafting,
	revising and typesetting the manuscript. I take full responsibility
	for the scientific content of this work.
	
	\clearpage
	\appendix
	\addtocontents{toc}{\protect\BMNtocbreak}
	
	\section{Reduction of the protected pairing}\label{sec:pairingappendix}
	
	\subsection{The mixed supercharge and the mass derivative}\label{app:mixed}
	
	Use $\mathrm{Tr}\,T^aT^b=\delta^{ab}$ for Hermitian generators. In this appendix let $d_c=m^2-1$, $r=m-1$ and $p=m(m-1)/2$. In the units of \eqref{bm:units}, a convenient form of the BMN supercharge~\cite{Finite} is
	\begin{equation}\label{bm:Q}
		\adjustbox{max width=.92\linewidth}{$\displaystyle Q=\mathrm{Tr}\,\theta\left[a^{-1/2}p_I\Gamma_I+\sqrt{a}\left(\frac{i}{2}[Y_I,Y_J]\Gamma_{IJ}+c_IY_I\Gamma_I\Gamma_*\right)\right]\varepsilon .$}
	\end{equation}
	In the variables of~\cite{Finite} one sets
	$X=\sqrt{6a}\,Y$, $g=(216a)^{-1/2}$ and measures the physical
	supercharge in units of $\sqrt{\gamma}$. Moving the spinor
	parameter to the right transposes the gamma products.
	Here $p_I=-i\partial_{Y_I}$, $\Gamma_*=\Gamma_{12z}$, $c_I=2,-1$ on the triplet and sextet, and $\Gamma_{IJ}=[\Gamma_I,\Gamma_J]/2$. In the complex spinor basis $\Gamma_z=\sigma_1$, $\Gamma_w=\sigma_2$, $\Gamma_i=\sigma_3\otimes i g_i$ for the other seven directions, use the bilinear form $\sigma_1\otimes 1$. The $g_i$ are real antisymmetric matrices satisfying $\{g_i,g_j\}=-2\delta_{ij}$. For a real unit spinor $e$ put
	\begin{equation}\label{bm:gspin}
		\adjustbox{max width=.92\linewidth}{$\displaystyle \varepsilon=(e,0),\qquad g_i g_j e=-\delta_{ij}e+f_{ijk}g_k e,\qquad g_v e=g_1g_2 e.$}
	\end{equation}
	This fixes the sign of the three-form $f$ and the axis $v$.
	For the seven directions orthogonal to $z,w$ we choose the basis
	adapted to this axis. Then $(\Gamma_z+i\Gamma_w)\varepsilon=0$ and $\Gamma_*\Gamma_{vw}\varepsilon=\varepsilon$. The superalgebra on Gauss singlets gives the $\Delta$ of Section~\ref{sec:pairing}, $Q^2=(Q^\dagger)^2$ and $[\Delta,Q]=0$. In particular, if $Q\chi=0$ then
	\begin{equation}\label{bm:hod}
		\adjustbox{max width=.92\linewidth}{$\displaystyle \frac{1}{2}QQ^\dagger(\Delta+\epsilon)^{-1}\chi=\Delta(\Delta+\epsilon)^{-1}\chi\to(1-P)\chi .$}
	\end{equation}
	The harmonic space saturates the bound $H/\gamma=J$. The other supercharges with the same bound annihilate it, and their mixed anticommutators make it an $SO(3)$ singlet. The rotation described below \eqref{bm:DJ} thus identifies the adjoint of either compressed insertion with itself. An exact vector pairs to zero with a closed bra. Inserting $P$ between two polynomials in a vacuum matrix element now gives the positive moment identity used in \eqref{bm:leak}.
	
	Take $b_0=(\Gamma_z\varepsilon)\cdot\theta$, $b_i=(\Gamma_i\varepsilon)\cdot\theta$ as exterior multiplication operators, and their adjoints as contractions. With color indices suppressed, put
	\begin{equation}\label{bm:diff}
		\adjustbox{max width=.92\linewidth}{$\displaystyle d=2b_0\partial_{\bar\phi}+\sum_i b_i\partial_{Y_i},\qquad F=N_b-4d_c,\qquad L={\mathcal{U}}-F/(2a),$}
	\end{equation}
	\begin{equation}\label{bm:twist}
		\adjustbox{max width=.92\linewidth}{$\displaystyle {\mathcal{U}}=\mathrm{Tr}\left[Y_v(2Y_z+iY_w)+\frac{i}{6}f_{ijk}Y_i[Y_j,Y_k]\right],$}
	\end{equation}
	\begin{equation}\label{bm:vector}
		\adjustbox{max width=.92\linewidth}{$\displaystyle V_0=[\phi,\phi^\dagger]/2,\qquad V_k=[\phi,Y_k]-i\sum_i c_i f_{ivk}Y_i .$}
	\end{equation}
	Here $N_b$ counts exterior degree. For instance, with $b_i^\vee$ denoting contraction, the spinors
	$\Gamma_z\Gamma_i\varepsilon$, $\Gamma_w\Gamma_i\varepsilon$ and
	$\Gamma_i\Gamma_j\varepsilon$ ($i\ne j$) correspond respectively
	to $-b_i^\vee$, $-i b_i^\vee$ and $i f_{ijk}b_k$.
	The cross term in the orbital part of $\Delta$ is
	$-i(Y_v\partial_w-Y_w\partial_v)=M_{vw}^{\rm orb}$, fixing the sign of $J$.
	Using \eqref{bm:gspin} in \eqref{bm:Q} gives $i\sqrt{a} Q=d-a\,d{\mathcal{U}}\wedge+a\iota_V$. The left equation in \eqref{bm:closed} follows by integration by parts in the top exterior pairing. Since $[F,d]=d$, $[F,\iota_V]=-\iota_V$ and $[{\mathcal{U}},d]=-d{\mathcal{U}}\wedge$, one has $\partial_a Q=[L,Q]$ and $\partial_a Q^\dagger=[-L^\dagger,Q^\dagger]$. The conjugation by the potential is the familiar deformation of the exterior derivative~\cite{n13}. Here the centered degree in $L$ also differentiates the relative coefficients of the exterior derivative and contraction, as in the conjugation approach of~\cite{CEP}.
	
	The vacuum matrix element of $L$ vanishes. The quadratic and cubic terms in $\mathcal U$ have zero rotational singlet projection. For the centered fermion number the scalar projection is proportional to the trace of the polarization complex structure against $\Gamma_*$, which vanishes by \eqref{bm:gspin}. The residual vector $(\partial_a-L-\cD/2)|i\rangle$ is closed. Its vacuum projection vanishes by the transport prescription. Its charge-two projection vanishes by
	\[
	L_{+2}=-\tfrac14\mathrm{Tr}(Y_v-iY_w)^2=-\tfrac12\cD_{+2}.
	\]
	For charge one, the required $(\mathbf1,\mathbf6)$ is absent from the symmetric coordinate bilinear, the antisymmetric cubic and the fermion bilinears $\wedge^2\mathbf{16}=\mathbf{36}\oplus\mathbf{84}$. Higher charges are absent and negative charges have positive $\Delta$. The residual is therefore exact by \eqref{bm:hod}. Applying the dual equation on the left cancels the two $L$ terms, proving \eqref{bm:flow} also in the presence of any fixed polynomial in $j$.
	
	On compact subintervals of $a>0$ the potential confines quadratically. To see the only delicate case, suppose a sequence of triplets of norm $R$ diverges with the deformed squares $o(R^2)$. After division by $R$ the matrices have a commuting subsequential limit. Diagonalize a real linear combination separating its distinct joint eigenvalues. Between different limiting eigenspaces the unscaled eigenvalue gaps are of order $R$. The commutators are $O(R)$, so the off-block entries of the triplet are $O(1)$. The trace of each commutator in a limiting block is then $O(1)$, since its internal commutator has trace zero. Tracing the deformed equations and dividing by $R$ sets every joint eigenvalue to zero, a contradiction. The sextet mass term controls the other directions. The Yukawa term grows at most linearly. The isolated vacuum projection is smooth in the common form domain. A truncated Gaussian multiplier and interior elliptic estimates give a small Gaussian weight for the states and their fixed derivatives. For each insertion of fixed polynomial degree the source has only finitely
	many $J$ components. On their direct sum $\Delta=H/\gamma-J$ has
	compact resolvent and a positive gap above its kernel. The reduced
	inverse in \eqref{bm:hod} therefore acts on $(1-P)\chi$ in this
	space. The same weighted estimate for the inhomogeneous equation
	gives Gaussian decay of the solution, with a smaller exponent if
	needed. This justifies the integrations by parts and the mass derivative
	at each fixed degree.
	
	\subsection{Vacuum lines and endpoint spectra}
	
	To extract the series in \eqref{bm:count}, assign a fugacity $t_n$ to each block of size $n$ in the half-BPS counting of~\cite{LM}. The coefficient of $t_n^{N_n}$ in $\prod_{k\geq0}(1-t_n q^k)^{-1}$ counts partitions of the charge into at most $N_n$ parts. Transposing the Young diagram gives $\prod_{s=1}^{N_n}(1-q^s)^{-1}$. The common trace oscillator is taken out once. The series are $1,(1-q^2)^{-1}$ at rank two, and $1,(1-q)^{-1},[(1-q^2)(1-q^3)]^{-1}$ at rank three. To obtain \eqref{bm:wells} and \eqref{bm:wells3} we use the low-level harmonic approximation in the separated wells~\cite{well}. In coordinates $\sqrt{a}\,\delta Y$ every oscillator with a color commuting with the background has sextet variance $1/2$. Acting on its ground state, $a\cD_{+2}$ creates a normalized double excitation with amplitude $1/\sqrt2$. Orthogonal colors add in norm squared. The Cartan background contributes $C_\nu$ to $A$. In this limit the gauge directions are removed before taking oscillator matrix elements. Equivalently one can localize the low spectral projectors with well cutoffs of radius $a^{-\beta}$, $1/3<\beta<1/2$. The cubic error is $O(a^{1-3\beta})$, the kinetic cutoff cost $O(a^{2\beta-1})$, and the gaps on the normal slice stay positive.
	
	For a constant vector $v$, put $h=v^\dagger G_0v$. The positive Hankel matrices give $h^{(2n)}\geq0$. Taylor expansion in both directions, with the integral remainder at even order, gives
	\begin{equation}\label{bm:expb}
		\adjustbox{max width=.92\linewidth}{$\displaystyle \frac{t^{2n}h^{(2n)}(a)}{(2n)!}\leq\frac{h(a+t)+h(a-t)}{2},\qquad 0<t<a .$}
	\end{equation}
	This bound gives local exponential moments for the positive Hamburger measure~\cite{SimonMoments}. Bounds on a slightly smaller interval also give convergence to the Taylor series. Uniqueness, polarization and transport between overlapping intervals give \eqref{bm:moment}. The same reasoning applies with a polynomial in $j$ on each side.
	
	For a transported vector the logarithmic derivative of its squared norm increases to the upper end of its support. Let $V_c$ consist of vectors supported in $\vartheta\leq c$. At large mass take the lowest $k$ generalized eigenvectors of $(G_1,G_0)$ in constant coordinates and pass to a limit of their spans. Monotonicity bounds their Rayleigh quotients at every earlier $a$ by the limiting $k$th eigenvalue. The min-max inequality gives the reverse dimension bound. At rank three this gives $\dim V_0=1$, $\dim V_4=2$. At rank two $\dim V_0=1$. The selected line tends to the irreducible well, so its support reaches $16$ or $4$, respectively.
	
	For the estimate \eqref{bm:atom} one can dominate the numerator for $a\geq2a_0>0$ by a constant times $e^{a_0(\vartheta-4)}$ on $\vartheta\leq4$. In the same range, Cauchy--Schwarz on $(-\infty,4]$ bounds the normalized overlap with $S_3$ by the square root of the fraction of its tilted norm in this interval. That fraction is $O(e^{-12a})$ because the upper atom is at $16$. The exclusion of extra atoms extends to mixed moments by Cauchy--Schwarz with the second state multiplied by a fixed polynomial in $j$.
	
	\subsection{Cartan reduction and the oriented residues}
	
	Write $\mathscr{D}=d+a\iota_V$. In the paired integral insert $\exp(-t\mathscr{D}\chi_0)$ with $\chi_0=\mathrm{Tr}\,V_0 b_0$. Invariance gives $\mathscr{D}^2\chi_0=0$, so the derivative in $t$ integrates to zero. The real damping is proportional to $at\Vert [\phi,\phi^\dagger]\Vert ^2$. In complex Schur coordinates $\phi=U(Z+N)U^\dagger$, $Z=\mathrm{diag}(z_i)$, $N$ is strictly upper triangular. Let $C=[Z+N,(Z+N)^\dagger]$ and $\Delta_z=\prod_{i<j}r_{ij}$. For a diagonal matrix $B$ with $B_{ii}-B_{jj}=j-i$,
	\begin{equation}\label{bm:schur}
		\adjustbox{max width=.92\linewidth}{$\displaystyle \mathrm{Tr}\,BC=\sum_{i<j}(j-i)|N_{ij}|^2,\qquad \sum_{i<j}|r_{ij}N_{ij}|^2\leq C_0\Vert C\Vert ^2 .$}
	\end{equation}
	The second bound follows by subtracting $[N,N^\dagger]$ using the first. Set $u_{ij}=\sqrt t\,|r_{ij}|N_{ij}$. The Jacobian cancels $|\Delta_z|^2$ in the Schur measure~\cite{KKSchur} and $t^p$ from the top power of $d\chi_0$. The bound gives an integrable Gaussian in $u$ uniformly at collisions. The remaining fermion factor for a root is $2ir_{ij} b_{0x}\wedge b_{0y}$ in the orthonormal real root plane. Thus the result is proportional to $a^{-p}\Delta_z$ with its holomorphic orientation.
	
	For the corresponding $Y_v$ plane let its upper entry be $(x-iy)/\sqrt2$ and let $\theta$ be the angle of $x+iy$. Here $V=ir_{ij}\partial_\theta$. The locally integrable form $d\theta$ satisfies $d(d\theta)=2\pi\delta_0 dx\wedge dy$. Integrating $\mathscr{D}(d\theta\wedge\eta)$ for the closed pairing $\eta$ gives $iar_{ij}$ times the plane integral equal to $-2\pi$ times the origin pullback. Apply this identity before dividing by any root. The product of the roots is already present in $\Delta_z$, and the resulting factor is a common constant times $a^{-2p}$.
	
	For the three remaining complex planes choose transverse pairs with $f_{abv}=1$ and put $U=Y_a+iY_b$. Then $i[Y_a,Y_b]=-[U,U^\dagger]/2$. This gives the coefficient of $s$ in Section~\ref{sec:pairing}. In polar coordinates $V=-i\sum_e g_e\partial_{\theta_e}$. Use the forms $A_\eta=e^{-\eta a{\mathcal{U}}}\psi_\eta$ and wedge on the left with the holomorphic Cartan volume $\omega=dz_1\wedge\cdots\wedge dz_r$. The difference between $d$ and the ordinary differential contains a $dz_i$ and drops out. Put
	\begin{equation}\label{bm:prim}
		\adjustbox{max width=.92\linewidth}{$\displaystyle H_i A=\int_{-\infty}^{\infty}\iota_{\partial_{s_i}}A\,ds_i,\qquad B_i A=\int_{\mathrm{sgn}(\mathbf m_i)\infty}^{s_i}\iota_{\partial_{s_i}} A(s_i')\,ds_i'.$}
	\end{equation}
	Since $V$ is independent of $s_i$, the homotopy equation on either side is $\mathscr{D} B_i A_+=A_+$. The difference of the two primitives is $-H_iA_+$. Distributionally,
	\begin{equation}\label{bm:jump}
		\adjustbox{max width=.92\linewidth}{$\displaystyle \mathscr{D} B_i A_+=A_+-\delta(\mathbf m_i)d\mathbf m_i\wedge H_iA_+ .$}
	\end{equation}
	After wedging with $A_-$ the total derivative vanishes and the integral of the other factor along $s_i$ gives $H_i A_-$. On a truncated boundary the only uncanceled real exponential is $\exp[a\mathbf m_i(s_i-s_i')]$, at most one for the indicated integration direction. In the next step the previous components of $\mathbf m$ vanish. The Gaussian weights of the original wave functions thus control every boundary. With $H_C=H_r\cdots H_1$ we obtain, up to a common constant,
	\begin{equation}\label{bm:jumpout}
		\adjustbox{max width=.92\linewidth}{$\displaystyle a^{-2p}\int_{\mathbf m=0}\left[\omega\wedge H_C A_-\wedge f(\cD,j)H_C A_+\right]_{\rm top}.$}
	\end{equation}
	The locus is parametrized by $t_i$ and the complex $U_e$. Its real dimension is $r+6d_c$. In the remaining deformation take $\chi=i\sum_e\bar g_e\rho_e d\theta_e$. This is smooth at the angular origins. Although $g_e$ depends on position, $\omega\wedge\mathcal L_V\chi=0$ since the extra terms contain $dg_e=\alpha_e\cdot dz$. Also $\iota_V\omega=0$. These facts justify the deformation used in Fig.~\ref{fig:bm2}.
	
	At an active root put $r_{ij}=x_r+iy_r$. In the normal coordinates the oriented factor is
	\begin{equation}\label{bm:orient}
		\adjustbox{max width=.92\linewidth}{$\displaystyle dr_{ij}\wedge d(i\bar g\rho\,d\theta)=-(\bar g+2\rho\partial_\rho x_r)dy_r\wedge d\rho\wedge d\theta .$}
	\end{equation}
	The same overall sign occurs for the inactive Gaussian. This gives the positive residue in \eqref{bm:active}. With several active roots the normal matrix $\partial_{\rho_j}x_{r_i}=\alpha_i\cdot\alpha_j/4$ is positive definite for independent roots. Its determinant cancels in the Gaussian change of variables. Root-difference coordinates from a spanning tree have unit transition determinant in absolute value. For rank three we use $(r_{12},r_{13})$ or $(r_{12},r_{23})$. The untouched factors are
	\begin{equation}\label{bm:prod}
		\adjustbox{max width=.92\linewidth}{$\displaystyle {\mathcal{Z}}(1+iu){\mathcal{Z}}(-1+iu)=\frac{1+u^2}{u^4(9+u^2)(4+u^2)^2}$}
	\end{equation}
	for one active edge and $\mathcal Z(4)$ for two consecutive edges. This yields \eqref{bm:pair}.
	
	To locate the degenerate contributions, consider the zeros of the exponent in the localization weight. By \eqref{bm:mslice}, $4|x|^2=\sum_e c_e\rho_e$, so at least one positive edge is needed for nonzero flow. With just two colors only the difference two is possible. With three colors two positive edges sharing a head or a tail give $\cD=16/3$. A negative edge meeting a positive one must place the third height between the endpoints. Otherwise an extreme vertex would have the wrong sign of net flow. The three heights are then $1,0,-1$, all imaginary parts coincide, and $\cD=4$. Ordering the colors by decreasing height and summing the flows in each direction, we find that
	$\rho_{13}=4+s$, $\rho_{32}=\rho_{21}=s$ solve
	\eqref{bm:mslice} for every $s\geq0$ at these heights. On the one-edge branch an additional inactive frequency can vanish at $u=0$.
	
	Insert $p_*^{2k}$ with $p_*=(\cD-4)(\cD-16/3)$ at rank three. At rank two take $p_*=1$. Write $F_*^2=\sum_e|g_e|^2\rho_e$, $R=1+|t|+|U|$, $b_*=\min(1,|p_*|)$, and let $Z_0$ be the closures of the regular zero sets. For some finite $N$ one has
	\begin{equation}\label{bm:dist}
		\adjustbox{max width=.92\linewidth}{$\displaystyle F_*\geq c(b_*/R)^N\min(1,\mathrm{dist}(\cdot,Z_0)).$}
	\end{equation}
	Indeed, on $R\leq T$, $|p_*|\geq1/T$ the ratio of $F_*$ to the truncated distance is bounded below by normal nondegeneracy and compactness. The infimum is a positive semialgebraic function of $T$, hence decreases at most as a power~\cite{BCR}. Set $T=R/b_*$. Each two-form in $d\chi$ contains an angular differential. At rank three the largest power of $\tau_{\rm loc}$ is $24$ and the regular zero sets have real codimension $48$. For $2k>52N$, \eqref{bm:dist} bounds the deformed integrand in the unit tubes by a polynomial times the original Gaussian and
	\begin{equation}\label{bm:tube}
		\adjustbox{max width=.92\linewidth}{$\displaystyle b_*\,\tau_{\rm loc}^{24}(1+\sqrt{\tau_{\rm loc}}\,\mathrm{dist}(\cdot,Z_0))^{-52}.$}
	\end{equation}
	Outside the tubes use the truncated distance. The tube volumes about planes, lines times circles and two-tori are bounded locally by a constant times the radius to power $48$, with polynomial growth at infinity. Thus small $b_*$ and large $R$ can be discarded uniformly, and the normal integral on the remainder is Gaussian. For rank two the corresponding numbers are $9$ and $18$. At rank three the factor $p_*^{2k}$ leaves only possible atoms
	at $\vartheta=4,16/3$ undetermined. The one-dimensional quotient
	above $4$ and the bound \eqref{bm:atom} exclude them, as shown
	in section~\ref{sec:pairing}. For mixed moments one first uses uniqueness in $\vartheta$ with any fixed polynomial in $j$, then positivity at fixed $\vartheta$ as described below.
	
	\subsection{Periods and their growth}\label{app:periods}
	
	Only degree zero in $H_C A_\eta$ survives the regular normal integral. Before imposing \eqref{bm:mslice}, keep $z$ fixed and contract each active $U_e$ to zero. The vector field vanishes on this path. Closure then keeps the degree-zero component constant. On the Cartan at $U=0$ closure makes it entire in $z$ after integration along $s$. Permuting colors changes the orientation of this integral by the Weyl sign. The centered exterior degree is $r-4d_c$ on the part integrated along $s$. The transport equation, with the exact term integrating to zero, gives
	\begin{equation}\label{bm:per}
		\adjustbox{max width=.92\linewidth}{$\displaystyle (H_C A_{\eta,v})_0=a^{(4d_c-r)/2}e^{a\cD/2}\Delta_z P_{\eta,v}(z).$}
	\end{equation}
	The transpose of $F$ in the top exterior pairing is $-F$. Hence the same power occurs at both ends. The factors $a^{4d_c-r}$ cancel $a^{-2p-3d_c}$ since $2p=d_c-r$. In particular the power at one end is $11/2$ for rank two and $15$ for rank three.
	
	We use the cluster decomposition of vacuum norm measures in the
	24 September 2026 version of~\cite[Corollary~6.6 and Eq.~(7.13)]{Threshold}.
	In oscillator coordinates $X'=\sqrt a\,Y=\sqrt\gamma\,X^{\rm phys}$ the mass
	parameter is one and the commutator coefficient is $h=a^{-1/2}$.
	Along a subsequence the entire norm is carried by the profile at
	the origin and the relative oscillator ground states of the separated
	clusters. To test this limit against $a\cD$ in \eqref{bm:weak} we
	need uniform integrability. Let $q_{h,1}$ be the mean squared norm of
	the sixteen real supercharges on gauge singlets. The rotation terms
	cancel in the average, giving the form of $H/\gamma$ up to a fixed
	positive factor. Summing the annular bound of~\cite[Proposition~7.1]{Threshold}
	with a smooth dyadic partition gives, for large $h$,
	\begin{equation*}
		q_{h,1}[u]\geq c\Vert |X'|u\Vert ^2-C\Vert u\Vert ^2 .
	\end{equation*}
	The radial multipliers preserve the gauge constraint and the rotation singlet sector of the vacua, where $\Delta=H/\gamma$. For a unit vacuum $\psi$ put $u=e^{\epsilon \min(|X'|^2,R^2)}\psi$, smoothing the corner if necessary. Only the commutator with the radial multiplier contributes to the supercharge norm. Its square is bounded by $C\epsilon^2\Vert |X'|u\Vert ^2$. Choose $\epsilon$ so that $C\epsilon^2<c/2$ and absorb the term $C\Vert u\Vert^2$ outside a fixed ball. The bound inside the ball is independent of $R$, so $R\to\infty$ gives uniform Gaussian integrability. Truncation now extends the limit to the quadratic insertion.
	
	On $|z|\leq a^{-1/2}$ the real growth of the twist at $U=0$ is bounded by $e^{C\sqrt{a}|s|}$. In $X'$ variables the potential coefficients grow at most as fixed powers of $a^{-1}$ and $1+|X'|$. Interior elliptic estimates on balls of radius $c a(1+|X'|)^{-2}$ thus cost only a fixed power of $a^{-1}$ times a polynomial in $|X'|$. The Gaussian bound absorbs this polynomial and the twist. The $r$ Cartan integrations cost $O(a^{-r/2})$. Equation \eqref{bm:per} implies $\sup_{|z|\leq a^{-1/2}}|\Delta_z P_{\eta,v}|\leq C a^{-M}$ for some finite $M$. By the Cauchy estimates each Taylor coefficient of degree $n$ is $O(a^{n/2-M})$, hence zero for $n>2M$. Antisymmetry gives divisibility by $\Delta_z$.
	
	At fixed $\vartheta$, the possible $j$'s form a compact set on the imaginary Cartan and at most two further points on the $(2,1)$ locus. Equation \eqref{bm:disc} separates these sets. Apply positivity to a countable dense family of polynomials in $j$ and approximate continuous test functions on each compact fiber. This yields a positive semidefinite outer product of left and right period polynomials almost everywhere on each locus.
	
	Since $\cD S_3-T_3$ has zero harmonic norm, its pairing with every polynomial state vanishes. On the open imaginary Cartan this implies $P_{\eta,T_3}=\cD P_{\eta,S_3}$, hence the identity holds polynomially. On $0<\vartheta<4$ only the two-block component occurs and $W$ has zero measure. The $S_3$ periods on the complex line $r_{12}=2$ are nonzero at the irreducible point on this line. The two mixed elements with $W$ then force its two periods to vanish identically on the line. Weyl symmetry supplies all its images, giving divisibility by $Q_3$. With our convention for $j$,
	\begin{equation}\label{bm:qpoly}
		\adjustbox{max width=.92\linewidth}{$\displaystyle Q_3=64-24\cD+\frac{9}{4}\cD^2-\cD^3/16-3j^2.$}
	\end{equation}
	For fixed near separation, a basis for the symmetric ring is $\cD^i j^b(\Delta_z^2)^n$, $b=0,1$. The degrees in the far separation are $2i+3b+4n$. At fixed degree the leading coefficients for distinct $n$ have different powers of the near separation. Thus a nonconstant quotient after division by $Q_3$ adds at least two powers on an open set. Since $Q_3$ has degree four there and the measure decays as $l^{-8}$, even one nonconstant quotient would give a norm squared at least of order $a^{-3/2}$, contrary to \eqref{bm:weak}. Normalize both constant quotients to one by the common pairing scale and the normalization of $W$. Positivity of the mixed elements with $W$ makes the two periods conjugates on the imaginary Cartan. The identity extends to the other real loci by symmetry, since $z$ and $-\bar z$ agree up to permutation.
	
	The bound on $P_{S_3}$ in Section~\ref{sec:pairing} now applies. Integrability of \eqref{bm:prod} fixes its zero at $4$. At rank two $P_{\eta,S_2}$ is a polynomial in the root difference squared. If either polynomial were nonconstant, the norm of $T_2=AS_2$ would contain the integral of $k(d)d^4$ times a polynomial growing at least quadratically. It grows at least as $a^{-3/2}$, also excluded by \eqref{bm:weak}. This gives both constant periods used in \eqref{bm:twoG}.
	
	We give the completeness argument for \eqref{bm:finitebasis}.
	On finite-charge harmonic states, \eqref{bm:hod} gives
	$[f][g]=[fg]$. Indeed one applies the identity to the entire
	closed vector $g(\cD,j)v$ before resolving its charges. The exact
	part stays exact on multiplication by $f$, and the positive-mass
	bounds of appendix~\ref{app:mixed} apply at every fixed degree.
	The rotation below \eqref{bm:DJ} gives $[f]^\dagger=[\overline f]$
	in matrix elements. This proves \eqref{bm:finitepair}.
	
	Represent $[f]v$ for a vacuum $v$ by the polynomial $fP_v$.
	By \eqref{bm:finitepair} a linear combination vanishes precisely
	when its polynomial vanishes. For the nontrivial implication it
	suffices to use the positive $(1,1,1)$ integral in \eqref{bm:pair}.
	The Jacobian of $(\cD,j)$ on the traceless Cartan is proportional
	to the Vandermonde, so the image contains an open set. A relation
	among the three rows of \eqref{bm:finitebasis} would therefore give
	\[
	Q_3 F(\cD,j)+(4-\cD)\bigl(G(\cD)+jH(\cD)\bigr)=0 .
	\]
	Since $Q_3(4,j)=-3j^2$ by \eqref{bm:qpoly}, $Q_3$ is coprime to
	$4-\cD$. It would have to divide $G+jH$, of degree at most one
	in $j$, whereas $Q_3$ has degree two. This proves independence.
	
	The three partitions in \eqref{bm:count} give the relative
	character~\cite{LM,short}
	\[
	\sum_{J\geq0}q^J\dim\mathcal H_J
	=1+\frac1{1-q}+\frac1{(1-q^2)(1-q^3)} .
	\]
	For $d\geq3$ every listed vector lies in $\mathcal H_{\leq d}$.
	A polynomial of degree $n$ in $\phi$ raises $J$ by at most $n$,
	and for $i\geq1$ one can first replace $[\cD]S_3$ by $T_3$.
	The number of vectors is $d+2+\#\{(i,k)\in\mathbb Z_{\geq0}^2:
	2i+3k\leq d\}$, which exhausts the character through charge $d$.
	
	To settle the first odd charge, combine $e^{i\pi J}$ with the
	triplet rotation reversing $z$. The triplet acts trivially on
	harmonic states, while the combined rotation sends $\phi$ to
	$-\phi$. The odd part through charge three thus has basis
	$[j]S_3,[j]T_3,[j]W$. Apply $[\cD]$ and reduce modulo
	$\mathcal H_{\leq3}$. The first vector maps to zero, the other two
	to the independent new vectors $[j\cD^2]S_3,[j\cD]W$ at $d=5$.
	The one-dimensional $\mathcal H_1$ must lie in this kernel. This
	identifies $[j]S_3$ and proves \eqref{bm:finitebasis} also for
	$d=0,1,2$.
	
	It follows from \eqref{bm:poly} and \eqref{bm:qpoly} that the
	polynomials representing all finite-charge states form the ideal
	$(4-\cD,Q_3)=(4-\cD,j^2)$ in $\mathbb C[\cD,j]$. On $(2,1)$
	each end vanishes at least as $u^2$ at the origin. Their product
	cancels the fourth-order pole in \eqref{bm:pair}. For a pure charge
	the Gram matrix is the Schur complement of the lower charges in
	the matrix of \eqref{bm:finitepair} with $h=1$. For other insertions
	one uses the same change of basis on the bra and ket.
	
	\subsection{Ordered shifts on the hemisphere}
	
	In the abelianized Coulomb-branch algebra~\cite{n25} the ordered product acts by successive shifts. The same ordering keeps track of screened terms in the SQCD examples of~\cite{n26}. For the ADHM theory we use the difference representation in~\cite{DFPY,KLP}. With the sign of the magnetic shift chosen to increase $i\Phi$ by $n$, the difference of $2^s B_{s+1}(1/2+i\Phi)/(s+1)$ across the shift yields $\sum_{h=0}^{n-1}(ix+1-n+2h)^s$. This follows from $B_{s+1}(y+1)-B_{s+1}(y)=(s+1)y^s$. Tracing over colors and subtracting the mean implements \eqref{bm:strings}.
	
	The shift and the common factor on each pair are given in
	\eqref{eq:p3shift} and \eqref{eq:p3bare}. Two successive moves in
	opposite directions contribute $R(-v)$ in the convention
	of \eqref{bm:shift}. For three unit colors let
	\begin{equation}\label{bm:ord}
		\adjustbox{max width=.92\linewidth}{$\displaystyle B=\sum_{i=1}^3\prod_{j\ne i}R(r_{ij}),\qquad C=\sum_{\sigma\in S_3}\prod_{i<j}R(r_{\sigma(i)\sigma(j)}).$}
	\end{equation}
	These correspond to $E_1E_2$ and $E_1^3$. Inverting all differences gives the same sums. With $r_{13}=r_{12}+r_{23}$ the two Newton combinations obey
	\begin{equation}\label{bm:abamp}
		\adjustbox{max width=.92\linewidth}{$\displaystyle Q_3(C-3B+3)=\frac{9}{2}(4-\cD),\qquad C-2B=\frac{\cD-12}{4}(C-3B+3).$}
	\end{equation}
	On $(2,1)$ the corresponding amplitudes follow from
	\eqref{bm:shift} and $Z_{E_1E_2}^{21}=1$. Only $E_1^3$ contributes
	on the single block. On the imaginary Cartan one divides the
	period by $Q_3$ in \eqref{bm:abamp}. On the active components
	one first takes the residues in \eqref{bm:active}.
	
	\subsection{The neutral integral and the constant per block}
	
	The neutral integral has three effects on the relative weights.
	Removing $b$ colors costs a chemical potential, the response of
	the density contributes a self-interaction for each charged color,
	and the finite extent of the neutral distribution generates the
	trap. Here we retain the finite terms in the large-$N$ reduction of~\cite{KLP}. At fixed total charge $m$ set $\ell=N_f$,
	$\lambda_\ell=N/\ell^2\to\lambda=1/(8a)$ and $\sigma_s=x_s/2$
	as in section~\ref{sec:pairing}, with $a>0$ fixed. With the functions in \eqref{bm:hn} put $U_n=-\log \mathsf h_n$, $L_n=\log F_n$ and ${\mathsf W}(x)=\sum_s L_{n_s}(x-\sigma_s)$. The zero-flux functions are $U_0=\log(2\cosh\pi x)$, $F_0=\tanh^2\pi x$. Before including the two amplitudes, hemisphere gluing~\cite{DFPY,mirror} with the sphere one-loop factors~\cite{n28} gives
	\begin{equation}\label{bm:finite}
		\adjustbox{max width=.92\linewidth}{$\displaystyle \frac{Z_{N-b}[{\mathsf W}]}{\prod_n N_n!}\prod_s\frac{d\sigma_s}{2}\mathsf h_{n_s}(\sigma_s)^\ell\prod_{s<t} F_{|n_s-n_t|}(\sigma_s-\sigma_t).$}
	\end{equation}
	The $1/2$ comes from an adjoint zero weight. The off-diagonal multiplets combine with the vector roots to produce $F$. A Cauchy determinant~\cite{gas,n29} gives the neutral gas in potential $V=\ell U_0-{\mathsf W}$,
	\begin{equation}\label{bm:gas}
		\adjustbox{max width=.92\linewidth}{$\displaystyle Z_M[{\mathsf W}]=\frac{1}{M!}\int\prod_{i=1}^M(e^{-V(y_i)}dy_i)\det\left[\frac{1}{2\cosh\pi(y_i-y_j)}\right]_{ij}.$}
	\end{equation}
	At ${\mathsf W}=0$ this is the $N_f$ model~\cite{n30,n31}. The kernel in~\cite{n32} is written in the coordinate $2\pi y$. With $p=-i\partial_x$, $C=(2\cosh(p/2))^{-1}$, chemical potential $u$ and $H=e^{(V-u)/2}$ put $D_F=H^{-1}CH^{-1}$. The determinant $\Xi_{\mathsf W}=\det(1+D_F)$ generates $e^{uM}Z_M[{\mathsf W}]$ and the occupation kernel is $K_{\mathsf W}=D_F(1+D_F)^{-1}$. Choose $u$ by $\mathrm{Tr}\,K_0=N$. For $A=u/(\pi\ell)$ the bulk density and its linear response are
	\begin{equation}\label{bm:bulk}
		\adjustbox{max width=.92\linewidth}{$\displaystyle \rho_0(x)=2u/\pi-2\ell x\coth(2\pi x),\qquad \widehat{\mathsf T f}(k)=\frac{k}{2\pi}\coth(k/4)\widehat f(k).$}
	\end{equation}
	The Fourier convention is $\widehat f(k)=\int e^{-ikx}f(x)dx$. For $n\geq1$ we have $\mathsf T L_n=-P_{n/2}$ with $P_b=b/[\pi(x^2+b^2)]$ and $L_n=P_{n/2}*L_0$. The following estimates keep the bulk approximation under control in a ratio of canonical partition functions.
	
	\paragraph{Interior occupation kernel.}
	For $A$ of order $\sqrt\ell$, the restriction to $\chi={\mathbf{1}}_{|x|\leq A-3B\log A}$ can be computed with the kernel
	\begin{equation}\label{bm:sin}
		\adjustbox{max width=.92\linewidth}{$\displaystyle K_*(x,y)=\frac{2\sin(f(x)-f(y))}{\sinh(2\pi(x-y))},\qquad f'=\pi {\mathsf T}(u-V).$}
	\end{equation}
	For any prescribed power $L$ one can choose $B$ large enough to obtain $\Vert \chi(K_{\mathsf W}-K_*)\chi\Vert _1=O(A^{-L})$ with the regulated functions below. In particular, on the support of $\chi$ the diagonal agrees with $\rho_0+{\mathsf T}{\mathsf W}$ in $L^1$ up to $O(A^{-L})$ and the regulator error. We give the argument since a constant depending on the number of charged colors survives the limit.
	
	Replace $2\cosh\pi x$ in $U_0$ by $2\cosh\pi x+\epsilon$ and $P_{n/2}$ in the sources by $P_{n/2+\epsilon}$, $\epsilon=\ell^{-10}$. The real-axis change through two derivatives is $O(\ell\epsilon)$ in $V$ and the canonical log error is $O(N\ell\epsilon)$. Now the potential is analytic across the closed strip $|\mathrm{Im}\,x|\leq1/2$. For $h=\log H$ Fourier transformation of two derivatives gives
	\begin{equation}\label{bm:phase}
		\adjustbox{max width=.92\linewidth}{$\displaystyle i[f(x)-f(x-i/2)]=h(x)+h(x-i/2).$}
	\end{equation}
	For $k\ne0$ we have $\widehat f(k)=i\coth(k/4)\widehat h(k)$,
	so that $i(1-e^{k/2})\widehat f(k)=(1+e^{k/2})\widehat h(k)$.
	The asymptote $f'=-4h+o(1)$ fixes the affine ambiguity. Set
	\[
	U=e^{if},\qquad A_\pm=(1+e^{\pm p/2})^{-1},\qquad
	K_\pm=U^{\pm1}A_\pm U^{\mp1}.
	\]
	Fourier inversion cancels the contact terms in $K_*=K_++K_--1$
	and gives \eqref{bm:sin}. To shift within the strip, use the cutoff
	\[
	\begin{gathered}
		t(x)=\exp\!\left[-\frac{\cosh(\kappa x)}
		{\cosh(\kappa(A-B\log A))}\right],
		\qquad 0<\kappa<\pi,\\
		t_\pm=t(x\mp i/2),\qquad
		B_\pm=e^{V(x)+V(x\mp i/2)-2u}.
	\end{gathered}
	\]
	Shifting the two Fourier multipliers using \eqref{bm:phase} gives
	\begin{equation}\label{bm:inv}
		\adjustbox{max width=.92\linewidth}{$\displaystyle tK_*-K_{\mathsf W}t=K_{\mathsf W}\sum_{\pm}[(t_\pm-t)(1-K_\pm)-t_\pm B_\pm K_\mp].$}
	\end{equation}
	For the shift to $x-i/2$ write
	$K_*=U A_+ U^{-1}-U^{-1} A_+ U$.
	Start on the dense span of Hermite functions. The bound
	$e^{dk}/(1+e^{k/2})\leq1$ for $0\leq d\leq1/2$ gives the
	$L^2$ strip bounds for $A_+$. The double exponential decay of $t$
	controls $HU^{\pm1}$ throughout the strip. Thus $HtK_*$ has
	square-integrable boundary values and $U(x)/U(x-i/2)=H(x)H(x-i/2)$ gives
	\[
	H e^{p/2}H\,t K_*=t_+(1-K_+)-t_+B_+K_- .
	\]
	For the opposite shift use $K_*=U^{-1} A_- U-U A_- U^{-1}$.
	Both right hand sides are bounded operators. Their sum $R$ satisfies
	$D_F R=tK_*$ on the dense domain, hence everywhere by continuity.
	Thus $tK_*$ takes values in $\mathrm{Ran}\,D_F$ and
	$D_F^{-1}tK_*=R$ by closedness of the inverse.
	Using $K_{\mathsf W}^{-1}=1+D_F^{-1}$ on this range yields \eqref{bm:inv}.
	
	\paragraph{Trace estimates and the edge.}
	Here are the trace estimates needed in \eqref{bm:inv}. Write $g_{y,p}(x)=(2\ell/\pi)^{1/4}e^{-\ell(x-y)^2+ipx}$ and $G_\ell=|g_{0,0}|^2$. By Parseval the integral of $\langle g_{y,p},K_{\mathsf W} g_{y,p}\rangle$ over $dy\,dp/(2\pi)$ with $y\in I$ gives $\mathrm{Tr}[(G_\ell*{\mathbf{1}}_I)K_{\mathsf W}]$. Shift the Fourier transform of $H^{-1}g$ by $i/4$ or $-i/4$ according to the sign of $k-p$. Gaussian completion bounds its squared modulus by $C_0\exp[u-V(y)+C_1\ell-|k-p|/2]$. Using $K_{\mathsf W}\leq D_F$ outside $|p|\leq4(u-V(y))_++C_2\ell$ and $K_{\mathsf W}\leq1$ inside gives
	\begin{equation}\label{bm:local}
		\adjustbox{max width=.92\linewidth}{$\displaystyle \mathrm{Tr}({\mathbf{1}}_I K_{\mathsf W})\leq C_3\int_{I^+}[(u-V(y))_++\ell]\,dy .$}
	\end{equation}
	Here $I^+$ extends $I$ by one at both ends. The diagonal of $D_F$ bounds the trace outside $[-A,A]$ by $O(\ell^{-1})$. Thus the total trace is $O(\ell A^2)$. In the inner strip of width $O(\log A)$ at either endpoint \eqref{bm:local} gives $O(\ell\log^2 A)$, which suffices.
	
	To bound the right side of \eqref{bm:inv}, use $\log|B_\pm|\leq2\pi\ell(|x|-A)+C\ell+C\log\ell$. Inside $|x|\leq A-(B/2)\log A$ the exponent is large and negative. Outside, $t_\pm B_\pm$ decays faster than every power of $A$ for $\kappa B/2>4$. On $|x|\leq A-2B\log A$ the difference $t_\pm-t$ is $O(A^{-\kappa B})$. Beyond this region the separated kernel of $(1-K_\pm)\chi$ costs $O(A^{-2\pi B})$ by the hyperbolic sine kernel. The trace norm after left multiplication by $K_{\mathsf W}$ is
	$O(\ell A^2(A^{-\kappa B}+A^{-2\pi B}))$, including the commutator
	$\chi[t,K_{\mathsf W}]\chi$ bounded by $2\Vert(1-t)\chi\Vert
	\mathrm{Tr}\,K_{\mathsf W}$. Since $t$ tends uniformly to one on the
	support of $\chi$, $\min(\kappa,2\pi)B>L+4$ suffices for the
	interior error. The bulk integral gives $N=2\ell A^2+O(\ell\log^2 A)$,
	so $2A^2/\ell=\lambda_\ell+O(\ell^{-1}\log^2 A)$.
	Monotonicity of the trace in $u$ brackets the solution at this scale.
	
	\paragraph{Quadratic response.}
	For two sources of the same total charge the difference of the tails starts at $O((1+\sum_s|\sigma_s|)A^{-3})$ at the edges. This follows from $L_n(x)=-n/(4x^2)+O(x^{-4})$. To track the overall normalization as well, interpolate from $0$ to ${\mathsf W}$. Along this path
	\[
	\partial_s\log\Xi_{s{\mathsf W}}
	=\mathrm{Tr}({\mathsf W} K_{s{\mathsf W}}).
	\] The part linear in ${\mathsf W}$ is evaluated in the unperturbed sea. In the interior the change of the diagonal is $s{\mathsf T}{\mathsf W}$. On the edges the change is controlled by the variance of the linear statistic $Y_E$ for $E=(1-\chi){\mathsf W}$,
	\begin{equation}\label{bm:var}
		\adjustbox{max width=.92\linewidth}{$\displaystyle \mathrm{Var}_s(Y_E)\leq\mathrm{Tr}(E^2 K_{s{\mathsf W}})=O(A^{-4}\ell\log^2 A)+O(\ell^{-1})=o(1)$}
	\end{equation}
	uniformly for $\sum_s|\sigma_s|\leq C\log A$. Indeed the covariance with $Y_{\mathsf W}$, integrated in $s$, is bounded by $\delta\sqrt V$, where $\delta^2$ bounds this variance and $V=\int_0^1\mathrm{Var}_s(Y_{\mathsf W})ds$. The interior estimate gives $V\leq C+\delta\sqrt V$, so $V=O(1)$. It follows that
	\begin{equation}\label{bm:logxi}
		\adjustbox{max width=.92\linewidth}{$\displaystyle \log(\Xi_{\mathsf W}/\Xi_0)=\mathrm{Tr}({\mathsf W}K_0)+\frac{1}{2}\langle {\mathsf W},{\mathsf T}{\mathsf W}\rangle+o(1),$}
	\end{equation}
	\begin{equation}\label{bm:diag}
		\adjustbox{max width=.92\linewidth}{$\displaystyle \langle {\mathsf W},{\mathsf T}{\mathsf W}\rangle=-\sum_{s,t} L_{n_s+n_t}(\sigma_s-\sigma_t).$}
	\end{equation}
	The second equality uses the Poisson convolution law, including $s=t$. The difference $\mathrm{Tr}({\mathsf W}K_0)-\int_{-A}^A\rho_0 {\mathsf W}$ is $m$ times its value on $L_1$, up to $o(1)$, since ${\mathsf W}-mL_1$ has the improved edge decay.
	
	\paragraph{Canonical normalization.}
	Let $v_s^2=\mathrm{Tr}\,K_{s{\mathsf W}}(1-K_{s{\mathsf W}})$ be
	the particle number variance and write $v=v_0$.
	Increasing $u$ by one adds $2A/\pi+o(1)$ particles in
	$[-A/2,A/2]$ to the unperturbed gas. Each occupation increases
	and the logarithmic derivative of its variance has modulus at
	most one. Hence $v^2\geq cA$.
	
	For $0\leq s\leq1$ write $D_s=D_F|_{\mathsf W\mapsto s\mathsf W}$
	and $M_s=e^{s\mathsf W/2}$. The nonzero spectrum of $D_s=M_sD_0M_s$
	is that of $D_0^{1/2}M_s^2D_0^{1/2}$. The Poisson representation
	bounds $\mathsf W\leq0$ uniformly from below at fixed $m$. Thus
	\[
	e^{-\Vert\mathsf W\Vert_\infty}D_0
	\leq D_0^{1/2}M_s^2D_0^{1/2}\leq D_0,\qquad
	v_s^2\leq e^{\Vert\mathsf W\Vert_\infty}v^2 .
	\]
	Indeed, each ordered eigenvalue $x$ of $D_0$ becomes $rx$ with
	$e^{-\Vert\mathsf W\Vert_\infty}\leq r\leq1$, and
	$rx/(1+rx)^2\leq r^{-1}x/(1+x)^2$. Over a shift $u\mapsto u+t/v$ with fixed $t$,
	the variances remain $O(v^2)$. With the cutoff fixed, the edge
	contribution to $\partial_u\log(\Xi_{\mathsf W}/\Xi_0)$ is the
	integral over $s$ of the covariance of $Y_E$ with the particle
	number. Its magnitude is at most $\delta\sup_s v_s=o(v)$ by
	\eqref{bm:var}. In the interior the change in the log ratio is
	$O_t(\Vert\mathsf W\Vert_1/v)+o(1)$ by \eqref{bm:sin}. Thus the
	whole log ratio changes by $o(1)$.
	
	The grand canonical particle number is a sum of independent Bernoulli variables with the occupation eigenvalues as parameters~\cite{n33}. Its centered log moment generating function at $t/v$ is $t^2/2+O_t(1/v)$ in the reference gas. The same limit holds with source and the same center. Bounds at $\pm 2t$ give convergence of the first two scaled moments. For the local central limit estimate~\cite{n34} we use Fourier inversion. The characteristic function bound $\exp[-2v_s^2\sin^2(\theta/2)]$ at $s=1,0$ gives probability $(1+o(1))/(\sqrt{2\pi}v)$ at $N-b$ with source and at $N$ without it. Consequently the log canonical ratio is \eqref{bm:logxi} plus $bu+o(1)$.
	
	\paragraph{One-body potential.}
	Put $V_n^A(z)=\ell U_n(z)-\int_{-A}^A\rho_0(x)L_n(x-z)dx$. For $|z|\leq C\log A$, the one-body potential of~\cite{KLP} has the uniform expansion
	\begin{equation}\label{bm:one}
		\adjustbox{max width=.92\linewidth}{$\displaystyle u-V_n^A(z)=n[u-V_1^A(0)]+\frac{n(n^2-1)}{12\lambda_\ell}-\frac{nz^2}{\lambda_\ell}+o(1).$}
	\end{equation}
	The constant at the origin can also be isolated by a subtraction.
	Put $R_n=L_n-nL_1$. Its integral is $(n-1)\pi/2$ and Stirling's
	expansion gives $R_n(y)=n(n^2-1)/(16y^4)+O_n(y^{-6})$.
	The full-line identity $\ell(U_n-nU_1)''=\rho_0*R_n''$ follows
	by Fourier transformation. Evenness makes the difference of the two undifferentiated
	functions constant. As $z\to+\infty$,
	$\ell(U_n-nU_1)(z)=(1-n)\pi\ell z+o(1)$, whereas
	$(\rho_0*R_n)(z)=(n-1)(u-\pi\ell z)+o(1)$.
	Consequently
	\begin{align*}
		V_n^A(0)-n V_1^A(0)+(n-1)u
		&=2\int_A^\infty\rho_0(y)R_n(y)\,dy\\
		&=-\frac{n(n^2-1)\ell}{24 A^2}+O_n(\ell A^{-4}).
	\end{align*}
	The coefficient uses $\int_A^\infty(A-y)y^{-4}dy=-1/(6A^2)$. For the displacement $D_n(z)=V_n^A(z)-V_n^A(0)$ differentiate twice and use $\ell U_n''=\rho_0*L_n''$ on the full line. Evenness fixes the integration constants, giving
	\begin{equation}\label{bm:out}
		\adjustbox{max width=.92\linewidth}{$\displaystyle D_n(z)=\int_A^\infty \rho_0(y)[L_n(y-z)+L_n(y+z)-2L_n(y)]dy .$}
	\end{equation}
	In $|z|\leq(1-\delta)A$, inserting the tail of $L_n$ gives $-(n\ell/2)\log(1-z^2/A^2)+O_\delta(\ell z^2/A^4)$. On $|z|\leq C\log A$ this gives
	$D_n(z)=nz^2/\lambda_\ell+O((\log A)^4/\ell)$.
	On the full interior it gives a Gaussian bound. In this region differences between equal-charge sources have edge errors $O_\delta((1+\sum|\sigma_s|)\log^2 A/A)$. Outside $\sum|\sigma_s|\leq C\log A$ the crude canonical probability ratio costs at most $O(\sqrt N)$, absorbed in the Gaussian. For $z\geq0$, integration by parts in \eqref{bm:out} gives $D_n'(z)\geq0$ since $L_n(y-z)-L_n(y+z)\leq0$ and $\rho_0(A),\rho_0'(y)\leq0$ there.
	
	\paragraph{Control outside the bulk.}
	For the remaining region a uniform one-sided estimate suffices,
	\begin{equation}\label{bm:outbound}
		\adjustbox{max width=.92\linewidth}{$\displaystyle \log(\Xi_{\mathsf W}/\Xi_0)\leq\int_{-A}^A \rho_0 {\mathsf W}\,dx+C_0\ell .$}
	\end{equation}
	To see this write $w=-{\mathsf W}\geq0$ and use the coherent states above in the trace of $\sqrt w K_{s{\mathsf W}}\sqrt w$. Since $-L_n=P_{n/2}*(-L_0)$, $w$ has positive real part and is bounded on $|\mathrm{Im}\,x|\leq1/4$ for a nonempty source. For $\eta=\sqrt w g_{y,p}$ the quadratic form of $D_F^{-1}$ is bounded by $\Vert C^{-1/2}H\eta\Vert ^2$, by the variational formula for the inverse. Shifting by $\pm i/4$ gives the upper bound $C\exp[\ell U_0(y)-u+C_1\ell+|p|/2]$. In $|p|/2\leq u-\ell U_0(y)-C_2\ell$, $C_2>C_1+1$, use $K_{s{\mathsf W}}\geq1-D_F^{-1}$ as forms, and outside use positivity. The leading density is the Gaussian smoothing of $2(u-\ell U_0-C_2\ell)_+/\pi$, within $O(\ell)$ uniformly of the truncated $\rho_0$. Integrate over $s$ to get \eqref{bm:outbound}.
	
	Choose $\delta$ small enough that $D_n((1-\delta)A)$ exceeds the constant cost in this bound. For $|z|>2A$, Stirling asymptotics give $D_n(z)\geq c\ell |z|$. This controls all polynomial moments and bounded screened amplitudes. Removing the regulator now incurs a uniform $o(1)$.
	
	These bounds justify taking the pointwise limit $\lambda_\ell\to\lambda$ under the integral. The common linear term and the
	diagonal factor are
	\[
	\beta=u-V_1^A(0)+\mathrm{Tr}(L_1 K_0)-\int_{-A}^A\rho_0 L_1,\qquad
	F_{2n}(0)=\frac{n^2\Gamma(n+1/2)^4}{\Gamma(n+1)^4}.
	\]
	With these values \eqref{bm:one} gives \eqref{bm:blockcancel}
	and \eqref{bm:diag} gives \eqref{bm:const}. The pair ratio $F_{|n_s-n_t|}/F_{n_s+n_t}$ telescopes to \eqref{bm:kernel} after $x=2\sigma$. Finally the Gaussian integral over $Q_{\rm cm}$ gives $\sqrt{\pi/(2ma)}$ with the delta function convention in \eqref{bm:measure}. Restoring this factor is essential when normalizing external legs of unequal charge.
	
	\subsection{Evaluation of the low-rank integrals}
	
	For $b>0$ introduce $J_b$ by representing $(d^2+b^2)^{-1}$ as a Laplace integral and carrying out the Gaussian in $d$~\cite{TemmeErfc}. A second pole follows by differentiation,
	\begin{equation}\label{bm:J}
		\adjustbox{max width=.92\linewidth}{$\displaystyle J_b(a)=\int_{\mathbb R}\frac{e^{-ad^2}}{d^2+b^2}dd=\frac{\pi}{b}e^{ab^2}\mathrm{erfc}(b\sqrt{a}),\qquad H_1=-\partial_{b^2}J_b|_{b=1}=(1/2-a)J_1+\sqrt{\pi a}.$}
	\end{equation}
	Partial fractions give all the functions used in Fig.~\ref{fig:bm3},
	\begin{equation}\label{bm:Ij}
		\adjustbox{max width=.92\linewidth}{$\displaystyle I_0=\sqrt{\pi/a}+2J_1-3H_1,\qquad I_1=J_1-H_1,\qquad I_2=\frac{4}{9}(J_1-J_2)-\frac{1}{3}H_1.$}
	\end{equation}
	The rank-two entries of table~\ref{tab:lowrank} and the
	weak-trap overlap follow from
	\[
	I_2'(0)=4I_2(0)-I_1(0)=-5\pi/18,\qquad
	I_1(0)-I_1(a)=2\sqrt{\pi a}+O(a).
	\]
	
	For the middle continuum in \eqref{bm:h21}, put $z=4a/3$. Then
	\[
	h_{3;(21)}(a)=\frac{8e^{4a}}{\pi^2}
	\left[\frac{8}{25}\bigl(J_2(z)-J_3(z)\bigr)
	+\frac{3}{5}\left.\partial_{b^2}J_b(z)\right|_{b=2}\right].
	\]
	For the fully split continuum define
	$M_n=\pi^{-2}\int_{\mathbb R^2}\cD^n k_3\,dx\,dy$.
	
	One explicit residue prescription is to apply $\mathcal R_y$ to $F=\cD^n k_3$, where
	\begin{equation}\label{bm:res}
		\adjustbox{max width=.92\linewidth}{$\displaystyle \mathcal R_y F=\sum_{b\in\{0,x\}}\left[\partial_y((y-b-i)^2F)|_{y=b+i}+((y-b-2i)F)|_{y=b+2i}\right].$}
	\end{equation}
	The sum is regular at $x=0$. The remaining upper poles are among $i,2i,3i,4i$. Thus $M_n=-4\sum_{s=1}^4\mathrm{Res}_{x=is}\mathcal R_y F$. This gives
	\begin{equation}\label{bm:Mn}
		\adjustbox{max width=.92\linewidth}{$\displaystyle (M_0,M_1,M_2,M_3)=\left(\frac{73}{1166400},-\frac{83}{291600},\frac{193}{72900},-\frac{1403}{18225}\right).$}
	\end{equation}
	For $n=0,1$ the moments give
	\[
	\pi h_{3;(111)}^{(n)}(0^+)
	=\frac{27}{8}\bigl(16M_n-8M_{n+1}+M_{n+2}\bigr).
	\]
	The mixed column in table~\ref{tab:lowrank} follows from
	\eqref{bm:twoid} and \eqref{bm:threeid}.
	
	For the second derivative use the region $|x|\leq\min(|y|,|y-x|)$. Here $|y-x|\geq |y|/2$ and $\cD\leq-2y^2/3$. Since $k(y)=O((1+y^2)^{-2})$, the integrand after multiplying by $\sqrt{a}$ and setting $y=v/\sqrt{a}$ is bounded by $Ck(x)e^{-2v^2/3}$. For almost every fixed $x,v$ the indicator tends to one. The three regions contribute a total coefficient
	\begin{equation}\label{bm:coef}
		\adjustbox{max width=.92\linewidth}{$\displaystyle 3\frac{27}{8\pi^3}\frac{256}{81}\frac{\pi}{18}=\frac{16}{9\pi^2}.$}
	\end{equation}
	The two-block integral is bounded after the same rescaling by a constant times $e^{-4v^2/3}$. This proves the two limits used in \eqref{bm:tailres}. The integration constants for $(\log h_3)''=h_3''/h_3-d_3^2$ are fixed by Table~\ref{tab:lowrank}.
	
	\section{Flux sums and the two-cluster limit}\label{app:p3}
	
	\subsection{Shift coefficients and ordered contours}\label{app:p3contour}
	
	We give the details of the deformation in \eqref{eq:p3contour}.
	Write $v_i=ix_i$ on the original contour, put $y_i=v_i-n_i$ and let
	$\tau_i$ translate $y_i$ by two. With the convention that the left
	factor acts first on the coordinates, the elementary difference
	operators are~\cite{KN,OY}
	\begin{equation}
		E_k=\sum_{|I|=k}\prod_{i\in I,\,j\notin I}F(y_i-y_j)
		\prod_{i\in I}\tau_i,\qquad F(u)=\frac{u+1}{u}.
		\label{eq:p3shift}
	\end{equation}
	Take the coefficient of $\prod_i\tau_i^{n_i}$ in a word $U$.
	For each pair with $r=n_i\geq s=n_j$ divide by
	\begin{equation}
		B_{rs}(u)=\prod_{j'=0}^{r-s-1}F(u-r+s+2j'),\qquad u=v_i-v_j,
		\qquad B_{sr}(u)=B_{rs}(-u).
		\label{eq:p3bare}
	\end{equation}
	The resulting coefficient is $Z_U^\nu$. A color with no net motion
	cancels in this prescription. On a given pair delete the simultaneous
	steps, then erase adjacent reversals. The unpaired steps give
	\eqref{eq:p3bare}, and each erased pair gives $z$ at its lower
	endpoint. In particular the number of reversals is $s-c_{ij}$.
	Reversing the path and changing all $v_i$ to $-v_i$ multiplies the
	weight of a forward step by $F(-y-2)/F(y)=y/(y+2)$. This telescopes
	to the ratio for $B$. The same argument for backward steps proves
	the reversal used in \eqref{eq:p3contour}.
	
	For clarity, commutativity of the positive steps can also be checked
	within \eqref{eq:p3shift}. In two successive steps the only
	order-dependent sum is over the $n$ colors used exactly once. If $k$
	are used first it is
	\begin{equation}
		S_{n,k}(y)=\sum_{|I|=k}\prod_{i\in I,\,j\notin I}z(y_i-y_j).
	\end{equation}
	The residues at coincident coordinates cancel in pairs. At
	$y_i-y_j=-2$ the residue is a common factor times
	$S_{n-2,k-1}$, since $z(-2-y)=z(y)$. Induction removes the poles
	of $S_{n,k}-S_{n,n-k}$. The difference tends to zero when all
	separations grow along a generic ray, hence is identically zero.
	
	We first locate possible poles of a full word. Each $E_k$ preserves
	symmetric polynomials. On a coincidence plane the two choices that
	move just one of the coincident coordinates have opposite residues.
	For an endpoint $\mathbf n$ of total degree $m$ let $A_{\mathbf n}$
	be the coefficient before division by the bare factors and put
	$R_{\mathbf n}=\sum_i(y_i+2n_i)^2$. Applying the word to successive
	powers of $\sum_i y_i^2$ and taking the polynomial combination
	which vanishes at the other endpoints shows that
	\begin{equation}
		A_{\mathbf n}\prod_{\mathbf n'\ne\mathbf n}
		(R_{\mathbf n}-R_{\mathbf n'})
		\quad\text{is a polynomial in the initial coordinates}.
		\label{eq:p3interp}
	\end{equation}
	At a generic point of a pair hyperplane only
	$\mathbf n'=\mathbf n+j(\mathbf e_i-\mathbf e_j)$ can collide.
	Here $-r\leq j\leq s$, $j\ne0$, and
	$R_{\mathbf n'}-R_{\mathbf n}=4j(u+r-s+2j)$. Consequently each pole
	is simple. The poles of $B_{rs}$ remove the interior candidates.
	The representation by reversals excludes the other parity, including
	the zeros of $B_{rs}$. Thus
	\begin{equation}
		\mathrm{poles}_u Z_U^\nu\ \subset\,
		\{\pm(r-s+2),\ \pm(r-s+4),\ldots,\ \pm(r+s)\}.
		\label{eq:p3poles}
	\end{equation}
	This argument applies to meromorphic coefficients, so regularity at
	generic points of the possible divisors suffices also at their
	intersections.
	
	Put $\kappa_{rs}(u)=K_{rs}(-iu)$. On a pair the history in which the
	first color completes all of its moves before the second has factor
	$A_+(u)$. The reverse has factor $A_-(u)$, with
	\begin{equation}
		A_+(u)=\prod_{j=0}^{s-1}z(u+r-s+2j),\qquad
		A_-(u)=A_+(-u),\qquad
		\kappa_{rs}(u)=\frac1{A_+(u)A_-(u)} .
		\label{eq:p3extreme}
	\end{equation}
	At $u=r+s$ the instantaneous difference after $i',j'$ steps on
	the two colors is $2(s+i'-j')$. A pole requires the second color
	to finish before the first starts. For these histories the two
	colors can be concatenated. From $c_1=1/\pi$ and
	$c_{n+1}/c_n=z(2n)^{-1}$,
	\begin{equation}
		A_+(r+s)=\frac{c_r}{c_{r+s}},\qquad
		\mathop{\rm Res}_{u=r+s} A_-(u)=\frac{c_1}{2c_s}.
		\label{eq:p3pairres}
	\end{equation}
	In the product of two amplitudes $\kappa_{rs}$ has a simple zero
	there, so both histories have to admit this concatenation. Multiplying
	by $c_r c_s$ gives $c_{r+s}/(2\pi)$.
	
	To keep the remaining colors, set $n=r+s$ and
	$w=(rv_i+sv_j)/n$. At the pole $v_i=w+s$, $v_j=w-r$.
	For another block of length $t$ set $x=w-v_k$. In comparing the
	separate and merged histories there is one inactive coordinate at
	$w+s-r$. Its contribution, including the bare factors, is
	\begin{equation}
		B^{\rm sp}_t(x)=
		\frac{B_{n,t}(x)}{B_{r,t}(x+s)B_{s,t}(x-r)}
		\prod_{h=0}^{t-1} F(-x-s+r-t+2h).
		\label{eq:p3spectator}
	\end{equation}
	This expression is independent of the interleaving with the
	spectator. Place all the spectator steps first and then last.
	Multiplication of the two ratios and use of \eqref{eq:p3extreme}
	give
	\begin{equation}
		\kappa_{r,t}(x+s)\kappa_{s,t}(x-r)
		[B^{\rm sp}_t(x)]^2=\kappa_{n,t}(x).
	\end{equation}
	Also $rv_i^2+sv_j^2=nw^2+rsn$ and
	$C_{(n)}-C_{(r)}-C_{(s)}=2rsn$. The Gaussian therefore becomes
	the merged Gaussian. For the labelled density $W$, including both
	amplitudes and omitting differentials and stabilizers, we obtain
	\begin{equation}
		\mathop{\rm Res}_{u=r+s}W_{\ldots,r,s,\ldots}
		=\frac{1}{2\pi}W_{\ldots,r+s,\ldots}.
		\label{eq:p3res}
	\end{equation}
	For a simultaneous step the same proof applies. A history contributing
	to the pole chooses at most one member of the fusing pair in that
	step, so the step size is preserved in the merged word.
	
	We describe the contour motion explicitly. Start with the rightmost
	group and add the other groups successively from the left. Keep the
	centers of processed blocks of length $p$ on lines with real parts
	$\sigma_p=-p\epsilon$, $0<\epsilon<1/(10m)$. Temporarily distinguish
	lines in the same group by shifts smaller than $\epsilon/10$.
	Translate the incoming lines of a group together, retaining these
	offsets. At each residue hold the fused center fixed and continue
	the common translation of the remaining lines. Thus at a fusion
	the other incoming singletons are already within $\epsilon/5$
	in real part of the singleton being absorbed.
	For a new singleton and an unselected block put
	$x=v_{\rm new}-v_{\rm old}$. The ordered factor from the ket and
	the measure is
	\begin{equation}
		\kappa_{1p}(x)z(x+p-1)=1-\frac{1}{(x-p)^2}.
	\end{equation}
	The motion to the imaginary axis crosses just $x=-p-1$ from the
	bra. In this coordinate \eqref{eq:p3res} has a minus sign. With
	$dv_{\rm new}/i$ the contour change adds the merged density with
	coefficient one, and $d(v_{\rm old}-1)=dv_{\rm old}$.
	
	A remaining singleton in the same group moves simultaneously with
	the first step of a newly formed block $r=p+1$. Their ket factor is
	one. The fused center is $v_{\rm old}-1$, so the initial real
	separation from it is $1-r$ up to the small offsets just described.
	By \eqref{eq:p3poles} the only possible poles of
	$\kappa_{1r}Z_V$ are at $\pm r$, outside the interval from $1-r$
	to $1-\sigma_p$ even with these offsets. For the subsequent displacement of merged centers
	it is useful to fix the first choice $\mu_i\in\{0,1\}$ in the ket.
	Its stripped coefficient equals
	\begin{equation}
		Z_{\rm rest}^{\mathbf n-\boldsymbol\mu}(v+\boldsymbol\mu)
		\prod_{\substack{\mu_i=1,\,\mu_j=0\\ n_i\leq n_j}}
		z(v_i-v_j+n_j-n_i).
		\label{eq:p3marked}
	\end{equation}
	This follows by cancelling the net steps in \eqref{eq:p3bare}.
	For equal lengths the zero of $\kappa$ at coincidence cancels the
	marked poles. For unequal lengths the nearest possible pole of the
	marked product with the measure lies outside
	$|\mathrm{Re}\,x|<1$. A new center relative to an unselected block
	of length $t$ starts at $-1+(t-p)\epsilon$. For $t>p$ it is already
	inside this strip. For $t\leq p$, $r>t$ and
	\eqref{eq:p3marked} and \eqref{eq:p3poles} give regularity also at
	$-1$. We can translate the new centers together by one, restore the
	offsets $\sigma_r$ and finally bring all the centers to the imaginary
	axis. The Gaussian controls the horizontal ends at each finite
	translation.
	
	If $s$ singletons survive and $M_p,U_p$ old blocks of length $p$
	are respectively selected and left untouched, the distinct choices
	and their assignments change the initial factorials into
	\begin{equation}
		\frac1{s!\prod_p M_p!U_p!}
		=\prod_{r\geq1}
		\frac{\binom{U_r+M_{r-1}}{M_{r-1}}}{(U_r+M_{r-1})!},
		\qquad M_0=s .
	\end{equation}
	These are the choices of the first step on the new blocks divided
	by their stabilizers. This completes the induction giving
	\eqref{eq:p3contour}.
	
	\subsection{The connected integral and its normalization}
	\label{app:p3norm}
	
	On the unit-flux lines a graph with directed edges in the bra has
	weight $(-1)^{m-1}m P'(0)$, apart from the edge functions. Here
	$P(L)$ counts the colorings by $L$ ordered layers with strict increase
	along each edge. If $a_b$ counts the surjective colorings with $b$
	layers, then $P(L)=\sum_b a_b\binom Lb$. This polynomial factors over
	components. For a selected edge within one ket group the double zero
	of $\kappa$ at the origin cancels the apparent pole of the edge.
	Between different groups the real offsets are separated by more than
	$4m$. Writing $v_i=\eta_{\alpha(i)}+iy_i$, the selected edge times
	its ket and measure factors is bounded by
	\begin{equation}
		\frac{{\rm const.}_m}{1+(y_i-y_j)^2}.
		\label{eq:p3linebound}
	\end{equation}
	All other factors are bounded. The bound is uniform as the line
	separations increase. The differences along a spanning tree give
	coordinates with unit Jacobian after one vertex is fixed.
	Integrating the common translation removes $Z_m^{\rm cm}$ and leaves
	$\exp[2a\sum_i(v_i-\bar v)^2]$, where here
	$\bar v=m^{-1}\sum_i v_i$ denotes the mean. At fixed offsets this
	factor is bounded uniformly for $0<a\leq1$. This proves the two
	successive applications of dominated convergence leading to
	\eqref{eq:p3vanish} for $h>1$.
	
	For $h=1$, expand $\kappa=1+f$ on pairs in the same bra layer and
	$\kappa z=1+g$ between different layers, so
	$f(u)=\kappa(u)-1$ and $g(u)=-1/(u-1)^2$. Equality of layer numbers
	on $f$ edges preserves the factorization of the coloring polynomial.
	For a connected graph with more than one occupied layer, fix a vertex
	outside the first layer and translate all the vertices in the first
	layer together. At least one $g$ edge leaves the layer. The resulting
	integrand has all poles on the right and decays at least quadratically. Closing on the left gives zero.
	The integral left for one layer is $(-1)^{m-1}m B_m$, with
	\begin{equation}
		B_m=\frac{1}{m!\pi^m}\int_{y_m=0}\prod_{i<m}dy_i
		\sum_{G\ {\rm connected}}\ \prod_{ij\in G} f(i(y_i-y_j)).
		\label{eq:p3conn}
	\end{equation}
	We include the one-vertex graph at $m=1$.
	
	To compute $B_m$, put $t=e^{-\epsilon}$, $\epsilon>0$, and define
	\begin{align}
		J_t(z)&=\frac{(1-z)(1-t^2z)}{(1-tz)^2},\qquad
		K_\epsilon(z)=J_t(z)J_t(1/z),\notag\\
		\Xi(v)&=\sum_{n\geq0}\frac{v^n}{n!}\,
		{\rm CT}\prod_{i<j}K_\epsilon(z_i/z_j).
		\label{eq:p3circle}
	\end{align}
	This circle integral is the unflavored Higgs index of
	\cite{HNO} with a rescaled fugacity.
	The diagonal factor changes their fugacity to $u=v(1-t)/(1+t)$.
	We recall the evaluation to keep this factor through the connected
	line limit. The constant term integrates each $z_i=e^{i\theta_i}$ with
	$d\theta_i/(2\pi)$. Expanding in $K_\epsilon-1$ and taking the
	logarithm selects the connected graphs~\cite{UeltschiCluster}. For $|\theta|\leq\pi$,
	\begin{equation}
		|K_\epsilon(e^{i\theta})-1|\leq
		\frac{{\rm const.}}{1+(\theta/\epsilon)^2},\qquad
		K_\epsilon(e^{i\epsilon y})\longrightarrow\kappa(iy).
	\end{equation}
	The bound follows from $J_t(z)=1-(1-t)^2z/(1-tz)^2$.
	Fix one vertex and use the principal angle differences along a tree
	divided by $\epsilon$. The remaining edges stay bounded. The
	integral of the common angle is one, so
	\begin{equation}
		\lim_{\epsilon\downarrow0}
		\left(\frac{2\pi}{\epsilon}\right)^{m-1}
		[v^m]\log\Xi(v)=\pi^m B_m .
		\label{eq:p3line}
	\end{equation}
	
	Write $\Delta_t=\prod_{i\ne j}(1-z_i/z_j)/(1-tz_i/z_j)$ and
	$(u;t)_n=\prod_{i=0}^{n-1}(1-ut^i)$. A rearrangement gives
	\begin{equation}
		\prod_{i<j}K_\epsilon(z_i/z_j)=
		\frac{\Delta_t}{(1+t)^n}
		\prod_{i,j=1}^n\frac{1-t^2z_i/z_j}{1-tz_i/z_j}.
	\end{equation}
	By the Hall--Littlewood Cauchy identity the product is
	$\sum_{\ell(\lambda)\leq n}t^{|\lambda|}
	P_\lambda(z;t)Q_\lambda(z^{-1};t)$.
	For monic $P_\lambda$ we use the normalization
	\begin{equation*}
		Q_\lambda=P_\lambda\prod_{j\geq1}(t;t)_{N_j(\lambda)} .
	\end{equation*}
	Finite-variable orthogonality~\cite{Macdonald} gives
	\begin{equation}
		\frac1{n!}{\rm CT}\,\Delta_t P_\lambda(z;t)Q_\lambda(z^{-1};t)
		=\frac{(1-t)^n}{(t;t)_{n-\ell(\lambda)}} .
	\end{equation}
	In the symmetrization of $P_\lambda$ the denominator contains the
	multiplicities of the zero parts as well as of the positive parts.
	The normalization of $Q_\lambda$ cancels only the latter. This
	accounts for the denominator on the right. Summing over the $j$
	positive parts gives $t^j/(t;t)_j$, and summing independently over
	the zero parts gives, for $u=v(1-t)/(1+t)$,
	\begin{align}
		\Xi(v)&=\frac1{(u;t)_\infty(ut;t)_\infty},\notag\\
		[v^m]\log\Xi(v)
		&=\left(\frac{1-t}{1+t}\right)^m
		\frac{1+t^m}{m(1-t^m)}
		\sim\frac1{m^2}\left(\frac{\epsilon}{2}\right)^{m-1}.
	\end{align}
	Equation~\eqref{eq:p3line} now gives $B_m=1/(\pi m^2)$ and
	$h_m(0)=m^2B_m$. The limit is taken separately at each fixed power of $v$.
	
	\subsection{Factorization, spectator particles and the single-particle test}
	\label{app:p3volume}
	
	We derive the factorization used in \eqref{eq:p3rec} with the
	weights of \eqref{bm:measure}. Let the bra $X_\lambda$ contain $l$
	labelled traces and the ket $X_I$ contain $k\geq l$, at fixed
	total charge $m$. Expand the ket into elementary words in
	\eqref{eq:p3contour}. Each word has $h\geq k$ nonempty groups.
	Choose offsets $\eta_\alpha=\xi_\alpha/\sqrt a$ with fixed,
	strictly increasing $\xi_\alpha$. The absolute Gaussian is bounded
	by a constant times $\exp(-2a\sum_i y_i^2)$.
	
	Assign each unit label to the bra trace that moves it. Within each
	trace the logarithm in \eqref{eq:p3layers} selects connected graphs.
	Choose a spanning tree of each graph, giving priority to edges on
	the same line. We keep all other edges in the integrand. Between
	different traces the ordered pair factors are bounded together with
	their $\kappa$ and ket factors, even at coincidence on one line.
	Deleting the edges joining different lines from the spanning forest
	leaves $t\geq h$ components. Each of the $t-l$ deleted edges costs
	$O(a)$ by the real separation of the contours. Integrate the
	remaining tree differences with \eqref{eq:p3linebound} and keep
	one Gaussian per root. Dividing by $Z_m^{\rm cm}$ gives
	\begin{equation}
		O\big(a^{t-l}a^{-t/2}\sqrt a\big)=O\big(a^{(t-2l+1)/2}\big).
		\label{eq:p3forest}
	\end{equation}
	
	If two bra traces occur on one line, then $t>h$. Thus at leading
	order $h=t=k$ and each ket trace occupies one line assigned to a
	single bra trace. This defines a surjection
	$\phi:I\to\{1,\ldots,l\}$ with $R_{\phi^{-1}(j)}=\lambda_j$.
	All $\kappa$ and $z$ factors between different bra traces are now
	$1+O(a)$ uniformly. Replacing them by one separates the integrals,
	including the factorial for each ket line. For each assignment we
	can restore the discarded terms in the separate integrals. Every
	such term has at least $k+1$ components in total, gaining at least
	$a^{1/2}$ by \eqref{eq:p3forest}. Each group contributes its own
	center integral, giving
	\begin{equation}
		(X_\lambda,X_I)_a=
		\frac{\prod_{j=1}^l Z_{\lambda_j}^{\rm cm}}{Z_m^{\rm cm}}
		\sum_\phi\prod_{j=1}^l T_{\phi^{-1}(j)}
		+O\big(a^{(k-2l+2)/2}\big).
		\label{eq:p3forestfactor}
	\end{equation}
	The error is absolute, including when the sum is empty. For $k=l$
	the assignments match equal charges. There are $g_\lambda$ such
	bijections in the norm, so \eqref{eq:p3orth} and \eqref{eq:p3V} give
	\begin{equation}
		\|X_\lambda\|_a^2\sim a^{-(l-1)/2}g_\lambda V_\lambda
		\prod_{j=1}^l h_{\lambda_j}(0).
		\label{eq:p3prodleading}
	\end{equation}
	Together with \eqref{eq:p3forest} this proves \eqref{eq:p3volume}.
	
	For $k=l+1$ write $\mu$ for the outgoing partition. In each
	assignment exactly one incoming trace receives two outgoing labels.
	Suppose $r=p+q$ splits into $p\leq q$ and set $n_j=N_j(\lambda)$,
	$\delta=\delta_{pq}$. Choose the incoming $r$, the two outgoing
	labels and a matching of the spectators. The $n_r$ choices of the
	parent combine with $(n_r-1)!$ spectator matchings to give $n_r!$.
	The two daughters form an unordered pair for $p=q$. Thus
	\[
	N_{\lambda\mu}=\frac{g_\lambda(n_p+1)(n_q+1+\delta)}{1+\delta},
	\qquad
	\frac{g_\mu}{g_\lambda}=\frac{(n_p+1)(n_q+1+\delta)}{n_r}.
	\]
	The spectator norms and center integrals cancel in
	\eqref{eq:p3forestfactor} after normalization. With $R_{\lambda\mu}$
	as in \eqref{eq:p3R} at $w_\nu=1$, \eqref{eq:p3legs} gives
	\[
	R_{\lambda\mu}=
	\frac{N_{\lambda\mu}}{\sqrt{g_\lambda g_\mu}}\,C_{p,q,r}
	+o(a^{3/4}).
	\]
	If $\mu$ cannot be obtained by splitting one part of $\lambda$,
	\eqref{eq:p3forestfactor} gives $R_{\lambda\mu}=o(a^{3/4})$.
	
	To project these overlaps onto channels of $\mathcal A$, set
	$u=a\cD$ and
	\[
	Q_l(u)=u^2+(l+\tfrac12)u+l(l-1)/4.
	\]
	Fusion preserves the roots in \eqref{bm:strings}, so $u$ and $u^2$
	pass through the contour deformation. A fixed fraction of the
	Gaussian absorbs either insertion in \eqref{eq:p3forest}. Thus
	normalized moments between different trace numbers are
	$O(a^{3|k-l|/4})$. In a diagonal block of $k$ traces only matching
	partitions contribute at order one. Rescale the line centers by
	$\sqrt a$, writing them as $w_i$ with weights $r_i$, and put
	$\bar w=\sum_i r_iw_i/m$. At fixed internal differences $u$ tends to
	the relative Gaussian exponent $G=2\sum_i r_i(w_i-\bar w)^2$.
	The tree bounds give an integrable majorant. In a diagonal block
	we can shift the relative contours back to the imaginary axes.
	The first two moments are $-d$ and $d(d+1)$, $d=(k-1)/2$.
	This gives the mean and variance used in \eqref{eq:p3hemicheck}.
	The mean of $Q_l$ tends to $(d-(l-1)/2)(d-l/2)$, zero for both
	$k=l$ and $k=l+1$.
	
	Between these two blocks a leading graph has one edge joining
	different lines. For $h=t=k=l+1$, each further
	edge between lines lies outside the forest and costs $O(a)$.
	Terms with $t>k$ already gain $O(a^{1/2})$ by \eqref{eq:p3forest}.
	For the edge between lines $i,j$ the difference $x$ of the
	two label coordinates obeys $\sqrt a\,x\to\pm(w_i-w_j)$ at fixed
	internal differences. Thus $1/[a x(x+2)]\to(w_i-w_j)^{-2}$, with
	a uniform bound from the separation of the real offsets. The internal integrations therefore
	leave a kernel $K$ homogeneous of degree $-2$ in the $l$ relative
	coordinates $w$. On the displaced lines let
	$I_s=\int G^s K e^G\,d^l w$. Integrating the divergence of
	$w G^s K e^G$ gives
	\[
	I_{s+1}=-\big(s+(l-2)/2\big) I_s,\qquad s=0,1.
	\]
	The lines avoid the poles and Gaussian decay removes the boundary
	terms. Substitution in $Q_l$ gives $I_0/2$, also for $l=1,2$.
	
	On $\mathcal V_m$ we have $P_m Q_l(u)P_m=\cL+Q_l(\mathcal A)$.
	The second term has zero matrix elements between distinct spectral
	clusters of $\mathcal A$. In the normalized trace products, the
	Gram matrix and first moment have blocks of order $O(a^{3/4})$ or
	smaller between different trace numbers. The limiting spectral gaps
	are fixed. Conjugating the first moment by the inverse square
	root of the Gram matrix preserves this estimate. The resolvent
	identity applied to this matrix and its block diagonal part
	bounds the mixing of clusters by $O(a^{3/4})$.
	Projection onto the two clusters followed by symmetric
	orthonormalization therefore changes the mixed element of $Q_l(u)$
	by $o(a^{3/4})$. Indeed each
	$O(a^{3/4})$ admixture multiplies a vanishing diagonal block or
	a second small factor, and the $o(1)$ rotation within either
	cluster multiplies an $O(a^{3/4})$ block. Hence
	$(e_\lambda,\cL e_\mu)_a=R_{\lambda\mu}/2+o(a^{3/4})$,
	giving \eqref{eq:p3splitmatrix} and the signs in
	\eqref{eq:p3spectatorlegs}.
	
	For the restriction to a single trace in the bra let
	$A_\lambda=\prod_j E_{\lambda'_j}$, where $\lambda'$ is the
	transposed partition~\cite{KLP}. In the first $k$ longest colors a layer can
	place at most $\min(k,\lambda'_j)$ units. Thus a nonzero coefficient
	requires $\sum_{i\leq k}n_i\leq\sum_{i\leq k}\lambda_i$ for all $k$
	with the parts ordered decreasingly. Saturation at every $k$ fixes
	the entire path and leaves $Z_{A_\lambda}^\lambda=1$ after the
	bare factors are divided out. The matrix
	\begin{equation}
		B_{\lambda\nu}=\int d\mu_{\nu,0}\,
		\overline{Z_{X_m}^\nu} Z_{A_\lambda}^\nu
	\end{equation}
	is therefore triangular in any linear extension of dominance order.
	Products of at least two traces span the decomposable homogeneous
	polynomials, as do the $A_\lambda$ with $\lambda\ne(1^m)$ by the
	invertible Newton transformation. Fixing $w_{(1^m)}=1$ removes this
	column and omitting $E_m$ removes the same row. The determinant is
	\begin{equation}
		\det B_{\rm red}=\prod_{\lambda\ne(1^m)} I_\lambda^{\rm cut},
		\qquad
		I_\lambda^{\rm cut}=
		\int d\mu_{\lambda,0}\,\overline{Z_{X_m}^{\lambda}} .
		\label{eq:p3diag}
	\end{equation}
	Reflection of the integration variables gives reality. A singular
	reduced matrix admits a real null vector, and a sufficiently small
	multiple of it preserves positivity of all weights. Hence
	nonvanishing of every factor in \eqref{eq:p3diag} is necessary and
	sufficient for this restricted test.
	
	\subsection{Uniform bounds and the largest gap}
	\label{app:p3gaps}
	
	For arbitrary blocks mark each reversal of a pair $i,j$ at difference
	$y$ by replacing its factor by $1+t_{ij}/[y(y+2)]$. When the marks
	between two sets are zero, the stripped coefficient of $E(t)^L$
	factorizes at the prescribed endpoint. Each step can choose subsets
	in the two sets independently, including an empty subset. The
	coefficient of a monomial whose marked graph has $h$ components is
	therefore divisible by $L^h$. This proves connectedness for $X_m$
	on every cut, with isolated vertices counted as components.
	
	A marked graph by itself can have spurious poles on coincident
	centers. To bound the sum, replace $v_j$ by $v_j+jw$.
	Equation~\eqref{eq:p3poles} gives analyticity of the full amplitude
	for $|w|\leq1/(4m)$. One can choose a radius
	$R\in[1/(8m),1/(4m)]$ satisfying
	\begin{equation}
		\left|R-\frac{|x_i-x_j|}{|i-j|}\right|\geq\epsilon_m
		\qquad(i\ne j)
	\end{equation}
	by excluding at most $m(m-1)/2$ intervals of length $2\epsilon_m$.
	On this circle, denominators with zero integer shift are bounded
	away from zero and ones with nonzero shift have modulus at least
	$3/4$. For large separations both grow linearly. Keeping a tree in
	every connected graph and using Cauchy's formula at $w=0$ gives
	\begin{equation}
		|Z_{X_m}^{\nu}|\leq C(m)
		\sum_{\mathcal T}\prod_{ij\in\mathcal T}
		\frac1{1+(x_i-x_j)^2},\qquad |Z_{X_\lambda}^\nu|\leq C(m).
		\label{eq:p3treebound}
	\end{equation}
	For the second bound retain all paths without the connectedness
	restriction. On the ordered line replace a missing nearest-neighbor
	edge by adding it to a tree and removing a longer edge across the
	same gap on the resulting cycle~\cite{Kruskal}. Iteration proves
	\eqref{eq:p3bound}. The same circle gives uniform remainders in
	\eqref{eq:p3tails} on compact sets of internal coordinates.
	
	The transformation to the total center and successive gaps has unit
	absolute Jacobian. All real $K_{rs}$ are bounded. Hence $T_{pq}(0)$
	is absolutely convergent, and the bound on $|Z_{X_m}|^2$ permits one
	extra factor of $S\leq C(m)\sum_i g_i^2$. In particular
	$h_m(a)=h_m(0)+O(a)$ and $h'_m(a)$ stays bounded. The factors
	$e^{a C_\nu}-1$ in the mixed element give $O(a)$.
	
	For $b\geq2$ divide the domain according to its largest gap $g_*$,
	and choose $A$ to its right. At fixed remaining gaps
	\begin{equation}
		d=g_*+{\rm const.},\qquad g_*\leq d\leq(b-1)g_*,
		\qquad S=S_A+S_B+\frac{rs}{m}d^2\leq C(m)d^2 .
	\end{equation}
	After $d=y/\sqrt a$, extend the integrand by zero outside its sector.
	The integrand of $[T_{pq}(a)-T_{pq}(0)]/\sqrt a$, with the
	$O(a)$ Casimir term already removed from the numerator, is bounded by
	\begin{equation}
		C(m)\frac{\min(1,y^2)}{y^2}\prod_{j\ne *}(1+g_j^2)^{-1}.
		\label{eq:p3majorant}
	\end{equation}
	Indeed $|1-e^{-2aS}|\leq C(m)\min(1,ad^2)$ and the largest tree
	denominator cancels the Jacobian and the extra $1/\sqrt a$.
	For the rescaled moment on the left of \eqref{eq:p3momentcalc}
	we instead have the integrable bound
	\begin{equation}
		C(m,k)(1+y^{6k})e^{-b_{rs}y^2}
		\prod_{j\ne *}(1+g_j^2)^{-2}.
	\end{equation}
	It follows from $|\cD|\leq C(m)(1+d^2)$ and
	$|j|\leq C(m)(1+d^3)$. Dominated convergence now reduces both
	integrals to the limits at fixed internal gaps.
	
	Equivalently sum over ordered positive block lengths with weight
	$1/b!$. Selecting $b_A$ blocks for one cluster gives the weight
	$1/(b_A!b_B!)$. For $d>0$ the two orientations are distinguished by
	their positions. For a full-line integral with the clusters assigned
	by momentum there is a further division by two when $p=q$.
	These are the conventions of \eqref{eq:p3momentcalc} and
	\eqref{eq:p3T}, respectively.
	
	For completeness the norm in \eqref{eq:p3fock} can be evaluated
	without choosing a largest gap. Expand the two ket traces by assigning
	each of the $n_i$ shifts to one trace or the other. The graph of
	each individual trace connects all colors it uses. Assignments with a
	shared color thus give connected graphs and have bounded relative
	integrals. For disjoint supports $A,B$ the internal factors are the
	single-trace amplitudes. The factors between the two supports are
	bounded on the displaced circle and tend to one as $|d|\to\infty$.
	In the absolute square, two different bipartitions give a connected
	union, again with a bounded integral. For identical bipartitions
	there are two free centers. Dividing by $Z_m^{\rm cm}$ leaves the full relative
	Gaussian $\sqrt{\pi/(ab_{pq})}$. For $p=q$ the two assignments
	of the supports have the same limit, giving $2^2/2!=2$. This
	argument uses the circle estimate on the complete sums on both
	sides before returning to the real axis.
	
	The same decomposition proves the spectral limit in
	\eqref{eq:p3filter}. For fixed $m$ and $0<a\leq1$,
	\eqref{eq:p3j} gives $a^3j^2\leq C(m)(1+(aS)^3)$. Thus
	$e^{a\cD}a^3j^2\leq C'(m)e^{a\cD/2}$. By \eqref{eq:p3prodleading}
	and asymptotic orthogonality the compression to $\mathcal V_m$
	is uniformly bounded. Two different unordered momentum divisions
	admit no common bipartition of disjoint supports. Their mixed
	integral with this insertion is therefore $O(1)$ by the connected
	bound above and vanishes after normalization. On matching supports
	the rescaling $y=\sqrt{a b_{pq}}\,d$ gives $\lambda_p y^6$ by
	\eqref{eq:p3node}. The Gaussian at half strength and the internal
	tree bounds justify this limit under the integral. Division by the
	pair norm leaves $15\lambda_p/8$, also for $p=q$ where the leading
	cubic terms cancel. Projecting the normalized products with
	$\mathsf R_2$ and orthonormalizing changes these entries by $o(1)$.
	At fixed $m$ this gives norm convergence in the resulting basis.
	The resolvent integral around each separated limiting eigenvalue
	then gives convergence of the corresponding line projector.
	
	\subsection{The quadratic identity}\label{app:p3cut}
	
	Let $A_{\mathbf n}$ now denote the unstripped coefficient of the
	difference between the sides of \eqref{eq:p3cut}. The insertions
	of centered power sums preserve the polynomial property used in
	\eqref{eq:p3interp}. In fact for $j=1,2$ choose a polynomial
	$P_j(y)$ with $P_j(y+2)-P_j(y)=(y+1)^j$. The sum of the $j$th
	powers along the strings is the difference of the endpoint and
	initial values of $\sum_iP_j(y_i)$~\cite{KLP}. It is implemented by a
	commutator with a symmetric multiplication operator. Composing
	the operation for $j=1$ gives the square required for centering.
	
	Proceed downwards in dominance order. The single-block coefficient
	vanishes by $\sum_{r=1}^{m-1}r(m-r)=m(m^2-1)/6$. For a pair of
	lengths $r\geq s$, the possible poles of the stripped difference
	are those of \eqref{eq:p3poles}. At such a point the colliding
	endpoint in \eqref{eq:p3interp} is strictly more dominant. Indeed
	$u=-(r-s+2k)$ gives $j=k$, and $u=r-s+2k$ gives
	$j=-(r-s)-k$. In both cases the new unordered pair is
	$(r+k,s-k)$. Its coefficient vanishes by induction. Interpolating
	only among the remaining endpoints proves regularity. Thus the
	stripped difference is a polynomial.
	
	Send one color of charge $r'$ away from the rest of charge
	$s'=m-r'$. The constant from $\cD Z_{X_m}^\nu$ is
	$2r's' Z_{X_{r'}}^A Z_{X_{s'}}^B$ by \eqref{eq:p3tails}.
	The product sum has the same constant. The polynomial therefore
	tends to zero in this coordinate for generic values of the others
	and vanishes identically.
	
	\subsection{The best single-block preparation}\label{app:opt}
	
	A word in the elementary steps needs at least $m-1$ layers to
	reach $w=(m-1,1)$. Only $E_1^m$ reaches $(m)$, with amplitude
	one. The only other word that reaches $w$ is
	$U_w=E_2E_1^{m-2}$. It has unit stripped amplitude there, since
	the double step raises both colors and the remaining steps all
	raise the long block. Thus, after fixing the top amplitude, the
	freedom on $w$ is addition of a multiple of $U_w$.
	
	To find the amplitude that must be approximated by a constant,
	expand the logarithm in \eqref{bm:newton}. The two relevant
	coefficients are $1$ and $-m$. In $E_1^m$ the short step can
	follow any $j$ of the $m-1$ long steps. Choose $d=x_1-x_2$, with the long block
	first. The erased reversal in \eqref{eq:p3shift} contributes
	\[
	u_j=id-m+2j,\qquad F(u_j)F(-u_j-2)=1+\frac{1}{u_j(u_j+2)} .
	\]
	The unpaired steps cancel against \eqref{eq:p3bare}. Hence
	\begin{equation}
		F_w(d)=Z_{X_m}^w=\frac12\sum_{j=0}^{m-1}
		\left(\frac1{u_j}-\frac1{u_j+2}\right)
		=-\frac{m}{m^2+d^2}.
		\label{eq:optcut}
	\end{equation}
	The sum extends through $d=0$ by continuity. On this cut the
	center separates with unit Jacobian,
	\[
	dx_1\,dx_2=dQ_{\rm cm}\,dd,\qquad
	\left.\cD\right|_{Q_{\rm cm}=0}=C_w-bd^2 .
	\]
	For $m\geq3$ let
	$J_a$ be the mass of $K_{m-1,1}(d)e^{-abd^2}\,dd$ and denote
	averages in its normalized measure by $\langle\cdot\rangle_w$.
	By positivity the contribution of $w$ alone bounds the optimum
	from below,
	\begin{equation}
		\epsilon_m^{\mathrm{opt}}\ \geq\
		\frac{c_{m-1}c_1}{c_m}e^{-a\Delta}J_a
		\left(\langle F_w^2\rangle_w-\langle F_w\rangle_w^2\right).
	\end{equation}
	The state $X_m-\langle F_w\rangle_w U_w$ attains this bound on
	$w$. Among the remaining cuts the largest $C_\nu$ occurs at
	$(1,1,1)$ for $m=3$ and at $(m-2,2)$ for $m\geq4$, by convexity
	of the cubic in \eqref{bm:cutD}. The gap below $C_w$ is respectively
	$4$ and $2m(m-3)$. The coefficients of the trial state stay bounded.
	Using integrability at any fixed $a_0>0$ to bound each remaining
	integral therefore gives an exponentially smaller error.
	
	For $m\geq3$ the kernel is smooth and positive at zero. Gaussian
	integration gives
	\[
	\begin{aligned}
		J_a&= K_{m-1,1}(0)\sqrt{\pi/(ab)}\,[1+O_m(a^{-1})],\\
		F_w(d)&=-1/m+d^2/m^3+O_m(d^4),\\
		\operatorname{Var}_w F_w&=\frac{1}{2a^2 b^2m^6}\,[1+O_m(a^{-1})].
	\end{aligned}
	\]
	This proves \eqref{eq:gopt}. For $X_m$ alone the second moment
	replaces the variance, giving the stated relative improvement.
	For $m=2$ the split measure includes $1/2!$ and
	$K_{11}(d)=4d^2+O(d^4)$. With the corresponding Gaussian weighted
	by $d^2$ one obtains
	\[
	\operatorname{Var}_w(d^2)\sim\frac{3}{2a^2},\qquad
	\epsilon_2^{\mathrm{opt}}\sim
	\frac{27}{1024\sqrt{\pi}}\,a^{-7/2}e^{-4a}.
	\]
	The restriction to ordinary trace products is essential. With
	neutral insertions one can also cancel the quadratic term on $w$.
	For instance, for $m\geq3$ the preparation
	\[
	X_m+\frac{U_w}{m}+\frac{(\cD-C_w)U_w}{bm^3}
	\]
	has amplitude $O_m(d^4)$ there and leaves odds of order
	$a^{-9/2}e^{-a\Delta}$.
	
	\subsection{Planar normalization of the winding traces}
	\label{app:p3mirror}
	
	For the planar calculation with one node see
	\cite{MPW} and \cite{BFZ}.
	Here we retain the cyclic node labels of the necklace and contract
	directly at extremality. We use the one-dimensional localization
	formula of~\cite{n23}
	with the mirror matrix integral and propagator of
	\cite{KLP}. Keep $\ell$ and the winding numbers fixed
	in the large-$N$ expansion. The long-distance forces set the node
	densities equal at leading order. For
	$x=\sigma/\sqrt{N\ell}$ let $\rho(x)$ have unit integral.
	The fundamental hypermultiplet contributes the linear potential.
	For the common density the remaining short-range interaction uses
	$-\int_{\mathbb R}\log\tanh^2(\pi y)\,dy=\pi/2$.
	Including the factor $1/2$ for a pair, the action and its saddle~\cite{GHPNecklace} are
	\begin{equation}
		\pi N^{3/2}\sqrt{\ell}\int
		\left(|x|\rho+\tfrac14\rho^2\right)dx,\qquad
		\rho(x)=(\sqrt2-2|x|)_+ .
	\end{equation}
	A common constant per link cancels between numerator and denominator.
	After removing it the local contraction kernel is
	$b(y)=\mathrm{sech}(\pi y)$. A loop of length $n$ with one vertex
	held fixed contributes
	\begin{equation}
		\begin{gathered}
			b_n=b^{*n}(0)=\int\frac{du}{2\pi}\,\mathrm{sech}^{\,n}(u/2)
			=\frac{\Gamma(n/2)}{\sqrt\pi\,\Gamma((n+1)/2)},\\
			H_n^{\rm pl}=\int\rho^n dx=\frac{2^{(n+1)/2}}{n+1}.
		\end{gathered}
		\label{eq:p3planar}
	\end{equation}
	Since the propagators have width of order one in $\sigma$, the
	density can be evaluated at the common vertex in the leading term~\cite{MPW}.
	Write $L_0=\sqrt{N\ell}$ and $n_0=\sqrt{N/\ell}$. A winding-$p$
	trace has $p$ cyclic matches consistent with the node labels.
	For the three-point function the short traces sit on two contiguous
	arcs. There are $h$ choices of the starting link of the first arc
	and $p,q$ allowed cyclic matches. Identifying the shared vertex
	leaves $h-1$ color sums. Thus, for labelled insertions,
	\begin{equation}
		B_p^{\rm pl}=p b_k L_0 n_0^k H_k^{\rm pl},\qquad
		T_{pq}^{\rm pl}=pqh b_k b_l L_0 n_0^{h-1}H_{h-1}^{\rm pl}.
	\end{equation}
	The common vertex is integrated once, so the two relative
	convolutions are independent. In particular at equal winding the
	short traces still have separate insertion points. Dividing by the
	three norms gives
	\begin{equation}
		\frac{T_{pq}^{\rm pl}}{\sqrt{B_p^{\rm pl}B_q^{\rm pl}B_m^{\rm pl}}}
		=
		\frac{\sqrt{klh}}{N^{3/4}\ell^{1/4}}
		\sqrt{\frac{b_k b_l}{b_h}}\,
		\frac{H_{h-1}^{\rm pl}}
		{\sqrt{H_k^{\rm pl}H_l^{\rm pl}H_h^{\rm pl}}}.
		\label{eq:p3mirror}
	\end{equation}
	Using $b_n=2^{n+1}/(\pi n D_n)$ from gamma duplication and $k+l=h$
	reduces \eqref{eq:p3mirror} to \eqref{eq:p3BZ}.
	
	\subsection{The relative oscillator and the transport equations}
	\label{app:p3osc}
	
	Use the plane-wave singlet polarization of~\cite{KY}. Under
	$SO(3)\times SO(6)$ the graviton and the three-form each contain
	one singlet. Reversing a triplet and a sextet axis changes the sign
	of the fermion complex structure set by $\Gamma_{123}$ and maps the
	empty state to the orthogonal filled state. The two singlets have
	opposite parity under this rotation, so their weights are equal.
	The graviton component in the triplet and sextet directions has tensor
	$T_f=\mathrm{diag}(\mathbf{1}_3/3,-\mathbf{1}_6/6)$, of norm squared
	$1/2$. For the relative oscillator the zero of energy includes
	the fermionic ground-state energy. With the measure $d^9s$,
	\begin{align}
		H_{\rm rel}&=L_{\rm osc}^{-2}\mathfrak h,\qquad
		\mathfrak h=-\tfrac12\Delta_s+
		2|\mathbf s_{(3)}|^2+\tfrac12|\mathbf s_{(6)}|^2-6,\notag\\
		\psi(\mathbf s)&=2^{3/4}\pi^{-9/4}
		\exp[-|\mathbf s_{(3)}|^2-|\mathbf s_{(6)}|^2/2].
		\label{eq:p3psi}
	\end{align}
	Write $z=s_z$, $w=s_w$ locally. Their variances are $1/4$ and
	$1/2$, so $\langle t_s\rangle=-1/2$ and $\langle t_s^2\rangle=3/4$.
	For $O=\mathrm{Re}(t_s^2+3t_s/2)$ the equation
	$\mathfrak h(F_0\psi)=O\psi$ becomes
	\begin{equation}
		\left(-\tfrac12\Delta_s+2z\partial_z+w\partial_w\right)F_0
		=4(z^4-6z^2w^2+w^4)+3(z^2-w^2).
	\end{equation}
	The freedom to add the zero mode changes the matrix element by
	a multiple of the ground-to-ground vertex. This vanishes at first
	order since the two ground states remain at zero energy. Choose
	\begin{equation}
		F_0=\tfrac12 z^4-4z^2w^2+w^4+\tfrac12(z^2-w^2).
	\end{equation}
	Then $F_0(0)=\nabla F_0(0)=\Delta F_0(0)=0$ and
	$T_f^{ij}\partial_i\partial_j F_0(0)=1/2$. These relations remove
	the scalar contact and trace terms at this derivative order.
	
	For the traceless coupling use the nonrelativistic normalization
	of \cite{HM} and the identical-particle
	conversion of \cite{MSY}. See also~\cite{n44} for a check of the three-point normalization.
	With $p_9=n/R_9$ the compact states and their continuum limits obey
	\begin{align}
		\langle\mathbf p',n'|\mathbf p,n\rangle
		&=(2\pi)^8\delta^8(\mathbf p'-\mathbf p)\delta_{n'n},
		&|\mathbf p,p_9\rangle&=\sqrt{2\pi R_9}\,|\mathbf p,n\rangle ,
		\notag\\
		\delta_{n_1+n_2,n_3}
		&\ \longrightarrow\
		\frac{2\pi\delta(p_{19}+p_{29}-p_{39})}{2\pi R_9}.
	\end{align}
	Here $\mathbf p$ denotes the eight noncompact components and
	$p_{i9}=n_i/R_9$. Strip off the energy and common center-of-mass
	delta functions. The state and momentum factors leave
	$(2\pi R_9)^{3/2}/(2\pi R_9)$. The relative fermion delta function
	selects the unit tensor $\varepsilon_i\varepsilon_j$.
	With unit circular polarization
	$\varepsilon=(e_9+i e_8)/\sqrt2$, the null transverse momentum
	satisfies $(\mathbf u\cdot\varepsilon^*)^2=2u_9^2$ for the
	corresponding complex branch. The coefficient of the tensor vertex
	therefore contains $(2\pi)^2/2$ as in \eqref{eq:p3compact}.
	For $\mathbf u=\sqrt{\nu_{\rm red}}\mathbf k$, the delta function
	in nine dimensions gives
	$\delta^9(\mathbf u-\mathbf u')=
	\nu_{\rm red}^{-9/2}\delta^9(\mathbf k-\mathbf k')$.
	For $p=q$ the even tensor couples equally to $\mathbf k$ and
	$-\mathbf k$. Its matrix element on the normalized sum
	$(|\mathbf k\rangle+|-\mathbf k\rangle)/\sqrt2$ is thus
	$\sqrt2$ times the full-space kernel. Combining \eqref{eq:p3mass}
	with these canonical momentum and exchange factors gives
	\begin{equation}
		|g_{pq}|\sqrt{1+\delta_{pq}}
		=\frac{(2\pi)^2}{2}\,
		m\nu_{\rm red}^{-5/2}\nu_{\rm red}^{9/4}\nu_{\rm red}
		=2\pi^2m\nu_{\rm red}^{3/4}.
	\end{equation}
	At $p=q=1$ this gives $2^{3/4}\pi^2$. The two physical derivatives
	in $-g_{pq}T_f^{ij}\partial_{r_i}\partial_{r_j}$ act on
	$L_{\rm osc}^2 F_0\psi$ with the wave function normalization
	$L_{\rm osc}^{-9/2}$. The result is
	$|g_{pq}|\psi(0)L_{\rm osc}^{-9/2}/2$, as in
	\eqref{eq:p3vertex}.
	
	One can check this last factor of $1/2$ using the two-body
	quadrupole tail in flat space. We use the full-space convention of
	\cite{MSY}, in which the tail is
	$B_9 r^{-9}(\hat n_i\hat n_j-\delta_{ij}/9)$ for
	$r=|\mathbf r|$ and $\hat{\mathbf n}=\mathbf r/r$, with
	$|B_9|=945\,2^{3/4}/(16\pi^2)$. For the role of this tail in
	the BFSS response see~\cite{n46,n47}. Take a smooth radial cutoff
	$\chi_M(r)=\chi(r/M)$ rising from zero to one on $M<r<2M$.
	At fixed $M$, as $L_{\rm osc}\to\infty$,
	$L_{\rm osc}^2 F_0(\mathbf r/L_{\rm osc})\psi(\mathbf r/L_{\rm osc})$
	tends with its first two derivatives to
	$\psi(0)(r_z^2-r_w^2)/2$. Pair the commutator of
	$-\Delta_r/2$ and $\chi_M$ on this polynomial with the flat tail.
	The radial integral and the angular average are
	\begin{align}
		-\int_M^{2M}(6\chi'_M+r\chi''_M/2)\,dr&=-11/2,\notag\\
		\frac{1}{\Omega_8}\int_{S^8}
		(\hat{\mathbf n}^{\rm t}T_f\hat{\mathbf n})\,
		\frac{\hat n_z^2-\hat n_w^2}{2}\,d\Omega
		&=\frac{1/3+1/6}{9\cdot11}=\frac1{198}.
	\end{align}
	The commutator on the polynomial is uniformly bounded on the shell.
	The weighted $L^2$ estimate for the remainder of the projected
	flat tail in~\cite{n47} gives $O(M^{9/2-\sigma})$ by
	Cauchy--Schwarz for $9/2<\sigma<6$. For this limit it suffices
	to take $\sigma=5$, as in appendix~A of~\cite{n46}, which gives
	$O(M^{-1/2})$.
	Taking $M\to\infty$ gives
	$|B_9|\psi(0)\Omega_8/36=|g_{11}|\psi(0)/2$,
	where $\Omega_8=32\pi^4/105$.
	
	For the finite-mass check let $\widetilde G=2\pi^2G$ in
	\eqref{bm:twoG} and set $f_a(\vartheta)=a^2\vartheta^2+3a\vartheta/2$. Then
	\begin{align}
		\widetilde G[f_a]_{S_2 E_2}
		&=\int_{\mathbb R}e^{-ad^2}\frac{d^4}{(1+d^2)^2}
		\left(\tfrac32a-a^2d^2\right)\,dd
		=\sqrt{\pi a}+O(a).
		\label{eq:p3ranktwo}
	\end{align}
	Replacing $d^4/(1+d^2)^2$ by one costs $O(a)$, since the
	difference is integrable and $ad^2 e^{-ad^2}$ is bounded.
	The two diagonal norms in the same convention are
	$\rho+I_2(0)+O(a)=\pi/2+O(a)$ and $\sqrt{\pi/a}+O(1)$.
	Orthogonalizing $E_2$ against $S_2$ subtracts a bounded multiple of
	$S_2$, with $\widetilde G[f_a]_{S_2 S_2}=O(a)$. For the $E_2$
	diagonal the integral of $e^{-ad^2}f_a(-d^2)$ vanishes, and
	$K(d)-1=O((1+d^2)^{-1})$ leaves $O(\sqrt a)$ before normalization.
	In the resulting orthonormal frame both diagonals of the compressed
	$f_a$ are thus $O(a)$. Replacing $f_a$ by $a\vartheta$ gives an off-diagonal
	element $O(a^{3/4})$ and a gap tending to $1/2$. The rotation to the
	eigenbasis changes the normalized mixed element of $f_a$ by
	$O(a^{7/4})$. Since the linear term is diagonal there, we obtain
	$|\ell_{11}|=\sqrt2\,\pi^{-1/4}a^{3/4}+O(a^{5/4})$.
	
	Finally, differentiating $a G_0^{-1}G_1$ using \eqref{bm:flow} gives
	\begin{equation}
		\partial_{\log a}(a G_0^{-1}G_1)
		=aG_0^{-1}G_1+a^2G_0^{-1}(G_2-G_1G_0^{-1}G_1).
	\end{equation}
	The change to a parallel orthonormal frame adds a commutator with
	$\mathcal A/2$ which vanishes. Removing the derivative of the norm
	from the ket equation gives \eqref{eq:p3transport}. If
	$\mathcal A|i\rangle=\alpha_i|i\rangle$, then for two distinct
	eigenvalues
	$\langle j|\dot i\rangle=\langle j|\cL|i\rangle/
	(\alpha_i-\alpha_j)$. In the two off-diagonal projections the
	rotation terms are $-2\ell_{pq}^*$ and $2\ell_{pq}$. The two
	normalization terms are $-s/4$ and $y/4$. This gives
	\eqref{eq:p3rotate}.
	
	\section{Cut weights, harmonic extensions and background averages}
	\label{app:geometry}
	
	\subsection{Resolving the flux partition}\label{app:gweights}
	
	At fixed total charge $M$ label the $M$ entries of the strings
	\eqref{bm:strings} by $z_i$. Their power sums follow from the scalar differences
	on the two arcs~\cite{KLP}. In the shift convention of appendix~\ref{app:p3}
	the difference of $2^j\mathrm{Tr}\,B_{j+1}(1/2+i\Phi)/(j+1)$
	between the end and the start of a word gives $\sum_i z_i^j$.
	Here $B_j$ is a Bernoulli polynomial and $\Phi$ denotes the scalar
	in the sphere shift convention. This follows by summing
	$B_{j+1}(x+1)-B_{j+1}(x)=(j+1)x^j$ on each string. Repeated
	differences give products of these power sums.
	
	For the sum over groupings in \eqref{eq:gQ}, the following argument
	also treats complex string entries.
	A grouping that separates a string has an adjacent pair in different
	groups. For a surviving grouping every product between two strings
	contains opposite real offsets with a common imaginary difference.
	These factors pair into absolute squares, and the zero-offset factor
	is positive. Thus $Q_\mu$ is positive almost everywhere precisely on
	cuts $\lambda$ refining $\mu$, written $\lambda\preceq\mu$.
	Coincident centers of distinct strings have zero measure.
	Newton's identities express \eqref{eq:gQ} in terms of the first
	$M$ power sums.
	
	To bound \eqref{eq:gtest}, use the centered measure.
	By \eqref{bm:cutD}, $Y\geq\sum_i n_i x_i^2$ on a cut with block lengths
	$n_i$. A centered entry has modulus squared at most
	$(M-1)^2+Y$. Hence $0\leq U_\mu\leq1$. Consequently
	$1-(1-U_\mu)^n$ is bounded by one and converges almost everywhere
	to the indicator in \eqref{eq:gtri}.
	
	To approximate these functions by actual polynomial insertions,
	expand first at fixed $n$. For a positive integer $b$ use
	\begin{align}
		(M^2+Y)^{-b}&=\frac{1}{\Gamma(b)}
		\int_0^\infty t^{b-1}e^{-M^2t} e^{-tY}\,dt,\notag\\
		e^{-tY}&=(1-v)\sum_{l\geq0}v^l L_l(\epsilon Y),
		\qquad v=\frac{t}{t+\epsilon},\quad 0<\epsilon<4a .
	\end{align}
	The second equality is the generating function of the ordinary
	Laguerre polynomials~\cite{DLMFOrthogonal}. The bound $|L_l(x)|\leq e^{x/2}$ for $x\geq0$
	follows from the number-state diagonal element of the oscillator
	displacement operator. It gives an integrable bound after multiplication
	by any fixed polynomial, by \eqref{bm:measure} and the real-axis estimates of
	appendix~\ref{app:p3}. One may therefore take the polynomial truncation to
	infinity first, then $n\to\infty$ and finally the large-charge limit.
	
	\subsection{Logarithmic asymptotics of the cut weights}\label{app:grate}
	
	For $p\ne0$ the transform of $-\log(s^2+c^2)$ is
	$2\pi e^{-c|p|}/|p|$. Each summand in the logarithm of \eqref{bm:kernel}
	gives a second difference of these transforms. The sum over every
	second index is geometric. The resulting factor
	$(1-e^{-t})^2/(1-e^{-2t})=\tanh(t/2)$, $t=|p|/D$, gives
	\eqref{eq:gFourier}. All differences vanish at spatial infinity,
	fixing the additive constant. At positive frequency the matrix
	$\widehat W$ is $2\pi |p|$ times the Green function of
	$-\partial_u^2+p^2$ on the half-line with zero Dirichlet value,
	evaluated at the distinct heights. In particular it is positive
	definite. At large frequency it tends to $\pi\mathbf1$, so finite
	limiting energy forces $L^2$ densities. Tightness follows from the
	quadratic term. Weak lower semicontinuity follows first on finite
	Fourier intervals and then by positivity. This gives existence and
	strict convexity of the equilibrium problem in \eqref{eq:gfunctional}.
	
	For the joint scaling the Gibbs exponent of the common heavy
	variables is of order $k^2/D$. The estimate in
	appendix~\ref{app:gfluct} implies exponential concentration outside
	any fixed neighborhood of the minimizer. For just weak convergence
	one can smooth at scale $D^{-4}$, take the lower bound on finite
	Fourier intervals and use a smooth product trial density for the
	upper bound. The entropy cost is $O(k\log D)=o(k^2/D)$.
	This proof also applies when the ratios in \eqref{eq:gscale}
	approach their limits without a specified rate. For an inserted
	row whose scaled length lies strictly between neighboring heights,
	\eqref{eq:gFourier} decays exponentially at high frequency.
	The potential of that row and its first several derivatives converge
	uniformly on compact sets. Confinement bounds its position outside
	a common compact interval. A fixed number of such rows changes the
	exponent by $O(k/D)$ on compact sets and leaves the concentration
	estimate unchanged.
	
	For a fixed number $b$ of fragments the stripped paths have at most
	$O_b(D)$ reversals and their number is at most $e^{O_b(D)}$.
	Use the displacement of appendix~\ref{app:p3}, $v_j\mapsto v_j+jw$, on the
	$b$ active colors only. The radius can be chosen between $1/(8b)$
	and $1/(4b)$ a fixed distance from the finitely many bad radii
	of zero integer shift. Nonzero shifts have modulus bounded below.
	By Cauchy's formula and the pole cancellation in appendix~\ref{app:p3} the
	full amplitude is bounded by $e^{O_b(D)}$ on the real contour.
	In disjoint scaled intervals all reversals are $1+O(D^{-2})$.
	The sum is then the number of allowed histories times
	$1+O_b(D^{-1})$. The pair kernels are bounded above uniformly
	by summing the $O((l+1)^{-2})$ bounds on their logarithms for
	indices $l\geq1$ in \eqref{bm:kernel}. The factor at $l=0$ is bounded above
	as well. All pair factors tend to one on disjoint intervals.
	Stabilizers, $c_n$ and integration Jacobians for the inserted rows
	give at most $O_b(\log k+\log D)$ in the logarithm. Shrinking the
	separate intervals to the common minimum proves the Laplace lower
	bound, including equal lengths. The upper bound follows by integrating
	the quadratic tails. This gives differences of sums of minima of
	\eqref{eq:gU}, and then \eqref{eq:gbinary} by continuity at the
	two endpoints.
	
	In \eqref{eq:ginsert} the unconstrained integrals $Z_\pm$ use $ds$,
	with $M_+=M_-+D_j$. The ratio of the center factors of
	\eqref{eq:gcenterfull} is $\sqrt{M_-/M_+}$. Its logarithm is
	$O(k^{-1})$, negligible on the scale $k/D$.
	For a smooth trial density compactly supported inside disk $j$,
	the lower bound in \eqref{eq:ginsert} and \eqref{eq:gFourier} give
	\begin{equation}
		\limsup -\frac Dk\log(Z_+/Z_-)
		\leq \nu_j+\frac{2h_j^3}{3\xi}.
		\label{eq:gchemical}
	\end{equation}
	The convolution against the test density is uniformly convergent.
	For the reverse inequality use the marginal of the larger ensemble
	as a trial state for the smaller one. Subadditivity of entropy gives
	$\log(Z_+/Z_-)\leq S(s_{\rm last})-\langle\Delta H\rangle_+$,
	where $\Delta H$ is the energy of insertion. The marginal entropy
	is bounded above by the Gaussian entropy at its second moment~\cite{CoverThomas}.
	Exchangeability within each species expresses the expected
	increment as its share of the one-body and cross energies and twice
	its share of the same-species pair energy. Their scaled expectations
	converge to the corresponding equilibrium values. Indeed varying
	the coefficients of these terms slightly preserves positivity and
	confinement, and uniqueness makes the limiting minimum differentiable
	there. Difference quotients of the concave free energy bound these
	expectations on either side. The Euler equality on the support now
	gives equality in \eqref{eq:gchemical}. Restoring the cubic term
	leaves $\nu_j$. Successive insertions of a fixed number of rows obey
	the same limit.
	
	For the separate fixed-$D$ limit the background equilibrium measure
	$r_D$ has unit mass and
	\begin{equation}
		A_D(s)=2s^2/\xi+[D V_{DD}(D\,\cdot\,)*r_D](s).
	\end{equation}
	The logarithmic singularity is locally integrable. With the kernel
	bounded below and confining quadratic potential one may use the
	fixed-kernel concentration theorem of~\cite{CGZ}, or the preceding
	truncation and product-density estimates at fixed $D$. The
	equilibrium potential is constant on its support in the variational
	sense and greater or equal elsewhere. The ratio of the Fourier
	multipliers for an inserted $n$ and a $D$ is
	$\sinh(up)/\sinh p=\widehat H_u(p)$. The zeroth and second moments
	of $H_u$ give
	\begin{equation}
		H_u*(2s^2/\xi)=\frac{2u}{\xi}
		\left(s^2+\frac{1-u^2}{3}\right).
	\end{equation}
	Summing over fragments restores the difference
	$2(1-\sum_i u_i^3)/(3\xi)$. For the ordinary column preparation the
	remaining amplitude is that of $E_1^D$ on the fragments. It is
	regular on the real contour and approaches a positive number of
	paths at separated centers. Hence every neighborhood of the minimum
	contains an open set of nonzero weight. This proves \eqref{eq:gfinite}.
	
	For $0\leq u_1<u_2\leq1$ subtract the line joining the two minima
	from $H_u*(A_D-\min A_D)$. Its boundary values on the substrip are
	nonnegative, and its growth at large $|s|$ is quadratic with positive
	coefficient for $u>0$. For $u_1=0$ the lower bound
	$u(cs^2-C)$ controls the corner at infinity. The strong minimum
	principle gives strict positivity in the interior and hence strict
	concavity of $g_D$. The Fourier weights $\eta_D$ increase to one.
	The finite-band lower bound and the limiting trial density give
	$r_D\to r_1$ for a single disk, with convergence of the quadratic
	and pair energies separately. Thus $\min A_D$ converges to the
	corresponding Euler constant with the cubic term removed. The
	interior strip kernels give convergence of the potentials and their
	derivatives on compact subsets. The rate for $(1^D)$ tends to
	\begin{equation}
		\mathcal I_{\rm unit}=g'(0^+)=\frac{\pi}{4}\int_{\mathbb R}
		\mathrm{sech}^2(\pi s/2)\,{\cal E}_1(s)\,ds.
		\label{eq:gunitrate}
	\end{equation}
	Indeed $\widehat H_{1/D}/(1/D)$ converges with an integrable
	exponential bound at high frequencies and the minima converge
	by confinement. Comparing its kernel with $H_u$ on $|s|>b_1$
	gives
	\begin{equation}
		1\leq\frac{\pi\sum_i g(u_i)}
		{{\cal I}_{\rm unit}\sum_i\sin(\pi u_i)}
		\leq 1+\frac{2}{\cosh(\pi b_1)-1}.
	\end{equation}
	
	\subsection{The minimum on the axis and the disk edge}\label{app:gaxis}
	
	The term with $i=j$ in the Euler equation contains $\pi r_j$.
	All other terms, including the reflected self-interaction, are
	analytic on the real axis. Thus $\pi r_j$ is the positive part
	of an analytic function. In particular $r_j$ is Lipschitz, with
	one-sided derivatives at a regular rim.
	
	Consider $F=\partial_s{\cal U}$ in $s,u>0$ with the conductor
	segments removed. It vanishes on the two axes and on the interiors
	of the conductors. Across the remaining part of the line $u=h_j$
	it is continuous. The direct Poisson kernel gives the jump
	\begin{equation}
		[\partial_u F]_{h_j^-}^{h_j^+}
		=-4\int_{-b_j}^{b_j}\frac{r_j(t)}{(s-t)^3}\,dt<0,\qquad s>b_j.
		\label{eq:grimjump}
	\end{equation}
	Consequently $F$ is superharmonic in the punctured quadrant.
	At the rim the two tangential limits are zero on the inside and
	$\mathcal E_j'(b_j^+)\geq0$ on the outside. The only term requiring
	a two-dimensional limit is $\pi P_{|u-h_j|}*r'_j$. Positivity of
	the Poisson kernel bounds its limiting values between the two
	one-sided values of $\pi r'_j$. This proves $\liminf F\geq0$ at the
	rim. At infinity $F=4us/\xi+o(1)$. Exhaustion by bounded domains
	and the strong minimum principle give $F>0$ in the interior.
	The boundary point lemma~\cite{GT} on the open axis then yields
	\begin{equation}
		{\cal U}_{ss}(0,u)>0,\qquad
		{\cal U}_{uu}(0,u)=-{\cal U}_{ss}(0,u),\qquad h_j<u<h_{j+1},
	\end{equation}
	including the first gap, with $h_0=0$. In the strip $0<u<1$ the
	boundary values and polynomial growth fix the harmonic extension
	uniquely. For example, the Fourier multiplier for the data on the
	upper boundary is $\sinh(u|p|)/\sinh |p|$, with value $u$ at zero.
	
	For the bottom derivative in \eqref{eq:gPhi} set $J=H'_0$. For
	$s>0$ one has
	\begin{align}
		\frac{\Phi'(s)}{a\xi}&
		=\int_{b_1}^{\infty}\mathcal E'_1(t)
		[J(s-t)-J(s+t)]\,dt>0,\notag\\
		\frac{\Phi''(0)}{a\xi}&=-2\int_{b_1}^\infty
		\mathcal E'_1(t)J'(t)\,dt>0.
	\end{align}
	To check the conversion in \eqref{eq:gLM}, average
	$(c+iy\cos\theta)^{-1}$ over $0<\theta<\pi$. The result is
	$(c^2+y^2)^{-1/2}$ for $\mathrm{Re}\,c>0$, with the branch fixed at
	$y=0$. Taking $c=|u-h|-it$ and its image gives the disk integral
	for a projected density at $t$~\cite{AIS}. The polynomial term uses
	$\langle\cos^2\theta\rangle=1/2$.
	
	Finally, at a simple edge let $l=s-b_1>0$,
	$\mathcal E_1(s)=e_1 l+O(l^2)$ and
	$q=2\pi\tanh(\pi b_1)$. Then $\log(x(s)/X)=-q l+O(l^2)$.
	Watson's lemma~\cite{DLMFAsymptotic} applied to \eqref{eq:gomega} gives
	\begin{equation}
		M_j=\frac{2e_1\sqrt X}{\mathcal I_* q^2}
		\frac{X^j}{j^2}\left(1+\frac{c_1}{j}+O(j^{-2})\right).
	\end{equation}
	Thus $M_j/M_{j+1}=X^{-1}(1+2/j+O(j^{-2}))$.
	Differentiating the inverse map in \eqref{eq:gradius} gives the
	stated correction.
	
	\subsection{Reduction of the D2 action}\label{app:gDBI}
	
	We use the axis functions in \eqref{eq:gaxiscoeffs}.
	Writing a dot for $\varrho\partial_\varrho$, the axisymmetric
	Laplace equation gives
	$\dot V_{\rm LM}=\mathcal K\varrho^2/2+O(\varrho^4)$ and
	$\ddot V_{\rm LM}-2\dot V_{\rm LM}=-\mathcal K''\varrho^4/8+
	O(\varrho^6)$. With
	$\Delta=(\ddot V_{\rm LM}-2\dot V_{\rm LM})V_{\rm LM}''
	-(\dot V_{\rm LM}')^2$ this gives
	$\Delta=-\mathcal K^2L^2\varrho^4/4+O(\varrho^6)$.
	The fields of~\cite{LM,Lin,NSexist}, restricted to the axis in
	string frame, reduce to
	\begin{align}
		g_{\rm ax}&=4A\,d\tau_E^2+\frac4A\,d\eta^2+
		\frac2\lambda\,d\Omega_2^2,\qquad
		e^{-\phi}=\frac{A^{3/2}\mathcal K L}{4},\notag\\
		B_2&=2(\eta-c)\omega,\qquad C_1=\tfrac12 A^2\mathcal K B\,d\tau_E,
		\qquad C_3=\frac{4\mathcal K}{L^2}\,d\tau_E\wedge\omega .
	\end{align}
	Both Ramond--Ramond coefficients have the opposite sign to the
	coefficients of $dt$ in~\cite{AIS}. In the orientation
	$d\sigma\wedge\omega$ an outgoing cylinder at constant height has
	$d\sigma=-2d\tau_E$. As a check, for the spherical configuration
	$\pi F=H\omega$ saturation gives $\partial_\sigma\eta=H-\eta$,
	hence $e^{-2\tau_E}\propto\mathcal K/(H-\eta)$, in agreement
	with~\cite{Lin}.
	
	Substitution of $2d\tau_E=-d\sigma-Bd\eta$ yields
	$g=(2/\lambda)(g_0+P\otimes P)$ and
	$\mathcal F=(2/\lambda)*_0 Q$. In an orthonormal frame the relevant
	determinant is $1+P^2+Q^2+(P\cdot Q)^2$. The two densities are
	\begin{align}
		e^{-\phi}\frac{\sqrt{\det(g+\mathcal F)}}{\sqrt{\det g_0}}
		&=\frac{2\mathcal K}{L^2}
		\sqrt{(1+P\cdot Q)^2+|P-Q|^2},\notag\\
		\frac{C_3+C_1\wedge\mathcal F}{d\mu_0}
		&=-\frac{A^2\mathcal K}{2}
		[1+B(\eta_\sigma+w_\sigma)+B^2 d\eta\cdot w].
	\end{align}
	Replacing the square root by its lower bound leaves
	\[
	\frac{A^2\mathcal K}{2}(L^2-B^2)d\eta\cdot w=2\mathcal K d\eta\cdot w .
	\]
	The exterior derivative in \eqref{eq:gbound} follows by inserting
	$d*_0w=-d\eta\wedge\omega$. Equality has $P=Q$ and $1+P^2>0$.
	
	In the coordinates of \eqref{eq:goblate}, $g_0$ is the flat metric
	divided by $R^2$. With orientation $(x,\varphi,v)$, direct pullback
	gives
	\begin{align}
		d\mu_0&=\frac{a_*^3(x^2+v^2)}{R^3}\,dx\,d\varphi\,dv,\qquad
		*_0d\eta=\frac{Ha_*}{\pi R}\,d\varphi\wedge dv,\notag\\
		|d\eta|_0^2d\mu_0&=\frac{H^2a_*}{\pi^2R(1+x^2)}\,dx\,d\varphi\,dv .
	\end{align}
	Since $R^2=Z_*^2+a_*^2$ at the ring, both the field strength and
	the action density have finite limits. On the tube $x^2+v^2=
	\epsilon^2$ the pullbacks of $*_0d\eta$ and $\omega$ are
	$O(\epsilon)$ in angular coordinates. The integrals of the flux
	and of the boundary form in \eqref{eq:gbound} therefore vanish
	with the tube radius.
	
	Regularity at each cap is also transparent after inversion.
	Set $\mathbf Y=\mathbf X/R^2$, $y=|\mathbf Y|$ and
	$h=(\eta-\eta_\infty)/y$, where $\eta_\infty$ is $0$ or $H$.
	The Kelvin transform $h$~\cite{ABRHarmonic} is bounded and harmonic near the puncture,
	so it extends smoothly and $h(0)\ne0$ by the monopole tail.
	Inversion reverses orientation. Thus $*_0d\eta=-y^{-1}*_{\mathbf Y}d\eta$
	and in the regular patch
	\[
	2\pi F-2\eta_\infty\omega=-2*_{\mathbf Y}dh .
	\]
	Odd reflection of $V-V(\eta_\infty)$ about the conductor and the
	simple zero of $\mathcal K$ make $\mathcal K/y$ smooth and positive
	there. The time coordinate $-\tfrac12\log(\mathcal K/y)$ is regular.
	
	\subsection{Prescribing the charges at several branch circles}
	\label{app:gmulti}
	
	Take $r$ copies of $\mathbb R^3$~\cite{KSS}. For $1\leq j<r$ interchange
	sheets $j$ and $j+1$ on crossing the cap
	\begin{equation}
		R=R_j=\delta^{j-1},\qquad
		Z/R_j\geq\sin[\pi(v_j-1/2)],\qquad 0<v_j<1,\quad 0<\delta<1.
	\end{equation}
	Transport the labels along the south axis. For an isolated cap
	its boundary has $Z_*/a_*=\tan[\pi(v_j-1/2)]$. Deforming the cut
	at fixed boundary and using \eqref{eq:gtwoleaf} gives values
	$p v_j,p(1-v_j)$ at the origins for outer values $p,0$.
	
	For the full cover impose the constants $(H,0,\ldots,0)$ on large
	outer spheres and minimize the Dirichlet energy. Truncation bounds
	the minimizer between zero and $H$. A trial function constant
	inside the outermost cap and interpolating on a fixed external
	annulus bounds the energy independently of the outer radius.
	Exterior radial barriers bound the deviations from the prescribed
	values by $O(H/R)$. Passing to the limit gives a bounded solution.
	Logarithmic cutoffs about a ring have energy $O(1/|\log\epsilon|)$,
	so the weak equation extends through the ring. The maximum principle
	gives uniqueness and hence axial symmetry. Locally put
	\begin{equation}
		\rho_X-a_*+i(Z-Z_*)=(\alpha_1+i\alpha_2)^2 .
	\end{equation}
	In this plane the divergence equation has scalar coefficient
	$a_*+\alpha_1^2-\alpha_2^2>0$ near the ring. Interior regularity
	therefore gives a smooth solution in the covering coordinates.
	
	The sum over sheets descends to a bounded harmonic function on
	$\mathbb R^3$ and tends to $H$, so it is $H$ everywhere. Write
	$F_{\delta,i}(v)=\eta_i(0)/H$. The image lies in the open simplex.
	For fixed $\delta$ the map is continuous. Indeed, on compact sets
	of $v$ the moving caps can be pulled back to fixed neighborhoods,
	using the square coordinates at the rims. Local estimates and
	uniqueness then fix the limit for every converging sequence of angles.
	
	On rescaling by $R_j$ and taking $\delta\to0$, each limiting
	problem contains a single cap. Boundedness makes the isolated
	inner point removable. To match the constants across the free
	annuli, the spherical mean on each sheet is $A+B/R$. The bound
	by $H$ at $2R_{j+1}$ and $R_j/2$ gives $|B|\leq C H R_{j+1}$.
	Thus the origin of the outer problem and infinity of the inner
	problem have the same limiting constant $A$. Higher spherical
	harmonics vanish at these two ends. Iteration yields
	\begin{equation}
		F_{0,j}=v_j\prod_{\ell<j}(1-v_\ell)\quad(j<r),\qquad
		F_{0,r}=\prod_{\ell<r}(1-v_\ell).
	\end{equation}
	Convergence is uniform on compact subsets by the same subsequence
	argument with convergent angles. In the rescaled coordinates the
	first derivatives converge at the rims as well, so the nonzero
	transverse gradient of the single ring persists.
	
	The inverse is $v_j=u_j/(1-\sum_{\ell<j}u_\ell)$. In the affine
	hyperplane $\sum_i u_i=1$ choose a closed ball about the prescribed
	$u$ contained in the open simplex. For sufficiently small positive
	$\delta$, the map $w\mapsto u+w-F_\delta(F_0^{-1}(w))$ sends the
	ball into itself. At a Brouwer fixed point the outgoing fractions
	are exactly $u_i$. A positive harmonic function decaying at an
	exterior end has positive $1/R$ coefficient by its spherical mean.
	Applying this statement to $\eta$ or $H-\eta$ gives a regular cap
	tail at every infinity.
	
	\subsection{The relative width at equal division}\label{app:gwidth}
	
	On the cut $(D^{k-1},r,r)$ with $D=2r$, the two equal blocks
	probe the stripped amplitude $Z_D(d)$ of $X_D$ on $(r,r)$.
	Its value at coincidence tends to zero as $D$ grows. To determine
	the width in \eqref{eq:gscale} we need its variation on the scale
	of the relative displacement $d=x_1-x_2$.
	
	After removing the common shift, the two active colors give
	$E_2=1$. With $x=id/2$ the relative operator for $E_1$ is
	\begin{equation}
		L=\left(1+\frac{1}{2x}\right)T_+
		+\left(1-\frac{1}{2x}\right)T_-,
		\qquad T_\pm f(x)=f(x\pm1).
	\end{equation}
	The Newton expansion of $\log(1+tL+t^2)$ gives $Z_D(d)$ as the
	coefficient of zero shift in $2T^{\rm Ch}_D(L/2)$, where
	$T^{\rm Ch}_D(\cos\theta)=\cos(D\theta)$. All shifts are even.
	
	To extract this coefficient use the Ferrers function $P_\nu(y)$,
	$\nu=x-1/2$, $-1<y<1$. Its recurrence gives
	$LP_\nu=2yP_\nu$~\cite{DLMF}. For $u=P_\mu(y)$ and
	$v=P_\nu(-y)$ the Legendre equations give
	$[(1-y^2)(uv'-u'v)]'=(\mu-\nu)(\mu+\nu+1)uv$.
	Evaluating the Wronskian at the endpoints yields
	\begin{equation}
		\int_{-1}^1P_\mu(y)P_\nu(-y)\,dy
		=\frac{2(\sin\pi\mu-\sin\pi\nu)}
		{\pi(\mu-\nu)(\mu+\nu+1)} .
	\end{equation}
	Here $P_\mu(1)=1$ and the coefficient of $\log(1+y)$ at $-1$
	is $\sin(\pi\mu)/\pi$. The integral vanishes for
	$\mu-\nu\in 2\mathbb Z\setminus\{0\}$. Taking $\mu\to\nu$ and
	extending to $d=0$ by continuity yields
	\begin{equation}
		\begin{gathered}
			f_d(\theta)=\sin\theta\,P_\nu(\cos\theta)P_\nu(-\cos\theta),\qquad J_0=\pi,\\
			J_d=\int_0^\pi f_d(\theta)\,d\theta
			=\frac{2\sinh(\pi d/2)}{d},\qquad
			Z_D(d)=\frac{2}{J_d}\int_0^\pi f_d(\theta)\cos(D\theta)\,d\theta .
		\end{gathered}
		\label{eq:gFerrers}
	\end{equation}
	For real $d$ the upper parameters of the hypergeometric series for
	$P_\nu$ are complex conjugates, so $f_d>0$ and $|Z_D(d)|\leq2$.
	
	Put $t=\min(\theta,\pi-\theta)$. The logarithmic expansion
	of the hypergeometric function~\cite{DLMFhyper} gives, uniformly
	for $|d|\leq R$ with $R$ fixed,
	\begin{align*}
		f_d(\theta)&=b(d)t\log(1/t)+c(d)t+O_R(t^3|\log t|),\\
		f_d''(\theta)&=-b(d)/t+O_R(t|\log t|),\qquad
		b(d)=2\cosh(\pi d/2)/\pi .
	\end{align*}
	Both the coefficient of the logarithm and the regular part admit
	convergent power series in $\sin^2(t/2)$, which we differentiate
	termwise before multiplying by $\sin\theta$.
	Since $1-\cos(D\theta)$ has double zeros at both endpoints,
	two integrations by parts give
	\begin{equation}
		Z_D(d)=\frac{2}{J_dD^2}\int_0^\pi f_d''(\theta)[1-\cos(D\theta)]\,d\theta
		=-\frac{4b(d)}{J_d}\frac{\log D}{D^2}+O_R(D^{-2}).
	\end{equation}
	Each endpoint contributes $-b(d)\int_0^{t_0}(1-\cos Dt)\,dt/t
	=-b(d)\log D+O_R(1)$ for fixed small $t_0>0$.
	
	In \eqref{bm:kernel}, extracting the zero at coincidence gives
	\[
	\frac{K_{rr}(d)}{d^2}
	=4\prod_{j=1}^{r-1}\left(1-\frac1{(2j+1)^2}\right)^2
	\left(1+\frac{d^2}{4r^2}\right)
	\frac{\prod_{j=1}^{r-1}(1+d^2/(2j)^2)^2}
	{\prod_{j=1}^{r}(1+d^2/(2j-1)^2)^2}.
	\]
	The Wallis product and the products for $\sinh$ and $\cosh$ give
	the limit $[\tanh(\pi d/2)/d]^2$, uniformly on compact real
	intervals, with the continuous value at zero. The amplitude ratio
	tends to $(\pi d/2)\coth(\pi d/2)$. Consequently
	\begin{equation}
		\frac{K_{rr}(d)}{d^2}
		\left|\frac{Z_D(d)}{Z_D(0)}\right|^2\longrightarrow\frac{\pi^2}{4}
		\qquad (|d|\leq R).
		\label{eq:gwidthuniform}
	\end{equation}
	
	Restore the center integral in \eqref{eq:gcenterfull} and
	condition on the $k-1$ scaled background centers $y_i$.
	With $s_i=x_i/D$, $z=s_1-s_2$, $L_0=k/D$ and
	$\xi_D=k/(aD^4)$ the conditional density is proportional to
	\begin{align}
		&e^{-L_0[f_k(s_1)+f_k(s_2)]}K_{rr}(Dz)|Z_D(Dz)|^2\,ds_1ds_2,
		\notag\\
		&f_k(s)=\frac{s^2}{\xi_D}
		+\frac Dk\sum_{i=1}^{k-1}V_{rD}\big(D(s-y_i)\big).
	\end{align}
	The height difference $1/2$ gives exponential decay in
	\eqref{eq:gFourier}. By appendix~\ref{app:grate}, $f_k$ concentrates
	in $C^3$ on compact sets about $\mathcal U(s,1/2)$ up to a constant.
	The interaction is uniformly bounded on the real axis. Thus for
	potentials sufficiently close to this limit the sample minimum
	$y_k$ is unique, with a uniform gap away from it and quadratic
	confinement at infinity. Its curvature converges in probability
	to $\kappa=\mathcal U_{ss}(0,1/2)>0$ by appendix~\ref{app:gaxis}.
	
	Put $S=(s_1+s_2)/2-y_k$, $q=\sqrt{L_0}\,S$ and
	$w=\sqrt{L_0}\,z=\sqrt{k/D^3}\,d$. Near the minimum,
	\[
	L_0[f_k(s_1)+f_k(s_2)-2f_k(y_k)]
	=f_k''(y_k)(q^2+w^2/4)+O\big((|q|+|w|)^3/\sqrt{L_0}\big).
	\]
	At fixed $w$, $d=O(D^{-1/2})$. After extracting
	$(D^2/L_0)|Z_D(0)|^2$, the pair factor tends to $\pi^2w^2/4$
	by \eqref{eq:gwidthuniform}. It is bounded by $C_R w^2$ for
	$|d|\leq R$. For $|d|>R$, $K_{rr}(d)\leq C d^2$ and
	$|Z_D(d)|\leq2$ give a bound $Cw^2D^4/\log^2D$.
	The curvature bound supplies a Gaussian tail starting at
	$w^2=kR^2/D^3\sim a\xi D R^2$, which absorbs this power of $D$. The gap and confinement control the integral
	outside the neighborhood, also with a factor $w^2$.
	
	For any fixed tolerance on the potential, exceptional backgrounds
	have probability at most $e^{-c k^2/D}$. The fragment integral
	changes the background weight by at most $e^{O(k/D)}$ in either
	direction, by confinement and the lower bound from
	\eqref{eq:gwidthuniform} on a fixed interval of nonzero $w$.
	Thus the curvature still concentrates after weighting by this
	integral. Integration over $q$ gives the limiting density
	proportional to $w^2 e^{-\kappa w^2/4}$ and
	\begin{equation}
		\lim\frac{k}{D^3}\langle d^2\rangle_{A,\tau_r}
		=\frac{\int_{\mathbb R}w^4 e^{-\kappa w^2/4}\,dw}
		{\int_{\mathbb R}w^2 e^{-\kappa w^2/4}\,dw}
		=\frac6\kappa .
	\end{equation}
	
	\subsection{Concentration and the expansion at fixed light charge}
	\label{app:gfluct}
	
	We use the full integral \eqref{eq:gcenterfull} and the integer
	scaling preceding \eqref{eq:gdrift}. Constants
	may depend on the finitely many separated heights, the limiting
	masses, $a,\xi$ and the fixed light charge. Let $\rho_j$ be the
	empirical measure of the full blocks at height $h_j$ in the variable
	$s=y/D$, divided by $k$, after removing one lowest block. We
	handle the complement of length $D-m$ separately. Write $W_D$ for
	the matrix kernel with Fourier multiplier $\eta_D\widehat W$ and set
	\begin{align}
		\epsilon&=D^{-6},\qquad \widetilde\rho=P_{\epsilon/2}*\rho,
		\qquad \delta=\widetilde\rho-r,\notag\\
		\|\delta\|_D^2&=\int\frac{dp}{2\pi}\,
		\widehat\delta^\dagger\widehat W_D\widehat\delta .
	\end{align}
	The profiles obey $|\widehat r(p)|\leq C/(1+p^2)$ by two integrations
	by parts, the second in the sense of measures. Cauchy--Schwarz
	bounds $|\langle\delta,(W_D-W)*r\rangle|$ by $B_D\|\delta\|_D$ with
	\begin{align}
		B_D^2&=\int\frac{dp}{2\pi}\,
		\frac{(1-\eta_D)^2}{\eta_D}\widehat r^\dagger\widehat W\widehat r
		\notag\\
		&\leq \frac{C}{D^4}\int_0^D\frac{p^4\,dp}{(1+p^2)^2}
		+\frac{C}{D}\int_D^\infty\frac{p\,dp}{(1+p^2)^2}
		=O(D^{-3}).
		\label{eq:gcross}
	\end{align}
	The expansion of $\tanh$ about zero is used only on $|p|\leq D$.
	
	Let $\mathcal E^{\rm disc}_D$ be the discrete energy in units
	$k^2/D$, omitting self-pairs and position-independent terms.
	Write $\mathcal E_D[r]$ for \eqref{eq:gfunctional} with $W_D$ in
	place of $W$. Smoothing both empirical measures in the interaction
	replaces an index $l$ in the logarithms of \eqref{bm:kernel} by $l+D\epsilon$,
	by the Poisson integral for $\log|Ds+il|$~\cite{ABRHarmonic}. The singular term at
	$l=0$ changes in the favorable direction for a lower bound.
	The other terms cost at most $CD^2\epsilon\sum_{l=1}^{O(D)}l^{-1}$,
	including the outside factor $D$ in \eqref{eq:gFourier}. Restoring
	the smoothed diagonal costs $O(D\log D/k)$. With
	$q_j(s)=2h_js^2/\xi$, expansion about $r$ gives
	\begin{align}
		\mathcal E^{\rm disc}_D[\rho]-\mathcal E_D[r]
		&\geq \tfrac12\|\delta\|_D^2+\langle\rho-r,q+W*r\rangle
		+\langle\delta,(W_D-W)*r\rangle\notag\\
		&\quad+\langle\widetilde\rho-\rho,W*r\rangle
		-O(D^{-3}\log D).
		\label{eq:gdiscfirst}
	\end{align}
	For a rounded trap coefficient there is an additional error
	$O(D^{-4})\int s^2\,d\sum_j\rho_j$. It is absorbed by a fraction
	of the exterior Euler excess, which grows quadratically, and a
	bounded $O(D^{-4})$ term. The Euler inequality on the original
	empirical measure bounds the second term below by $-C/k$.
	Only the bounded Lipschitz function $W*r$ is tested against the
	smoothing error, at cost $O(\epsilon|\log\epsilon|)$. The quadratic
	trap is kept on the original points. Completing the square gives
	\begin{equation}
		\mathcal E^{\rm disc}_D[\rho]-\mathcal E_D[r]
		\geq \tfrac14\|\delta\|_D^2-CD^{-3}\log D .
		\label{eq:gdisc}
	\end{equation}
	
	Set $L=k^2/D$. For a lower bound on the normalization give each
	point on layer $j$ the independent density $r_j/\lambda_j$ and
	apply Jensen's inequality. The expected pair term differs from
	the continuum trial energy by $O(1/k)$ in scaled units, by the
	bounded interaction of the smooth densities and the omission of
	the diagonal. Entropy and measure factors cost at most
	$O(k\log D)$ in the exponent. For an upper bound retain a fraction
	$D/k$ of the quadratic confinement to integrate the positions.
	As above the remaining trap gives \eqref{eq:gdisc} with a changed
	constant. The smallest index in an interaction with the complement
	is at least $m$. The sum of absolute logarithmic second differences
	is bounded by $C\sum_{l\geq m}l^{-2}$ per pair. Restricting the
	complement to a fixed interval for the lower bound and integrating
	its Gaussian for the upper bound costs $O(k+\log D)$ in the
	exponent. Finally $|f_*|\leq CD^2$ by \eqref{eq:gunit} and
	evaluation at zero. These bounds hold in the law tilted by
	$e^{-mf_*}$. They give
	\begin{align}
		{\mathbb P}(\|\delta\|_D^2>z)
		&\leq \min\{1,\exp[L(CD^{-3}\log D-cz)]\},\notag\\
		\mathbb E\|\delta\|_D^2&=O(D^{-3}\log D).
		\label{eq:gconcentrate}
	\end{align}
	
	At small frequency $\widehat W_{ij}=2\pi|p|\min(h_i,h_j)+O(p^2)$.
	The matrix of minima is positive definite since it is the Gram
	matrix of the indicators of the intervals $[0,h_i]$. At infinity
	$\widehat W\to\pi\mathbf1$. Positivity on compact frequency
	intervals away from zero therefore gives
	\begin{equation}
		\lambda_{\min}(\widehat W_D(p))\geq
		c\,\frac{\min(|p|,1)}{1+|p|/D},\qquad
		\widehat v_h(p)=2\pi |p|e^{-h|p|}.
		\label{eq:gdual}
	\end{equation}
	Every fixed derivative of $v_h$, at any translate, has bounded
	dual norm. The logarithm in \eqref{eq:gunit} gives
	$D^2V_{1,Dh}(Ds)=v_h(s)+O(D^{-2})$ with the same derivative
	bounds. For $\psi_Y(s)=f_Y(Ds)/D^2$ we obtain, for fixed $j$,
	\begin{equation}
		\sup_s|\partial_s^j(\psi_Y-\Phi)|
		\leq C_j(\|\delta\|_D+D^{-2}+\epsilon|\log\epsilon|+k^{-1}) .
		\label{eq:gtests}
	\end{equation}
	The last term accounts for the one complement. The estimate follows
	by pairing $v_h$ with $\delta$, using the Lipschitz smoothing bound,
	and expanding $k/D^4$. A fixed strip of imaginary shifts in the
	original variable $x$ stays a distance of order $D$ from the poles.
	
	On the event $\|\delta\|_D$ sufficiently small the global minimum
	lies in a fixed strictly convex neighborhood of the origin, by the
	gap and quadratic growth of $\Phi$. Taylor's theorem at zero gives
	$|x_*|/D\leq C(\|\delta\|_D+D^{-2})$. On the complement the minimum
	still lies in a fixed scaled interval by the uniform bound on the
	interaction. Thus $x_*/D=O_{L^2}(D^{-3/2}\sqrt{\log D})$.
	Using the evenness of $\Phi$ in \eqref{eq:gtests} proves
	\eqref{eq:gdrift}, with convergence in $L^2$ for the fourth
	derivative. The fifth derivative of $f_Y$ is $O_m(D^{-3})$ in the
	strip needed for \eqref{eq:gstring}.
	
	The expansion on one string with $t_l=1-n+2l$ is
	\begin{align}
		F_{n,Y}(x_*+z)-nf_*
		&=2\alpha_Y\sum_l(z+it_l)^2
		+\frac{f_Y'''(x_*)}{6}\sum_l(z+it_l)^3\notag\\
		&\quad+\frac{f_Y^{(4)}(x_*)}{24}\sum_l(z+it_l)^4
		+O_m(D^{-3}(1+|z|^5)),\notag\\
		\sum_l(z+it_l)^4
		&=nz^4-2n(n^2-1)z^2+\frac{n(n^2-1)(3n^2-7)}{15}.
		\label{eq:gstring4}
	\end{align}
	On good backgrounds the centered real potential has a uniform
	quadratic lower bound. Symmetric imaginary shifts change it by
	at most a constant for fixed $m$, by the second derivative bound.
	The finite light kernels and regular amplitudes have at most
	polynomial growth on the real contour. Consequently the region
	$|z|>D^{1/10}$ is exponentially suppressed. The exceptional
	backgrounds have probability $e^{-cL}$, which absorbs the
	$e^{O_m(D^2)}$ bound from the interaction of the light blocks with
	the background. On the remaining region the expansion under the
	integrals is dominated by Gaussian moments. The averaged absolute
	cubic correction is $O(D^{-5/2}\sqrt{\log D})$ and the second-order
	curvature correction is $O(D^{-3}\log D)$. The estimates hold for
	a product of finitely many strings. The Gaussian center factor
	multiplies all three entries of \eqref{eq:gmvec} equally at first
	order. Its covariance with the curvature on the good event is
	$O(D^{-3}\log D)$.
	
	For the projection in \eqref{eq:gdistinguish}, a change
	$\mathbf m\mapsto\mathbf m+\varepsilon\mathbf m''$ changes the
	ratios to first order by $\varepsilon(U_0'',V_0'')+
	2\varepsilon(m_1/m_0)(U_0',V_0')$. Calibration removes the second
	term and the component along the tangent from the first.
	The remaining coefficient is
	\begin{equation}
		V_0''-\frac{V_0'}{U_0'}U_0''
		=\frac{\det(\mathbf m,\mathbf m',\mathbf m'')}{m_0^3 U_0'}
		=\frac{\Delta_3}{m_0\Delta_2}.
	\end{equation}
	
	\phantomsection\label{app:moving}
	\paragraph{Calibration along a sequence of diagrams.}
	For integer diagrams obeying \eqref{eq:gscale}, the ratios of the
	limiting heights may be irrational. For each diagram set
	\[
	h_{j,D}=D_j/D,\qquad\lambda_{j,D}=k_j/k,\qquad\xi_D=k/(aD^4).
	\]
	Use these parameters in the continuum problem \eqref{eq:gfunctional}
	and denote its minimizer by $r^{[D]}$. Assume regular profiles with
	common compact support bounds and uniformly bounded variation of
	their first derivatives extended by zero. Write $\alpha^{[D]}$
	and $\beta_4^{[D]}$ for \eqref{eq:gquartic} evaluated on this
	profile. Compactness and the Euler inequalities identify every
	subsequential limit with the unique limiting minimizer. The kernels
	in \eqref{eq:gPhi} and their derivatives are uniformly bounded for
	these heights, so $\alpha^{[D]}\to\alpha$ and
	$\beta_4^{[D]}\to\beta_4$.
	
	The derivative bound gives
	$|\widehat r^{[D]}(p)|\leq C/(1+p^2)$ uniformly. Hence
	\eqref{eq:gcross} still gives $B_D^2=O(D^{-3})$ with all kernels
	evaluated at the actual heights. In \eqref{eq:gdiscfirst} the
	mass discrepancy is now just $-1/k$ on the lowest disk. The trap
	coefficient is exact and the diagonal and entropy costs are unchanged.
	Since the limiting heights are separated and positive, the lower
	bound in \eqref{eq:gdual} holds uniformly. Equations
	\eqref{eq:gconcentrate} and \eqref{eq:gtests} therefore give
	\[
	\mathbb E|\alpha_Y-\alpha^{[D]}|^2=O(D^{-3}\log D).
	\]
	Evenness of the moving potential $\Phi^{[D]}$ and the uniform gap
	away from its minimum give the cubic and quartic estimates of
	\eqref{eq:gdrift} with $\beta_4$ replaced by $\beta_4^{[D]}$.
	The choice of center matters. For one disk with
	$k=\lfloor a(\xi+D^{-1/2})D^4\rfloor$, the shift
	$\alpha^{[D]}-\alpha$ is of order $D^{-1/2}$ by
	appendix~\ref{app:gsingle}.
	
	Expand \eqref{eq:gmvec} at $\alpha^{[D]}$. The square of the mean
	shift about this value is $o(D^{-2})$. Fitting $U_{\rm bg}$ removes
	the tangent term at this same point, giving
	\[
	D^2\big[V_{\rm bg}-V_0(\alpha_{\rm fit})\big]
	=-\frac{\beta_4^{[D]}}8
	\left.\frac{\Delta_3}{m_0\Delta_2}\right|_{\alpha^{[D]}}+o(1).
	\]
	The fitted residual thus has the limit \eqref{eq:gdistinguish}
	for any rate of convergence in \eqref{eq:gscale}.
	
	\subsection{One disk and two configurations of four disks}
	\label{app:gsingle}
	
	For one disk of radius $b$ in scaled units set
	$F_b=\pi\xi r_1/2$, $\mu=\xi\nu_1/2+1/3$ and let $K_b$ denote
	convolution with $P_2$ restricted to $[-b,b]$. Extend $F_b$ by
	zero outside. The Euler equation and the normalization~\cite{NSexist} read
	\begin{equation}
		(1-K_b)F_b=\mu-s^2,\qquad F_b(b)=0,\qquad
		\xi=\frac{2}{\pi}\int_{-b}^b F_b(s)\,ds .
		\label{eq:gsingledisk}
	\end{equation}
	For finite $b$, $\|K_b\|_\infty<1$ and
	$h_b=(1-K_b)^{-1}1$ is positive, even and decreasing for $s>0$
	by the Neumann series. Convolution of even decreasing nonnegative
	functions preserves this ordering, as seen by superposing interval
	indicators. The boundary condition fixes $\mu$ uniquely. In fact
	$(1-K_b)F_b'=-2s$, by integration by parts using both endpoint
	values. The odd kernel $P_2(s-t)-P_2(s+t)$ is positive on
	$s,t>0$. Hence $F_b'<0$ for $s>0$, and $F_b$ is positive inside.
	Outside, $s^2-\mu-P_2*F_b$ increases from zero. This constructs
	the equilibrium profile for every radius.
	
	Rescaling to a fixed interval permits differentiation with respect
	to $b$. At fixed interior $s$ the boundary terms vanish, giving
	\begin{equation}
		\partial_b F_b=\mu' h_b,\qquad
		\mu'=-\frac{F_b'(b^-)}{h_b(b)}>0,\qquad \xi'(b)>0 .
	\end{equation}
	At small $b$, $F_b=O(b^2)$ and $\xi\to0$. If the mass stayed
	bounded as $b\to\infty$, then $\mu=b^2-(P_2*F_b)(b)$ would diverge.
	Equation \eqref{eq:gsingledisk} on a fixed central interval would
	force the mass to diverge as well. Thus the parametrization covers
	all positive $\xi$.
	
	Put $v=v_1$ from \eqref{eq:gPhi}. Then
	\begin{align}
		\zeta&=1+\frac{1}{2\pi}\int_{-b}^b v''F_b\,ds,\qquad
		\frac{d\zeta}{db}=\frac{\mu'}{2\pi}\int_{-b}^b v''h_b\,ds,\notag\\
		v'(s)&=\frac{4s(s^2-3)}{(1+s^2)^3}.
	\end{align}
	For $b\leq\sqrt3$ the boundary term $v'(b)h_b(b)$ is nonpositive
	and $-\int_0^b v'h_b'\,ds<0$. For larger radii use the equivalent
	formula with $J=H'_0$ from appendix~\ref{app:gaxis},
	\begin{equation}
		\zeta=\frac12\int_{|s|>b}J''(s)
		[s^2-\mu-(P_2*F_b)(s)]\,ds .
	\end{equation}
	For $b\geq\mathrm{arcosh}(2)/\pi$ the kernel is nonnegative
	on this domain. The bracket vanishes at the edge and has derivative
	$-\mu'(1+P_2*h_b)<0$ with respect to $b$. The two intervals
	overlap. Since $\mu>0$ by monotonicity and its small-radius limit,
	the bracket lies between zero and $s^2$. The two formulas give
	$\zeta=1-3\xi+o(\xi)$ at small radius and $\zeta\to0$ at large
	radius.
	
	For the four-disk construction absorb the constant cubic term into
	$\widetilde\nu_j$ and write
	\begin{equation}
		\pi r_j(s)=
		\left[\widetilde\nu_j-2h_js^2/\xi-F_j(s)\right]_+,\qquad
		F_j=\sum_i (W_{h_jh_i}-\pi\delta_{ij}\delta_0)*r_i .
	\end{equation}
	All kernels in $F_j$ are smooth and even. Their second derivatives
	are uniformly bounded when the charges range in a compact
	neighborhood of the two configurations. For sufficiently small
	$\xi$ the bracket is strictly concave. Subtraction at the edge
	gives $\pi r_j(s)=(2h_j/\xi)(b_j^2-s^2)[1+O(\xi)]$ inside.
	Integration gives the first relation in \eqref{eq:gnarrow}.
	The second follows by parity and $b_j^2=O(\xi^{2/3})$.
	Tightness, strict convexity and trial profiles with rescaled masses
	give weak continuity of the minimizing densities in the masses.
	The moments in \eqref{eq:ggeom} are therefore continuous.
	
	For $\mathbf h=(2,3,4)$ with powers taken entrywise one finds
	\begin{align}
		\mathbf h\cdot\mathbf v&=\mathbf h\cdot\mathbf w=0,\qquad
		\mathbf h^{-4}\cdot\mathbf v=0,\qquad
		\mathbf h^{-4}\cdot\mathbf w=31/256,\notag\\
		\mathbf h^{-6}\cdot\mathbf v&=14143/2304,\qquad
		\mathbf h^{-6}\cdot\mathbf w=127/4096.
	\end{align}
	Thus $\delta M_4^{\rm g}=(31/256)s+O(\xi^{2/3})$ uniformly at
	fixed $t$ in \eqref{eq:gchoice}. The signs at
	$s=\pm C\xi^{2/3}$ are opposite for large fixed $C$ and sufficiently
	small $\xi$. At a zero the change in $M_6^{\rm g}$ remains positive.
	For integer realizations take the same $D$ and $k$ on both sides
	and round the upper multiplicities. The mismatch in $M/D$ is a
	bounded integer $e$. Adding $-e$ blocks of height $2$ and $e$
	blocks of height $3$ increases $M/D$ by $e$, with negative
	increments interpreted as removals. Taking $e$ to be the required
	correction enforces exact equality of the total ranks. The resulting
	ratio errors are $O(k^{-1})=O(D^{-4})$.
	
	\subsection{Limits of reconstruction from the splitting curve}
	\label{app:inversebounds}
	
	Consider unknown backgrounds in the continuum limit \eqref{eq:gscale}
	at $\xi=h_1=\lambda_1=1$. The lowest density can respond to changes
	in the upper charges. In each pair below the total block count and
	momentum in scaled units agree.
	
	\paragraph{Finitely many measurements.}
	For $d$ continuous real readings, choose $d+3$ upper heights
	$\mathbf h=(h_2,\ldots,h_{d+4})$ far apart and far above the first
	disk. Vary the upper charges on the sphere $S^d$ given by
	\[
	\boldsymbol\lambda=\mathbf 1+v,\qquad
	v\cdot\mathbf 1=v\cdot\mathbf h=0,\qquad |v|=1/4 .
	\]
	In the positive-part formula for $\pi r_j$ in
	appendix~\ref{app:gsingle}, the second derivative of the bracket
	is bounded above by $-4h_j+\lambda_j/(4h_j^3)+o(1)<0$.
	Indeed $\pi\|P_{2h_j}''\|_\infty=1/(4h_j^3)$ and the other
	kernels have uniformly small second derivatives at large separation.
	Each profile therefore has one interval of support with simple
	edges. Confinement and uniqueness give continuous dependence on
	the charges as in appendix~\ref{app:gsingle}. The smooth convolutions converge
	locally uniformly, and the mass constraints fix the limiting
	constants in the brackets. The excesses have a common quadratic
	bound, so the exponential tails of $H_u$ give uniform convergence
	of the splitting curves. The Borsuk--Ulam
	theorem~\cite{Borsuk} gives opposite points with identical readings
	and charge vectors a distance $1/2$ apart. Here the number of disks
	can grow with the number of readings.
	
	\begin{samepage}
		\paragraph{Four disks with no upper bound on height.}
		Take heights $(1,L,2L,3L)$ and compare charges $(1,1,1,1)$ and
		$(1,1+t,1-2t,1+t)$ at fixed $0<t<1/2$. For each $L$ take
		\eqref{eq:gscale} first. The same concavity estimate holds for
		large $L$. The potential $T=\sum_{j>1}W_{1h_j}*r_j$ on the lowest
		disk satisfies $\|T''\|_\infty=O(L^{-4})$ by the image subtraction
		in \eqref{eq:gP} and $\|\partial_h P_h''\|_\infty=O(h^{-4})$.
		By evenness $\widetilde T(s)=T(s)-T(0)=O(L^{-4}s^2)$.
		
		Writing $r=r_1$ and absorbing the constant in $c$, we have
		\[
		\pi r=[c-2s^2+\pi P_2*r-\widetilde T]_+ .
		\]
		The convolutions are uniformly bounded, so unit mass bounds $c$
		and confines both supports to a common interval $I=[-B,B]$.
		Write $\delta$ for the difference of the two solutions. Adding
		their variational inequalities cancels $\delta c$ and gives
		\[
		\pi\left(1-\sup_{s\in I}\int_I P_2(s-y)\,dy\right)
		\|\delta r\|_2^2
		\leq \pi\langle\delta r,\delta r-P_2*\delta r\rangle
		\leq -\langle\delta r,\delta\widetilde T\rangle .
		\]
		The positive prefactor gives $\|\delta r\|_2=O(L^{-4})$.
		By monotonicity in $c$ and equality of masses,
		$|\delta c|\leq\|\pi P_2*\delta r-\delta\widetilde T\|_{L^\infty(I)}
		=O(L^{-4})$. It follows that
		\[
		{\cal E}_1=[2s^2-\pi P_2*r+\widetilde T-c]_+,\qquad
		|\delta{\cal E}_1(s)|\leq C L^{-4}(1+s^2).
		\]
		The strip kernel $H_u$ has mass $u$ and second moment $u(1-u^2)/3$.
		Comparing also with $T=0$ shows that $\mathcal I_*$ tends to its
		positive one-disk value. Hence
		\[
		\sup_{0<u<1}\left|\delta\!\left(\frac{{\cal I}_1(u)}{{\cal I}_*}\right)\right|
		=O(L^{-4}),\qquad
		|\delta\boldsymbol\lambda|=\sqrt{6}\,t .
		\]
		The inverse from the normalized curve to the charges therefore
		fails to be uniformly continuous on this family.
	\end{samepage}
	
	\par
\end{document}